\documentclass[12pt,dvipsnames]{article}

\usepackage{iftex}
\ifLuaTeX
\usepackage{polyglossia}
\usepackage{fontspec}
\setmainlanguage{english}
\usepackage[nosort]{cite}
\else
\usepackage[utf8]{inputenc}
\usepackage[T1]{fontenc}
\usepackage[nosort]{cite}
\usepackage[english]{babel}
\fi

\usepackage[top=2cm,bottom=2cm,outer=2.5cm,inner=2.5cm,marginparwidth=2.5cm]{geometry}
\usepackage{fvextra}
\usepackage{authblk}
\usepackage{mathrsfs}
\usepackage{xcolor}
\usepackage{tabularx}
\usepackage{booktabs}
\usepackage{longtable}
\usepackage[all]{xy}
\usepackage[margin=1cm]{caption}

\ifLuaTeX
\usepackage[unicode]{hyperref}
\usepackage{pdftexcmds}
\makeatletter
\let\pdfstrcmp\pdf@strcmp
\makeatother
\else
\usepackage{hyperref}
\fi

\usepackage{graphicx}
\usepackage{tikz}
\usepackage{pgfplots}
\usetikzlibrary{arrows.meta,shapes.geometric}
\usetikzlibrary{external}
\tikzifexternalizing{\AtBeginDocument{\renewcommand{\tableofcontents}{}}}{}
\newcommand{\drawcurve}[2][]{%
  \begingroup
  \edef\kcurve{\noexpand\draw[#1] \csname curve@#2\endcsname;}%
  \kcurve
  \endgroup
}
\newcommand{\drawmarks}[3][]{%
  \begingroup
  \edef\kmarks{\noexpand\foreach \noexpand\p in {\csname curve@#3\endcsname}
    \noexpand\fill[#1] \noexpand\p circle (#2);}%
  \kmarks
  \endgroup
}
\pgfplotsset{compat=1.18}
\usepgfplotslibrary{groupplots}
\usepackage{amsmath}
\usepackage{amsfonts}
\usepackage{amssymb}
\usepackage{empheq}
\usepackage{romanbar}
\usepackage{dsfont}
\usepackage{slashed}
\usepackage{lmodern}
\usepackage{caption}
\usepackage{subcaption}
\usepackage{titlesec}
\usepackage{fancyhdr}
\usepackage{abstract}
\usepackage[super]{nth}
\usepackage{tocloft}
\usepackage{mathtools}
\usepackage{hhline}

\hypersetup{
pdfstartview={FitH},
pdftitle={},
pdfauthor={},
pdfsubject={},
pdfcreator={},
pdfkeywords={},
colorlinks=true,
citecolor=MidnightBlue,
linkcolor=MidnightBlue,
urlcolor=MidnightBlue
}

\numberwithin{equation}{section}
\DeclareMathOperator{\tr}{tr}

\DeclareMathOperator{\diag}{diag}

\DeclareMathOperator{\Pf}{Pf}
\DeclareMathOperator*{\res}{res}

\DeclareMathAlphabet{\mathsfbf}{OT1}{lmss}{bx}{n}
\def\aQ{\mathsfbf{Q}}
\def\aP{\mathsfbf{P}}
\def\aq{\mathsfbf{q}}
\def\ap{\mathsfbf{p}}

\def\bC{\mathbb{C}}
\def\bR{\mathbb{R}}

\def\bB{\mathbb{B}}
\def\bA{\mathbb{A}}

\def\bZ{\mathbb{Z}}

\def\cN{{\mathcal{N}}}

\def\cQ{{\mathcal{Q}}}

\newcommand{\slf}{\mathfrak{sl}}
\newcommand{\osp}{\mathfrak{osp}}

\newcommand{\bea}{\begin{eqnarray}}
\newcommand{\eea}{\end{eqnarray}}
\newcommand{\beq}{\begin{equation}}
\newcommand{\eeq}{\end{equation}}
\newcommand{\bal}{\begin{equation}\begin{aligned}}
\newcommand{\eal}{\end{aligned}\end{equation}}

\makeatletter
\long\def\OLD#1{{\color [gray]{0.55}%
\let\label\@gobble \let\ltx@label\@gobble \let\label@in@display\@gobble
[{\bf OLD:} #1]}}
\makeatother

\title{
The Spectrum of Strings on $AdS_5\times S^5$
\vspace{5mm}}
\author{Nadav~Drukker%
\thanks{\href{mailto:nadav.drukker@gmail.com}{nadav.drukker@gmail.com}}}
\affil{\it Department of Mathematics, King's College
London,\protect\\London,
WC2R 2LS, United Kingdom \vspace{4pt}}

\date{}

\let\oldus\_ \renewcommand{\_}{\oldus\allowbreak}
\begin{document}

\maketitle\phantomsection\label{doc}

\begin{abstract}
We solve the spectral problem of light strings in $AdS_5\times S^5$ 
in a systematic expansion at large 't~Hooft coupling. The quantum spectral 
curve of planar $\mathcal N=4$ SYM has a strong coupling limit, 
in which each state is represented by a pair of 
polynomials---the limits of Fredholm determinants. 
The polynomials satisfy a finite set of algebraic equations, 
their zeros give the energy, and the corrections to both 
follow order by order from linear equations. We 
find the dimension of the Konishi operator analytically to 
tenth order and those of a few thousand other states to fifth 
order. With angular momentum on $S^5$ the states at each 
excitation level combine into algebraic curves, and varying 
also the spin or twist joins these into surfaces, whose 
slices include the Regge trajectories. A similar formalism 
applies to strings on $AdS_3\times S^3\times T^4$ and 
to ABJM theory, and we provide 
new data on the spectrum of these theories.

\end{abstract}

\thispagestyle{empty}
\newpage
{\renewcommand{\boldsymbol}{}
\tableofcontents}

\section{Introduction}

What is the mass of the lightest massive string in $AdS_5\times S^5$? In
flat space it is
$m^2 = 4/\alpha'$~\cite{Virasoro:1969me,Shapiro:1970gy,Green:1981yb}. In $AdS_5\times S^5$ the
$AdS$/CFT correspondence~\cite{Maldacena:1997re,Gubser:1998bc,Witten:1998qj}
identifies the string with the Konishi operator~\cite{Konishi:1983hf} of
$\cN=4$ supersymmetric Yang--Mills
theory~\cite{Brink:1976bc,Gliozzi:1976qd}. The answer is its dimension at
large 't~Hooft coupling $\lambda$~\cite{tHooft:1973alw},
\begin{equation}\label{eq:konishi_intro}
\Delta = 2\lambda^{1/4} - 2 + \frac{2}{\lambda^{1/4}}
+ \frac{1/2 - 3\zeta_3}{\lambda^{3/4}}
+ \frac{1/2 + 6\zeta_3 + 15\zeta_5/2}{\lambda^{5/4}}
+ \mathcal{O}(\lambda^{-7/4})\,.
\end{equation}
The first term is the flat-space mass and dates from
1998~\cite{Gubser:1998bc}. The next two took more than a
decade~\cite{Roiban:2009aa,Gromov:2011de,Roiban:2011fe,Vallilo:2011fj,%
Beccaria:2011uz}, and
each of the following ones required a new
idea~\cite{Gromov:2011bz,Basso:2011rs,Gromov:2014bva} or a fit to numerical
data~\cite{Hegedus:2016eop,Ekhammar:2024rfj}. This work derives the series
systematically. It is given in closed form through order $\lambda^{-19/4}$
in \eqref{eq:Konishi_exact}, and with the same method we computed 
the dimensions of a few thousand other string states to order 
$\lambda^{-9/4}$.

These states have a structure that no single one of them reveals. The
simplest example is a pair of states of spin two at the second string level,
with angular momentum $J$ on $S^5$ and~\cite{Ekhammar:2024rfj}
\begin{equation}\label{eq:pair_intro}
(\Delta + 2)^2 = 8\sqrt{\lambda} + J^2 + 4
+ \frac{1}{\sqrt{\lambda}}\left(
\frac{5J^2 - 16 \pm 3\sqrt{J^4 - 4J^2 + 36}}{2} - 48\zeta_3\right)
+ \mathcal{O}(\lambda^{-1})\,.
\end{equation}
Neither expression is a polynomial in $J^2$, rather they are the 
roots of a quadratic equation, so 
the two states live on two sheets of one algebraic curve. 
We organise the computed string spectrum on such algebraic curves, 
and higher dimensional surfaces. 
In the limit $\lambda\to\infty$ such curves are built 
from two copies of a simpler one,
for the left-movers and the right-movers of the string. Each point on the
simpler curve is a polynomial, and two conditions at its zeros 
capture the full spectral problem.

String theory has not provided these results directly. Its various
formulations on this
background~\cite{Metsaev:1998it,Berkovits:2000fe} have failed to provide a
systematic perturbative framework for the simplest string states, with
charges of order one and low excitation number. Supergravity describes the
protected operators~\cite{Kim:1985ez} and semiclassical strings those of
large charge or large
spin~\cite{Berenstein:2002jq,Gubser:2002tv,Frolov:2002av,Callan:2003xr,%
Callan:2004uv,Beisert:2005bm,Gromov:2007aq,Gromov:2008ec,Beccaria:2010ry,%
Beccaria:2012xm}. In between,
results were derived by extrapolation from other corners of the parameter
space or by indirect methods like the conformal
bootstrap~\cite{Beem:2013qxa,Goncalves:2014ffa,Alday:2022uxp,Alday:2022xwz,%
Alday:2023jdk,Alday:2023flc,Alday:2023mvu,Fardelli:2023fyq,Julius:2023hre,%
Ekhammar:2026deo}. The recent work employing string field
theory~\cite{Cho:2018nfn,Cho:2025coy,Cho:2026kue,Alday:2026jkn} is an
exception to this.

Integrability allows us to resolve this problem. Its ingredients are
assembled from both gauge theory and string theory
inputs~\cite{Minahan:2002ve,Beisert:2003tq,Beisert:2003yb,Bena:2003wd,%
Kazakov:2004qf,Arutyunov:2004vx,Beisert:2005fw,Beisert:2005tm,Janik:2006dc,%
Beisert:2006ez,Beisert:2010jr}. They were combined in the thermodynamic
Bethe ansatz~\cite{Zamolodchikov:1989cf,Dorey:1996re,Ambjorn:2005wa,%
Arutyunov:2007tc,Bombardelli:2009ns,Gromov:2009bc,Gromov:2009tv,%
Arutyunov:2009zu,Arutyunov:2009ur,Arutyunov:2009kf,Cavaglia:2010nm,%
Balog:2011nm,Gromov:2011cx}, and its most advanced incarnation, the
quantum spectral curve
(QSC)~\cite{Gromov:2013pga,Gromov:2014caa,Gromov:2017blm}, describes the
spectrum at all values of the coupling
\begin{equation}\label{eq:coupling}
g = \frac{\sqrt{\lambda}}{4\pi}\,.
\end{equation}
It is very efficient perturbatively at small
$g$~\cite{Marboe:2014gma,Marboe:2017dmb,Marboe:2018ugv}, going far beyond
earlier results~\cite{Fiamberti:2007rj,Velizhanin:2008jd,Bajnok:2008bm,
Bajnok:2009vm,Arutyunov:2010gb,Leurent:2013mr}, and applicable numerically at
finite $g$~\cite{Gromov:2015wca,Hegedus:2016eop}. Strong coupling was
reached only by tracing operators numerically from weak to
intermediate coupling and
extrapolating~\cite{Gromov:2009zb,Frolov:2010wt,Frolov:2012zv,%
Hegedus:2016eop,Gromov:2023hzc,Ekhammar:2024rfj}. In practice, this was done
for 219 states to varying degrees of accuracy in the heroic
work~\cite{Gromov:2023hzc}.

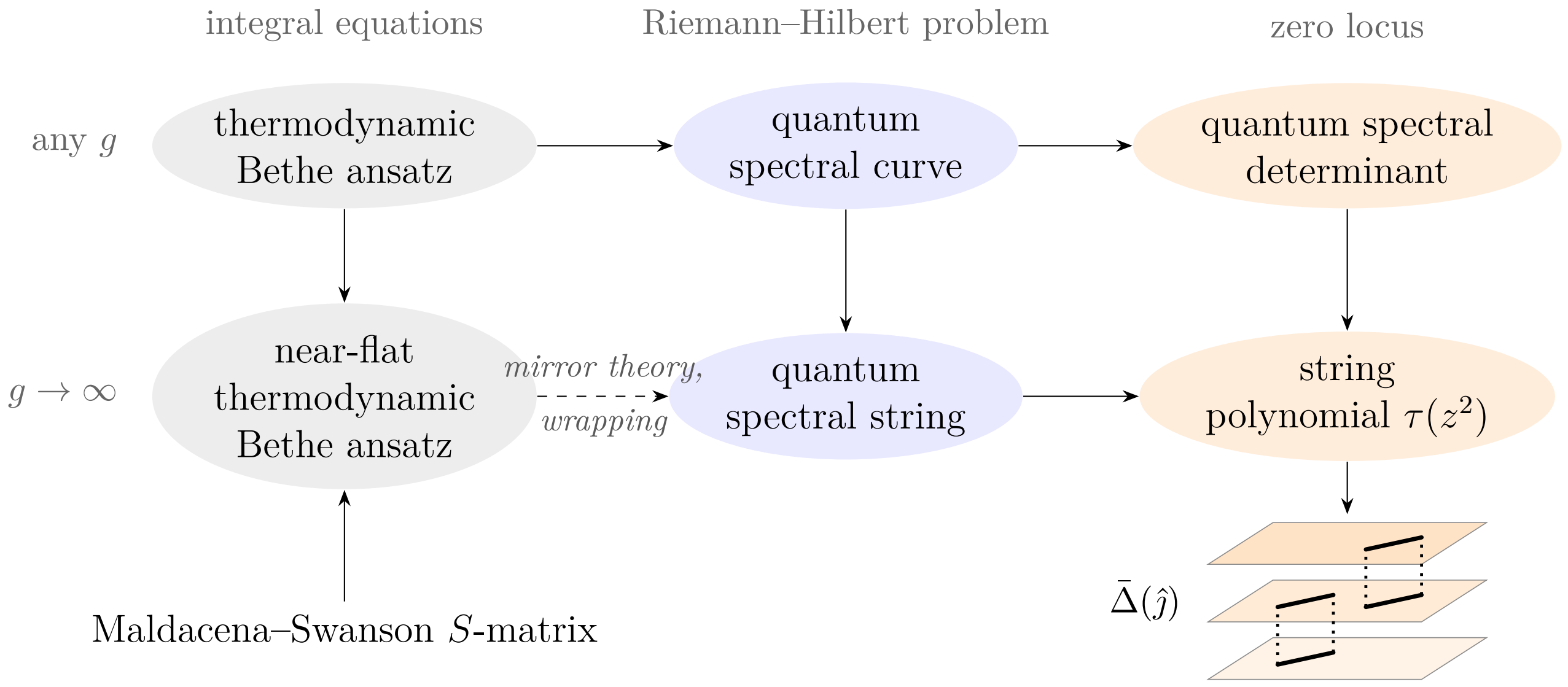
\begin{figure}[t]
\centering
\begin{tikzpicture}[>={Stealth[length=5pt]},
  blob/.style={ellipse, align=center, inner sep=1.5pt, minimum width=3.3cm,
    minimum height=1.35cm, draw=none},
  A/.style={blob, fill=black!7},
  B/.style={blob, fill=blue!9},
  C/.style={blob, fill=orange!14},
  lab/.style={font=\footnotesize\itshape, text=black!65},
  hd/.style={font=\small, text=black!60}]
\def\cx{5.4} \def\ry{2.7}
\node[hd] at (0,1.3) {integral equations};
\node[hd] at (\cx,1.3) {Riemann--Hilbert problem};
\node[hd] at (2*\cx,1.3) {zero locus};
\node[hd, anchor=east] at (-2.3,0) {any $g$};
\node[hd, anchor=east] at (-2.3,-\ry) {$g \to \infty$};
\node[A] (tba) at (0,0) {thermodynamic\\ Bethe ansatz};
\node[B] (qsc) at (\cx,0) {quantum\\ spectral curve};
\node[C] (qsd) at (2*\cx,0) {quantum spectral\\ determinant};
\node[A, minimum height=1.9cm] (nf) at (0,-\ry) {near-flat\\ thermodynamic\\ Bethe ansatz};
\node[B] (qss) at (\cx,-\ry) {quantum\\ spectral string};
\node[C] (sp) at (2*\cx,-\ry) {string\\ polynomial $\tau(z^2)$};
\node (ms) at (0,-2*\ry+0.2) {Maldacena--Swanson $S$-matrix};
\draw[->] (tba) -- (qsc);
\draw[->] (qsc) -- (qsd);
\draw[->] (tba) -- (nf);
\draw[->] (qsc) -- (qss);
\draw[->] (qsd) -- (sp);
\draw[->, dashed] (nf) -- node[lab, above] {mirror theory,} node[lab, below] {wrapping} (qss);
\draw[->] (qss) -- (sp);
\draw[->] (ms) -- (nf);
\begin{scope}[shift={(2*\cx-1.5,-2*\ry-0.35)}]
  \foreach \h/\c in {0/orange!10, 0.62/orange!16, 1.24/orange!22}{
    \fill[\c, draw=black!45, line width=0.3pt]
      (0,\h) -- (2.3,\h) -- (3.0,\h+0.45) -- (0.7,\h+0.45) -- cycle;}
  \foreach \xa/\xb/\h in {0.75/1.35/0, 0.75/1.35/0.62, 1.7/2.3/0.62, 1.7/2.3/1.24}{
    \draw[black, line width=1.3pt, line cap=round] (\xa,\h+0.16) -- (\xb,\h+0.29);}
  \foreach \x/\ya in {0.75/0.16, 1.35/0.29}{
    \draw[black, line width=0.9pt, dotted] (\x,\ya) -- (\x,\ya+0.62);}
  \foreach \x/\ya in {1.7/0.78, 2.3/0.91}{
    \draw[black, line width=0.9pt, dotted] (\x,\ya) -- (\x,\ya+0.62);}
  \coordinate (rs) at (1.5,1.78);
  \node[font=\small, anchor=east] at (-0.15,0.85) {$\bar\Delta(\hat\jmath)$};
\end{scope}
\draw[->] (sp) -- (rs);
\end{tikzpicture}
\caption{The formulations of the spectral problem used in this paper. The
upper row holds at any coupling and the lower row is its strong coupling
limit. The relation to the Maldacena--Swanson 
$S$-matrix~\cite{Maldacena:2006rv,Klose:2007rz} and 
its TBA are not included in this paper but are outlined 
in the ancillary note \texttt{tba.tex}. 
The string polynomials at a
given level are the sheets of one curve over $\hat\jmath$.}
\label{fig:formulations}
\end{figure}
We close the gap with an analytic strong coupling limit of the QSC.
The limit is a problem of the same form, the quantum spectral string, and is
solved by a Fredholm determinant~\cite{IIKS,Harnad:1997hf} that reduces to the 
aforementioned polynomial. The
corrections in $1/g$ follow from linear equations and varying the spin together
with the level joins the curves into Regge surfaces. 
Figure~\ref{fig:formulations} summarises the steps.
The same limit
applies to strings on $AdS_3\times S^3\times T^4$~\cite{Babichenko:2009dk, 
Cavaglia:2021eqr,Ekhammar:2021pys,Cavaglia:2022xld,Ekhammar:2024kzp, 
Cavaglia:2026scj,Cavaglia:2026tqc,Ekhammar:2026ykk}
and with some 
further complications to ABJM theory~\cite{Aharony:2008ug,%
Cavaglia:2014exa,Bombardelli:2017vhk,Bombardelli:2018bqz}. The
following section presents the formalism and outlines the results. The
details are in ten appendices and in the ancillary files described in
Section~\ref{sec:main_outlook}.

\subsection*{Methodology}
This project relied heavily on AI tools to derive 
the results under my guidance. Code was all 
written and run by LLMs that also wrote 
all the supplementary material and drafts of the main text. 
I checked the derivations and compared all 
results to those already in the literature. For previously 
unknown expressions I tried to find independent cross checks.

\section{Main results}
\label{sec:QSS}

\subsection{From the quantum spectral curve to a polynomial}
\label{sec:main_polynomial}

The quantum spectral curve~\cite{Gromov:2013pga,Gromov:2014caa}, reviewed
in Appendix~\ref{sec:QSC:qsc}, describes
a string state by four functions $\mathbf{P}_a(u)$ associated with $S^5$ and four
functions $\mathbf{Q}_i(u)$ associated with $AdS_5$. They have branch points at
$u = \pm 2g$, and the charges of the state are in their powers at large $u$, for
example
\begin{equation}\label{eq:PQ_main}
\mathbf{P}_1 \sim u^{-\frac{J}{2} - 1}\,, \qquad
\mathbf{Q}_1 \sim u^{\frac{\bar\Delta - S}{2}}\,, \qquad
\bar\Delta = \Delta + 2\,,
\end{equation}
with $J$ the angular momentum on $S^5$ and $S$ the spin. The continuation of these
functions around the branch points is a Riemann--Hilbert problem.
Following Its, Izergin, Korepin and Slavnov
(IIKS)~\cite{IIKS, Harnad:1997hf}, Appendix~\ref{sec:sol} solves it in terms of
a Fredholm determinant on a cut in the variable $y = e^{2\pi(u - 2g)}$. The
solution replaces $\mathbf{P}_a$ and $\mathbf{Q}_i$ by functions
$\ap_a$ and $\aq_i$ of the endpoint of the cut
\eqref{eq:Phidef}, \eqref{eq:PhiP_jump}, which have poles at the
zeros of the determinant. The state is encoded in the positions of these zeros,
and we call the determinant the quantum spectral determinant.

As $g \to \infty$ the two branch points move apart, and a light string is
described by what happens at a finite distance from each of
them~\cite{Maldacena:2006rv,Ekhammar:2024rfj}. Good
coordinates near $u = 2g$ are $y$ and $z$, defined in terms of the Zhukovsky
variable $x$~\cite{Beisert:2004hm} by
\begin{equation}\label{eq:wzdef0}
\frac{u}{2g}=\frac{1}{2}\Bigl(x + \frac{1}{x}\Bigr)
=\frac{8\pi g+z^2}{8\pi g - z^2}\,,
\qquad
z = 2\sqrt{2\pi g}\,\frac{x - 1}{x + 1}\,,
\qquad
\log y = \frac{z^2}{1 - z^2/(8\pi g)}\,.
\end{equation}
The second branch point is at $z = \infty$ and has the coordinate $8\pi g/z$. The
limit of the spectral curve at fixed $z$ is taken in
Appendix~\ref{sec:deriveQSS}, and we call it the quantum spectral string (QSS).
The two branch points become two copies of the same problem, one for the
left-movers of the string and one for the right-movers.

In this limit the Fredholm determinant is a polynomial,
\begin{equation}\label{eq:tau_main}
\tau(z^2) = z^{2L} + c_1z^{2L-2} + \dots + c_L\,,
\end{equation}
which we call the string polynomial. It has $L$ pairs of zeros $\pm z_*$, and
$L$ is the excitation level of the string, as shown in
Section~\ref{sec:main_energies}. Its zeros are the poles of
the functions 
$\ap_a$ and $\aq_i$ that are then rational up to an exponential. 
The first components are
\begin{equation}\label{eq:pq_main}
\ap_1 \propto e^{-Jz/2\sqrt{2\pi g}}\,\frac{M_1(z)}{\tau(z^2)}\,, \qquad
\aq_1 \propto e^{\bar\Delta z/2\sqrt{2\pi g}}\,\frac{N_1(z)}{\tau(z^2)}\,,
\end{equation}
where $M_1$ and $N_1$ are also polynomials and the exponentials are the limits of
$x^{-J/2}$ and $x^{\bar\Delta/2}$, which carry the powers of $u$ in
\eqref{eq:PQ_main}. The components $a, i = 2$ have the same form and
$a, i = 3, 4$ have the inverse exponentials. The spectral problem
is reduced to finding these polynomials. 

\subsection{The conditions at the zeros}
\label{sec:main_conditions}

The zeros of $\tau$ supply the quantisation condition,
since the functions $\mathbf{P}_a$ and
$\mathbf{Q}_i$ have no poles there, as shown in
Appendix~\ref{sec:poles}. For states with
left-right symmetry this means that the Laurent expansions of
$\aq_i$ as functions of $y$, and of $\ap_a$ as functions of $1/y$, have no
constant term,
\begin{equation}\label{eq:no_constant_main}
\aq_i = \frac{\text{const}}{y - y_*} + \mathcal{O}(y - y_*)\,, \qquad
\ap_a = \frac{\text{const}}{1/y - 1/y_*} + \mathcal{O}(1/y - 1/y_*)\,.
\end{equation}
At $g = \infty$ the variable $y$ is $e^{z^2}$. The change of variables from $y$ to
$z$ produces a constant term, and the expansion
$(c_{-1})_i/(z - z_*) + (c_0)_i + \dots$ of $\aq_i$ at a zero $z_*$, and
the same with the index $a$ for $\ap_a$, has
\begin{equation}\label{eq:conditions_main}
(c_0)_i = -\Bigl(z_* + \frac{1}{2z_*}\Bigr)(c_{-1})_i\,, \qquad\qquad
(c_0)_a = \Bigl(z_* - \frac{1}{2z_*}\Bigr)(c_{-1})_a\,.
\end{equation}

These conditions determine the polynomials. The simplest case is $L = 1$, with
$\tau = z^2 - z_*^2$, where $M_1$ and $N_1$ have degree
one. At large $g$ and finite $J$ the exponential in $\ap_1$ \eqref{eq:pq_main} tends
to $1$. The ratio $c_0/c_{-1}$ of $M_1/\tau$ is
$\partial_zM_1/M_1 - 1/(2z)$ at $z = \pm z_*$, and the condition on $\ap_1$ is
\begin{equation}\label{eq:M1_main}
\partial_zM_1 = z\,M_1 \quad\text{at}\quad z = \pm z_*
\qquad\Rightarrow\qquad
M_1 = z\,, \qquad z_*^2 = 1\,.
\end{equation}
For $\aq_1$ the dimension is large, the exponential remains and the condition is
\begin{equation}\label{eq:N1_main}
\partial_zN_1 = -\Bigl(z + \frac{\bar\Delta}{2\sqrt{2\pi g}}\Bigr)N_1
\ \ \text{at}\ \ z = \pm z_*
\quad\Rightarrow\quad
N_1 = z - \frac{\bar\Delta}{2\sqrt{2\pi g}}\,, \quad
z_*^2 = \frac{\bar\Delta^2}{8\pi g} - 1\,.
\end{equation}
The two values of $z_*^2$ have to agree, so $\bar\Delta^2 = 16\pi g$. With
$4\pi g = \sqrt\lambda$ this is
\begin{equation}\label{eq:mass_one_main}
\tau(z^2) = z^2 - 1\,, \qquad \bar\Delta = \Delta + 2 \simeq 2\lambda^{1/4}\,,
\end{equation}
the lightest massive string in flat space~\cite{Gubser:1998bc}.

For polynomials of higher degree the conditions are written in
Appendix~\ref{sec:algorithm} as polynomial equations for the coefficients of
$\tau$, $M_1$ and $N_1$, and are solved in the same way.

\subsection{The energy and the Konishi operator}
\label{sec:main_energies}

To go beyond the leading order \eqref{eq:mass_one_main}, we relate the
dimension to the positions of the zeros. At large $u$ the dimension appears in the
combination $\langle\mathbf{Q}, \partial_u\mathbf{Q}\rangle$, which is quadratic in
the four functions $\mathbf{Q}_i$~\cite{Gromov:2014caa} \eqref{eq:R_Q_bracket}. For states of spin $S = 2$ in the
symmetric traceless representations of $SO(6)$ it is
\begin{equation}\label{eq:QdQ_main}
\frac{\langle\mathbf{Q}, \partial_u\mathbf{Q}\rangle}{2\pi i}
= -\frac{\bar\Delta^2 - J^2}{4\pi u^2} + \mathcal{O}(u^{-3})\,.
\end{equation}
The same combination of the functions $\aq_i$ has a pole with residue $-1$ at every
zero of $\tau$ \eqref{eq:currentpole}. We first ignore the difference between
$\mathbf{Q}_i$ and $\aq_i$ away from the poles, and apply the residue theorem on the
$z$ sphere to the one-form
\begin{equation}\label{eq:oneform_main}
\frac{u}{2g}\,\frac{\langle\aq, \partial_u\aq\rangle}{2\pi i}\,du\,,
\qquad \frac{u}{2g} = 1 + \frac{\log y}{4\pi g}\,.
\end{equation}
The point $u = \infty$ is at $z = \pm2\sqrt{2\pi g}$, and for both signs the
residue is $(\bar\Delta^2 - J^2)/(8\pi g)$. The $2L$ zeros of $\tau$ near each branch point
contribute $-1 - \log y_*/(4\pi g)$ each. When the string polynomials at the
two branch points are equal, the sum of all the residues is
\begin{equation}\label{eq:residues_main}
\frac{\bar\Delta^2 - J^2}{4\pi g} - 4L
- \frac{2}{4\pi g}\sum_{z_*}\log y_* = 0\,.
\end{equation}
The number of zeros gives again the leading term $\bar\Delta^2 \simeq 4L\sqrt\lambda$,
which is the flat-space spectrum at the $L$'th excited level. The positions of the
zeros give the correction. The difference between $\mathbf{Q}_i$ and $\aq_i$ is
an integral over the cut, which first contributes a term with
$\zeta_3 = \zeta(3)$, calculated in \eqref{eq:zeta3_residue}. Altogether
\begin{equation}\label{eq:energy_main}
\bar{\Delta}^2 = 4L\sqrt{\lambda} + J^2 + 2\sum_{z_*}\log y_*
- \frac{12L^2\zeta_3}{\sqrt{\lambda}} + \mathcal{O}(\lambda^{-1})\,.
\end{equation}
Appendix~\ref{sec:energy_zeros} has the full derivation and the constants
that other spins and representations add at order $\lambda^0$.

At order $\lambda^{-1/2}$ this requires the first correction to
$z_*^2 = 1$. The condition on $\ap_a$ in \eqref{eq:no_constant_main} holds at finite
$g$, where \eqref{eq:wzdef0} adds to \eqref{eq:conditions_main} the term
$(z_*^3 - z_*)/(4\pi g)$. The polynomial $M_1$ is corrected as well. Between
the two branch points $x^{J/2}\mathbf{P}_1$ behaves as $1/z$ near
$z = 0$, as $z$ near $z = \infty$ and as $1/u$ at large $u$, and is therefore
proportional to
\begin{equation}\label{eq:P_outer_main}
\frac{x}{x^2 - 1} \propto \frac{1}{z}\Bigl(1 - \frac{z^2}{8\pi g}\Bigr)
\qquad\Rightarrow\qquad
M_1 = z + M_1(0) - \frac{z^3}{8\pi g}\,.
\end{equation}
The logarithmic derivative of the factor $x^{-J/2}$ is still that of the exponential
in \eqref{eq:pq_main} at this order, and the condition at $z = \pm z_*$ is
\begin{equation}\label{eq:M1_first_main}
\partial_zM_1 = \Bigl(z + \frac{J}{2\sqrt{2\pi g}}
+ \frac{z^3 - z}{4\pi g}\Bigr)M_1\,.
\end{equation}
The part that is odd in $z$ gives $M_1(0) = -J/(2\sqrt{2\pi g})$, and the even part is
\begin{equation}\label{eq:zstar_main}
1 - \frac{3z_*^2}{8\pi g} = z_*^2 + \frac{z_*^4 - 2z_*^2 - J^2}{8\pi g}
\quad\Rightarrow\quad
z_*^2 = 1 + \frac{J^2 - 2}{8\pi g}\,, \quad
\log y_* = 1 + \frac{J^2 - 1}{8\pi g}\,.
\end{equation}
The logarithm of the zero appears four times in \eqref{eq:energy_main}, and
$8\pi g = 2\sqrt\lambda$, so
\begin{equation}\label{eq:konishi_main_energy}
\bar\Delta^2 = 4\sqrt\lambda + J^2 + 4
+ \frac{2(J^2 - 1 - 6\zeta_3)}{\sqrt\lambda} + \mathcal{O}(\lambda^{-1})\,.
\end{equation}
This agrees
with~\cite{Gromov:2011de,Roiban:2011fe,Vallilo:2011fj,Gromov:2011bz,Basso:2011rs}.
At $J = 2$ the square root gives the first four terms of the Konishi dimension
\eqref{eq:konishi_intro}.

Each further order in $1/g$ is again a set of linear equations, described in
Appendix~\ref{sec:perturbation}. The next corrections to the polynomial are
\eqref{eq:Delta_second_third}, \eqref{eq:tau_third}
\begin{equation}\label{eq:tau_konishi_main}
\begin{aligned}
\tau(z^2) = z^2 - 1 &- \frac{J^2 - 2}{4\,(2\pi g)}
+ \frac{2J^2 - 7}{16\,(2\pi g)^2}
+ \frac{2J^4 - 11J^2 + 30 - 4(3J^2 - 4)\zeta_3}{64\,(2\pi g)^3}
+ \mathcal{O}(g^{-4})\,.
\end{aligned}
\end{equation}
Continuing in this way gives the dimension in closed form through order
$\lambda^{-19/4}$ and numerically through order $\lambda^{-39/4}$, as listed in
Appendix~\ref{sec:detailed_konishi}. Figure~\ref{fig:sl2_spectrum_egr} compares the
series for this state and twenty others of spin two with the weak coupling series
and with the numerical solution of the spectral curve at finite coupling. The
results agree with those obtained from world-sheet perturbation theory and by
extrapolation from finite
coupling~\cite{Roiban:2009aa,Gromov:2011de,Roiban:2011fe,Vallilo:2011fj,%
Gromov:2011bz,Frolov:2012zv,Gromov:2014bva,Hegedus:2016eop,Gromov:2023hzc,%
Ekhammar:2024rfj,Cho:2026kue}.\footnote{Some minor discrepancies are found
in cases where the extrapolation was conjectural.}
The energies of the other states and the orders to which they are known are in
Appendix~\ref{sec:detailed_results}.

\begin{figure}[t]
\tikzexternaldisable 
\input{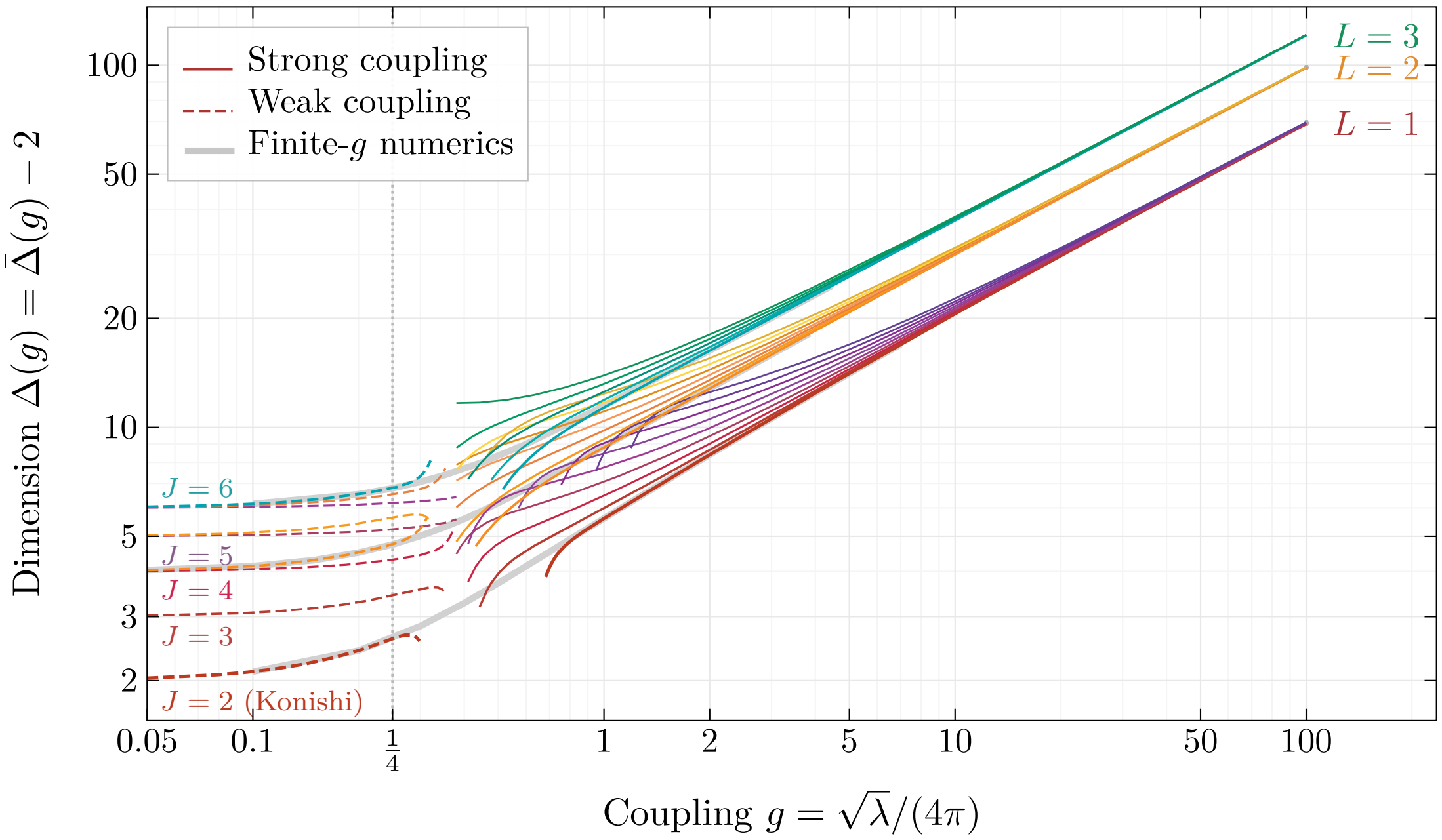}
\centering
\begin{tikzpicture}[x=1cm, y=1cm]
  \foreach \x in {0.28,0.517,0.723,0.904,2.131,2.755,3.197,3.54,3.821,4.058,%
      4.263,4.444,6.295,6.737,7.361,7.598,7.803,7.984,9.212,9.835,10.278,%
      10.901,11.138,11.343,11.524,12.752}
    \draw[gray!8] (\x,0) -- (\x,7.2);
  \foreach \y in {1.504,2.147,2.392,2.604,2.79,4.701,5.157,5.8,6.045,6.257,6.443}
    \draw[gray!8] (0,\y) -- (13.0,\y);
  \foreach \x in {0,1.066,2.475,4.606,5.672,7.08,8.146,10.621,11.686}
    \draw[gray!18] (\x,0) -- (\x,7.2);
  \foreach \y in {0.404,1.048,1.858,2.958,4.057,5.511,6.611}
    \draw[gray!18] (0,\y) -- (13.0,\y);

  \begin{scope}
    \clip (0,0) rectangle (13.0,7.2);
    \drawcurve[black!18, line width=1.9pt]{egr_exact_n1_L2}
    \drawcurve[black!18, line width=1.9pt]{egr_exact_n2_L4}
    \drawcurve[black!18, line width=1.9pt]{egr_exact_n3_L6}
    \drawmarks[black!32]{0.65pt}{egr_exact_g100}

    \draw[gray!55, densely dotted, thick] (2.475,0) -- (2.475,7.2);

    \drawcurve[BrickRed!90!Orange, line width=0.95pt,
      dash pattern=on 3.2pt off 1.4pt]{egr_weak_n1_L2}
    \drawcurve[BrickRed!85!Orchid, line width=0.68pt,
      dash pattern=on 3.2pt off 1.4pt]{egr_weak_n1_L3}
    \drawcurve[BrickRed!65!Magenta, line width=0.62pt,
      dash pattern=on 3.2pt off 1.4pt]{egr_weak_n1_L4}
    \drawcurve[BrickRed!45!Purple, line width=0.60pt,
      dash pattern=on 3.2pt off 1.4pt]{egr_weak_n1_L5}
    \drawcurve[Mulberry!85!RoyalPurple, line width=0.60pt,
      dash pattern=on 3.2pt off 1.4pt]{egr_weak_n1_L6}
    \drawcurve[BurntOrange!95!Red, line width=0.72pt,
      dash pattern=on 3.2pt off 1.4pt]{egr_weak_n2_L4}
    \drawcurve[BurntOrange!90!Yellow, line width=0.62pt,
      dash pattern=on 3.2pt off 1.4pt]{egr_weak_n2_L5}
    \drawcurve[Orange!95!black, line width=0.62pt,
      dash pattern=on 3.2pt off 1.4pt]{egr_weak_n2_L6}
    \drawcurve[TealBlue!85!MidnightBlue, line width=0.75pt,
      dash pattern=on 3.2pt off 1.4pt]{egr_weak_n3_L6}

    \drawcurve[BrickRed!90!Orange, line width=0.95pt]{egr_strong_n1_L2}
    \drawcurve[BrickRed!85!Orchid, line width=0.65pt]{egr_strong_n1_L3}
    \drawcurve[BrickRed!65!Magenta, line width=0.56pt]{egr_strong_n1_L4}
    \drawcurve[BrickRed!45!Purple, line width=0.54pt]{egr_strong_n1_L5}
    \drawcurve[Mulberry!85!RoyalPurple, line width=0.54pt]{egr_strong_n1_L6}
    \drawcurve[Purple!75!RoyalPurple, line width=0.52pt]{egr_strong_n1_L7}
    \drawcurve[Plum!80!RoyalPurple, line width=0.52pt]{egr_strong_n1_L8}
    \drawcurve[RoyalPurple!85!Plum, line width=0.52pt]{egr_strong_n1_L9}
    \drawcurve[RoyalPurple!95!black, line width=0.52pt]{egr_strong_n1_L10}
    \drawcurve[BurntOrange!95!Red, line width=0.70pt]{egr_strong_n2_L4}
    \drawcurve[BurntOrange!90!Yellow, line width=0.60pt]{egr_strong_n2_L5}
    \drawcurve[Orange!95!black, line width=0.56pt]{egr_strong_n2_L6}
    \drawcurve[Apricot!40!Orange, line width=0.54pt]{egr_strong_n2_L7}
    \drawcurve[YellowOrange!85!Brown, line width=0.54pt]{egr_strong_n2_L8}
    \drawcurve[Goldenrod!90!Orange, line width=0.52pt]{egr_strong_n2_L9}
    \drawcurve[Goldenrod!80!Brown, line width=0.52pt]{egr_strong_n2_L10}
    \drawcurve[TealBlue!85!MidnightBlue, line width=0.72pt]{egr_strong_n3_L6}
    \drawcurve[TealBlue!90!Green, line width=0.58pt]{egr_strong_n3_L7}
    \drawcurve[PineGreen!85!TealBlue, line width=0.56pt]{egr_strong_n3_L8}
    \drawcurve[ForestGreen!85!TealBlue, line width=0.54pt]{egr_strong_n3_L9}
    \drawcurve[ForestGreen!90!black, line width=0.52pt]{egr_strong_n3_L10}

    \node[font=\footnotesize, ForestGreen!85!black, anchor=west]
      at (11.805,6.913) {$L = 3$};
    \node[font=\footnotesize, BurntOrange!90!black, anchor=west]
      at (11.805,6.587) {$L = 2$};
    \node[font=\footnotesize, BrickRed!80!RoyalPurple, anchor=west]
      at (11.805,6.026) {$L = 1$};

    \node[font=\scriptsize, BrickRed!90!Orange, anchor=north west, inner sep=1pt]
      at (0.09,0.356) {$J = 2$ (Konishi)};
    \node[font=\scriptsize, BrickRed!75!Orchid, anchor=north west, inner sep=1pt]
      at (0.09,0.994) {$J = 3$};
    \node[font=\scriptsize, BrickRed!55!Magenta, anchor=north west, inner sep=1pt]
      at (0.09,1.456) {$J = 4$};
    \node[font=\scriptsize, Purple!70!black, anchor=north west, inner sep=1pt]
      at (0.09,1.806) {$J = 5$};
    \node[font=\scriptsize, TealBlue!80!black, anchor=south west, inner sep=1pt]
      at (0.09,2.215) {$J = 6$};
  \end{scope}

  \draw (0,0) rectangle (13.0,7.2);
  \foreach \x/\lbl in {0/$0.05$, 1.066/$0.1$, 2.475/$\frac{1}{4}$, 4.606/$1$,%
      5.672/$2$, 7.08/$5$, 8.146/$10$, 10.621/$50$, 11.686/$100$} {
    \draw (\x,0) -- (\x,0.12) (\x,7.2) -- (\x,7.08);
    \node[font=\footnotesize, anchor=north, inner sep=2.5pt] at (\x,0) {\lbl};
  }
  \foreach \y/\lbl in {0.404/$2$, 1.048/$3$, 1.858/$5$, 2.958/$10$,%
      4.057/$20$, 5.511/$50$, 6.611/$100$} {
    \draw (0,\y) -- (0.12,\y) (13.0,\y) -- (12.88,\y);
    \node[font=\footnotesize, anchor=east, inner sep=2.5pt] at (0,\y) {\lbl};
  }
  \node[font=\small, anchor=north] at (6.5,-0.55)
    {Coupling $g = \sqrt{\lambda}/(4\pi)$};
  \node[font=\small, rotate=90, anchor=south] at (-0.85,3.6)
    {Dimension $\Delta(g) = \bar{\Delta}(g) - 2$};

  \node[anchor=north west, draw=gray!50, fill=white, fill opacity=0.92,
    text opacity=1, font=\footnotesize, inner sep=4pt] at (0.2,7.0) {%
    \begin{tabular}{@{}l@{\;}l@{}}
      \tikz\draw[BrickRed!85!RoyalPurple, thick] (0,0) -- (0.5,0); &
        Strong coupling \\
      \tikz\draw[BrickRed!85!RoyalPurple, thick,
        dash pattern=on 3.2pt off 1.4pt] (0,0) -- (0.5,0); &
        Weak coupling \\
      \tikz\draw[black!22, line width=1.9pt] (0,0) -- (0.5,0); &
        Finite-$g$ numerics
    \end{tabular}};
\end{tikzpicture}
\caption{Dimensions $\Delta = \bar{\Delta} - 2$ of the
twenty-one folded strings with $S = 2$, $L = 1, 2, 3$ and
$2L \le J \le 10$, as in Figure~9 of~\cite{Ekhammar:2024rfj}. Solid
curves are the strong-coupling series, through
$\lambda^{-27/4}$ at $L = 1$ and $J = 2$, through $\lambda^{-15/4}$ at
$L = 1$ and $J \ge 3$, and through $\lambda^{-7/4}$ at $L = 2, 3$.
Dashed curves are the nine- and ten-loop weak-coupling
series~\cite{Marboe:2014gma} for $J \le 6$, and the vertical 
dotted line is
$g = 1/4$, the radius of convergence expected from the collision of
the branch points at $g = \pm i/4$. Gray curves are the interpolated
finite-coupling QSC and TBA
numerics~\cite{Frolov:2012zv,Hegedus:2016eop,Gromov:2023hzc,Ekhammar:2024rfj}.}
\label{fig:sl2_spectrum_egr}
\end{figure}

\subsection{Regge trajectories and surfaces}
\label{sec:main_regge}

The Konishi operator is the first of a family of states with the maximal spin
$S = 2L$, one at every level for a given $J$. Their string polynomials are built
from Hermite polynomials, as shown in Appendix~\ref{sec:tau_explicit}, and the
first two orders of their energies are polynomials in $L$. As functions of the
spin they are \eqref{eq:regge_surface}
\begin{equation}\label{eq:leading_trajectory_main}
\bar\Delta^2 = 2S\sqrt\lambda + J^2 + \frac{3S^2}{2} - S
+ \frac{1}{\sqrt\lambda}\Bigl[J^2S - \frac{3S^3}{8} + \frac{3S^2}{8}
- \frac{S}{4} - 3S^2\zeta_3\Bigr] + \mathcal{O}(\lambda^{-1})\,,
\end{equation}
which at $S = 2$ is \eqref{eq:konishi_main_energy}. The next orders are in
Appendix~\ref{sec:detailed_coefficients}. The coefficients are fitted to
the energies at $L \le 5$ and agree with those computed at higher levels, through
$L = 14$. We assume that the formula holds for any value of $S$, and it then
describes the leading Regge trajectory~\cite{Regge:1959mz,Gribov:1961fr}.

At $J = 2$ this trajectory is the Pomeron, which governs the Regge limit of the
four-point function of the stress-tensor multiplet~\cite{Costa:2012cb}. Its
intercept $j_0$ is the value of $S + 2$ at $\bar\Delta = 0$. Solving
\eqref{eq:leading_trajectory_main} for $S$ order by order gives
\begin{equation}\label{eq:intercept_main}
j_0 = 2 - \frac{2}{\sqrt\lambda} - \frac{1}{\lambda}
+ \frac{1}{4\lambda^{3/2}} + \mathcal{O}(\lambda^{-2})\,,
\end{equation}
in agreement with~\cite{Brower:2006ea,Costa:2012cb,Kotikov:2013xu,Brower:2013jga,%
Gromov:2014bva}. The orders through $\lambda^{-4}$ are in \eqref{eq:pomeron_main}.

The next states have $S = 2L - 2$, and the first of them with the spin of the
Konishi operator are at $L = 2$. At finite $J$ one of the solutions of the
equations at $g = \infty$ is $z^4 - z^2 + 5/4$, and the equations for its first
correction leave a coefficient $c_1^{(1)}$ undetermined \eqref{eq:tau1_free},
\begin{equation}\label{eq:free_main}
\tau(z^2) = z^4 - z^2 + \frac{5}{4}
+ \frac{1}{2\pi g}\Bigl[c_1^{(1)}\Bigl(z^2 - \frac{11}{6}\Bigr)
- \frac{J^2 + 1}{6}\Bigr] + \mathcal{O}(g^{-2})\,.
\end{equation}
The reason is that two different states have the same polynomial at
$g = \infty$. They are resolved by changing the parameter $J$. In \eqref{eq:M1_first_main}
it appears in the combination
\begin{equation}\label{eq:jhat_main}
\hat\jmath = \frac{J}{2\sqrt{2\pi g}}\,, \qquad
\hat\jmath^2 = \frac{J^2}{2\sqrt\lambda}\,.
\end{equation}
When $J$ grows with $g$ so that $\hat\jmath$ is
fixed~\cite{Arutyunov:2004vx,Maldacena:2006rv,Aprile:2020luw,Alday:2023flc,%
Fardelli:2023fyq}, the exponential in $\ap_1$
\eqref{eq:pq_main} is $e^{-\hat\jmath z}$ and enters the equations at leading
order. At $L = 1$ the solution \eqref{eq:mass_one_main} 
is deformed to $\tau = z^2 - 1 - \hat\jmath^2$. At $L = 2$
there are three solutions \eqref{eq:tau2_j},
\begin{equation}\label{eq:level_two_main}
\begin{aligned}
\tau(z^2) &= z^4 - \Bigl(1 + \frac{\hat\jmath^2}{2}\Bigr)z^2
+ \frac{\hat\jmath^4}{16} + \frac{\hat\jmath^2}{4} + \frac{5}{4}\,, \\
\tau(z^2) &= z^4 - \bigl(1 + 2\hat\jmath^2\bigr)z^2
+ \hat\jmath^4 + 3\hat\jmath^2 + \frac{5}{4}\,, \\
\tau(z^2) &= z^4 - \bigl(7 + 2\hat\jmath^2\bigr)z^2
+ \hat\jmath^4 + 5\hat\jmath^2 + \frac{21}{4}\,,
\end{aligned}
\end{equation}
and the first two are the ones that coincide at $\hat\jmath = 0$ 
\eqref{eq:free_main}.

\begin{figure}[t]
\centering
\begin{tikzpicture}
\begin{axis}[
  width=0.5\textwidth, height=6.4cm,
  xmin=-5.5, xmax=2.5, ymin=-35, ymax=50,
  xlabel={$\hat\jmath^2$}, ylabel={$\mathcal{E}$},
  ylabel style={yshift=-1ex},
  grid=both, grid style={gray!15},
  label style={font=\small}, tick label style={font=\footnotesize},
]
  \addplot[BrickRed, very thick, domain=-5.5:2.5, samples=2] {4 + 2*x};
  \addplot[BrickRed, very thick, domain=-5.5:2.5, samples=2] {4 + 8*x};
  \addplot[BrickRed, very thick, domain=-5.5:2.5, samples=2] {28 + 8*x};
  \addplot[only marks, mark=*, mark size=2pt] coordinates {(0,4) (-4,-4)};
\end{axis}
\begin{axis}[
  xshift=0.52\textwidth, width=0.5\textwidth, height=6.4cm,
  xmin=-8, xmax=22, ymin=-25, ymax=75,
  xlabel={$J^2$}, ylabel={$\sqrt\lambda\,(\mathcal{E} - 4) + 48\zeta_3$},
  ylabel style={yshift=-1ex},
  grid=both, grid style={gray!15}, samples=121,
  label style={font=\small}, tick label style={font=\footnotesize},
]
  \addplot[gray, thick, dashed, domain=-8:22] {x};
  \addplot[gray, thick, dashed, domain=-8:18.75] {4*x};
  \addplot[BrickRed, very thick, domain=-8:22]
    {(5*x - 16 + 3*sqrt(x^2 - 4*x + 36))/2};
  \addplot[BrickRed, very thick, domain=-8:22]
    {(5*x - 16 - 3*sqrt(x^2 - 4*x + 36))/2};
  \addplot[MidnightBlue,only marks, mark=*, mark size=2pt]
    coordinates {(4, 11) (9, 28) (16, 54.6495) (16, 9.3505)};
\end{axis}
\end{tikzpicture}
\caption{The three states with $L = 2$ described by \eqref{eq:energy_main}. Left, the
leading order curve \eqref{eq:level_two_lines_main}. The dots are at
$\hat\jmath^2 = 0$ and $\hat\jmath^2 = -4$, where two of its sheets cross. Right, the region of $\hat\jmath = 0$ at fixed $J$. The
dashed lines are the two sheets on the left and the solid curve is
\eqref{eq:conic_main}. The blue dots are the states with $J = 2$, $3$ and $4$.}
\label{fig:level_two_main}
\end{figure}
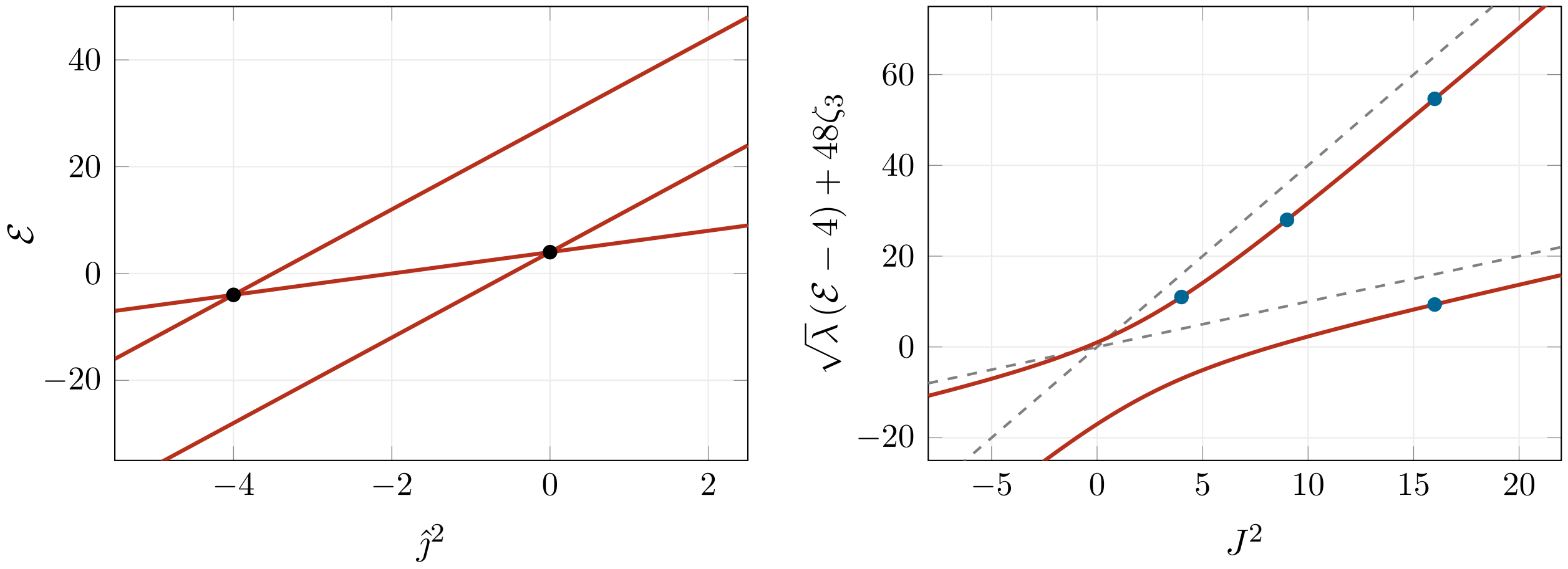

At leading order $\log y_* = z_*^2$, and the sum over the four zeros in
\eqref{eq:energy_main} is twice the coefficient of $-z^2$. The three values of
$\mathcal{E} = \bar\Delta^2 - 4L\sqrt\lambda - J^2$ are the solutions of
\begin{equation}\label{eq:level_two_lines_main}
\bigl(\mathcal{E} - 4 - 2\hat\jmath^2\bigr)
\bigl(\mathcal{E} - 4 - 8\hat\jmath^2\bigr)
\bigl(\mathcal{E} - 28 - 8\hat\jmath^2\bigr) = 0\,,
\end{equation}
the three lines on the left of Figure~\ref{fig:level_two_main}, two of which cross
at $\hat\jmath = 0$.

To return to finite $J$ we need the corrections close to the crossing. The
correction to each separate energy has poles at $\hat\jmath = 0$, from the energy
denominator of the two levels, but the poles cancel in the coefficients of
the corrected equation \eqref{eq:n2_sum}. It can therefore be used at $\hat\jmath^2 = J^2/(2\sqrt\lambda)$. There
$\mathcal{E} - 4$ is of order $\lambda^{-1/2}$, and the first two factors, which are
$(\mathcal{E} - 4 - J^2/\sqrt\lambda)(\mathcal{E} - 4 - 4J^2/\sqrt\lambda)$,
receive corrections of the same order as themselves. Without the zeta values they
become \eqref{eq:n2_conic}
\begin{equation}\label{eq:conic_main}
(\mathcal{E} - 4)^2 - \frac{5J^2 - 16}{\sqrt\lambda}\,(\mathcal{E} - 4)
+ \frac{4J^4 - 31J^2 - 17}{\lambda} = 0\,.
\end{equation}
This is the hyperbola on the right of Figure~\ref{fig:level_two_main}. With
the term $-48\zeta_3/\sqrt\lambda$ of \eqref{eq:energy_main} its two solutions are
\begin{equation}\label{eq:pair_main}
\mathcal{E} = 4 + \frac{1}{\sqrt\lambda}\biggl(
\frac{5J^2 - 16 \pm 3\sqrt{J^4 - 4J^2 + 36}}{2} - 48\zeta_3\biggr)
+ \mathcal{O}(\lambda^{-1})\,,
\end{equation}
the pair of states \eqref{eq:pair_intro} of the
introduction~\cite{Ekhammar:2024rfj}. That the order $\lambda^{-1/2}$ is not a
polynomial in $J^2$ for such states was noted
in~\cite{Gromov:2011bz,Gromov:2014bva}. The two lines have
joined into one curve. A path in the complex $J^2$ plane around one of the points
$J^2 = 2 \pm 4\sqrt{2}\,i$, where the square root vanishes, exchanges the two
states. Appendix~\ref{sec:every_level} finds the energies of the $L$ states that
mix in the same way at level $L$, and Appendix~\ref{sec:detailed_modes} lists those
of all the states at level two.

These three states belong to families as well. The states with $S = 2L - 2$ are the
first daughters of the leading trajectory~\cite{Brizio:2024nso,Julius:2024ewf}, and
at every level $L \ge 2$ the energies of three of them are at leading order the
solutions of
\begin{equation}\label{eq:daughters_main}
\begin{aligned}
&(\mathcal{E} - 6L^2 + 6L + 8 - (4L - 6)\hat\jmath^2)
(\mathcal{E} - 6L^2 + 6L + 8 - 4L\hat\jmath^2)
(\mathcal{E} - 6L^2 - 6L + 8 - 4L\hat\jmath^2) = 0\,,
\end{aligned}
\end{equation}
which at $L = 2$ is \eqref{eq:level_two_lines_main}. With both $L$ and
$\hat\jmath^2$ as variables this is a surface with three sheets. 
The curves in Figure~\ref{fig:level_two_main} are its sections at
$L = 2$, and the Regge trajectories are its sections at fixed $J$. The corrections
join the sheets where they cross \eqref{eq:regge_cubic}. This and other surfaces are
the subject of Appendix~\ref{sec:regge_limit}.

For states of any spin at a fixed level the conditions \eqref{eq:conditions_main} are
polynomial equations in $\hat\jmath^2$ and the coefficients of $\tau$, and their
solutions lie on algebraic curves over the $\hat\jmath^2$ plane, studied in
Appendix~\ref{sec:organising}. Following these
curves from the solutions in Appendix~\ref{sec:tau_explicit}, which are known at
every level, leads to the others. We found all the string polynomials through
$L = 8$, and at $L = 8$ alone there are $3743$ of them. Their number is the one expected from
the flat-space string~\cite{Green:1981yb,Hanany:2010da,Georgoudis:2026pzy}, whose
multiplets are decomposed under the symmetries of
$AdS_5\times S^5$~\cite{Bianchi:2003wx,Beisert:2003te,Alday:2023flc} in
Appendix~\ref{sec:multiplets}. At large $\hat\jmath$ the curves reach the
semiclassical string~\cite{Arutyunov:2004vx,Maldacena:2006rv}, and the zeros of
$\tau$ collect into groups labelled by the mode numbers of the string oscillators
\eqref{eq:large_j_tau}.

\subsection{Other backgrounds and extra results}
\label{sec:main_outlook}

The same steps apply with few changes to type IIB strings on
$AdS_3\times S^3\times T^4$~\cite{Maldacena:1997re,Babichenko:2009dk} with
Ramond--Ramond flux, starting from the spectral curve
of~\cite{Cavaglia:2021eqr,Ekhammar:2021pys,Cavaglia:2022xld,Ekhammar:2024kzp,%
Cavaglia:2026scj,Cavaglia:2026tqc,Ekhammar:2026ykk}.
The four functions $\mathbf{Q}_i$ are replaced by two pairs, which are exchanged by
$z \to -z$. The determinant of each pair again reduces to a polynomial, but it is not
even in $z$. For the lightest state, with $S = 2$, it is $z + 1/\sqrt2$
\eqref{eq:ads3_S2_sol}. This zero is a double root of the condition that fixes it, so
it moves at order $\lambda_h^{-1/4}$ and not $\lambda_h^{-1/2}$, where $\lambda_h$ is
the counterpart of $\lambda$ \eqref{eq:ads3_coupling}. The dimension is a series in
$\lambda_h^{-1/4}$,
\begin{equation}\label{eq:ads3_main}
\Delta = 2\lambda_h^{1/4} + \frac{J^2 + 2}{4\lambda_h^{1/4}}
+ \frac{J}{2\lambda_h^{1/2}}
- \frac{J^4 - 12J^2 - 4 + 96\zeta_3}{64\lambda_h^{3/4}}
+ \mathcal{O}(\lambda_h^{-5/4})\,.
\end{equation}
The first three terms were proposed from the numerical solution of the curve
in~\cite{Ekhammar:2026ykk}. Appendix~\ref{sec:ads3} has the lowest state of every even
spin through order $\lambda_h^{-3/2}$ \eqref{eq:ads3_delta_boxed}.

The spectral curve of ABJM theory~\cite{Aharony:2008ug,%
Cavaglia:2014exa,Bombardelli:2017vhk,Bombardelli:2018bqz} has a strong coupling limit
of the same form, but we found no string polynomials, 
and instead we solve the limiting equations numerically. 
The lightest unprotected state has $J = S = 1$, and in terms of the
coupling $g$ of \eqref{eq:abjm_gdef} its dimension is
\begin{equation}\label{eq:abjm_main}
\Delta = 2\sqrt g - \frac12 + \frac{9}{16\sqrt g}
- \Bigl(\frac{81}{1024} + \frac{9\zeta_3}{4}\Bigr)g^{-3/2}
+ \mathcal{O}(g^{-5/2})\,.
\end{equation}
These terms were proposed from the numerical solution of the curve
in~\cite{Bombardelli:2018bqz}. An expansion around $S = -1$, with the
semiclassical result of~\cite{Beccaria:2012qd} and assumptions on the dependence on
$S$ similar to those of~\cite{Gromov:2014eha}, gives closed forms for three more orders \eqref{eq:abjm_konishi_dim}, in agreement with our
numerical solution. The limiting equations also have solutions with
$\Delta^2 \simeq 4ng$ for $n = 2, 3, 4$, evenly spaced like the levels of the
string. The details are in Appendix~\ref{sec:abjm}.

Two limitations are common to all these results. The series in $1/\sqrt\lambda$
do not include nonperturbative
corrections~\cite{Dorigoni:2014hea,Aniceto:2018bis}. The conditions
\eqref{eq:no_constant_main} on the zeros are derived from the spectral curve,
and their origin on the string worldsheet is not known.

The ancillary files in Table~\ref{tab:ancillary} contain extended 
derivations, the data, and some material that did not fit
in the appendices. Three topics appear only there. The first is the thermodynamic Bethe ansatz of the
Maldacena--Swanson $S$-matrix~\cite{Maldacena:2006rv,Klose:2007rz}, which leads to the
quantum spectral string along the left column of Figure~\ref{fig:formulations}. The
second is the resummation of the Konishi series, whose Borel transform indicates
corrections of order $e^{-2\sqrt\lambda}$. The third is the Galois groups of the curves
of string polynomials.

References in the ancillary files that are not cited above or in the
appendices: \cite{Aharony:2008gk,Baggio:2018gct,Bertola:2008moments,%
Cavaglia:2016oda,Chang:2020qpj,Dolan:2002zh,Dubovsky:2012wk,Frolov:2019nrr,%
Janik:2007wt,Lee:2018jvn,Lee:2019oml,Luscher:1985dn,OhlssonSax:2018hgc,%
Remiddi:1999ew,Smirnov:2016lqw,Stieltjes:1885,Szego:1975,Velizhanin:2022faj}.

A new formalism opens exciting possibilities. Some are explored 
in the appendices and ancillary files, and
extra results on the $AdS$ Virasoro--Shapiro amplitude are 
in~\cite{Alday-Drukker:2026}. Many others are left 
for the future.

\begin{table}[htbp]
\centering
\renewcommand{\arraystretch}{1.15}
\begin{tabular}{@{}lp{0.72\textwidth}@{}}
\toprule
file & content \\
\midrule
\texttt{det.tex} & quantum spectral determinant at finite coupling, gluing
conditions, nonperturbative effects \\
\texttt{taus.tex} & string polynomials, their curves, Galois groups and
representations, comparison to~\cite{Gromov:2023hzc} \\
\texttt{lambda.tex} & degenerate and nondegenerate 
perturbation theory in $1/g$ \\
\texttt{expansions.tex} & coefficients at higher orders, comparison with
worldsheet loops, large twist, resummation \\
\texttt{regge.tex} & Regge trajectories and surfaces, daughters, continuous
spin \\
\texttt{tba.tex} & TBA at strong coupling and its relation to the quantum
spectral string \\
\texttt{ads3.tex} & strings on $AdS_3\times S^3\times T^4$ \\
\texttt{abjm.tex} & ABJM theory \\
\texttt{tau\_curves.nb} & curves through $L = 8$ and string polynomials through
$L = 6$ \\
\texttt{tau\_perturbation.nb} & corrections to the string polynomials \\
\texttt{energy\_curves.nb} & energies of all states with $L \le 4$ and
some with $L = 5, \dots, 24$, through order $\lambda^{-2}$ in $\bar\Delta^2$ \\
\bottomrule
\end{tabular}
\caption{The ancillary files.}
\label{tab:ancillary}
\end{table}

\section*{Acknowledgements}
I am grateful to L.F.~Alday, D.~Anninos and N.~Berkovits 
for fruitful discussions.
ND's research is supported in part by the 
Science and Technology Facilities Council under the
grants ST/C004231/1 and UKRI4231.
I acknowledge OpenAI, Anthropic and Google for providing 
free/discounted subscriptions to their AI models.

\appendix

\section{The quantum spectral curve}
\label{sec:QSC:qsc}

The quantum spectral curve (QSC), in its 
$\mathbf{Q}\omega$-formulation~\cite{Gromov:2014caa},
uses the four-component
column vector $\mathbf{Q}(u) = (\mathbf{Q}_1,\allowbreak\mathbf{Q}_2,\allowbreak\mathbf{Q}_3,\allowbreak
\mathbf{Q}_4)^{\mathsf T}$ and raised-index row vector $(\mathbf{Q}^i)$
together with a $4\times 4$ antisymmetric matrix
$\omega_{ij}(u)$. 
The spectral parameter $u$ is related to the Zhukovsky variable $x$ by
\begin{equation}\label{eq:Zhukovsky}
u = g\left(x + \frac{1}{x}\right),
\end{equation}
with branch points $u=\pm 2g$ at $x=\pm 1$.

There are two representations of these functions, known 
as the 
physical (short-cut) and mirror (long-cut) sheets. 
The functions $\mathbf{Q}$ are equal on the upper
half plane, while the two versions of $\omega$ agree only on the strip
$0 < \operatorname{Im} u < 1$. They have different continuations beyond it,
by the choice of cuts.
The analytic continuation of the functions around the 
$u=2g$ branch point is always denoted by $\tilde{\mathbf{Q}}$ and 
$\tilde\omega$.
Across the cut $[-2g, 2g]$ on the physical sheet
(or $(-\infty,-2g]\cup[2g, \infty)$ on the mirror sheet), the functions satisfy
the $\mathbf{Q}\omega$ monodromy and discontinuity equations
\begin{equation}\label{eq:Qwsystem_comp}
\tilde{\mathbf{Q}}_i = \omega_{+ij}\mathbf{Q}^j\,, \qquad
\omega_{+ij} - \omega_{-ij} = \tilde{\mathbf{Q}}_i\mathbf{Q}_j
- \mathbf{Q}_i\tilde{\mathbf{Q}}_j\,, \qquad
\mathbf{Q}_i\mathbf{Q}^i = \mathbf{Q}_i\tilde{\mathbf{Q}}^i = 0\,,
\end{equation}
where $\omega_{\pm ij} = \omega_{ij}(u \pm i0)$ are the values just
above and below the branch cut.
We write
\begin{equation}\label{eq:pairing_def}
\langle a, b\rangle = a^i\,b_i
\end{equation}
for the pairing of two vectors with components $a_i$, $a^i$ and $b_i$, $b^i$, so the
last relations in \eqref{eq:Qwsystem_comp} are
$\langle\mathbf{Q}, \mathbf{Q}\rangle = \langle\tilde{\mathbf{Q}}, \mathbf{Q}\rangle
= 0$.

The states of planar $\cN=4$ super Yang--Mills theory have scaling dimension
$\Delta$ and Lorentz spins $S_{1,2}$, which are equal to $S$ for a symmetric
traceless tensor. They are in the $SO(6)$ representation with Dynkin labels
$[q_1, p, q_2]$, and in place of $p$ we use
\begin{equation}\label{eq:J_labels}
J = p + 2 + \frac{q_1 + q_2}{2}\,.
\end{equation}
The operators similar to $\tr(D^S Z^J)$ of the $\slf(2)$
sector, with $D$ a light-cone derivative and $Z$ a complex scalar, have
$S_{1,2} = S$, $q_{1,2} = 0$ and twist $J$ (often denoted $L$). For even $S$ we take
them to be invariant under two $\bZ_2$ symmetries~\cite{Gromov:2023hzc}. The
left-right symmetry exchanges the two $SU(2|2)$ subgroups of
$PSU(2,2|4)$. The other reverses the order of the fields in the trace
and acts as $u \to -u$. A state invariant under it behaves in the same
way at the two branch points $u = \pm 2g$, so it is enough to study
$u = 2g$. This appendix and Appendix~\ref{sec:sol} hold for all states.
Appendix~\ref{sec:deriveQSS} assumes both symmetries, except in
Appendix~\ref{sec:no_left_right}.

In addition to \eqref{eq:Qwsystem_comp}, the functions 
$\mathbf{Q}(u)$ and $\omega(u)$ satisfy asymptotic conditions. 
In the basis where $\mathbf{Q}_i$ and
$\mathbf{Q}^i$ are analytic on the upper half-plane, 
they grow at $u \to \infty$ as~\cite{Gromov:2014caa}
\begin{equation}\label{eq:Qpow_u}
\begin{aligned}
\mathbf{Q}_1 &\sim \bB_1 u^{\frac{\bar{\Delta}-S_1}{2}}\,, &
\mathbf{Q}_2 &\sim \bB_2 u^{\frac{\bar{\Delta}+S_1}{2}-1}\,, &
\mathbf{Q}_3 &\sim \bB_3 u^{-\frac{\bar{\Delta}+S_2}{2}}\,, &
\mathbf{Q}_4 &\sim \bB_4 u^{-\frac{\bar{\Delta}-S_2}{2}-1}\,, \\
\mathbf{Q}^1 &\sim \bB^1 u^{-\frac{\bar{\Delta}-S_1}{2}-1}\,, &
\mathbf{Q}^2 &\sim \bB^2 u^{-\frac{\bar{\Delta}+S_1}{2}}\,, &
\mathbf{Q}^3 &\sim \bB^3 u^{\frac{\bar{\Delta}+S_2}{2}-1}\,, &
\mathbf{Q}^4 &\sim \bB^4 u^{\frac{\bar{\Delta}-S_2}{2}}\,,
\end{aligned}
\end{equation}
with $\bar{\Delta} = \Delta + 2$. There is a gauge
freedom of rescaling the constants $\bB_i$, with the inverse rescaling of $\bB^i$.
The products $\mathbf{Q}_i\mathbf{Q}^i \sim \bB_i\bB^i\,u^{-1}$ with the same index
are invariant and are fixed by the charges~\cite{Gromov:2014caa}.

On the physical sheet $\mathbf{Q}(u)$ 
has an infinite ladder of short cuts $[-2g - in, 2g - in]$
($n \in \mathbb{Z}_{\ge 0}$). 
The function $\omega(u)$ has the short cuts
$[-2g + in, 2g + in]$ ($n \in \mathbb{Z}$) and approaches constant matrices as
$\operatorname{Re} u \to \pm\infty$. It is antisymmetric, has unit Pfaffian and is
$i$-periodic,
\begin{equation}\label{eq:omegaprops}
\omega^{\mathsf T} = -\omega\,, \qquad
\Pf\,\omega = 1\,, \qquad
\omega(u+i) = \omega(u)\,.
\end{equation}
On the mirror sheet $\mathbf{Q}(u)$ has only the single long cut
$(-\infty, -2g] \cup [2g, \infty)$. With long cuts, $\omega(u)$ has the
cuts $(-\infty, -2g + in] \cup [2g + in, \infty)$, $n \in \mathbb{Z}$.
It is not periodic, and continuing it through the long cut gives
$\tilde{\omega}(u) = \omega(u + i)$.

The second equation in \eqref{eq:Qwsystem_comp} also has a multiplicative form,
which we refer to as the jump of $\omega$ across the cut,
\begin{equation}\label{eq:omegajump}
\bigl(\delta_i^k - \mathbf{Q}_i\mathbf{Q}^k\bigr)\,\omega_{+kl}\,
\bigl(\delta_j^l - \mathbf{Q}_j\mathbf{Q}^l\bigr)
= \omega_{+ij} + \mathbf{Q}_i\tilde{\mathbf{Q}}_j
- \tilde{\mathbf{Q}}_i\mathbf{Q}_j
= \omega_{-ij}\,.
\end{equation}
The terms linear in $\mathbf{Q}_i\mathbf{Q}^k$ contain
$\mathbf{Q}^k\omega_{+kj} = -\tilde{\mathbf{Q}}_j$, which is the first equation in
\eqref{eq:Qwsystem_comp} with the antisymmetry of $\omega$. The quadratic term
contains $\mathbf{Q}^k\omega_{+kl}\mathbf{Q}^l = 0$.

Moreover, because $\mathbf{Q}^i\mathbf{Q}_i = 0$, the rank-one matrix
$\mathbf{Q}_i\mathbf{Q}^j$ is nilpotent, so
$\delta_i^j - \mathbf{Q}_i\mathbf{Q}^j$ has unit determinant and a simple inverse,
\begin{equation}\label{eq:Dinv}
\bigl(\delta_i^k - \mathbf{Q}_i\mathbf{Q}^k\bigr)
\bigl(\delta_k^j + \mathbf{Q}_k\mathbf{Q}^j\bigr) = \delta_i^j\,, \qquad
\det\bigl(\delta_i^j - \mathbf{Q}_i\mathbf{Q}^j\bigr) = 1\,.
\end{equation}
In particular, \eqref{eq:omegajump} automatically preserves $\Pf\,\omega = 1$.
Additionally, \eqref{eq:Qwsystem_comp} and \eqref{eq:omegaprops} are invariant under
constant $H$-transformations~\cite{Gromov:2014caa,Hegedus:2016eop},
\begin{equation}\label{eq:Hsym}
\mathbf{Q}_i \longmapsto H_i{}^j\,\mathbf{Q}_j\,, \qquad
\mathbf{Q}^i \longmapsto \mathbf{Q}^j\,(H^{-1})_j{}^i\,, \qquad
\omega \longmapsto H\omega H^{\mathsf T}\,, \qquad
\det H = 1\,.
\end{equation}

The functions $\mathbf{Q}_i$ are half of the quantum spectral curve.
The other half are four functions $\mathbf{P}_a(u)$, $a = 1, \dots, 4$,
with the single short cut $[-2g, 2g]$ on the physical sheet, and an
antisymmetric matrix $\mu_{ab}(u)$. On the mirror sheet $\mu$ is
$i$-periodic, with the long cuts $(-\infty, -2g] \cup [2g, \infty) + i\bZ$.
On the physical sheet it has instead the short cuts $[-2g, 2g] + i\bZ$ and
is not periodic, and its continuation through the cut on the real axis is
the shift $\tilde\mu(u) = \mu(u + i)$~\cite{Gromov:2014caa}. The two
versions of $\mu$ agree on the strip $0 < \operatorname{Im} u < 1$. 
Together with the raised components $\mathbf{P}^a$ they satisfy the
$\mathbf{P}\mu$-system~\cite{Gromov:2014caa}
\begin{equation}\label{eq:Pmu_system}
\tilde{\mathbf{P}}_a = \mu_{ab}\mathbf{P}^b\,, \qquad
\tilde\mu_{ab} - \mu_{ab} = \mathbf{P}_a\tilde{\mathbf{P}}_b
- \mathbf{P}_b\tilde{\mathbf{P}}_a\,, \qquad
\mathbf{P}_a\mathbf{P}^a = 0\,, \qquad
\Pf\,\mu = 1\,.
\end{equation}
This is akin to \eqref{eq:Qwsystem_comp}, with the short and long
cuts exchanged, under the substitution
\begin{equation}\label{eq:Pmu_to_Qw}
\omega_+ = -\mu\,, \qquad \omega_- = -\tilde\mu\,, \qquad
\mathbf{Q}_i = i\mathbf{P}_a\,, \qquad \mathbf{Q}^i = -i\mathbf{P}^a\,,
\end{equation}
with $a = i$.
The functions themselves are related
through the $4\times 4$ matrix $\mathcal{Q}_{a|i}(u)$, analytic in
the upper half plane~\cite{Gromov:2014caa}
\begin{equation}\label{eq:PQ_relations}
\mathcal{Q}_{a|i}^+ - \mathcal{Q}_{a|i}^- = \mathbf{P}_a\mathbf{Q}_i\,,
\qquad
\mathbf{P}_a = -\mathbf{Q}^i\mathcal{Q}_{a|i}^\pm\,, \qquad
\mathbf{P}^a\mathcal{Q}_{a|i}^\pm = -\mathbf{Q}_i\,, \qquad
\omega_{ij} = \mathcal{Q}_{b|i}^-\,\mu^{ba}\,\mathcal{Q}_{a|j}^-\,,
\end{equation}
where here $\mathcal{Q}^\pm(u) = \mathcal{Q}(u \pm i/2)$. 
At large $u$~\cite{Gromov:2014caa}
the $\mathbf{P}$ functions asymptote to
\begin{equation}\label{eq:Ppow_u}
\begin{aligned}
\mathbf{P}_1 &\sim \bA_1u^{-\frac{J + q_2}{2} - 1}\,,\quad &
\mathbf{P}_2 &\sim \bA_2u^{-\frac{J - q_2}{2}}\,, \quad&
\mathbf{P}_3 &\sim \bA_3u^{\frac{J - q_1}{2} - 1}\,,\quad&
\mathbf{P}_4 &\sim \bA_4u^{\frac{J + q_1}{2}}\,, \\
\mathbf{P}^1 &\sim \bA^1u^{\frac{J + q_2}{2}}\,, &
\mathbf{P}^2 &\sim \bA^2u^{\frac{J - q_2}{2} - 1}\,, &
\mathbf{P}^3 &\sim \bA^3u^{-\frac{J - q_1}{2}}\,, &
\mathbf{P}^4 &\sim \bA^4u^{-\frac{J + q_1}{2} - 1}\,,
\end{aligned}
\end{equation}
with exponents fixed by the $SO(6)$ charges alone, while those of $\mathbf{Q}$
in \eqref{eq:Qpow_u} carry $\bar{\Delta}$ and $S_{1,2}$. The products
$\bA_a\bA^a$ with the same index are fixed by the charges, as those of $\bB$.

For a state invariant under the left-right symmetry $S_1 = S_2 = S$ and
$q_1 = q_2$, and the raised components are given by the lowered
ones~\cite{Gromov:2014caa},
\begin{equation}\label{eq:chi}
\mathbf{Q}^i = -\chi^{ij}\mathbf{Q}_j\,, \qquad
\mathbf{P}^a = \chi^{ab}\mathbf{P}_b\,, \qquad
\chi =
\begin{pmatrix}
0 & 0 & 0 & -1 \\
0 & 0 & 1 & 0 \\
0 & -1 & 0 & 0 \\
1 & 0 & 0 & 0
\end{pmatrix}.
\end{equation}
We then use the column vectors $\mathbf{Q} = (\mathbf{Q}_i)$ and
$\mathbf{P} = (\mathbf{P}_a)$ alone. The matrix $\chi$ is antisymmetric, so the row
$(\mathbf{Q}^i)$ is $\mathbf{Q}^{\mathsf T}\chi$, and the pairing
\eqref{eq:pairing_def} of two column vectors is
\begin{equation}\label{eq:chiprops}
\langle a, b\rangle = a^{\mathsf T}\chi\,b = -\langle b, a\rangle\,, \qquad
\chi^{\mathsf T} = \chi^{-1} = -\chi\,, \qquad
\chi^2 = -I\,,
\end{equation}
where $I$ is the $4\times 4$ identity matrix. The relations \eqref{eq:Qwsystem_comp}
become
\begin{equation}\label{eq:Qwsystem}
\tilde{\mathbf{Q}} = -\omega_+\chi\mathbf{Q}\,, \qquad
\omega_+ - \omega_-
= \tilde{\mathbf{Q}}\mathbf{Q}^{\mathsf T}
- \mathbf{Q}\tilde{\mathbf{Q}}^{\mathsf T}\,,
\end{equation}
and the matrix in \eqref{eq:omegajump} is $I - \mathbf{Q}\mathbf{Q}^{\mathsf T}\chi$,
which preserves $\chi$. The transformations \eqref{eq:Hsym} that preserve the
symmetry satisfy $H\chi H^{\mathsf T} = \chi$.

\section{The quantum spectral determinant}
\label{sec:sol}

The jump of $\omega$ in \eqref{eq:omegajump} has the form of the
Riemann--Hilbert problem of an integrable Fredholm operator in the sense
of Its, Izergin, Korepin and Slavnov~\cite{IIKS, Harnad:1997hf}, with
$\mathbf{Q}_i$ and $\mathbf{Q}^i$ as its data. This appendix uses that structure to
trade them and $\omega$ for the functions $\mathbf{q}_i$ and $\mathbf{q}^i$.
The standard construction for such operators expresses $\omega$ through
the solution $\Psi$ of a linear Riemann--Hilbert problem. Moving the
endpoint of the cut~\cite{Tracy:1993ah, Harnad:1997hf}, as Jimbo,
Miwa, M\^ori and Sato did for the impenetrable Bose
gas~\cite{Jimbo:1979rt},
turns $\Psi$ into the solution of a linear differential equation whose
coefficient is built from $\mathbf{q}_i$ and $\mathbf{q}^i$, and the gluing on the long cut
becomes two conditions at each of their poles. The poles are the
zeros of a Fredholm determinant, and we call this formulation the quantum
spectral determinant (QSD). The coupling is kept 
arbitrary throughout, and the
construction holds for all integer spins $S_{1,2}$.

\subsection{Variables}
\label{sec:QSD_variables}

The regular coordinates of the QSC are the spectral parameter $u$
and the Zhukovsky variable $x$. They are replaced by $z$ and $y$. The
first resolves the square-root branch point at $u = 2g$,
\begin{equation}\label{eq:wzdef}
z = 2\sqrt{2\pi g}\;\frac{x - 1}{x + 1}\,, \qquad
u - 2g = g\Bigl(x + \frac{1}{x} - 2\Bigr)
= \frac{4g\,z^2}{8\pi g - z^2}\,.
\end{equation}
The map from $x$ to $z$ is a real M\"obius transformation, so the
mirror sheet $\operatorname{Im} x > 0$ is the upper half-plane
$\operatorname{Im} z > 0$ at every $g$. The long cut $u > 2g$, which is
$x > 0$, is the segment $|z| < 2\sqrt{2\pi g}$ of the real axis, with
$x > 1$ at $z > 0$ and $0 < x < 1$ at $z < 0$, so that $x \to 1/x$ is
$z \to -z$. The upper unit semicircle, which is $u + i0$ on the short
cut, is the positive imaginary axis $z \in i\bR_+$, and the lower
semicircle is the negative imaginary axis. The long cut $u < -2g$, which
is $x < 0$, is the real axis at $|z| > 2\sqrt{2\pi g}$. The branch point
$u = 2g$ is at $z = 0$, the branch point $u = -2g$ is at $z = \infty$,
and $u = \infty$ is at $z = \pm 2\sqrt{2\pi g}$, which is $x = \infty$
and $x = 0$. The reflection $u \to -u$, which is $x \to -1/x$, acts as
\begin{equation}\label{eq:z_reflection}
z \to -\frac{8\pi g}{z}\,,
\end{equation}
and exchanges the neighbourhoods of the two branch points.

The second variable is adapted to $\omega$, which on the physical sheet
is $i$-periodic in $u$ and is therefore a single-valued function of
\begin{equation}\label{eq:qdef}
y = e^{2\pi(u - 2g)}
= \exp\Bigl[\frac{8\pi g\,z^2}{8\pi g - z^2}\Bigr]\,.
\end{equation}
Under \eqref{eq:z_reflection}, $\log y \to -8\pi g - \log y$.
All the short cuts $[-2g, 2g] + i\bZ$ of $\omega$ map to the interval
$y \in [e^{-8\pi g}, 1]$, and $u + i0$ maps to $y + i0$. The limits
$\operatorname{Re} u \to \pm\infty$, where $\omega$ tends to constant
matrices, are $y = \infty$ and $y = 0$. So $\omega(y)$ is analytic on
$\bC\setminus[e^{-8\pi g}, 1]$, including the point $y = 0$, and its
boundary values $\omega_\pm(y) = \omega(y \pm i0)$ on the cut are
related by \eqref{eq:omegajump},
\begin{equation}\label{eq:omegajump_y}
\omega_{-ij} = \bigl(\delta_i^k - \mathbf{Q}_i\mathbf{Q}^k\bigr)\,\omega_{+kl}\,
\bigl(\delta_j^l - \mathbf{Q}_j\mathbf{Q}^l\bigr)\,,
\qquad y \in (e^{-8\pi g}, 1)\,,
\end{equation}
with $\mathbf{Q}_i$ and $\mathbf{Q}^i$ evaluated at $u + i0$.

On the mirror sheet along the long cut $u > 2g$ ($y>1$), 
the functions $\mathbf{Q}_i(u)$ and $\mathbf{Q}^i(u)$ are
discontinuous~\cite{Gromov:2014caa} 
and $\omega$ is analytic. The first relation in 
\eqref{eq:Qwsystem_comp} is then
\begin{equation}\label{eq:Qgluing_x}
\mathbf{Q}_i(-z + i0) = \omega_{ij}(y)\,\mathbf{Q}^j(z + i0)\,,
\qquad 0 < z < 2\sqrt{2\pi g}\,,
\end{equation}
with $y > 1$ given by \eqref{eq:qdef}. The jump \eqref{eq:omegajump_y}
and the gluing \eqref{eq:Qgluing_x} are the two equations solved in this
appendix. The gluing on the other long cut $u < -2g$, which is
$0 < y < e^{-8\pi g}$, is discussed in Appendix~\ref{sec:lower_endpoint}.

At $u \to +\infty$, which is $z \to 2\sqrt{2\pi g}$, the matrix $\omega$ in
\eqref{eq:Qgluing_x} tends to the constant $\omega(\infty)$. In a basis with the
asymptotics \eqref{eq:Qpow_u} its only nonzero components are $\omega_{12}(\infty)$ and
$\omega_{34}(\infty)$, up to antisymmetry~\cite{Gromov:2014caa}. Their product is $1$,
since $\Pf\,\omega = 1$, and a diagonal transformation \eqref{eq:Hsym} sets
\begin{equation}\label{eq:omegainf_QSC}
\omega(\infty) = \Pi\chi\,, \qquad
\Pi = \begin{pmatrix} 0 & I_2 \\ I_2 & 0 \end{pmatrix},
\end{equation}
with $\chi$ in \eqref{eq:chi}, where $\Pi\chi\Pi = \chi$.

\subsection{Reduction to linear system}
\label{sec:IIKS}

The first step in the solution is to define the auxiliary
$4 \times 4$ matrix function $\Psi$ with components $\Psi_i{}^j$, analytic for
$y\in\bC\setminus[e^{-8\pi g}, 1]$, with
\begin{equation}\label{eq:Psiinf}
\Psi(\infty) = I\,,
\end{equation}
and the boundary values $\Psi_\pm(y) = \Psi(y \pm i0)$ are taken
to have the multiplicative jump
\begin{equation}\label{eq:Psijump}
(\Psi_-)_i{}^j = (\Psi_+)_i{}^k
\bigl(\delta_k^j + \mathbf{Q}_k\mathbf{Q}^j\bigr)\,,
\qquad y \in (e^{-8\pi g}, 1)\,,
\end{equation}
with $\mathbf{Q}_k$ and $\mathbf{Q}^j$ evaluated on the short cut, as
in \eqref{eq:omegajump_y}. The last factor is the inverse \eqref{eq:Dinv} of
the one in the jump \eqref{eq:omegajump_y} of $\omega$ and has unit determinant.
Therefore
\begin{equation}\label{eq:PsiomegaPsijump}
\bigl(\Psi\omega\Psi^{\mathsf T}\bigr)_-
= \bigl(\Psi\omega\Psi^{\mathsf T}\bigr)_+\,, \qquad
\det\Psi_- = \det\Psi_+\,.
\end{equation}
Both $\Psi\omega\Psi^{\mathsf T}$ and $\det\Psi$ are thus
analytic away from the endpoints $y = e^{-8\pi g}$ and $y = 1$ of the
cut. There $\Psi$ has at
most logarithmic singularities, because by \eqref{eq:PsiCauchy} and
\eqref{eq:Fredholm} below it is the Cauchy integral of the bounded density
$\Psi_i{}^k\mathbf{Q}_k\mathbf{Q}^j$, and we assume the same
for $\omega$. The two functions then have removable singularities at
the endpoints and are constant, and their values
at $y = \infty$ follow from \eqref{eq:Psiinf} and \eqref{eq:omegainf_QSC},
\begin{equation}\label{eq:PsiLiouville}
\det\Psi = 1\,, \qquad
\Psi\omega\Psi^{\mathsf T} = \Pi\chi\,.
\end{equation}
The matrix $\Psi$ is invertible, and
\begin{equation}\label{eq:omegaPsi}
\omega = \Psi^{-1}\,\Pi\chi\,\bigl(\Psi^{-1}\bigr)^{\mathsf T}\,.
\end{equation}
The gluing matrix $\omega$ is thus determined by $\Psi$.

The function $\Psi$ is in turn determined by $\mathbf{Q}_i$ and $\mathbf{Q}^i$.
Multiplying \eqref{eq:Psijump} by $\mathbf{Q}_j$ on the right, or its inverse by
$\mathbf{Q}^i$ on the left, and using $\mathbf{Q}^i\mathbf{Q}_i = 0$ gives
\begin{equation}\label{eq:PsiaQnojump}
(\Psi_-)_i{}^j\,\mathbf{Q}_j = (\Psi_+)_i{}^j\,\mathbf{Q}_j\,, \qquad
\mathbf{Q}^j\,(\Psi_-^{-1})_j{}^i = \mathbf{Q}^j\,(\Psi_+^{-1})_j{}^i\,,
\end{equation}
so these products need no $\pm$ label. Cauchy's theorem with \eqref{eq:Psiinf}
gives
\begin{equation}\label{eq:PsiCauchy}
\Psi_i{}^j(y) = \delta_i^j + \frac{1}{2\pi i}\int_{e^{-8\pi g}}^1
\frac{\Psi_i{}^k(y')\,\mathbf{Q}_k(y')\,\mathbf{Q}^j(y')}{y - y'}\,dy'\,.
\end{equation}
Multiplying \eqref{eq:PsiCauchy} by $\mathbf{Q}_j(y)$ and letting $y$ approach the
cut from either side, with
\begin{equation}\label{eq:Plemelj_delta}
\frac{1}{y \pm i0 - y'} = \mathrm{P}\,\frac{1}{y - y'}
\mp i\pi\,\delta(y - y')\,,
\end{equation}
gives a principal value integral and a term proportional to
$\mathbf{Q}^j(y)\mathbf{Q}_j(y) = 0$. For the same
reason the numerator of the integrand vanishes at $y' = y$, so the integrand
is finite there and the principal value is an ordinary integral. Hence
$\Psi_i{}^j\mathbf{Q}_j$ solves the Fredholm equation
\begin{equation}\label{eq:Fredholm}
(I - K_1)\,\Psi_i{}^j\mathbf{Q}_j = \mathbf{Q}_i\,, \qquad
\bigl[K_1\Psi_i{}^j\mathbf{Q}_j\bigr](y)
= \int_{e^{-8\pi g}}^1 K(y, y')\,\Psi_i{}^j(y')\,\mathbf{Q}_j(y')\,dy'\,,
\end{equation}
for $y$ on the cut, where $K_1$ is the integral operator on
$L^2((e^{-8\pi g}, 1), dy)$ with the kernel
\begin{equation}\label{eq:Kdef}
K(y, y') = \frac{\langle\mathbf{Q}(y'), \mathbf{Q}(y)\rangle}{2\pi i(y - y')}\,.
\end{equation}
The same steps for $\Psi^{-1}$ show that $\mathbf{Q}^j(\Psi^{-1})_j{}^i$ solves the
transposed equation, with the source $\mathbf{Q}^i$ and the kernel $K(y', y)$.

A kernel of the form
$\sum_k f_k(y)g_k(y')/(y - y')$ with $\sum_k f_k(y)g_k(y) = 0$ is an
integrable kernel in the sense of~\cite{IIKS}, and
\eqref{eq:Psijump}--\eqref{eq:Fredholm} are its standard Riemann--Hilbert
formulation~\cite{Harnad:1997hf}.
If $I - K_1$ is
invertible, \eqref{eq:Fredholm} determines $\Psi_i{}^j\mathbf{Q}_j$,
\eqref{eq:PsiCauchy} then determines $\Psi$, and \eqref{eq:omegaPsi}
determines $\omega$. The jump of $\omega$ is then solved for any
$\mathbf{Q}_i$ and $\mathbf{Q}^i$, and only the gluing \eqref{eq:Qgluing_x} remains.

\subsection{Dependence on the endpoint of the cut}
\label{sec:flow}

The upper endpoint of the cut is now a variable $t$, and $y$ remains
the point of the plane. For $e^{-8\pi g} < t \le 1$ let $\Psi_t$ be the
solution of \eqref{eq:Psiinf} and \eqref{eq:Psijump} on the cut
$(e^{-8\pi g}, t)$, and $K_t$ the operator \eqref{eq:Fredholm} on
$L^2((e^{-8\pi g}, t), dy)$. Then $\Psi_1 = \Psi$, and $\Psi_t$
tends to $I$ when the cut closes at $t = e^{-8\pi g}$. The relations of
Appendix~\ref{sec:IIKS} hold for $\Psi_t$ with the upper integration limit
$1$ in \eqref{eq:PsiCauchy}
replaced by $t$. The products \eqref{eq:PsiaQnojump} are finite at the
endpoint $y = t$, because by \eqref{eq:PsiCauchy} the logarithmic
singularity of $\Psi_t$ there is $(\Psi_t)_i{}^k\mathbf{Q}_k\mathbf{Q}^j$
times a logarithm, and $\mathbf{Q}^j\mathbf{Q}_j = 0$.
Their values at $y = t$ define%
\footnote{The functions $\mathbf{Q}_i$ and $\mathbf{q}_i$ are the functions $f$ and $F$
of~\cite[eqs.~(1.18) and~(1.33a)]{Harnad:1997hf}.}
\begin{equation}\label{eq:Phidef}
\mathbf{q}_i(t) = (\Psi_t)_i{}^j(t)\,\mathbf{Q}_j(t)\,, \qquad
\mathbf{q}^i(t) = \mathbf{Q}^j(t)\,(\Psi_t^{-1})_j{}^i(t)\,,
\end{equation}
which satisfy
\begin{equation}\label{eq:PhichiPhi}
\langle\mathbf{q}, \mathbf{q}\rangle = \langle\mathbf{Q}, \mathbf{Q}\rangle = 0\,.
\end{equation}

The jump \eqref{eq:Psijump} does not depend on $t$, so on $(e^{-8\pi g}, t)$ it
cancels in
\begin{equation}\label{eq:dPsinojump}
\bigl(\partial_t\Psi_t\,\Psi_t^{-1}\bigr)_-
= \bigl(\partial_t\Psi_t\,\Psi_t^{-1}\bigr)_+\,.
\end{equation}
The function $\partial_t\Psi_t\,\Psi_t^{-1}$ is therefore analytic
in $y$ away from the two endpoints of the cut. The lower endpoint does
not move and gives no singularity, and at $y = \infty$ the function
vanishes \eqref{eq:Psiinf}. At $y = t$ it has a simple pole, whose residue
comes
from differentiating the upper limit
of \eqref{eq:PsiCauchy}~\cite[Theorem~2.1]{Harnad:1997hf},
\begin{equation}\label{eq:dPsires}
\bigl(\partial_t\Psi_t\,\Psi_t^{-1}\bigr)_i{}^j
= \frac{\mathbf{q}_i(t)\,\mathbf{Q}^k(t)\,(\Psi_t^{-1})_k{}^j(t)}
{2\pi i(y - t)} + \mathcal{O}(1)
= \frac{\mathbf{q}_i(t)\,\mathbf{q}^j(t)}{2\pi i(y - t)} + \mathcal{O}(1)\,,
\qquad y \to t\,.
\end{equation}
Liouville's theorem now gives
\begin{equation}\label{eq:PsiODE}
\partial_t(\Psi_t)_i{}^j(y)
= \frac{\mathbf{q}_i(t)\,\mathbf{q}^k(t)}{2\pi i(y - t)}\,
(\Psi_t)_k{}^j(y)\,,
\end{equation}
with the initial value $I$ at $t = e^{-8\pi g}$. Multiplying by $\mathbf{Q}_j(y)$,
which does not depend on $t$, and in the same way for the inverse, gives
\begin{equation}\label{eq:backwardODEq}
\begin{aligned}
\partial_t\bigl[(\Psi_t)_i{}^j(y)\,\mathbf{Q}_j(y)\bigr]
&= \frac{\mathbf{q}_i(t)\,\mathbf{q}^k(t)}{2\pi i(y - t)}\,
(\Psi_t)_k{}^j(y)\,\mathbf{Q}_j(y)\,, \\
\partial_t\bigl[\mathbf{Q}^j(y)\,(\Psi_t^{-1})_j{}^i(y)\bigr]
&= -\mathbf{Q}^j(y)\,(\Psi_t^{-1})_j{}^k(y)\,
\frac{\mathbf{q}_k(t)\,\mathbf{q}^i(t)}{2\pi i(y - t)}\,,
\end{aligned}
\end{equation}
and by this initial value and the definition \eqref{eq:Phidef}
the solution of the first has the boundary values
\begin{equation}\label{eq:backward_ends}
(\Psi_t)_i{}^j(y)\,\mathbf{Q}_j(y)\big|_{t = y} = \mathbf{q}_i(y)\,, \qquad
(\Psi_t)_i{}^j(y)\,\mathbf{Q}_j(y)\big|_{t = e^{-8\pi g}} = \mathbf{Q}_i(y)\,,
\end{equation}
and that of the second has $\mathbf{q}^i$ and $\mathbf{Q}^i$.
Integrating \eqref{eq:backwardODEq} from $t = y$ down to the lower
endpoint therefore reconstructs $\mathbf{Q}_i$ and $\mathbf{Q}^i$ from
$\mathbf{q}_i$ and $\mathbf{q}^i$, and \eqref{eq:PsiODE}
reconstructs $\Psi$ and, by \eqref{eq:omegaPsi}, $\omega$.
The pole of the coefficients in \eqref{eq:backwardODEq} at $t = y$ does not
obstruct the integration, because the matrix
$\mathbf{q}_i(y)\mathbf{q}^k(y)$ annihilates both initial values
\eqref{eq:PhichiPhi}.
The functions $\mathbf{q}_i$ and $\mathbf{q}^i$ are the only
unknowns.

The one-form $\langle\mathbf{q}, d\mathbf{q}\rangle$ fixes the poles of
$\mathbf{q}_i$ and the energy. We now show that the one-form is
determined by the Fredholm determinant $\det(I - K_t)$ of the integrable
kernel \eqref{eq:Kdef}~\cite{Jimbo:1979rt, Tracy:1993ah,
Harnad:1997hf},
which is normalised such that where the cut closes,
\begin{equation}\label{eq:taudef}
\lim_{t \to e^{-8\pi g}}\det(I - K_t) = 1\,.
\end{equation}
For a kernel built from exponentials this determinant is the tau
function of Jimbo, Miwa and Ueno~\cite{Jimbo:1981zz}, as shown
in~\cite{Harnad:1997hf}. Its relation to the resolvent holds for any
$\mathbf{Q}_i$ and $\mathbf{Q}^i$.
The logarithmic derivative of $\det(I - K_t)$ with respect to $t$ is
given by the resolvent kernel $R$ of $(I - K_t)^{-1}K_t$ with both
arguments at the endpoint~\cite{Tracy:1993ah, Harnad:1997hf},
\begin{equation}\label{eq:dlogtau}
\partial_t\log\det(I - K_t) = -R(t, t)\,.
\end{equation}
The numerator of \eqref{eq:Kdef} is a sum of products of functions of
each of its two arguments, and for such a kernel $R$ has the same form, with each factor
replaced by its image under $(I - K_t)^{-1}$ or its
transpose~\cite{IIKS, Harnad:1997hf}. On $(e^{-8\pi g}, t)$ these images are the
products \eqref{eq:PsiaQnojump}, as shown below \eqref{eq:Kdef}, so for two points $y$
and $y'$ of this interval
\begin{equation}\label{eq:resolvent}
R(y, y') = \frac{\mathbf{Q}^k(y')\,(\Psi_t^{-1})_k{}^i(y')\,
(\Psi_t)_i{}^j(y)\,\mathbf{Q}_j(y)}{2\pi i(y - y')}\,.
\end{equation}
At $y = t$ the numerator vanishes as $y' \to t$
\eqref{eq:PhichiPhi}, and expanding it to first order in $y' - t$
gives
\begin{equation}\label{eq:resolvent_diag}
R(t, t) = \frac{1}{2\pi i}\,\mathbf{q}^i(t)\,
\partial_{y}\bigl[(\Psi_t)_i{}^j(y)\,\mathbf{Q}_j(y)\bigr]\big|_{y = t}\,.
\end{equation}
The total derivative of $\mathbf{q}_i$ in \eqref{eq:Phidef} adds to the derivative
in \eqref{eq:resolvent_diag} the limit of the first line of \eqref{eq:backwardODEq} as
$y \to t$, which is $\mathbf{q}_i(t)$ times a scalar. Its contraction with
$\mathbf{q}^i(t)$ vanishes \eqref{eq:PhichiPhi}, so
$\langle\mathbf{q}, \partial_t\mathbf{q}\rangle$ equals the contraction
in \eqref{eq:resolvent_diag}, and
\begin{equation}\label{eq:Freddet_exact}
\partial_t\log\det(I - K_t)
= -\frac{\langle\mathbf{q}(t), \partial_t\mathbf{q}(t)\rangle}{2\pi i}\,.
\end{equation}
A zero of $\det(I - K_t)$, where the Fredholm equation \eqref{eq:Fredholm}
on $(e^{-8\pi g}, t)$ has no unique
solution, is therefore a pole of the one-form
$\langle\mathbf{q}, d\mathbf{q}\rangle$, and of $\mathbf{q}_i$ and $\mathbf{q}^i$.
Equation \eqref{eq:Freddet_exact} is used in
Appendix~\ref{sec:quantisation}
to identify the string polynomial $\tau(z^2)$ at leading order and fix the
quantisation conditions on the states.

\subsection{Real-axis gluing}
\label{sec:gluing}

The jump across the cut
$y \in (e^{-8\pi g}, 1)$ is solved for any $\mathbf{Q}_i$ and $\mathbf{Q}^i$ by
Appendix~\ref{sec:IIKS}, and Appendix~\ref{sec:flow} expresses them and
$\omega$ through $\mathbf{q}_i$ and $\mathbf{q}^i$. The remaining equation is the
gluing \eqref{eq:Qgluing_x} on $0 < z < 2\sqrt{2\pi g}$, which this
subsection translates into conditions on $\mathbf{q}_i$ and $\mathbf{q}^i$.
With \eqref{eq:omegaPsi} for $\Psi = \Psi_1$ it reads
\begin{equation}\label{eq:realaxis_gluing}
(\Psi_1)_i{}^j(y)\,\mathbf{Q}_j(-z + i0)
= (\Pi\chi)_{ij}\,\mathbf{Q}^k(z + i0)\,(\Psi_1^{-1})_k{}^j(y)\,,
\qquad 0 < z < 2\sqrt{2\pi g}\,, \quad y > 1\,.
\end{equation}
The point $y > 1$ of \eqref{eq:realaxis_gluing} lies beyond the
branch point, where $z$ is real. The functions $\mathbf{q}_i$ and $\mathbf{q}^i$ are
needed there,
so the endpoint is continued from $t \le 1$ to $t > 1$. In this range
$\Psi_t$ is no longer defined by a jump. It is the solution
of \eqref{eq:PsiODE}, with $\mathbf{q}_i$ and $\mathbf{q}^i$ continued in $z$, and the
boundary values \eqref{eq:backward_ends} still hold.

The left-hand side of \eqref{eq:realaxis_gluing} is the result of integrating the
first line of \eqref{eq:backwardODEq} from $\mathbf{q}_i(-z)$, and the right-hand side
of integrating the second line from $\mathbf{q}^i(z)$. We assume that the
two initial values are related in the same way,
\begin{equation}\label{eq:Phireflect}
\mathbf{q}_i(-z) = (\Pi\chi)_{ij}\,\mathbf{q}^j(z)\,,
\end{equation}
so the raised components at $z$ are the lowered ones at $-z$, up to a constant
matrix. Since $\Pi\chi$ is antisymmetric,
\eqref{eq:Phireflect} at $z$ and at $-z$ gives
\begin{equation}\label{eq:coeffparity}
\mathbf{q}_i(-z)\,\mathbf{q}^k(-z)\,(\Pi\chi)_{kj}
= -(\Pi\chi)_{ik}\,\mathbf{q}^k(z)\,\mathbf{q}_j(z)\,.
\end{equation}
The endpoint reaches $t = 1$ from $t = y$ along the real $z$-axis in two
ways, from $z$ to $0$ and from $-z$ to $0$. By \eqref{eq:coeffparity} the first line
of \eqref{eq:backwardODEq} along the second segment is the second line along the
first one multiplied by $\Pi\chi$. The initial values are related by the same matrix
\eqref{eq:Phireflect}, so the results are as well, and this is
\eqref{eq:realaxis_gluing}.

The reflection maps the segment from $-z + i0$ to $0$ to one that ends at
$z - i0$. It passes the poles of $\mathbf{q}^i$ between $0$ and $z$ on the
opposite side from the segment that ends at $z + i0$. The solution
of \eqref{eq:PsiODE} is well-defined only if it returns to itself when
the endpoint encircles these poles.%
\footnote{The gluing \eqref{eq:realaxis_gluing} requires this only of
$\mathbf{Q}^j(z + i0)(\Psi_t^{-1})_j{}^i(y)$. Since the components
$\mathbf{Q}^j$ grow as four different powers of $u$ \eqref{eq:Qpow_u}, while
the change of $\Psi_t(y)$ around a pole is a series in $1/y$ with
constant coefficients \eqref{eq:loop1q}, the matrix must return as well.}
This is required for every $z$ in this segment, and increasing
$z$ past one pole at a time makes the monodromy around each pole trivial
separately. The monodromy around a pole $t_*$ is analytic in $y$ as long as
the singular point $t = y$ of \eqref{eq:PsiODE} stays away from $t_*$, so
it is trivial for all $y$.
The gluing is thus reduced to the
relation \eqref{eq:Phireflect} and, at each pole $t_*$ of $\mathbf{q}_i$ and
$\mathbf{q}^i$ on the real axis, to
\begin{equation}\label{eq:single_valued}
\Psi_t^{\circlearrowleft}(y) = \Psi_t(y)\,,
\end{equation}
where the superscript $\circlearrowleft$ denotes the continuation of a
function of $t$ once around $t_*$.

\subsection{Conditions at a pole}
\label{sec:poles}

The condition \eqref{eq:single_valued} holds for every $y$. Expanded
in powers of $1/y$, it becomes two conditions on the Laurent
coefficients of $\mathbf{q}_i$ and $\mathbf{q}^i$ at the poles.

Consider a simple pole of $\mathbf{q}_i$ and $\mathbf{q}^i$ at $z = z_*$, where the
endpoint takes the value $t_* \ne 1$, near which
\begin{equation}\label{eq:Phipoleexpand}
\begin{aligned}
\mathbf{q}_i(t) &= \frac{(v_{-1})_i}{t - t_*} + (v_0)_i + (v_1)_i\,(t - t_*)
+ \mathcal{O}\bigl((t - t_*)^2\bigr)\,, \\
\mathbf{q}^i(t) &= \frac{(v_{-1})^i}{t - t_*} + (v_0)^i + (v_1)^i\,(t - t_*)
+ \mathcal{O}\bigl((t - t_*)^2\bigr)\,.
\end{aligned}
\end{equation}
The coefficients with raised and lowered indices are independent, up to the
relations that follow from $\langle\mathbf{q}, \mathbf{q}\rangle = 0$.
At large $y$, \eqref{eq:PsiODE} and its initial value $I$ give
$\Psi_t(y) = I + \mathcal{O}(y^{-1})$, so to order $y^{-1}$ the
right-hand side of \eqref{eq:PsiODE} is
$\mathbf{q}_i(t)\mathbf{q}^j(t)/(2\pi i y)$, and therefore
\begin{equation}\label{eq:loop1q}
\bigl(\Psi_t^{\circlearrowleft} - \Psi_t\bigr)_i{}^j(y)
= \frac{1}{2\pi i y}\oint_{t_*}\mathbf{q}_i\,\mathbf{q}^j\,dt
+ \mathcal{O}(y^{-2})
= \frac{1}{y}\bigl[(v_{-1})_i(v_0)^j + (v_0)_i(v_{-1})^j\bigr]
+ \mathcal{O}(y^{-2})\,.
\end{equation}
The condition \eqref{eq:single_valued} for all $y$ requires the bracket to vanish.
Contracting it with a vector not orthogonal to $(v_{-1})^j$ shows that $(v_0)_i$
is proportional to $(v_{-1})_i$, and then the relation itself shows that
$(v_0)^j$ is proportional to $(v_{-1})^j$ with the opposite constant. The endpoint
$t$ depends on its coordinate $z$ as $y$
does in \eqref{eq:qdef}. To express this in terms of $z$, expand $t$
around $z_*$, with the derivatives $\partial_z t$ and $\partial_z^2 t$
evaluated at $z_*$,
\begin{equation}\label{eq:zq_expand}
\begin{aligned}
t - t_* &= \partial_z t\,(z - z_*) + \frac{\partial_z^2 t}{2}(z - z_*)^2
+ \mathcal{O}\bigl((z - z_*)^3\bigr)\,, \\
\frac{1}{z - z_*} &= \frac{\partial_z t}{t - t_*}
+ \frac{\partial_z^2 t}{2\,\partial_z t} + \mathcal{O}(z - z_*)\,.
\end{aligned}
\end{equation}
The Laurent expansions in $z$ are
\begin{equation}
\mathbf{q}_i = \frac{(c_{-1})_i}{z - z_*} + (c_0)_i + \mathcal{O}(z - z_*)\,, \qquad
\mathbf{q}^i = \frac{(c_{-1})^i}{z - z_*} + (c_0)^i + \mathcal{O}(z - z_*)\,,
\end{equation}
and the condition is
\begin{equation}\label{eq:finite_laurent}
\begin{aligned}
(c_0)_i &= \biggl[-\frac{\partial_z^2 t}{2\,\partial_z t}\bigg|_{z = z_*}
+ C(z_*)\biggr](c_{-1})_i\,, \\
(c_0)^i &= \biggl[-\frac{\partial_z^2 t}{2\,\partial_z t}\bigg|_{z = z_*}
- C(z_*)\biggr](c_{-1})^i\,,
\end{aligned}
\end{equation}
with the same constant $C(z_*)$ for every component. We call
\eqref{eq:finite_laurent} the Laurent condition. The constant $C(z_*)$ is not fixed
by the monodromy. The coefficients $(c_{-1})^i$ and $(c_0)^i$ at $z_*$ are, up to a
constant matrix, $-(c_{-1})_i$ and $(c_0)_i$ at $-z_*$ \eqref{eq:Phireflect}. Since
$t$ is even in $z$, this gives $C(-z_*) = C(z_*)$.

The second condition comes from order $y^{-2}$. The coefficient in
\eqref{eq:PsiODE} does not change when $\mathbf{q}_i$ is multiplied by a scalar
function of $t$ and $\mathbf{q}^i$ is divided by it. With the function
$1 - C(z_*)(t - t_*)/\partial_z t$ this removes both constant terms $v_0$
when the Laurent condition holds, so in the rest of this
subsection $v_0 = 0$. The pairing $\langle v_{-1}, v_1\rangle$, which appears in the
result, is unchanged. The first orders of
$\langle\mathbf{q}, \mathbf{q}\rangle = 0$ are then
\begin{equation}\label{eq:pchip}
\langle v_{-1}, v_{-1}\rangle = 0\,, \qquad
\langle v_1, v_{-1}\rangle = -\langle v_{-1}, v_1\rangle\,.
\end{equation}
With
\begin{equation}\label{eq:Psi_large_q}
\mathcal{J}_i{}^j(t) = \frac{\mathbf{q}_i(t)\,\mathbf{q}^j(t)}{2\pi i}\,, \qquad
\Psi_t(y) = I + \frac{1}{y}\int_{e^{-8\pi g}}^{t}\mathcal{J}\,dt'
+ \mathcal{O}(y^{-2})\,,
\end{equation}
where the second relation integrates the order $y^{-1}$
of \eqref{eq:PsiODE} from its initial value, the expansion
$1/(y - t) = 1/y + t/y^2 + \mathcal{O}(y^{-3})$ in \eqref{eq:PsiODE}
gives
\begin{equation}\label{eq:loop2q}
\partial_t\Psi_t(y) = \frac{\mathcal{J}}{y}
+ \frac{1}{y^2}\Bigl(t\,\mathcal{J}
+ \mathcal{J}\int_{e^{-8\pi g}}^{t}\mathcal{J}\,dt'\Bigr) + \mathcal{O}(y^{-3})\,.
\end{equation}
To find the residues of the right-hand side
at $t=t_*$, \eqref{eq:Phipoleexpand} gives
\begin{equation}\label{eq:PhiPhi_pole}
\begin{gathered}
\mathcal{J} = \frac{\mathcal{J}_{-2}}{(t - t_*)^2} + \mathcal{J}_0
+ \mathcal{O}(t - t_*)\,, \\
(\mathcal{J}_{-2})_i{}^j = \frac{(v_{-1})_i(v_{-1})^j}{2\pi i}\,, \qquad
(\mathcal{J}_0)_i{}^j = \frac{(v_{-1})_i(v_1)^j
+ (v_1)_i(v_{-1})^j}{2\pi i}\,,
\end{gathered}
\end{equation}
and
\begin{equation}
\int_{e^{-8\pi g}}^{t}\mathcal{J}\,dt'
= -\frac{\mathcal{J}_{-2}}{t - t_*}
+ \text{const} + \mathcal{J}_0\,(t - t_*)
+ \mathcal{O}\bigl((t - t_*)^2\bigr)\,.
\end{equation}
In the coefficient of $y^{-2}$ in \eqref{eq:loop2q}, write
$t = t_* + (t - t_*)$. The constants $t_*$ and const multiply only
the terms of order $(t - t_*)^{-2}$ and $(t - t_*)^0$ of $\mathcal{J}$,
and give no residue. The residue comes from $(t - t_*)$ times
$\mathcal{J}_{-2}/(t - t_*)^2$, from $\mathcal{J}_{-2}/(t - t_*)^2$
times $\mathcal{J}_0\,(t - t_*)$, and from $\mathcal{J}_0$ times
$-\mathcal{J}_{-2}/(t - t_*)$. With \eqref{eq:pchip},
$\mathcal{J}_0\mathcal{J}_{-2} = -\mathcal{J}_{-2}\mathcal{J}_0$
and
\begin{equation}\label{eq:loop2q_res}
\begin{aligned}
\bigl(\Psi_t^{\circlearrowleft} - \Psi_t\bigr)_i{}^j(y)
&= \frac{2\pi i}{y^2}\bigl(\mathcal{J}_{-2}
+ [\mathcal{J}_{-2}, \mathcal{J}_0]\bigr)_i{}^j + \mathcal{O}(y^{-3}) \\
&= \frac{(v_{-1})_i(v_{-1})^j}{y^2}
\Bigl(1 + \frac{2\langle v_{-1}, v_1\rangle}{2\pi i}\Bigr)
+ \mathcal{O}(y^{-3})\,.
\end{aligned}
\end{equation}
Therefore \eqref{eq:single_valued} requires
\begin{equation}\label{eq:polemonodromy}
\frac{2\langle v_{-1}, v_1\rangle}{2\pi i} = -1\,.
\end{equation}
We call \eqref{eq:polemonodromy} the residue condition.

Conversely, assume the Laurent and residue conditions
\eqref{eq:finite_laurent}, \eqref{eq:polemonodromy}, remove $v_0$ as above and define
\begin{equation}\label{eq:Psigauge}
\Lambda = I + \frac{\mathcal{J}_{-2}}
{(y - t_*)(t - t_*)}\,.
\end{equation}
With \eqref{eq:pchip},
\begin{equation}\label{eq:gaugechi}
\Lambda^{-1} = 2I - \Lambda\,, \qquad
\partial_t\Lambda\,\Lambda^{-1}
= \frac{I-\Lambda}{t - t_*}\,,
\end{equation}
and \eqref{eq:PsiODE} becomes
\begin{equation}\label{eq:Psitilde_ode}
\partial_t\bigl(\Lambda\Psi_t(y)\bigr) = \Bigl(
\frac{I-\Lambda}{t - t_*}
+ \frac{\Lambda\,\mathcal{J}(t)\,\Lambda^{-1}}
{y - t}\Bigr)\Lambda\Psi_t(y)\,.
\end{equation}
With $v_0 = 0$ and \eqref{eq:pchip},
$(v_{-1})^i\mathbf{q}_i = -\mathbf{q}^i(v_{-1})_i
= \langle v_{-1}, v_1\rangle\,(t - t_*)
+ \mathcal{O}\bigl((t - t_*)^2\bigr)$, so
\begin{equation}\label{eq:Phitilde}
\begin{aligned}
\Lambda_i{}^j\,\mathbf{q}_j
&= \Bigl[\frac{1}{t - t_*}
+ \frac{\langle v_{-1}, v_1\rangle}{2\pi i(y - t_*)}\Bigr](v_{-1})_i
+ \mathcal{O}(t - t_*)\,, \\
\mathbf{q}^j\,(\Lambda^{-1})_j{}^i
&= \Bigl[\frac{1}{t - t_*}
+ \frac{\langle v_{-1}, v_1\rangle}{2\pi i(y - t_*)}\Bigr](v_{-1})^i
+ \mathcal{O}(t - t_*)\,.
\end{aligned}
\end{equation}
Inserting \eqref{eq:Phitilde} and
$1/(y - t) = 1/(y - t_*) + (t - t_*)/(y - t_*)^2
+ \mathcal{O}\bigl((t - t_*)^2\bigr)$ into the coefficient
of \eqref{eq:Psitilde_ode}, the double poles cancel and
\begin{equation}\label{eq:connexpand}
\frac{I - \Lambda}{t - t_*}
+ \frac{\Lambda\,\mathcal{J}\,\Lambda^{-1}}{y - t}
= \frac{\Lambda - I}{y - t_*}
\Bigl(1 + \frac{2\langle v_{-1}, v_1\rangle}{2\pi i}\Bigr)
+ \mathcal{O}(1)\,.
\end{equation}
The right-hand side has a simple pole at $t = t_*$ \eqref{eq:Psigauge},
and its coefficient vanishes by the residue condition. The
coefficient of \eqref{eq:Psitilde_ode} is then analytic at
$t = t_*$, so
$\Lambda\Psi_t(y)$ is analytic there.
Since $\Lambda$ is single-valued in $t$,
so is $\Psi_t(y)$.
The Laurent condition \eqref{eq:finite_laurent} and the residue
condition \eqref{eq:polemonodromy} at a pole of $\mathbf{q}_i$ and $\mathbf{q}^i$ are
thus equivalent to trivial monodromy of $\Psi_t$ around it.

The gluing of Appendix~\ref{sec:gluing} imposes the Laurent and residue
conditions only at the poles on the segment $0 < z < 2\sqrt{2\pi g}$,
where $\mathbf{Q}_i$ and $\mathbf{Q}^i$ have their cut. At the other poles both
conditions hold
without the gluing. In the upper half-plane
$\operatorname{Im} z > 0$ the functions $\mathbf{Q}_i$ and $\mathbf{Q}^i$ are
analytic, so the
kernel \eqref{eq:Kdef} on a contour from the lower endpoint to $t$
depends analytically on $t$. This region includes the positive imaginary
$z$-axis, which is $e^{-8\pi g} < t < 1$, where $K_t$ is the operator
of \eqref{eq:Fredholm} itself. The determinant is not identically
zero \eqref{eq:taudef}, so $(I - K_t)^{-1}$, $\Psi_t$, $\mathbf{q}_i$ and
$\mathbf{q}^i$
are meromorphic and single valued there, and the lower half-plane is the
image of the upper one under \eqref{eq:Phireflect}. The two conditions
therefore hold at every pole.

\subsection{The other endpoint}
\label{sec:lower_endpoint}

The cut has two endpoints, the branch points $u = \pm 2g$, and
Appendices~\ref{sec:flow} to~\ref{sec:poles} move only the upper one.
The lower endpoint is on the same footing, and the two are coupled. In
this subsection the cut is $(t_-, t_+)$, where $t_+$ is the endpoint called
$t$ above, and $\Psi_{t_+}$, $K_{t_+}$ and $\mathbf{q}_+$ are $\Psi_t$,
$K_t$ and $\mathbf{q}$, with raised or lowered indices.
The function $\Psi_{t_+}$ now also depends
on $t_-$, and in addition to \eqref{eq:Phidef} we define
\begin{equation}\label{eq:Phidef_lower}
\mathbf{q}_{-\,i} = (\Psi_{t_+})_i{}^j(t_-)\,\mathbf{Q}_j(t_-)\,, \qquad
\mathbf{q}_-^i = \mathbf{Q}^j(t_-)\,(\Psi_{t_+}^{-1})_j{}^i(t_-)\,, \qquad
\langle\mathbf{q}_-, \mathbf{q}_-\rangle = 0\,.
\end{equation}
The steps from \eqref{eq:dPsinojump} to \eqref{eq:PsiODE} apply to the
lower limit of the integral in \eqref{eq:PsiCauchy}, whose derivative
has the opposite sign, and those from \eqref{eq:dlogtau}
to \eqref{eq:Freddet_exact} apply to the determinant on $(t_-, t_+)$,
\begin{equation}\label{eq:PsiODE_lower}
\partial_{t_-}(\Psi_{t_+})_i{}^j(y)
= -\frac{\mathbf{q}_{-\,i}\,\mathbf{q}_-^k}{2\pi i(y - t_-)}\,
(\Psi_{t_+})_k{}^j(y)\,, \qquad
\partial_{t_-}\log\det(I - K_{t_+})
= \frac{\langle\mathbf{q}_-, \partial_{t_-}\mathbf{q}_-\rangle}{2\pi i}\,.
\end{equation}
At a pole of $\mathbf{q}_-$ the calculation of Appendix~\ref{sec:poles}
with this sign gives the Laurent condition \eqref{eq:finite_laurent}
unchanged, and in \eqref{eq:loop2q_res} the term $\mathcal{J}_{-2}$
changes sign while the commutator does not, so the residue condition is
\begin{equation}\label{eq:polemonodromy_lower}
\frac{2\langle v_{-1}, v_1\rangle}{2\pi i} = 1\,.
\end{equation}

The functions $\mathbf{q}_\pm$ are mapped to each other, up to a constant
matrix, by the reflection $u \to -u$. In the
variable $e^{-8\pi g}/y$ the cut $(e^{-8\pi g}, 1)$ is mapped to itself
with the endpoints exchanged, the point $y = 0$ is mapped to infinity,
and the two sides of the cut are exchanged. The function
$\Psi_{t_+}(0)^{-1}\Psi_{t_+}(y)$ tends to $I$ at $y = 0$, and its jump is
\eqref{eq:Psijump} with $i\mathbf{Q}_i$ and $i\mathbf{Q}^i$ in
place of $\mathbf{Q}_i$ and $\mathbf{Q}^i$ \eqref{eq:Dinv}. It is therefore the
function $\Psi$ of the reflected problem, for which \eqref{eq:Phidef} is
\begin{equation}\label{eq:q_lower_reflected}
i\,\bigl(\Psi_{t_+}(0)^{-1}\bigr)_i{}^j\,\mathbf{q}_{-\,j}\,, \qquad
i\,\mathbf{q}_-^j\,\bigl(\Psi_{t_+}(0)\bigr)_j{}^i\,.
\end{equation}
Up to the matrix $\Psi_{t_+}(0)$, which does not depend on $y$,
$\mathbf{q}_-$ is thus the $\mathbf{q}_+$ of the
problem reflected by $u \to -u$. Its natural coordinate is the
image \eqref{eq:z_reflection} of $z$, and its poles are found by
continuing $t_-$ to the long cut $u < -2g$ and to the upper half-plane,
as those of $\mathbf{q}_+$ are for $t_+$ in Appendices~\ref{sec:gluing}
and~\ref{sec:poles}.

The gluing on the second half of the
long cut $u < -2g$ is a further condition, on
$0 < y < e^{-8\pi g}$. It is the gluing \eqref{eq:Qgluing_x} of the
reflected problem, and gives the Laurent condition and the residue
condition \eqref{eq:polemonodromy_lower} at the poles of
$\mathbf{q}_-$, together with one condition on the constant matrix
$\Psi_1(0)$, which relates the normalisations of $\Psi$ at $y = \infty$
and at $y = 0$. For a state invariant under $u \to -u$ the reflected
problem is the problem itself, and the conditions on $\mathbf{q}_-$ are
those on $\mathbf{q}_+$.

The functions $\mathbf{q}_+$ and $\mathbf{q}_-$ are not independent. Evaluating
\eqref{eq:PsiODE_lower}
at $y = t_+$ and \eqref{eq:PsiODE} at $y = t_-$ and multiplying by
$\mathbf{Q}_j$ gives
\begin{equation}\label{eq:endpoint_cross}
\frac{\partial\mathbf{q}_{+\,i}}{\partial\log t_-}
= -\frac{t_-}{t_+ - t_-}\,
\frac{\langle\mathbf{q}_-, \mathbf{q}_+\rangle}{2\pi i}\,\mathbf{q}_{-\,i}\,,
\qquad
\frac{\partial\mathbf{q}_{-\,i}}{\partial\log t_+}
= -\frac{t_+}{t_+ - t_-}\,
\frac{\langle\mathbf{q}_+, \mathbf{q}_-\rangle}{2\pi i}\,\mathbf{q}_{+\,i}\,,
\end{equation}
and similar equations for the raised components.
For the reflected functions \eqref{eq:q_lower_reflected}, the factor
$\Psi_{t_+}(0)^{-1}$ also depends on $t_+$. Including its derivative
from \eqref{eq:PsiODE} at $y = 0$ shifts the prefactor in the second
equation from $t_+/(t_+ - t_-)$ to $t_-/(t_+ - t_-)$,
\begin{equation}\label{eq:endpoint_cross_reduced}
\frac{\partial}{\partial\log t_+}
\Bigl[\bigl(\Psi_{t_+}(0)^{-1}\bigr)_i{}^j\,\mathbf{q}_{-\,j}\Bigr]
= -\frac{t_-}{t_+ - t_-}\,
\frac{\langle\mathbf{q}_+, \mathbf{q}_-\rangle}{2\pi i}\,
\bigl(\Psi_{t_+}(0)^{-1}\bigr)_i{}^j\,\mathbf{q}_{+\,j}\,,
\end{equation}
so the coupling in both directions carries the same factor
$t_-/(t_+ - t_-)$.

The quantum spectral determinant is thus the following problem. Find
functions $\mathbf{q}_{+\,i}$ and $\mathbf{q}_+^i$ with simple poles, with
$\langle\mathbf{q}_+, \mathbf{q}_+\rangle = 0$ and the
relation \eqref{eq:Phireflect}, whose Laurent coefficients at every pole
satisfy the Laurent condition \eqref{eq:finite_laurent} and the residue
condition \eqref{eq:polemonodromy}. Their poles are the zeros of
$\det(I - K_{t_+})$ \eqref{eq:Freddet_exact}, and the residue condition
makes each zero simple. Integrating \eqref{eq:backwardODEq} then gives
$\mathbf{Q}_i$ and $\mathbf{Q}^i$, \eqref{eq:PsiODE} gives $\Psi$, and
\eqref{eq:omegaPsi}
gives $\omega$, which together solve the jump \eqref{eq:omegajump_y} and
the gluing \eqref{eq:Qgluing_x}. The gluing on the long cut requires the
same of $\mathbf{q}_-$, with the residue
condition \eqref{eq:polemonodromy_lower}, and the condition on
$\Psi_1(0)$. The functions $\mathbf{q}_\pm$ are built from the same $\mathbf{Q}_i$ and
$\mathbf{Q}^i$ and
are tied by \eqref{eq:endpoint_cross}. A state is selected by the
requirement that the reconstructed $\mathbf{Q}_i$ and $\mathbf{Q}^i$ are analytic on the
mirror sheet with the asymptotics \eqref{eq:Qpow_u}.

\section{The strong coupling limit}
\label{sec:deriveQSS}
This appendix derives the quantum spectral string equations
as the expansion of the usual quantum spectral curve
equations~\cite{Gromov:2014caa,%
Gromov:2013pga,Gromov:2017blm} at
large $g$ and fixed $z$.
In particular, we start from the $\mathbf{Q}\omega$-\hspace{0pt}formulation~\cite{Gromov:2014caa, 
Hegedus:2016eop} used in the intermediate 
coupling work of Ekhammar, Gromov and Ryan~\cite{Ekhammar:2024rfj}.
In the same limit the conditions of Appendix~\ref{sec:sol} become
equations for rational functions, and the Fredholm determinant becomes
the string polynomial $\tau(z^2)$ of Appendix~\ref{sec:quantisation}. The
$\mathbf{P}\mu$-system has a limit of the same form, and
Appendix~\ref{sec:P_side} shows that it leads to the same polynomial.
Bold letters $\mathbf{Q}$, $\mathbf{q}$ and $\mathbf{P}$ denote the
exact functions at finite $g$, and sans-serif letters $\aQ$, $\aq$ and
$\aP$ their asymptotic series in $1/(2\pi g)$ at fixed
$z$, defined in \eqref{eq:pole_side_series}. This appendix and
Appendices~\ref{sec:leading_solutions} and~\ref{sec:organising} work at
leading order, and there the sans-serif letters stand for the leading
terms of these series.

The states in this appendix are invariant under the left-right symmetry
\eqref{eq:chi} and under $u \to -u$. States without left-right symmetry are treated
in Appendix~\ref{sec:no_left_right}. For a symmetric state the matrix in
\eqref{eq:Psijump} preserves $\chi$, so $\Psi_t\chi\Psi_t^{\mathsf T}$ has no jump as
well. It is equal to $\chi$ at $y = \infty$ \eqref{eq:Psiinf}, and with
\eqref{eq:omegaPsi} and \eqref{eq:Phidef}
\begin{equation}\label{eq:Psi_symmetric}
\Psi_t\chi\Psi_t^{\mathsf T} = \chi\,, \qquad
\Psi_t^{-1} = -\chi\Psi_t^{\mathsf T}\chi\,, \qquad
\mathbf{q}^i = -\chi^{ij}\mathbf{q}_j\,, \qquad
-\omega\chi = \Psi^{-1}\Pi\Psi\,.
\end{equation}
There is then a single vector $\mathbf{q} = (\mathbf{q}_i)$, and the pairing is
$\langle a, b\rangle = a^{\mathsf T}\chi\,b$ \eqref{eq:chiprops}. The components of
$\mathbf{Q}$ satisfy
$\mathbf{Q}_{3,4}(x) = \mathbf{Q}_{1,2}(1/x)$~\cite{Ekhammar:2024rfj}, and the
relation \eqref{eq:Phireflect} between $\mathbf{q}_i$ and $\mathbf{q}^i$ is the same
parity for $\mathbf{q}$,
\begin{equation}\label{eq:Qparity_x}
\mathbf{Q}(-z) = \Pi\,\mathbf{Q}(z)\,, \qquad
\mathbf{q}(-z) = \Pi\,\mathbf{q}(z)\,.
\end{equation}
The parity of $\mathbf{Q}$ agrees with the normalisation \eqref{eq:omegainf_QSC}. The
two sides of \eqref{eq:Qgluing_x} are $\Pi\mathbf{Q}(z - i0)$ and
$-\omega(y)\chi\mathbf{Q}(z + i0)$, and the four components of $\mathbf{Q}$ grow with
different powers \eqref{eq:Qpow_u}, so at $u \to +\infty$ they are equal only if
$\Pi = -\omega(\infty)\chi$. The two lines of \eqref{eq:finite_laurent} are
proportional for a symmetric state, and
\begin{equation}\label{eq:C_symmetric}
C(z_*) = 0\,.
\end{equation}

\subsection{Scaling near the branch point \texorpdfstring{$u = 2g$}{u = 2g}}
\label{sec:scaling}

At strong coupling the two branch points $u = \pm 2g$ are 
well separated. In~\cite{Ekhammar:2024rfj} it was found 
that for short strings the densities 
$\eta_{13}$ and $\eta_{24}$ in the representation of the 
$\mathbf{Q}$ function in \eqref{eq:EGReta} below
are supported within an $\mathcal{O}(1)$ distance of
$u = 2g$, so 
the strong coupling limit of the QSC should keep $u - 2g$ 
fixed. This is the near-flat-space limit
of Maldacena and Swanson~\cite{Maldacena:2006rv} 
and indeed some of the results here can be derived from that 
limit, as explored in \texttt{tba.tex}. 
The neighbourhood of $u = -2g$ decouples in the large 
$g$ limit. Each branch
point has its own vector $\mathbf{q}$, 
and the dependence of one on the other is exponentially small in
$g$.

The coordinate adapted to this limit is $z$ of \eqref{eq:wzdef}. 
At large $g$ and fixed $z$,
\begin{equation}\label{eq:qdef_limit}
u - 2g = \frac{z^2}{2\pi} + \mathcal{O}(g^{-1})\,, \qquad
y = e^{z^2} + \mathcal{O}(g^{-1})\,.
\end{equation}
As $g \to \infty$ the points $z = \pm 2\sqrt{2\pi g}$ and the long cut
$u < -2g$ move to infinity, and the long cut $u > 2g$ becomes the whole
real axis. In the limit, the dimension of short string states scales 
as $g^{1/2}$, so we define the finite dimensions
\begin{equation}\label{eq:Deltahat}
\hat\Delta = \frac{\bar{\Delta}}{2\sqrt{2\pi g}}\,, 
\qquad
\hat\delta = \lim_{g\to\infty}\hat\Delta\,.
\end{equation}
The twist or R-charge is rescaled in the same
way,
\begin{equation}\label{eq:jhat_def}
\hat\jmath = \lim_{g\to\infty}\frac{J}{2\sqrt{2\pi g}}\,,
\end{equation}
which is finite when $J$ grows as
$\sqrt{g}$~\cite{Arutyunov:2004vx,Maldacena:2006rv,Aprile:2020luw,%
Alday:2023flc,Fardelli:2023fyq} and vanishes at fixed $J$.
A folded string with spin $S$, mode number $n$ and twist $J$ has
$\bar{\Delta}^2 \simeq 2Sn\sqrt{\lambda} + J^2$, so that
$\hat\delta^2 = Sn + \hat\jmath^2$.

With the spin kept fixed, 
the large-$u$ asymptotics \eqref{eq:Qpow_u} give $\mathbf{Q}_{1,2}$ the
power $u^{\sqrt{2\pi g}\hat{\Delta}}$. 
At $x\to0$, the other point where $u = \infty$, they carry 
$u^{-\sqrt{2\pi g}\hat{\Delta}}$ \eqref{eq:Qparity_x}.
The only function on
the $x$-sphere with these two powers and no other zeros or singularities is
$x^{\sqrt{2\pi g}\hat{\Delta}}$, or in terms of $z$ \eqref{eq:wzdef}
\begin{equation}\label{eq:xDelta}
x^{\pm\sqrt{2\pi g}\hat{\Delta}}
= \Bigl(\frac{2\sqrt{2\pi g} + z}{2\sqrt{2\pi g} - z}\Bigr)^{\pm\sqrt{2\pi g}\,\hat\Delta}
\longrightarrow e^{\pm\hat\delta z}\,.
\end{equation}
At finite $g$ the factor $x^{\pm\sqrt{2\pi g}\hat{\Delta}}$ 
is not an exponential of
$z$, but its logarithmic derivative is rational,
$\partial_z\log x^{\sqrt{2\pi g}\hat{\Delta}} = \hat\Delta/(1 - z^2/(8\pi g))$.
The limit $\hat\delta$ is finite in the short string limit
$\bar{\Delta} = \mathcal{O}(\sqrt{g})$.

Let us focus on the case of $S = 2$ and $q_{1,2} = 0$, 
where the expressions are simpler and then state
how the result changes for general even $S$.
In this case, the EGR representation~\cite{Ekhammar:2024rfj} of the
upper-half-plane analytic $\mathbf{Q}$ at $|x| > 1$,
$\operatorname{Im} x > 0$ is
\begin{equation}\label{eq:EGReta}
\begin{aligned}
\mathbf{Q}_1(x) &= x^{\frac{\bar{\Delta}}{2}}\int_0^\infty
\frac{dx'}{2\pi i}\,\eta_{13}(x')
\Bigl(\frac{1}{x' - x} - \frac{1}{x' + x}\Bigr)\,, \\
\mathbf{Q}_2(x) &= x^{\frac{\bar{\Delta}}{2}}\Bigl[r_0 + \int_0^\infty
\frac{dx'}{2\pi i}\,\eta_{24}(x')
\Bigl(\frac{1}{x' - x} + \frac{1}{x' + x}\Bigr)\Bigr]\,,
\end{aligned}
\end{equation}
with $\eta_{13}$ a real density, $\eta_{24}$ an imaginary density, 
$r_0$ a constant
and $\mathbf{Q}_{3,4}(x) = \mathbf{Q}_{1,2}(1/x)$. Two conditions
normalise the densities. This representation isolates the 
asymptotic factors in \eqref{eq:xDelta}, so the integrals 
themselves are finite.
Expanding \eqref{eq:EGReta} at large $x$ and using
$\mathbf{Q}_{3,4}(x) = \mathbf{Q}_{1,2}(1/x)$ gives
\begin{equation}\label{eq:Qasymp_x}
\begin{aligned}
\mathbf{Q}_1 &\simeq \frac{i}{\pi}\Bigl(\int_0^\infty\eta_{13}\,dx'\Bigr)
x^{\frac{\bar{\Delta}}{2} - 1}\,, &
\mathbf{Q}_2 &\simeq r_0\,x^{\frac{\bar{\Delta}}{2}}\,, \\
\mathbf{Q}_3 &\simeq -\frac{i}{\pi}\Bigl(\int_0^\infty
\frac{\eta_{13}}{x'^2}\,dx'\Bigr)x^{-\frac{\bar{\Delta}}{2} - 1}\,,
\qquad &
\mathbf{Q}_4 &\simeq \Bigl(r_0 + \int_0^\infty
\frac{\eta_{24}}{i\pi x'}\,dx'\Bigr)x^{-\frac{\bar{\Delta}}{2}}\,.
\end{aligned}
\end{equation}
The exponents of $\mathbf{Q}_1\mathbf{Q}_4$ and of $\mathbf{Q}_2\mathbf{Q}_3$
add to $-1$, so the products of the coefficients in \eqref{eq:Qasymp_x}
equal $\bB_1\bB_4/g$ and $\bB_2\bB_3/g$ 
\eqref{eq:Qpow_u}. These
products are invariant under the diagonal transformation \eqref{eq:Hsym} and
are known exactly~\cite{Gromov:2014caa},
\begin{equation}\label{eq:BB_exact}
\begin{aligned}
\bB_1\bB_4
&= \frac{i\bigl((\bar{\Delta} - S)^2 - J^2\bigr)
\bigl((\bar{\Delta} - S + 2)^2 - J^2\bigr)}
{16(S - 1)\bar{\Delta}(\bar{\Delta} - S + 1)}\,, \\
\bB_2\bB_3
&= \frac{i\bigl((\bar{\Delta} + S)^2 - J^2\bigr)
\bigl((\bar{\Delta} + S - 2)^2 - J^2\bigr)}
{16(S - 1)\bar{\Delta}(\bar{\Delta} + S - 1)}\,.
\end{aligned}
\end{equation}

A diagonal gauge parameter 
\eqref{eq:Hsym} $H=\diag(a,a^{-1},a,a^{-1})$ 
rescales $\eta_{13}$ by
$a$ and $\eta_{24}$, $r_0$ by $a^{-1}$. We fix $a$ so that
$\int_{\bR}\eta_{13}\,dz=-i\int_{\bR}\eta_{24}\,dz$, 
and write the densities in terms of a
positive constant $m$ and two real functions $F(z)$ and $f(z)$,
\begin{equation}\label{eq:etaprofiles}
\begin{aligned}
\frac{\eta_{13}(x')}{\pi\sqrt{2\pi g}} &= m\,F(z')\,, &
\frac{\eta_{24}(x')}{i\pi\sqrt{2\pi g}}
&= m\Bigl(F(z') + \frac{f(z')}{2\pi g}\Bigr)\,, \\
\int_{\bR}F(z)\,dz &= 1\,, & \int_{\bR}f(z)\,dz &= 0\,.
\end{aligned}
\end{equation}
The densities are supported on $x' > 0$, which is
$|z'| < 2\sqrt{2\pi g}$, and $F$ and $f$ are extended by zero to the rest
of the real axis. We assume that $F$ and $f$ have
finite limits as $g \to \infty$, with finite moments
\begin{equation}\label{eq:mu_def}
F_r = \int_{\bR} z^r F(z)\,dz\,, \qquad
f_r = \int_{\bR} z^r f(z)\,dz\,.
\end{equation}
With $x'$ of \eqref{eq:wzdef} and \eqref{eq:etaprofiles}, equating the
products of the coefficients in \eqref{eq:Qasymp_x} to $\bB_1\bB_4/g$ and
$\bB_2\bB_3/g$ gives
\begin{equation}\label{eq:BB_match}
\begin{aligned}
m\Bigl(r_0 + m\int_{\bR}\frac{F(z) + f(z)/(2\pi g)}{1 - z^2/(8\pi g)}\,dz\Bigr)
\int_{\bR}\frac{F(z)\,dz}{\bigl(1 - z/(2\sqrt{2\pi g})\bigr)^2}
&= \frac{\bB_1\bB_4}{ig}\,, \\
-m\,r_0\int_{\bR}\frac{F(z)\,dz}{\bigl(1 + z/(2\sqrt{2\pi g})\bigr)^2}
&= \frac{\bB_2\bB_3}{ig}\,.
\end{aligned}
\end{equation}
At large $g$, with $\bar{\Delta} = 2\hat\delta\sqrt{2\pi g}$ and
$J = 2\hat\jmath\sqrt{2\pi g}$, \eqref{eq:BB_exact} gives for any $S$
\begin{equation}\label{eq:BB_F_asymp}
\frac{\bB_1\bB_4}{ig}
= \frac{\pi(\hat\delta^2 - \hat\jmath^2)^2}{2(S - 1)\hat\delta^2}
\biggl[1 - \frac{(S - 1)(3\hat\delta^2 + \hat\jmath^2)}
{2\hat\delta(\hat\delta^2 - \hat\jmath^2)\sqrt{2\pi g}}\biggr]
+ \mathcal{O}(g^{-1})\,,
\end{equation}
and $\bB_2\bB_3/(ig)$ is the same expression with the opposite sign of the
second term in the brackets.
With \eqref{eq:mu_def} the two integrals of $F$
in \eqref{eq:BB_match} are $1 \pm F_1/\sqrt{2\pi g} + \mathcal{O}(g^{-1})$,
the integral of $F + f/(2\pi g)$ is $1 + \mathcal{O}(g^{-1})$, and
at $S = 2$ the relations \eqref{eq:BB_F_asymp} determine $m$ and $r_0$ as
\begin{equation}\label{eq:m_r0_limit}
m = \frac{\sqrt{\pi}\,(\hat\delta^2 - \hat\jmath^2)}{\hat\delta}
+ \mathcal{O}(g^{-1})\,, \qquad
r_0 + \frac{m}{2}
= -\frac{1}{\sqrt{2g}}\Bigl(\frac{3\hat\delta^2 + \hat\jmath^2}
{4\hat\delta^2}
+ \frac{(\hat\delta^2 - \hat\jmath^2)\,F_1}{2\hat\delta}\Bigr)
+ \mathcal{O}(g^{-1})\,.
\end{equation}

Next we write $\mathbf{Q}$ itself in terms of $z$. The map
\eqref{eq:wzdef} is a M\"obius transformation, under which
$dx'/(x' - x) = dz'/(z' - z) - dz'/(z' - 2\sqrt{2\pi g})$, and $x \to -x$
is $z \to 8\pi g/z$, so \eqref{eq:etaprofiles} turns \eqref{eq:EGReta} into
\begin{equation}\label{eq:Qfiniteg_unrescaled}
\begin{aligned}
\mathbf{Q}_1 &= \frac{m\sqrt{2\pi g}}{2i}\,x^{\frac{\bar{\Delta}}{2}}
\int_{\bR}F(z')\Bigl(\frac{1}{z' - z} - \frac{1}{z' - 8\pi g/z}\Bigr)dz'\,, \\
\mathbf{Q}_2 &= x^{\frac{\bar{\Delta}}{2}}\Bigl[r_0
+ \frac{m\sqrt{2\pi g}}{2}\int_{\bR}\Bigl(F(z') + \frac{f(z')}{2\pi g}\Bigr)
\Bigl(\frac{1}{z' - z} + \frac{1}{z' - 8\pi g/z}
- \frac{2}{z' - 2\sqrt{2\pi g}}\Bigr)dz'\Bigr]\,.
\end{aligned}
\end{equation}
The second pole of the kernels, at $z' = 8\pi g/z$, is the image of $z$
under $x \to -x$, and the third, at $z' = 2\sqrt{2\pi g}$, is $x' = \infty$.
At fixed $z$ and $z'$ both are far from the support of $F$ and $f$, and
as $g \to \infty$ both kernels tend to $1/(z' - z)$. The leading terms of $\mathbf{Q}_2$ and
$i\mathbf{Q}_1$ are therefore equal and scale as
$\sqrt{2\pi g}$. This suggests to change the 
basis of functions to
\begin{equation}\label{eq:Qrescaling}
\aQ_{1,3} = \frac{\mathbf{Q}_{1,3}}{\sqrt{2\pi g}}\,, \qquad
\aQ_{2,4} = \sqrt{2\pi g}\bigl(\mathbf{Q}_{2,4}
- i\mathbf{Q}_{1,3}\bigr)\,.
\end{equation}
This change of basis is of the form \eqref{eq:Hsym} 
(with nondiagonal $H$), so these functions also 
satisfy the equations \eqref{eq:Qwsystem} 
with $\omega \mapsto H\omega H^{\mathsf T}$.
In analogy with \eqref{eq:Qpow_u}, we define the coefficients
$\hat{\bB}_i$ by the leading asymptotics of $\aQ$ at
$1 \ll |z| \ll g^{1/3}$ \eqref{eq:xDelta}
off the real axis,
\begin{equation}\label{eq:Bhat_def}
\aQ_{1,2}(z) \simeq \hat{\bB}_{1,2}\,e^{\hat\delta z}z^{\mp\sigma}\,,
\qquad
\aQ_{3,4}(z) \simeq \hat{\bB}_{3,4}\,e^{-\hat\delta z}z^{\mp\sigma}\,.
\end{equation}
The positive integer $\sigma$ is the power of $z$ in these
asymptotics. It is $1$ for the densities \eqref{eq:etaprofiles}, and
as shown in Appendix~\ref{sec:generalSlimit} it 
satisfies $\sigma \ge S/2$ for general $S$.

To write the $\aQ$ functions explicitly, take \eqref{eq:Qfiniteg_unrescaled} and note that at 
fixed $z$ and $z'$, as $g \to \infty$,
\begin{equation}\label{eq:kernel_limits}
\frac{2\pi g}{z' - 8\pi g/z} \to -\frac{z}{4}\,, \qquad
\frac{2\sqrt{2\pi g}}{2\sqrt{2\pi g} - z'} \to 1\,.
\end{equation}
In $\aQ_2$ of \eqref{eq:Qrescaling} the first gives the term proportional
to $z$, and the second the constant $m/2$ that combines with $r_0$.
Using \eqref{eq:xDelta}, \eqref{eq:etaprofiles}, 
\eqref{eq:mu_def} and the constant \eqref{eq:m_r0_limit} gives
\begin{equation}\label{eq:Qinner_S2}
\aQ_1(z) = \hat{\bB}_1\,e^{\hat\delta z}
\int_{\bR}\frac{F(z')\,dz'}{z - z'}\,, \qquad
\aQ_2(z) = \hat{\bB}_2\,e^{\hat\delta z}\Bigl[
z + b_1
+ 2\int_{\bR}\frac{f(z')\,dz'}{z - z'}\Bigr]\,.
\end{equation}
The constant $b_1$ is the coefficient of the first subleading 
power of $z$ in $\aQ_2$. At $S = 2$ and at general 
even $S$ below it is
\begin{equation}\label{eq:beta1_def}
b_1 = F_\sigma + \frac{\sigma(3\hat\delta^2 + \hat\jmath^2)}
{\hat\delta(\hat\delta^2 - \hat\jmath^2)}\,.
\end{equation}
At large $z$ off the real axis $\int_{\bR}F(z')\,dz'/(z - z') \simeq 1/z$, so \eqref{eq:Bhat_def} holds with
$\hat{\bB}_1 = im/2$ and $\hat{\bB}_2 = -m/4$. 
The parity \eqref{eq:Qparity_x} carries over to the new 
functions \eqref{eq:Qrescaling},
\begin{equation}\label{eq:Qparity}
\aQ(-z) = \Pi\,\aQ(z)\,.
\end{equation}
With \eqref{eq:Bhat_def}, this gives
$\hat{\bB}_{3,4} = -\hat{\bB}_{1,2}$. The constant $m$ thus
only normalises $\hat{\bB}$, and by \eqref{eq:BB_F_asymp}
and \eqref{eq:m_r0_limit} the gauge-invariant products are the limits of the
finite-coupling ones,
\begin{equation}\label{eq:BBhat_S2}
\hat{\bB}_1\hat{\bB}_4 = \hat{\bB}_2\hat{\bB}_3
= \frac{im^2}{8}
= \frac{1}{4}\lim_{g\to\infty}\frac{\bB_1\bB_4}{g}
= \frac{i\pi(\hat\delta^2 - \hat\jmath^2)^2}{8\hat\delta^2}\,.
\end{equation}

\subsubsection{General even \texorpdfstring{$S$}{S}}
\label{sec:generalSlimit}
For general even $S$ the representation \eqref{eq:EGReta} changes in
three places~\cite{Ekhammar:2024rfj}. The prefactors
of $\mathbf{Q}_1$ and $\mathbf{Q}_2$ become $x^{\bar{\Delta}/2 - S/2 + 1}$
and $x^{\bar{\Delta}/2 + S/2 - 1}$, the constant $r_0$ becomes a
polynomial $\sum_{l=0}^{S/2-1}r_{2l}\,x^{-2l}$, and the decay of
$\mathbf{Q}_3$ in \eqref{eq:Qpow_u} requires the moments
$\int_0^\infty\eta_{13}\,x^{-2l}\,dx$ to vanish for
$1 \le l \le S/2 - 1$. In terms of $z$ these are $S/2 - 1$ independent
linear relations among $g^{-r/2}F_r$ with $r \ge 0$. A density with a
finite limit satisfies them only if its first moments vanish in the
limit, $F_r \to 0$ for $r < \sigma - 1$, with an integer
$\sigma \ge S/2$. This is the integer $\sigma$ of \eqref{eq:Bhat_def}.
A solution with a given $\sigma$
describes states with $S = 2, 4, \dots, 2\sigma$. The
densities \eqref{eq:etaprofiles} are replaced by
\begin{equation}\label{eq:etaprofiles_S}
\frac{\eta_{13}(x)}{\pi\sqrt{2\pi g}} = m\,(2\pi g)^{\frac{\sigma - 1}{2}}F(z)\,,
\qquad
\frac{\eta_{24}(x)}{i\pi\sqrt{2\pi g}}
= (-1)^{\sigma - \frac{S}{2}}\,m\,(2\pi g)^{\frac{\sigma - 1}{2}}
x^{2-S}\Bigl(F(z) + \frac{f(z)}{(2\pi g)^{\sigma}}\Bigr)\,,
\end{equation}
with $F_{\sigma-1} = 1$ \eqref{eq:mu_def}
and $f_{\sigma-1} = 0$ \eqref{eq:etaprofiles}. The factor
$x^{2-S}$ is the ratio of the prefactors of $\mathbf{Q}_1$ and
$\mathbf{Q}_2$, and the property $\eta_{24}\sim i\eta_{13}$ at
$S = 2$ becomes $\eta_{24} = (-1)^{\sigma - S/2}\,i\,x^{2-S}\eta_{13}$ up
to corrections of relative order $g^{-\sigma}$. The linear transformation
\eqref{eq:Qrescaling} is replaced by
\begin{equation}\label{eq:QrescalingS}
\begin{aligned}
\aQ_{1,3} &= (2\pi g)^{-\frac{\sigma}{2}}\,
\frac{\sqrt{(\sigma + \frac{S}{2} - 1)!\,(\sigma - \frac{S}{2})!}}
{2^{\sigma-1}(\sigma - 1)!}\,\mathbf{Q}_{1,3}\,, \\
\aQ_{2,4} &= (2\pi g)^{\frac{\sigma}{2}}\,
\frac{2^{\sigma-1}(\sigma - 1)!}
{\sqrt{(\sigma + \frac{S}{2} - 1)!\,(\sigma - \frac{S}{2})!}}\,
\bigl(\mathbf{Q}_{2,4} - (-1)^{\sigma - \frac{S}{2}}\,i\,\mathbf{Q}_{1,3}\bigr)\,.
\end{aligned}
\end{equation}
The numerical factor is chosen such that $\hat{\bB}_1$
in \eqref{eq:Bhat_def} does not depend on $S$. At $S = 2\sigma$ it is
$\sqrt{(2\sigma - 1)!!/(2\sigma - 2)!!}$. The limit \eqref{eq:Qinner_S2}
then becomes
\begin{equation}\label{eq:Qinner}
\begin{aligned}
\aQ_1(z) &= \hat{\bB}_1\,e^{\hat\delta z}
\int_{\bR}\frac{F(z')}{z - z'}\,dz'\,, \\
\aQ_2(z) &= \hat{\bB}_2\,e^{\hat\delta z}\biggl[z^{\sigma}
+ b_1\,z^{\sigma-1}
+ \cdots + (-1)^{\frac{S}{2}+1}
\frac{2^{2\sigma-1}\sigma\,((\sigma - 1)!)^2}
{(\sigma + \frac{S}{2} - 1)!\,(\sigma - \frac{S}{2})!}
\int_{\bR}\frac{f(z')}{z - z'}\,dz'\biggr]\,.
\end{aligned}
\end{equation}
The prefactors $x^{\mp(S/2 - 1)}$ tend to $1$ at fixed $z$, so the spin
appears here only in the coefficient of the last integral, which is
$(-1)^{\sigma+1}(2\sigma)!!/(2\sigma - 1)!!$ at $S = 2\sigma$.

At large $z$ off the real axis \eqref{eq:Bhat_def} becomes
\begin{equation}\label{eq:Q_asymp_summary}
\begin{aligned}
\aQ_1(z) &= \hat{\bB}_1\,e^{\hat\delta z}z^{-\sigma}
\Bigl(1 + \frac{F_{\sigma}}{z} + \mathcal{O}(z^{-2})\Bigr)\,, &
\hat{\bB}_1 &= \frac{i\sqrt{\pi}\,(\hat\delta^2 - \hat\jmath^2)}
{2\hat\delta}\,, \\
\aQ_2(z) &= \hat{\bB}_2\,e^{\hat\delta z}z^{\sigma}
\Bigl(1 + \frac{b_1}{z}
+ \mathcal{O}(z^{-2})\Bigr)\,, 
\qquad&
\hat{\bB}_2 &= \frac{(-1)^{\sigma}\sqrt{\pi}\,(\hat\delta^2 - \hat\jmath^2)}
{4\sigma\hat\delta}\,.
\end{aligned}
\end{equation}
The parity \eqref{eq:Qparity} still holds, so
$\hat{\bB}_{3,4} = (-1)^{\sigma}\hat{\bB}_{1,2}$, and the invariant products
\eqref{eq:BBhat_S2} become
\begin{equation}\label{eq:BBhat_S}
\hat{\bB}_1\hat{\bB}_4 = \hat{\bB}_2\hat{\bB}_3
= \frac{S - 1}{4\sigma}\lim_{g\to\infty}\frac{\bB_1\bB_4}{g}
= \frac{i\pi(\hat\delta^2 - \hat\jmath^2)^2}{8\sigma\hat\delta^2}\,.
\end{equation}
Since $F$, $f$, $\hat\delta$, $F_r$ and the coefficients of the
polynomial are real, $\overline{\aQ_1(z)} = -\aQ_1(\bar z)$ and
$\overline{\aQ_2(z)} = \aQ_2(\bar z)$. On the positive imaginary axis, where
$\bar z = -z$, \eqref{eq:Qparity} then gives
\begin{equation}\label{eq:Qimagconj}
\aQ_3(z) = -\overline{\aQ_1(z)}\,, \qquad
\aQ_4(z) = \overline{\aQ_2(z)}\,, \qquad z \in i\bR_+\,.
\end{equation}

The factor $S - 1$ in \eqref{eq:BBhat_S} cancels the one
in \eqref{eq:BB_F_asymp}, so the product does not depend on $S$.
With \eqref{eq:Q_asymp_summary},
\begin{equation}\label{eq:b1_general_S}
\langle \aQ, \partial_z\aQ\rangle
= \frac{4\hat{\bB}_1\hat{\bB}_4}{z}
\bigl(\hat\delta\,(F_\sigma - b_1) - \sigma\bigr)
+ \mathcal{O}(z^{-2})\,,
\end{equation}
and \eqref{eq:BB_exact} fixes the coefficient of $z^{-1}$ to
$-2\pi i\,(\hat\delta^2 - \hat\jmath^2)$ for every $S$. The constant
$b_1$ is therefore \eqref{eq:beta1_def} for every $S$ as well. The
power $\sigma$ thus labels the solution, 
and the spin enters only through the rescaling
\eqref{eq:QrescalingS}. Appendix~\ref{sec:multiplets} relates $\sigma$,
and the power $\kappa$ of $\aP$ in Appendix~\ref{sec:P_side}, to the
representations carried by the state.

\subsection{The quantum spectral string}
\label{sec:QSS_limit}
The quantum spectral string is the expansion in $1/(2\pi g)$ at
fixed $z$ of the jump \eqref{eq:omegajump_y} and the
gluing \eqref{eq:Qgluing_x}. At leading order $y =\exp(z^2)$
\eqref{eq:qdef_limit}, the cut
$[e^{-8\pi g}, 1]$ of $\omega$ becomes $[0, 1]$ and the range
$0 < z < 2\sqrt{2\pi g}$ of the gluing becomes $z > 0$. The functions
$\mathbf{Q}$ are replaced by $\aQ$ \eqref{eq:QrescalingS}, which satisfy
the same two equations with $\omega \mapsto H\omega H^{\mathsf T}$
\eqref{eq:Hsym}. At leading order the jump and the gluing are
\begin{equation}\label{eq:Qw_folded_index}
\begin{aligned}
\omega_- &= \bigl(I - \aQ\aQ^{\mathsf T}\chi\bigr)\,\omega_+\,
\bigl(I - \aQ\aQ^{\mathsf T}\chi\bigr)^{\mathsf T}\,,
&\;\; y &\in (0, 1)\,, \\
\aQ(-z + i0) &= -\omega(e^{z^2})\,\chi\,\aQ(z + i0)\,,
&\;\; z &> 0\,.
\end{aligned}
\end{equation}
The transformation \eqref{eq:QrescalingS} commutes with $\Pi$, so the
normalisation \eqref{eq:omegainf_QSC} is unchanged,
\begin{equation}\label{eq:omegainf_QSS}
\omega(\infty) = \Pi\chi\,.
\end{equation}

The unknowns are an antisymmetric matrix $\omega(y)$ with
$\Pf\,\omega = 1$, analytic on $\bC\setminus[0, 1]$, and a vector
$\aQ(z)$ with the asymptotics \eqref{eq:Q_asymp_summary}. On the mirror
sheet $\operatorname{Im} z > 0$ the functions $\mathbf{Q}$ have no cuts
and are given by the spectral representation
of~\cite{Ekhammar:2024rfj}, whose limit \eqref{eq:Qinner} is analytic
there, so $\aQ$ is analytic at $\operatorname{Im} z > 0$. In the first
line of
\eqref{eq:Qw_folded_index} $\aQ$ is evaluated on the positive imaginary
axis at $z^2 = \log y$, where it satisfies \eqref{eq:Qimagconj}. In the
second line it is evaluated at the points $\pm z$ of the real axis,
approached from $\operatorname{Im} z > 0$. Both lines thus involve only
$\aQ$ at $\operatorname{Im} z \ge 0$. Its values at
$\operatorname{Im} z < 0$ are $\Pi\aQ(-z)$ \eqref{eq:Qparity}, and its
discontinuity across the real axis gives the densities $F$ and $f$
\eqref{eq:Qinner}. Table~\ref{tab:Qw_comparison} lists the corresponding
elements of the finite-coupling system \eqref{eq:Qwsystem} and of
\eqref{eq:Qw_folded_index}.

\begin{table}[htbp]
\centering
\small
\renewcommand{\arraystretch}{1.25}
\begin{tabularx}{\textwidth}{@{}
>{\raggedright\arraybackslash}p{2.6cm}
>{\raggedright\arraybackslash}X
>{\raggedright\arraybackslash}X@{}}
& Quantum spectral curve & Quantum spectral string \\
\midrule
Variables & $u = g(x + x^{-1})$ & $z = 2\sqrt{2\pi g}\,(x - 1)/(x + 1)$,
$y = e^{z^2}$ \\
Cuts of $\omega$ & $[-2g, 2g] + i\bZ$, $\omega(u + i) = \omega(u)$ &
$y \in (0, 1)$, single-valued in $y$ \\
Cuts of $\mathbf{Q}$, $\aQ$ & $[-2g, 2g] - in$, $n \ge 0$ &
$z \in \bR$ \\
Parity & $\mathbf{Q}_{3,4}(x) = \mathbf{Q}_{1,2}(1/x)$ &
$\aQ(-z) = \Pi\aQ(z)$ \\
Discontinuity of $\omega$ & $\omega_+ - \omega_- = \tilde{\mathbf{Q}}\mathbf{Q}^{\mathsf T}
- \mathbf{Q}\tilde{\mathbf{Q}}^{\mathsf T}$ &
$\omega_+ - \omega_- = \aQ\aQ^{\mathsf T}\chi\omega_+
- \omega_+\chi\aQ\aQ^{\mathsf T}$ \\
Gluing & $\tilde{\mathbf{Q}} = -\omega_+\chi\mathbf{Q}$ on $[-2g, 2g]$ &
$\aQ(z - i0) = -\Pi\omega\chi\,\aQ(z + i0)$, $z > 0$ \\
Asymptotics &
$\mathbf{Q}_1 \sim \bB_1 u^{\frac{\bar{\Delta}-S}{2}}$,
$\mathbf{Q}_2 \sim \bB_2 u^{\frac{\bar{\Delta}+S}{2}-1}$ &
$\aQ_{1,2} \sim \hat{\bB}_{1,2}\,e^{\hat\delta z}z^{\mp\sigma}$ \\
Invariant products & $\bB_1\bB_4$,
$\bB_2\bB_3$ \eqref{eq:BB_exact} &
$\hat{\bB}_1\hat{\bB}_4 = \hat{\bB}_2\hat{\bB}_3$
\eqref{eq:BBhat_S} \\
Normalisation & $\omega(+\infty) = \Pi\chi$ & $\omega(\infty) = \Pi\chi$ \\
Gauge & $H = \operatorname{diag}(a, a^{-1}, a, a^{-1})$ &
$H = \operatorname{diag}(A, A)$,
$A = \bigl(\begin{smallmatrix} a & 0 \\ ic & a^{-1} \end{smallmatrix}\bigr)$ \\
\bottomrule
\end{tabularx}
\caption{The finite-coupling $\mathbf{Q}\omega$-system and its
expansion in $1/(2\pi g)$ at fixed $z$, the $\aQ\omega$ quantum spectral
string. 
The discontinuity and gluing conditions have the same content in 
both cases, but are written slightly differently. 
On the left we keep the conventions of using the 
analytically continued 
$\tilde{\mathbf{Q}}$ and on the right in terms of only 
$\aQ$.}
\label{tab:Qw_comparison}
\end{table}

Equations \eqref{eq:Qw_folded_index} are the
jump \eqref{eq:omegajump_y} and the gluing \eqref{eq:Qgluing_x} with the
cut $(0, 1)$, with $\aQ$ in place of $\mathbf{Q}$ and with
$y = \exp(z^2)$. The lower endpoint of the cut has moved to $0$, and
with it the other branch point leaves the problem. The vectors
$\mathbf{q}_\pm$ of Appendix~\ref{sec:lower_endpoint} are coupled
through \eqref{eq:endpoint_cross} and \eqref{eq:endpoint_cross_reduced}
with the strength $t_-/(t_+ - t_-)$, which is of order $e^{-8\pi g}$
when $t_+$ is within a finite distance in $u$ of $u = 2g$ and $t_-$ of
$u = -2g$. We assume that $\langle \mathbf{q}_-, \mathbf{q}_+\rangle$
and $\Psi_{t_+}(0)^{-1}\mathbf{q}_+$ are not exponentially large in $g$.
Then $\mathbf{q}_+$ does not depend on the lower endpoint, and the
vector \eqref{eq:q_lower_reflected} does not depend on the upper one, at
any order in $1/g$. We also assume that the condition on $\Psi_1(0)$ of
Appendix~\ref{sec:lower_endpoint} does not constrain the expansion in
$1/g$, and do not impose it. Each branch point then has its own vector with
its own poles satisfying the conditions, 
in its own coordinate, $z$ at $u = 2g$
and its image $-8\pi g/z$ 
\eqref{eq:z_reflection} at $u = -2g$, and the two are
related only through the function $\mathbf{Q}$ from which both are
built. For a state invariant under $u \to -u$ the second vector is the
image of the first. This is the case in the expansion of
Appendix~\ref{sec:states}, but the ancillary 
database has the explicit calculation for more general 
states as well.

The steps of Appendix~\ref{sec:sol} with one moving endpoint, with
$\aQ$ in place of $\mathbf{Q}$ and $y = \exp(z^2)$, therefore give a
vector $\aq$, the limit of $\mathbf{q}_+$. Its poles satisfy the
residue condition \eqref{eq:polemonodromy} and the Laurent
condition \eqref{eq:finite_laurent}, which with $\log t = z^2$ and
$C(z_*) = 0$ \eqref{eq:C_symmetric} is
\begin{equation}\label{eq:laurent_z_cond}
(c_0)_i = -\Bigl(z_* + \frac{1}{2z_*}\Bigr)(c_{-1})_i\,.
\end{equation}

Strictly speaking, the determinant $\det(I - K_t)$ \eqref{eq:Freddet_exact} 
itself has no $g \to \infty$ limit. 
Its logarithmic derivative and the
ratios of its values do, as explained in
Appendix~\ref{sec:quantisation}. In the rest of this appendix and in
Appendix~\ref{sec:leading_solutions} the equations of
Appendix~\ref{sec:sol} are cited with these replacements.

\subsection{The number of poles}
\label{sec:residues}

The Laurent and residue conditions hold at each pole of $\aq$
separately and do not fix the number of poles. The number follows from
the residue theorem for the one-form
$\langle \aq, d\aq\rangle/(2\pi i)$.

At large $z$ the components $\aQ_{1,2}$ are 
$e^{\hat\delta z}z^{\mp\sigma}$ \eqref{eq:Q_asymp_summary}, and
$\aQ_{3,4}(z) = \aQ_{1,2}(-z)$ \eqref{eq:Qparity}. We assume that
$e^{-\hat\delta z}\aq_1(z)$ and $e^{-\hat\delta z}\aq_2(z)$ are rational
functions of $z$ with the same powers $z^{-\sigma}$ and $z^{\sigma}$ at
large $z$. Parity \eqref{eq:Qparity_x} gives
\begin{equation}\label{eq:Phiform}
\aq(z) = \begin{pmatrix}
\aq_1(z) & \aq_2(z) & \aq_1(-z) & \aq_2(-z)
\end{pmatrix}^{\mathsf T}\,,
\end{equation}
so that
\begin{equation}\label{eq:currentinf1}
\langle \aq(z), \partial_z\aq(z)\rangle
= \aq_2(-z)\partial_z\aq_1(z) - \aq_1(z)\partial_z\bigl(\aq_2(-z)\bigr)
+ \aq_2(z)\partial_z\bigl(\aq_1(-z)\bigr) - \aq_1(-z)\partial_z\aq_2(z)\,.
\end{equation}
Each term pairs a component at $z$ with a component at $-z$, so the
factors $e^{\hat\delta z}$ and $e^{-\hat\delta z}$ cancel and the one-form
is meromorphic on the Riemann sphere in $z$.

At a pole, the expansion \eqref{eq:Phipoleexpand} with $v_0 = 0$, together
with \eqref{eq:pchip},
$\langle v_1, v_{-1}\rangle = -\langle v_{-1}, v_1\rangle$ and the residue
condition \eqref{eq:polemonodromy}, gives
\begin{equation}\label{eq:currentpole}
\langle \aq, \partial_t\aq\rangle
= -\frac{\langle v_{-1}, v_{-1}\rangle}{(t - t_*)^3}
+ \frac{\langle v_{-1}, v_1\rangle - \langle v_1, v_{-1}\rangle}{t - t_*}
+ \mathcal{O}(1)
= -\frac{2\pi i}{t - t_*} + \mathcal{O}(1)\,.
\end{equation}
The residue of $\langle \aq, d\aq\rangle/(2\pi i)$ is therefore $-1$ at
each pole, in $z$ as well as in $t$.

At $z = \infty$ the leading term of the one-form is fixed by the assumed
powers alone. Since $e^{-\hat\delta z}\aq_1$ and
$e^{-\hat\delta z}\aq_2$ are rational,
\begin{equation}\label{eq:Phi_derivs}
\partial_z\aq_1(z) = \Bigl(\hat\delta - \frac{\sigma}{z}
+ \mathcal{O}(z^{-2})\Bigr)\aq_1(z)\,, \qquad
\partial_z\aq_2(z) = \Bigl(\hat\delta + \frac{\sigma}{z}
+ \mathcal{O}(z^{-2})\Bigr)\aq_2(z)\,,
\end{equation}
and inserting them into \eqref{eq:currentinf1} gives
\begin{equation}\label{eq:currentinf2}
\langle \aq(z), \partial_z\aq(z)\rangle
= \Bigl(2\hat\delta - \frac{2\sigma}{z}\Bigr)\aq_1(z)\aq_2(-z)
- \Bigl(2\hat\delta + \frac{2\sigma}{z}\Bigr)\aq_2(z)\aq_1(-z)
+ \mathcal{O}(z^{-2})\,.
\end{equation}
The first two terms of \eqref{eq:currentinf1} give the first product and
the last two give the second. The two products tend to
the same constant at large $z$, so the terms of order $z^0$ cancel and
$\langle \aq, \partial_z\aq\rangle = \mathcal{O}(z^{-1})$.

The coefficient of $z^{-1}$ requires the first correction to the leading
powers of $\aq_1$ and $\aq_2$, which follows from that of $\aQ$
\eqref{eq:Q_asymp_summary}. The two vectors are related by integrating
\eqref{eq:backwardODEq} in the endpoint $t$ from $y$, the point where
$\aQ$ is evaluated, down to $0$, with the boundary
values \eqref{eq:backward_ends}. Let $z'$ be the coordinate of $t$, so
that $y = \exp(z^2)$ and $t = \exp(z'^2)$. Replacing
$\Psi_t(y)\aQ(y)$ under the integral by its value $\aq(z)$ at $t = y$
gives the first iterate
\begin{equation}\label{eq:backward_volterra}
\aQ(z) = \aq(z) - \int_0^y
\frac{\aq(z')\langle \aq(z'), \aq(z)\rangle}
{2\pi i(y - t)}\,dt + \cdots\,,
\qquad z' = z + \frac{\log(t/y)}{2z} + \mathcal{O}(z^{-3})\,.
\end{equation}
The pairing vanishes at $z' = z$ \eqref{eq:PhichiPhi}, and its expansion
around this point is
\begin{equation}\label{eq:Phi_pairing_Taylor}
\langle \aq(z'), \aq(z)\rangle
= -(z' - z)\,\langle \aq(z), \partial_z\aq(z)\rangle
+ \frac{(z' - z)^2}{2}\,\partial_z\langle \partial_z\aq(z), \aq(z)\rangle
+ \mathcal{O}\bigl((z' - z)^3\bigr)\,,
\end{equation}
where the second term uses
$\langle \partial_z\aq, \partial_z\aq\rangle = 0$. The factor
$\log(t/y)$ in $z' - z$ cancels the pole at $t = y$. At large $z$
the factors $e^{\pm\hat\delta(z' - z)}$ in the components of
$\aq(z')/\aq(z)$ tend to $1$, and with
$\int_0^y\log(t/y)\,dt/(y - t) = -\pi^2/6$ the integral
in \eqref{eq:backward_volterra} is
\begin{equation}\label{eq:volterra_leading}
\int_0^y
\frac{\aq(z')\langle \aq(z'), \aq(z)\rangle}
{2\pi i(y - t)}\,dt
= -\frac{i\pi}{24z}\,\aq(z)\,\langle \aq(z), \partial_z\aq(z)\rangle
\bigl(1 + \mathcal{O}(z^{-1})\bigr)\,.
\end{equation}
The second term of \eqref{eq:Phi_pairing_Taylor} is smaller than the first
by a factor $(z' - z)/z$. Inserting \eqref{eq:volterra_leading}
into \eqref{eq:backward_volterra} gives
\begin{equation}\label{eq:aQ_Phi_relative}
\aQ(z) = \Bigl(1 + \frac{i\pi}{24z}\,\langle \aq(z), \partial_z\aq(z)\rangle
+ \cdots\Bigr)\aq(z)\,.
\end{equation}
The $k$-th iterate of \eqref{eq:backwardODEq} contains $k$ nested
integrals of the same type, each with a pairing of $\aq$ at two
neighbouring points that is small by the Taylor
expansion \eqref{eq:Phi_pairing_Taylor}. The sum of these iterates
relates the large-$z$ expansions of $\aq$ and $\aQ$ at every order in
$1/(2\pi g)$, and forms part of the systematic 
perturbative calculation in Appendix~\ref{sec:konishi}.

Since $\langle \aq, \partial_z\aq\rangle = \mathcal{O}(z^{-1})$, the
vectors $\aq$ and $\aQ$ differ only at relative order $z^{-2}$
\eqref{eq:aQ_Phi_relative}. The
first correction then follows from \eqref{eq:Q_asymp_summary},
\begin{equation}\label{eq:f12asymp}
\begin{aligned}
\aq_1(z) &= \hat{\bB}_1\,e^{\hat\delta z}z^{-\sigma}
\Bigl(1 + \frac{F_{\sigma}}{z} + \mathcal{O}(z^{-2})\Bigr)\,, \\
\aq_2(z) &= \hat{\bB}_2\,e^{\hat\delta z}z^{\sigma}
\Bigl(1 + \frac{b_1}{z}
+ \mathcal{O}(z^{-2})\Bigr)\,.
\end{aligned}
\end{equation}
With these expansions,
\begin{equation}\label{eq:Phi_products}
\begin{aligned}
\aq_1(z)\aq_2(-z)
&= (-1)^{\sigma}\hat{\bB}_1\hat{\bB}_2\Bigl(1 - \frac{b_1 - F_\sigma}{z}
+ \mathcal{O}(z^{-2})\Bigr)\,, \\
\aq_2(z)\aq_1(-z)
&= (-1)^{\sigma}\hat{\bB}_1\hat{\bB}_2\Bigl(1 + \frac{b_1 - F_\sigma}{z}
+ \mathcal{O}(z^{-2})\Bigr)\,,
\end{aligned}
\end{equation}
in which $F_{\sigma}$ cancels. Substituting \eqref{eq:Phi_products}
into \eqref{eq:currentinf2}, and using
$(-1)^{\sigma}\hat{\bB}_1\hat{\bB}_2 = \hat{\bB}_1\hat{\bB}_4$
from \eqref{eq:Qparity} and its value \eqref{eq:BBhat_S}, with
$b_1 - F_\sigma$ from \eqref{eq:beta1_def},
\begin{equation}\label{eq:currentinf_res}
\frac{\langle \aq(z), \partial_z\aq(z)\rangle}{2\pi i}
= -\frac{16\sigma\hat\delta^2\,(-1)^{\sigma}\hat{\bB}_1\hat{\bB}_2}
{2\pi i\,(\hat\delta^2 - \hat\jmath^2)\,z}
+ \mathcal{O}(z^{-2})
= -\frac{\hat\delta^2 - \hat\jmath^2}{z} + \mathcal{O}(z^{-2})\,.
\end{equation}
Inserting \eqref{eq:currentinf_res} into \eqref{eq:aQ_Phi_relative} also
fixes the relative order $z^{-2}$ in the relation between $\aq$ and
$\aQ$,
\begin{equation}\label{eq:Phi_aQ_zeta2}
\aq(z) = \Bigl(1 - \frac{\pi^2(\hat\delta^2 - \hat\jmath^2)}{12\,z^2}
+ \mathcal{O}(z^{-3})\Bigr)\aQ(z)\,.
\end{equation}

The residue of the one-form at $z = \infty$ is thus
$\hat\delta^2 - \hat\jmath^2$ for every even $S$
\eqref{eq:currentinf_res}, and at each pole it is $-1$
\eqref{eq:currentpole}. The residues sum to zero. Since
$\aq_{3,4}(z) = \aq_{1,2}(-z)$, the poles come in pairs $\pm z_*$. We
call the number of pairs the level $L$, and
\begin{equation}\label{eq:quantisation}
\hat\delta^2 - \hat\jmath^2 = 2L\,.
\end{equation}
With \eqref{eq:Deltahat} and \eqref{eq:jhat_def} this is the flat-space
spectrum
\begin{equation}\label{eq:flat_spectrum}
\bar{\Delta}^2 \simeq 4L\sqrt{\lambda} + J^2\,.
\end{equation}
The folded string with spin $S$ and mode number $n$ has
$L = nS/2$.

\subsection{The string polynomial}
\label{sec:quantisation}

The poles studied above define the string polynomial, 
which has leading coefficient $1$
and is even in $z$,
\begin{equation}\label{eq:Pdef}
\tau(z^2) = \prod_{z_*}(z - z_*)\,, \qquad
\deg_z\tau(z^2) = 2L\,.
\end{equation}
The one-form $\langle \aq, d\aq\rangle/(2\pi i) + d\log\tau$ has no poles
in $\bC$ and is of order $z^{-2}dz$ at infinity \eqref{eq:currentinf_res},
\eqref{eq:quantisation}. It therefore vanishes,
\begin{equation}\label{eq:current_logP}
\frac{\langle \aq(z), \partial_z\aq(z)\rangle}{2\pi i}
= -\frac{\partial_z\tau}{\tau}\,.
\end{equation}
We call \eqref{eq:current_logP} the determinant identity.
Its left-hand side
is $-\partial_z\log\det(I - K_t)$ \eqref{eq:Freddet_exact}, continued from
$t \in (0, 1)$,
which is the imaginary $z$-axis, to the $z$-plane. At large $g$ the Fredholm
determinant is thus a constant times the
string polynomial $\tau(z^2)$. The normalisation \eqref{eq:taudef} is
imposed at $t = e^{-8\pi g}$, which is $z^2 = -8\pi g$, outside the
region of fixed $z$, so the constant carries powers of $g$ and only the
ratio of the determinants at two values of $t$ has a limit at
$g = \infty$.\footnote{At $g = \infty$ the interval
$(e^{-8\pi g}, t)$ becomes $(0, t)$ and the operator $K_t$ is
not trace class. The diagonal of its resolvent kernel is
$R(t, t) = -\partial_t\log\tau$ \eqref{eq:dlogtau}, which is
$-L/(t\log t)$ at $t \to 0$ and is not integrable there. The
Fredholm determinant of the limiting kernel therefore does not exist.
The derivative $\partial_t\log\det(I - K_t)$ and the ratios of
determinants have limits, and only these are used.} The constant drops
out of \eqref{eq:current_logP} and of $\aq$, whose components are
$e^{\pm\hat\delta z}$ times ratios with denominator $\tau$. Conversely,
the determinant identity gives residue $-1$ at every root, which
is \eqref{eq:polemonodromy} once $v_0 = 0$. The invertibility of
$I - K_t$ at $t = 1$, required in
Appendix~\ref{sec:IIKS}, is $\tau(0) \ne 0$. A zero of the
determinant at $0 < t < 1$ is a root of $\tau(z^2)$ with $z^2 < 0$,
which first occurs at $L = 6$, as stated in Appendix~\ref{sec:multiplets}.

At large $g$ the problem stated at the end of Appendix~\ref{sec:poles}
is thus a problem for rational functions. A solution is a vector $\aq$
of the form \eqref{eq:Phiform}, with $e^{-\hat\delta z}\aq_1(z)$ and
$e^{-\hat\delta z}\aq_2(z)$ rational with the
expansions \eqref{eq:f12asymp}, whose poles are the roots of $\tau$,
are simple, lie at $\exp(z_*^2) \ne 1$, and satisfy the Laurent
condition \eqref{eq:laurent_z_cond} and the residue
condition \eqref{eq:polemonodromy}. The scaled energy enters through
$\hat\delta$, and the twist only through the
expansions \eqref{eq:f12asymp} at large $z$, in the coefficient $b_1$
and in the normalisation \eqref{eq:BBhat_S}, which is fixed
by \eqref{eq:BB_exact}. The Laurent condition does not involve $J$.

These conditions are also sufficient. With trivial monodromy at every
pole, the vector $\aQ$ obtained by
integrating \eqref{eq:backwardODEq} is single valued around the poles of
$\aq$. It is bounded there, because the transport around a small loop
that encloses a pole and the starting point is analytic in the starting
point. It is therefore analytic at the poles. It is bounded at $z = 0$
when $\tau(0) \ne 0$, and its discontinuity on the real axis decays as
$\exp(-z^2)$. A root with $z_*^2 < 0$ is a pole on the path of integration
from $y = 0$, which passes it on either side, since the transport is
single valued around it. The vector $\aQ$ then
solves \eqref{eq:Qw_folded_index}, so regularity of $\aQ$ does not
select among the solutions of the conditions at the poles.

At finite coupling the count is made on a circle. For
$1 \ll R \ll \sqrt{g}$ the circle $|z| = R$ crosses only the short cut
and the long cut $u > 2g$, where the exact vector $\mathbf{q}$ is
meromorphic, and with \eqref{eq:currentpole}
\begin{equation}\label{eq:circle_count}
\frac{1}{2\pi i}\oint_{|z| = R}\frac{\langle \mathbf{q}, d\mathbf{q}\rangle}
{2\pi i} = -2L
\end{equation}
is minus the number of poles inside it. The left-hand side does not depend
on $R$. When the integrand is expanded at fixed $z$ in powers of
$1/(2\pi g)$, only its coefficient of $z^{-1}$ contributes, and this
coefficient is $-2L$ at leading order and vanishes at every higher
order. The leading order
is \eqref{eq:quantisation}, and the higher orders fix the corrections to
the energy in Appendix~\ref{sec:states}. In that appendix
$\tau(z^2)$ is the polynomial \eqref{eq:Pdef} of the $2L$ poles inside
the circle, with coefficients that depend on $g$. The equality
\eqref{eq:current_logP} then holds only up to a one-form without poles
inside the circle, and zeros of $\det(I - K_t)$ outside it do not
enter the expansion at fixed $z$.

The same problem is posed at the other branch point $u = -2g$, in the
coordinate $-8\pi g/z$ of \eqref{eq:z_reflection} and with the same
$\hat\delta$. A state is therefore a pair of string polynomials, one at each
branch point. For a state invariant under $u \to -u$, which 
is the focus of Appendix~\ref{sec:leading_solutions}, 
the two string polynomials are equal.
The conditions that relate two different string polynomials are treated in
Appendix~\ref{sec:further_higherS}.

\subsection{The \texorpdfstring{$\aP\mu$}{P mu}-system}
\label{sec:Pmu_limit}

The functions $\mathbf{P}_a$ and $\mu_{ab}$ of \eqref{eq:Pmu_system} have a limit
at fixed $z$, as $\mathbf{Q}_i$ and $\omega_{ij}$ do. The two limits are exchanged by a
rotation of $z$, together with an exchange of $\hat\delta$ and $\hat\jmath$.

In the representation of $\mathbf{P}$ in~\cite{Ekhammar:2024rfj} the prefactors
$x^{\bar{\Delta}/2}$ of \eqref{eq:EGReta} are replaced by $x^{-J/2}$, and the densities
are integrated along $x=e^{i\theta}$ with $|\theta|<\pi/2$, which is the segment
$|z| < 2\sqrt{2\pi g}$ of the imaginary $z$-axis \eqref{eq:wzdef}. As in
Appendix~\ref{sec:generalSlimit}, we assume that the two densities are supported at
$z = \mathcal{O}(1)$ and that their ratio is constant up to corrections of relative order
$g^{-\kappa}$, for a positive integer $\kappa$. A real diagonal transformation of
$\mathbf{P}_a$, the counterpart of \eqref{eq:Hsym}, sets the ratio to
$(-1)^\kappa i$, and the counterpart of \eqref{eq:QrescalingS} is
\begin{equation}\label{eq:Prescaling}
\aP_{1,3} = (2\pi g)^{-\frac{\kappa}{2}}\,\frac{\sqrt{\kappa}}{2^{\kappa - 1}}
\,\mathbf{P}_{1,3}\,, \qquad
\aP_{2,4} = (2\pi g)^{\frac{\kappa}{2}}\,\frac{2^{\kappa - 1}}{\sqrt{\kappa}}
\bigl(\mathbf{P}_{2,4} - (-1)^\kappa i\,\mathbf{P}_{1,3}\bigr)\,,
\end{equation}
where the numerical factor makes $\hat{\bA}_1$ below independent of $\kappa$. The
functions $\aP_a$ are analytic off the imaginary $z$-axis, and the prefactor $x^{-J/2}$
tends to $e^{-\hat\jmath z}$, as in \eqref{eq:xDelta}. The limit of $\aP_1$ exists only
if the first $\kappa - 1$ moments of the density of $\mathbf{P}_1$ vanish as
$g \to \infty$, so the expansion of $e^{\hat\jmath z}\aP_1$ at large $z$ starts at
$z^{-\kappa}$, as that of $e^{-\hat\delta z}\aQ_1$ does at $z^{-\sigma}$
\eqref{eq:Bhat_def},%
\footnote{This expansion holds for $z \gg 1/\hat\jmath$, because in the string polynomials
of Appendix~\ref{sec:leading_solutions} the coefficient of $z^{-k}$ grows at most as
$\hat\jmath^{-k}$. At $\hat\jmath = 0$ the power of $z$ can drop below $-\kappa$, as for
$\sigma = \kappa = 1$ in \eqref{eq:tau2_j}, where $\aP_1 \sim z^{-2}$.}
\begin{equation}\label{eq:aP_asymp}
\aP_{1,2}(z) = \hat{\bA}_{1,2}\,e^{-\hat\jmath z}z^{\mp\kappa}
\bigl(1 + \mathcal{O}(z^{-1})\bigr)\,, \qquad
\aP_{3,4}(z) = \aP_{1,2}(-z)\,.
\end{equation}

The matrix $\mu$ is $i$-periodic on the mirror sheet, so it is a function of $y$
\eqref{eq:qdef}. Its long cuts at $u > 2g$ map to $y > 1$, and those at $u < -2g$ shrink
to $y = 0$ as $g \to \infty$. On $y > 1$ the values at $y + i0$ and $y - i0$ are $\mu$
and $\tilde\mu$, and the short cut of $\mathbf{P}$ is the imaginary $z$-axis, where
$y \in (0, 1)$. The relations \eqref{eq:Pmu_system} are invariant under
\eqref{eq:Prescaling}, and with \eqref{eq:Pmu_to_Qw} in \eqref{eq:omegajump} their limit
is the $\aP\mu$-system
\begin{equation}\label{eq:Pmu_folded}
\begin{aligned}
\mu(y - i0) &= \bigl(I + \aP\aP^{\mathsf T}\chi\bigr)\,\mu(y + i0)\,
\bigl(I + \aP\aP^{\mathsf T}\chi\bigr)^{\mathsf T}\,,
&\;\; y &> 1\,, \\
\aP(-z + 0) &= \mu(e^{z^2})\,\chi\,\aP(z + 0)\,,
&\;\; z &\in i\bR_+\,,
\end{aligned}
\end{equation}
with $\aP$ in the first line evaluated at $z = \sqrt{\log y}$.

The rotation $z \mapsto iz$ exchanges $y$ and $1/y$ \eqref{eq:qdef_limit},
\begin{equation}\label{eq:q_rotation}
y(iz) = e^{-z^2} = \frac{1}{y(z)}\,.
\end{equation}
In the variable $1/y$ the cut of $\mu$ is $(0, 1)$ and the values at $y \pm i0$ are
exchanged, and $\aP(iz)$ has its cuts on the real $z$-axis. The second line of
\eqref{eq:Pmu_folded} at large $|z|$ gives $\mu(0) = -\Pi\chi$, as for
\eqref{eq:omegainf_QSS}. With \eqref{eq:Dinv}, \eqref{eq:Pmu_folded} is then
\eqref{eq:Qw_folded_index} with $\aP(iz)$ and $-\Pi\mu\Pi$ in place of $\aQ(z)$ and
$\omega$, and with the asymptotics
\begin{equation}\label{eq:aP_rotated}
\aP_{1,2}(iz) = i^{\mp\kappa}\hat{\bA}_{1,2}\,e^{-i\hat\jmath z}
z^{\mp\kappa}\bigl(1 + \mathcal{O}(z^{-1})\bigr)
\end{equation}
in place of \eqref{eq:Bhat_def}. The $\aQ\omega$-system is thus mapped to the
$\aP\mu$-system by
\begin{equation}\label{eq:PQ_exchange}
\sigma \to \kappa\,, \qquad
\hat\delta \to -i\hat\jmath\,, \qquad
\hat\jmath \to -i\hat\delta\,, \qquad
z \to -iz\,.
\end{equation}

The constants $\hat{\bA}_{1,2}$ are fixed, as $\hat{\bB}_{1,2}$ in \eqref{eq:BBhat_S}, by
the products of the coefficients in \eqref{eq:Ppow_u}, which are known
exactly~\cite{Gromov:2014caa}, and at $q_{1,2} = 0$ are
\begin{equation}\label{eq:AA_exact}
\begin{aligned}
\bA_1\bA_4
&= -\frac{i\bigl((J + S)^2 - \bar{\Delta}^2\bigr)
\bigl((J - S + 2)^2 - \bar{\Delta}^2\bigr)}{16J(J + 1)}\,, \\
\bA_2\bA_3
&= -\frac{i\bigl((J - S)^2 - \bar{\Delta}^2\bigr)
\bigl((J + S - 2)^2 - \bar{\Delta}^2\bigr)}{16J(J - 1)}\,.
\end{aligned}
\end{equation}
At large $g$ the spin drops out of both products up to relative order $g^{-1}$. The
calculation of Appendix~\ref{sec:generalSlimit} with these products gives, up to a common
sign of $\hat{\bA}_{1,2}$,
\begin{equation}\label{eq:AAhat}
\begin{gathered}
\hat{\bA}_1 = \frac{i\sqrt{\pi}\,(\hat\delta^2 - \hat\jmath^2)}
{2\hat\jmath}\,, \qquad
\hat{\bA}_2 = \frac{(-1)^{\kappa + 1}\sqrt{\pi}\,
(\hat\delta^2 - \hat\jmath^2)}{4\kappa\hat\jmath}\,, \\
\hat{\bA}_1\hat{\bA}_4 = \hat{\bA}_2\hat{\bA}_3
= \frac{1}{4\kappa}\lim_{g\to\infty}\frac{\bA_1\bA_4}{g}
= -\frac{i\pi(\hat\delta^2 - \hat\jmath^2)^2}{8\kappa\hat\jmath^2}\,,
\end{gathered}
\end{equation}
with $\hat{\bA}_{3,4} = (-1)^\kappa\hat{\bA}_{1,2}$ \eqref{eq:aP_asymp}. The two products
\eqref{eq:AA_exact} differ at relative order $g^{-1/2}$, which gives
\begin{equation}\label{eq:aP_shift}
\frac{\hat{\bA}_1\aP_2(z)}{\hat{\bA}_2\aP_1(z)}
= z^{2\kappa}\Bigl(1 + \frac{\kappa(\hat\delta^2 + 3\hat\jmath^2)}
{\hat\jmath(\hat\delta^2 - \hat\jmath^2)\,z}
+ \mathcal{O}(z^{-2})\Bigr)\,.
\end{equation}
The product in \eqref{eq:AAhat} and the term of order $z^{-1}$ in \eqref{eq:aP_shift} are
the images under \eqref{eq:PQ_exchange} of \eqref{eq:BBhat_S} and of the difference of
the terms of order $z^{-1}$ in \eqref{eq:Q_asymp_summary}.

\subsection{Solving the \texorpdfstring{$\aP\mu$}{P mu} side}
\label{sec:P_side}

The $\aP\mu$-system leads to a vector $\ap$ in place of $\aq$. This subsection shows
that the poles of $\ap$ are those of $\aq$, so the two systems have the same string
polynomial $\tau$.

By \eqref{eq:PQ_exchange} the construction of Appendices~\ref{sec:IIKS}
to~\ref{sec:poles} applies to $\aP(iz)$. The cut of $\mu$ is $y > 1$ and its truncation
is $y > t$. The counterparts of $\Psi_t$ and of $\aq$ in \eqref{eq:Phidef} are a matrix
$\Phi_t(y)$, analytic for $y \in \bC\setminus[t, \infty)$, and the vector $\ap$,
\begin{equation}\label{eq:PhiP_jump}
\begin{gathered}
\Phi_t(0) = I\,, \qquad
\ap(t) = \Phi_t(t)\aP(t)\,, \\
\Phi_t(y + i0) = \Phi_t(y - i0)\bigl(I + \aP\aP^{\mathsf T}\chi\bigr)
\,, \quad y > t\,,
\end{gathered}
\end{equation}
with $\aP$ evaluated at $z = \sqrt{\log y}$. We assume the parity
\eqref{eq:Qparity_x} for $\ap$. As a function of $z$, the poles of $\ap(iz)$ satisfy the
conditions \eqref{eq:laurent_z_cond} and \eqref{eq:polemonodromy}, and at large $z$ the
vector $\ap$ has the asymptotics \eqref{eq:aP_asymp} and \eqref{eq:aP_shift} of $\aP$.
The one-form $\langle \ap, d\ap\rangle$ is given as in \eqref{eq:Freddet_exact} by the
Fredholm determinant of the kernel \eqref{eq:Kdef} built from $\aP$.

Thus far, the solution to the $\aP\mu$ system is independent 
of the $\aQ\omega$ one, but 
the functions $\aP$ and $\aQ$ are related by the limit 
$\hat{\mathcal{Q}}_{a|i}$ of the matrix
$\mathcal{Q}_{a|i}$ \eqref{eq:PQ_relations}. 
The transformations \eqref{eq:Prescaling} on the
index $a$ and \eqref{eq:QrescalingS} on the index $i$ are of the
form \eqref{eq:Hsym}, which preserves \eqref{eq:PQ_relations}. The
shift $u \to u \pm i/2$ is $z^2 \to z^2 \pm i\pi$
\eqref{eq:qdef_limit}, so the values at $z^2 \pm i\pi$ satisfy
\begin{equation}\label{eq:hatQ_relations}
\hat{\mathcal{Q}}^+_{a|i} - \hat{\mathcal{Q}}^-_{a|i}
= \aP_a\aQ_i\,, \qquad
\aP_a = -\aQ^i\hat{\mathcal{Q}}^\pm_{a|i}\,, \qquad
\aP^a\hat{\mathcal{Q}}^\pm_{a|i} = -\aQ_i\,.
\end{equation}
At large $z$ the shift is $z \to z \pm i\pi/(2z)$, and the first relation
becomes $\partial_z\hat{\mathcal{Q}}_{a|i} = z\,\aP_a\aQ_i/\pi i$ up to
relative order $z^{-2}$. Integrating with \eqref{eq:aP_asymp}
and \eqref{eq:Q_asymp_summary}, with the constant of integration fixed to
zero by the second relation, gives
\begin{equation}\label{eq:hatQ_asymp}
\hat{\mathcal{Q}}_{a|i}
= \frac{z\,\aP_a\aQ_i}{\pi i(\hat\delta - \hat\jmath)}
\Bigl(1 - \frac{1+(-1)^a\kappa+(-1)^i\sigma}{(\hat\delta - \hat\jmath)\,z}
+ \mathcal{O}(z^{-2})\Bigr)\,, \qquad a, i \le 2\,.
\end{equation}
The other components are given by the same
expression with $\hat\jmath$ replaced by $-\hat\jmath$ in the two factors
$\hat\delta - \hat\jmath$ for $a > 2$, and $\hat\delta$ by $-\hat\delta$
for $i > 2$. This is the limit of the large-$u$ asymptotics of
$\mathcal{Q}_{a|i}$ in~\cite{Gromov:2014caa}.

The relation between the two determinants comes from the matrix
$\hat{\mathcal{Q}}^-$ with entries $\hat{\mathcal{Q}}^-_{a|i}$. As a
function of
$y$ it is analytic on the strip $0 < \operatorname{Im} u < 1$, which is
$y \notin [0, \infty)$, and its discontinuity across $y > 0$ is
$\aP\aQ^{\mathsf T}$. A calculation similar
to \eqref{eq:PsiomegaPsijump} shows that the matrix
\begin{equation}\label{eq:Xi_def}
\Xi = \Phi_t\,\hat{\mathcal{Q}}^-\chi\,\Psi_t^{-1}
\end{equation}
has no discontinuity on $y > 0$. Assuming, as for \eqref{eq:PsiLiouville}, that
its singularities at $y = 0$, $t$ and $\infty$ are removable, it does
not depend on $y$. Evaluating it at $y = t$, and its derivative with
respect to $t$ at $y = 0$ with \eqref{eq:PsiODE}, gives
\begin{equation}\label{eq:PQ_limit}
\ap = \Xi\,\aq\,, \qquad
\ap^{\mathsf T}\chi\,\Xi = \aq^{\mathsf T}\chi\,, \qquad
\partial_z\Xi = \frac{z}{\pi i}\,\ap\,\aq^{\mathsf T}\chi\,,
\end{equation}
as functions of the endpoint. The third relation
and \eqref{eq:PhichiPhi} give $(\partial_z\Xi)\,\aq = 0$, so
$\partial_z\ap = \Xi\,\partial_z\aq$ by the first, and with the second
\begin{equation}\label{eq:current_PQ}
\langle \ap, \partial_z\ap\rangle
= \ap^{\mathsf T}\chi\,\Xi\,\partial_z\aq
= \langle \aq, \partial_z\aq\rangle\,.
\end{equation}
The two one-forms are equal, so the two Fredholm determinants agree up to
a constant factor \eqref{eq:current_logP}, the poles of $\ap$ are the roots of
$\tau(z^2)$, and their number is \eqref{eq:quantisation}.

\subsection{States without left-right symmetry}
\label{sec:no_left_right}

Without the left-right symmetry $\mathbf{q}_i$ and $\mathbf{q}^i$ are different
functions, and so are their limits $\aq_i$ and $\aq^i$. We assume that these limits
exist as for the symmetric states. The vector $\aq$ has the components $\aq_i$, and
the raised components are \eqref{eq:Phireflect}
\begin{equation}\label{eq:dual_row}
\aq^i(z) = (\Pi\,\aq(-z))_j\,\chi^{ji}\,.
\end{equation}
The Laurent conditions \eqref{eq:finite_laurent} are
\begin{equation}\label{eq:laurent_z_general}
\begin{aligned}
\aq_i(z)\,:\quad (c_0)_i
&= \Bigl[-z_* - \frac{1}{2z_*} + C(z_*)\Bigr](c_{-1})_i\,, \\
\aq^i(z)\,:\quad (c_0)^i
&= \Bigl[-z_* - \frac{1}{2z_*} - C(z_*)\Bigr](c_{-1})^i\,.
\end{aligned}
\end{equation}
Each $\aq^i(z)$ is, up to a sign, one component of $\aq(-z)$, so the second line at
$z_*$ is the first at $-z_*$, and $C(z_*) = C(-z_*)$.

The functions $\aq^i$ and $\aq_i$ have the same poles, and those of $\aq^i$ are at
minus those of $\aq_i$ \eqref{eq:dual_row}. The poles therefore still come in
pairs $\pm z_*$. The residue condition \eqref{eq:polemonodromy} is unchanged, and
\eqref{eq:PhichiPhi} and the determinant identity \eqref{eq:current_logP} are
\begin{equation}\label{eq:current_general}
\aq^i(z)\,\aq_i(z) = 0\,, \qquad
\frac{1}{2\pi i}\,\aq^i(z)\,\partial_z\aq_i(z)
= -\frac{\partial_z\tau(z^2)}{\tau(z^2)}\,.
\end{equation}
The first holds identically for the symmetric states, because $\chi$ is antisymmetric.
Here it is a further condition on $\aq$.

The functions $\mathbf{P}_a$ and $\mathbf{P}^a$ are also different. The product
$\mathbf{P}_a\mathbf{Q}_i$ in \eqref{eq:PQ_relations} contains two lowered components,
and the same relation for two raised ones is~\cite{Gromov:2014caa}
\begin{equation}\label{eq:PQ_raised}
\mathcal{Q}^{a|i\,+} - \mathcal{Q}^{a|i\,-} = \mathbf{P}^a\mathbf{Q}^i\,, \qquad
\mathbf{P}^a = \mathcal{Q}^{a|i\,\pm}\,\mathbf{Q}_i\,, \qquad
\mathcal{Q}^{a|i}\mathcal{Q}_{a|j} = -\delta^i_j\,.
\end{equation}
We define $\ap$ as in Appendix~\ref{sec:P_side}, but from the raised components
\begin{equation}\label{eq:p_raised}
(\mathbf{P}^4,\, -\mathbf{P}^3,\, \mathbf{P}^2,\, -\mathbf{P}^1)^{\mathsf T}
= -\chi\,(\mathbf{P}^1,\, \mathbf{P}^2,\, \mathbf{P}^3,\, \mathbf{P}^4)^{\mathsf T}\,,
\end{equation}
which are $\mathbf{P}_a$ for a symmetric state \eqref{eq:chi}. The matrix
$\Xi = (\Xi_{a|i})\chi$ is then given by \eqref{eq:Xi_def} with
$\hat{\mathcal{Q}}_{a|i}$ replaced by the limit of
$\chi_{ab}\,\mathcal{Q}^{b|j}\chi_{ji}$. The first relation $\ap = \Xi\,\aq$ in
\eqref{eq:PQ_limit} is unchanged, and with \eqref{eq:dual_row} the third is
\begin{equation}\label{eq:Xi_comp}
\partial_z\Xi_{a|i} = \frac{z}{\pi i}\,\ap_a(z)\,(\Pi\,\aq(-z))_i\,,
\end{equation}
without a constant of integration, as in \eqref{eq:hatQ_asymp}.
Both $\Phi_t$ and $\Psi_t$ in \eqref{eq:Xi_def} are single-valued around
$z_*$, and therefore also $\Xi$. The right-hand side of
\eqref{eq:Xi_comp} then has a double pole without residue at $z_*$, so
$\Xi_{a|i}$ has a simple pole there. The coefficients of $1/(z - z_*)$ in
\eqref{eq:Xi_comp} cancel if the constants in the Laurent conditions for $\ap_a(z)$
and $(\Pi\,\aq(-z))_i$ add up to $-1/z_*$. The latter is, up to a sign, a component of
$\aq^i(z)$, with the constant in the second line of \eqref{eq:laurent_z_general}. The
condition for $\ap_a$ is therefore
\begin{equation}\label{eq:laurent_p_general}
\ap_a(z)\,:\quad (c_0)_a = \Bigl[z_* - \frac{1}{2z_*} + C(z_*)\Bigr](c_{-1})_a\,,
\end{equation}
with the same $C(z_*)$ as for $\aq$.

The powers at large $z$ are $z^{\mp\sigma_1}$ in $\aq_{1,2}$, $z^{\mp\sigma_2}$ in
$\aq_{3,4}$, $z^{\mp\kappa_1}$ in $\ap_{1,2}$ and $z^{\mp\kappa_2}$ in $\ap_{3,4}$.
The expansions of \eqref{eq:current_general} and of the first relation in
\eqref{eq:PQ_limit} at large $z$ give the number of poles \eqref{eq:quantisation} and
the products of constants that replace \eqref{eq:BBhat_S},
\begin{equation}\label{eq:BB_pairs}
(-1)^{\sigma_1}\hat{\bB}_1\hat{\bB}_2
= \frac{i\pi(\hat\delta^2 - \hat\jmath^2)^2}{8\sigma_1\hat\delta^2}\,,
\qquad
(-1)^{\sigma_2}\hat{\bB}_3\hat{\bB}_4
= \frac{i\pi(\hat\delta^2 - \hat\jmath^2)^2}{8\sigma_2\hat\delta^2}\,.
\end{equation}

\section{Leading order string polynomials}
\label{sec:leading_solutions}

At $g \to \infty$ each branch point carries two vectors, $\aq$ of
Appendix~\ref{sec:quantisation} and $\ap$ of Appendix~\ref{sec:P_side},
whose components are exponentials times rational functions of $z$ with the
same denominator $\tau(z^2)$ \eqref{eq:Pdef}. The conditions on them are
imposed at the roots of $\tau$, which are themselves unknown. Here 
the conditions
are written as polynomial equations and solved, first for the Konishi
operator and then at every level, where the Fredholm determinant 
$\tau$ is expressed as a finite one.

A state is a pair of string polynomials, one at each branch point. This appendix
finds the string polynomials at one branch point, and
Appendix~\ref{sec:further_higherS} pairs them. The number of 
string polynomials at a given level grows very quickly, as reviewed in 
Appendix~\ref{sec:organising}. Luckily we do not need to find 
them all individually, as they are connected by continuous 
and discrete transformations. In all our tests we were able to 
find all string polynomials by starting from the string polynomials presented
in this appendix.

\subsection{The polynomial equations}
\label{sec:algorithm}

The components of $\aq$ and $\ap$ are exponentials times rational
functions with the denominator $\tau(z^2)$ \eqref{eq:Pdef},
\begin{align}
\label{eq:NJ_ansatz}
\aq_{1,2}(z) &= \hat{\bB}_{1,2}\,e^{\hat\delta z}\,
\frac{N_{1,2}(z)}{\tau(z^2)} \sim e^{\hat\delta z}z^{\mp\sigma_1}\,,
& \aq_{3,4}(z) &= \hat{\bB}_{3,4}\,e^{-\hat\delta z}\,
\frac{N_{3,4}(z)}{\tau(z^2)} \sim e^{-\hat\delta z}z^{\mp\sigma_2}\,, \\
\label{eq:nP_ansatz}
\ap_{1,2}(z) &= \hat{\bA}_{1,2}\,e^{-\hat\jmath z}\,
\frac{M_{1,2}(z)}{\tau(z^2)} \sim e^{-\hat\jmath z}z^{\mp\kappa_1}\,,
& \ap_{3,4}(z) &= \hat{\bA}_{3,4}\,e^{\hat\jmath z}\,
\frac{M_{3,4}(z)}{\tau(z^2)} \sim e^{\hat\jmath z}z^{\mp\kappa_2}\,,
\end{align}
where the polynomials $\tau$, $N$ and $M$ have leading coefficient $1$. At
each root $z_*$ of $\tau(z^2)$ their Laurent coefficients satisfy
\eqref{eq:laurent_z_general}, \eqref{eq:laurent_p_general}
\begin{equation}\label{eq:pq_ratios}
\begin{aligned}
\aq_i(z)\,:\quad (c_0)_i
&= \Bigl[-z_* - \frac{1}{2z_*} + C(z_*)\Bigr](c_{-1})_i\,, \\
\ap_a(z)\,:\quad (c_0)_a
&= \Bigl[z_* - \frac{1}{2z_*} + C(z_*)\Bigr](c_{-1})_a\,.
\end{aligned}
\end{equation}
The $L$ constants $C(z_*) = C(-z_*)$ are unknown for a general state and vanish
for a left-right symmetric one. The coefficients $c_0$ and $c_{-1}$ are
different for every component of $\aq$ and $\ap$, and $C(z_*)$ is the same for
all. We take $C(z)$ to be the even polynomial of degree
below $2L$ with these values at the roots.

These conditions are polynomial identities. At a simple root the function
$e^{\hat\delta z}N(z)/\tau(z^2)$ has
\begin{equation}\label{eq:c0_c1_ratio}
\frac{c_0}{c_{-1}} = \hat\delta
+ \frac{\partial_z N(z)\big|_{z_*}}{N(z_*)}
- \frac{\partial_z^2 \tau(z^2)\big|_{z_*}}
{2\,\partial_z \tau(z^2)\big|_{z_*}}\,.
\end{equation}
Plugging into \eqref{eq:pq_ratios} and multiplying by
$2z_*N(z_*)\,\partial_z\tau(z^2)|_{z_*}$ gives a polynomial that vanishes
at all roots of $\tau(z^2)$,
\begin{equation}\label{eq:TN_poly_z}
2z\,\partial_z \tau(z^2)\,\partial_z N(z)
+ \Bigl[\bigl(2z(\hat\delta + z - C(z)) + 1\bigr)\partial_z \tau(z^2)
- z\,\partial_z^2 \tau(z^2)\Bigr]N(z) \equiv 0 \pmod{\tau(z^2)}\,,
\end{equation}
for $N = N_{1,2}$, and with $\hat\delta \to -\hat\delta$ for
$N = N_{3,4}$. For $\ap$ it is
\begin{equation}\label{eq:TN_poly_z_P}
2z\,\partial_z\tau(z^2)\,\partial_z M(z)
- \Bigl[\bigl(2z(\hat\jmath + z + C(z)) - 1\bigr)\partial_z\tau(z^2)
+ z\,\partial_z^2\tau(z^2)\Bigr]M(z) \equiv 0 \pmod{\tau(z^2)}\,,
\end{equation}
for $M = M_{1,2}$, and with $\hat\jmath \to -\hat\jmath$ for
$M = M_{3,4}$.

The remaining conditions on $\aq$ are the two relations in
\eqref{eq:current_general}. With
the products \eqref{eq:BB_pairs} the first is
\begin{equation}\label{eq:null_poly}
\begin{aligned}
&\frac{(-1)^{\sigma_1}}{\sigma_1}
\bigl(N_1(z)N_2(-z) - N_2(z)N_1(-z)\bigr)
+ \frac{(-1)^{\sigma_2}}{\sigma_2}
\bigl(N_3(z)N_4(-z) - N_4(z)N_3(-z)\bigr) = 0\,.
\end{aligned}
\end{equation}
In the second the derivatives of $1/\tau(z^2)$ cancel with
\eqref{eq:null_poly}, and it is
\begin{equation}\label{eq:current_poly_general}
\begin{aligned}
&\frac{(-1)^{\sigma_1}}{\sigma_1}\Bigl[
\hat\delta\bigl(N_1(z)N_2(-z) - N_2(z)N_1(-z)\bigr)
+ N_2(-z)\partial_zN_1(z) - N_1(-z)\partial_zN_2(z)\Bigr] \\
&+ \frac{(-1)^{\sigma_2}}{\sigma_2}\Bigl[
-\hat\delta\bigl(N_3(z)N_4(-z) - N_4(z)N_3(-z)\bigr)
+ N_4(-z)\partial_zN_3(z) - N_3(-z)\partial_zN_4(z)\Bigr] \\
&\qquad + \frac{16\hat\delta^2}{(\hat\delta^2 - \hat\jmath^2)^2}\,
\tau(z^2)\,\partial_z\tau(z^2) = 0\,.
\end{aligned}
\end{equation}
A multiple of $N_1$ added to $N_2$ cancels in the first bracket of each
equation and in \eqref{eq:TN_poly_z}, and so does a multiple of $N_3$ added
to $N_4$, so this is a freedom in $N_2$ and $N_4$.

The substitution \eqref{eq:PQ_exchange} exchanges the conditions
\eqref{eq:pq_ratios} on $\aq$ with those on $\ap$, with
$C(z) \to iC(iz)$. It sends $\hat\jmath^2$ to
$-\hat\delta^2 = -2L - \hat\jmath^2$, so a string polynomial with
$\sigma_{1,2}$ and $\kappa_{1,2}$ gives one where they are exchanged,
through
\begin{equation}\label{eq:tau_P_reflection}
\tau(z^2) \;\mapsto\;
(-1)^L\,\tau(-z^2)\big|_{\hat\jmath^2 \,\to\, -2L - \hat\jmath^2}\,.
\end{equation}

The Konishi operator and the string polynomials in
Appendix~\ref{sec:tau_explicit} are left-right
symmetric \eqref{eq:Phiform}. They have $C = 0$,
$\sigma_1 = \sigma_2 = \sigma$ and $\kappa_1 = \kappa_2 = \kappa$, and
\eqref{eq:current_poly_general} becomes the residue identity
\begin{equation}\label{eq:current_poly_id}
\begin{aligned}
&(-1)^{\sigma}\frac{(\hat\delta^2 - \hat\jmath^2)^2}{\hat\delta^2}\Bigl[
2\hat\delta\bigl(N_1(z)N_2(-z) - N_2(z)N_1(-z)\bigr)
+ N_2(-z)\partial_zN_1(z) - N_1(z)\partial_z\bigl(N_2(-z)\bigr) \\
&\qquad + N_2(z)\partial_z\bigl(N_1(-z)\bigr)
- N_1(-z)\partial_zN_2(z)\Bigr]
+ 16\sigma\,\tau(z^2)\,\partial_z \tau(z^2) = 0\,.
\end{aligned}
\end{equation}
The freedom of adding $N_1$ to $N_2$ is fixed by setting the coefficient of
$z^{-\sigma}$ in $N_2/\tau(z^2)$ to zero.

\subsection{The Konishi operator}
\label{sec:sol_S2}

As poles come in pairs $\pm z_*$, the simplest string polynomial has
$L = 1$, with $\tau(z^2) = z^2 - z_*^2$. It is left-right symmetric,
with $\sigma = \kappa = 1$. The
polynomials $N_1 = z + F_1$ and $M_1$ have degree one, and at
$z = \pm z_*$ the identities \eqref{eq:TN_poly_z} and
\eqref{eq:TN_poly_z_P} are
\begin{equation}\label{eq:n1_N1cond}
\partial_zN_1 + (\hat\delta + z)N_1 = 0\,, \qquad
\partial_zM_1 - (\hat\jmath + z)M_1 = 0\,.
\end{equation}
The difference and the sum of the two values of $z$ give
$N_1 = z - \hat\delta$ with $z_*^2 = \hat\delta^2 - 1$ and
$M_1 = z - \hat\jmath$ with $z_*^2 = \hat\jmath^2 + 1$. Hence
\begin{equation}\label{eq:n1_kR}
\hat\delta^2 = 2 + \hat\jmath^2\,, \qquad
\tau(z^2) = z^2 - 1 - \hat\jmath^2\,,
\end{equation}
in agreement with \eqref{eq:quantisation}. At fixed $J$, including the
Konishi operator at $J = 2$, this is $\hat\delta = \sqrt{2}$ and
$z_* = 1$, and the leading energy is
$\bar{\Delta}^2 \simeq 4\sqrt{\lambda} + J^2$.

The polynomial $N_2$ has degree three, and its coefficient of $z^2$ is
$b_1 = (1 + \hat\jmath^2)/\hat\delta$ \eqref{eq:f12asymp},
\eqref{eq:beta1_def}. Up to a multiple of $N_1$, which is
free, $N_2$ is $(z + b_1)(z^2 - z_*^2)$ plus a constant, and the first
equation of \eqref{eq:n1_N1cond}, with $N_2$ in place of $N_1$, gives the constant $-2b_1$. The solution is
\begin{equation}\label{eq:n1_Phi0}
\begin{aligned}
\aq_1(z)
&= \hat{\bB}_1\,e^{\hat\delta z}\,
\frac{z - \hat\delta}{z^2 - 1 - \hat\jmath^2}\,,
\\
\aq_2(z) &= \hat{\bB}_2\,e^{\hat\delta z}
\Bigl(z + \frac{1 + \hat\jmath^2}{\hat\delta}
- \frac{2(1 + \hat\jmath^2)}
{\hat\delta\,(z^2 - 1 - \hat\jmath^2)}\Bigr)\,.
\end{aligned}
\end{equation}
To match \eqref{eq:Qinner_S2} through \eqref{eq:Phi_aQ_zeta2}, $N_2$ is
replaced by $N_2 - \pi^2N_1/6$,
\begin{equation}\label{eq:n1_Phi}
\frac{\aq_2(z)}{\hat{\bB}_2\,e^{\hat\delta z}}
= z + \frac{1 + \hat\jmath^2}{\hat\delta}
- \frac{2(1 + \hat\jmath^2)}{\hat\delta\,(z^2 - 1 - \hat\jmath^2)}
- \frac{\pi^2}{6}\,\frac{z - \hat\delta}{z^2 - 1 - \hat\jmath^2}\,.
\end{equation}

\subsection{The string polynomial as a determinant}
\label{sec:tau_det}

Another way to get $\tau$ for Konishi, which generalises to 
other cases, is from the matrix $\Xi$ \eqref{eq:Xi_def}. With 
$\ap_1 = \hat{\bA}_1e^{-\hat\jmath z}(z - \hat\jmath)/\tau$ its first entry
\eqref{eq:Xi_comp} is
\begin{equation}\label{eq:n1_Xi}
\Xi_{1|1} = \frac{\hat{\bA}_1\hat{\bB}_1}{\pi i}\int dz\,z\,
e^{(\hat\delta - \hat\jmath)z}\,
\frac{(z - \hat\jmath)(z - \hat\delta)}{\tau(z^2)^2}
= \frac{\hat{\bA}_1\hat{\bB}_1}{\pi i}\,
\frac{e^{(\hat\delta - \hat\jmath)z}}{\hat\delta - \hat\jmath}\,
\frac{z - \frac{1}{2}(\hat\delta + \hat\jmath)}{\tau(z^2)}\,.
\end{equation}
The entries with $a = 3$ follow from $\hat\jmath \to -\hat\jmath$ and
those with $i = 3$ from $\hat\delta \to -\hat\delta$, each with a change of
the overall sign. Taking the determinant of these four entries the
exponentials cancel,
\begin{equation}\label{eq:n1_detXi}
\det_{a, i \in \{1, 3\}}\Xi_{a|i}
= \frac{\hat{\bA}_1^2\hat{\bB}_1^2}{\pi^2\,\tau(z^2)^2}\biggl[
\frac{z^2 - \frac{1}{4}(\hat\delta + \hat\jmath)^2}
{(\hat\delta - \hat\jmath)^2}
- \frac{z^2 - \frac{1}{4}(\hat\delta - \hat\jmath)^2}
{(\hat\delta + \hat\jmath)^2}\biggr]
= \frac{\hat{\bA}_1^2\hat{\bB}_1^2\,\hat\delta\hat\jmath}
{\pi^2\,\tau(z^2)}\,,
\end{equation}
and one factor of $\tau$ cancels as well.

The simplification in \eqref{eq:n1_detXi} happens at every level. At a
root $z_*$ the residue of $\Xi_{a|i}$ is a constant times the product of
the residues of $\ap_a(z)$ and $(\Pi\,\aq(-z))_i$. 
This matrix has rank one, so any $2\times2$ minor has
only simple poles. The numerators of the entries with
$a, i \in \{1, 3\}$ have the lowest degree in $z$ 
and the leading term of \eqref{eq:hatQ_asymp} gives
\begin{equation}\label{eq:detXi_large}
\det_{a, i \in \{1, 3\}}\Xi_{a|i} \simeq
\frac{4\hat\delta\hat\jmath}{\pi^2(\hat\delta^2 - \hat\jmath^2)^2}\,
z^2\,\ap_1(z)\ap_3(z)\,\aq_1(-z)\aq_3(-z)
\propto z^{2 - \sigma_1 - \sigma_2 - \kappa_1 - \kappa_2}\,.
\end{equation}
Its simple poles are at roots of $\tau(z^2)$, so its product with
$\tau(z^2)$ is a polynomial whose degree in $z$ is $2n$, with
\begin{equation}\label{eq:sigma_kappa_general}
n = L + 1 - \frac{\sigma_1 + \sigma_2 + \kappa_1 + \kappa_2}{2} \ge 0\,.
\end{equation}
For the left-right symmetric string polynomials this is
\begin{equation}\label{eq:sigma_kappa_bound}
\sigma + \kappa \le L + 1\,.
\end{equation}
For $n = 0$ it is a constant, and
\begin{equation}\label{eq:detXi_tau}
\det_{a, i \in \{1, 3\}}\Xi_{a|i} \propto \frac{1}{\tau(z^2)}\,.
\end{equation}

To find $\tau$ we thus need $\Xi$, which is itself unknown.
To determine it, consider the inverse of this $2 \times 2$ matrix
\begin{equation}\label{eq:Xi_inverse_entries}
\Xi^{-1} \propto \tau(z^2)
\begin{pmatrix}
\Xi_{3|3} & -\Xi_{1|3} \\
-\Xi_{3|1} & \Xi_{1|1}
\end{pmatrix}.
\end{equation}
The derivatives of the entries of $\Xi^{-1}$ follow from \eqref{eq:Xi_comp},
\begin{equation}\label{eq:Xi_inverse}
\partial_z(\Xi^{-1})_{i|a} = -\frac{z}{\pi i}\,U_iV_a\,, \qquad
U_i = \sum_{a = 1, 3}(\Xi^{-1})_{i|a}\,\ap_a(z)\,, \qquad
V_a = \sum_{i = 1, 3}(\Pi\,\aq(-z))_i\,(\Xi^{-1})_{i|a}\,.
\end{equation}
The products $\Xi^{-1}\Xi$ and $\Xi\,\Xi^{-1}$ have no poles, and the
residue of $\Xi_{a|i}$ is proportional to
$\res_{z_*}\ap_a\res_{z_*}(\Pi\,\aq(-z))_i$, so
\begin{equation}\label{eq:Xi_null}
\sum_a(\Xi^{-1})_{i|a}(z_*)\,\res_{z_*}\ap_a = 0\,, \qquad
\sum_i\res_{z_*}(\Pi\,\aq(-z))_i\,(\Xi^{-1})_{i|a}(z_*) = 0\,.
\end{equation}
Hence $U_i$ and $V_a$ have no poles. They are exponentials times
polynomials, whose degrees follow from the powers in \eqref{eq:NJ_ansatz}
and \eqref{eq:nP_ansatz},
\begin{equation}\label{eq:UV_form}
U_{1,3} \propto e^{\mp\hat\delta z}
\bigl(z^{\sigma_{2,1} - 1} + \dots\bigr)\,, \qquad
V_{1,3} \propto e^{\pm\hat\jmath z}
\bigl(z^{\kappa_{1,2} - 1} + \dots\bigr)\,.
\end{equation}
The string polynomial is the determinant of their integrals,
\begin{equation}\label{eq:tau_det}
\tau(z^2) \propto \det\Xi^{-1}\,, \qquad
(\Xi^{-1})_{i|a} = -\frac{1}{\pi i}\int dz\,z\,U_iV_a\,.
\end{equation}
At $\hat\jmath = 0$, where the coefficient in \eqref{eq:detXi_large}
vanishes, $\tau$ is the limit $\hat\jmath \to 0$ of this expression.

The coefficients of the polynomials in \eqref{eq:UV_form} are fixed by the
Laurent conditions \eqref{eq:pq_ratios}. Expand $\Xi^{-1}\ap = U$ around
$z_*$, with the derivatives of $\Xi^{-1}$ from \eqref{eq:Xi_inverse}. The
first two terms in the expansion of $\ap$ are proportional to its residue,
which $\Xi^{-1}(z_*)$ annihilates \eqref{eq:Xi_null}, so at $z = z_*$
\begin{equation}\label{eq:UV_order0}
-\frac{z_*}{\pi i}\,U_i\sum_aV_a\res_{z_*}\ap_a = U_i\,.
\end{equation}
This and the same expansion of $V$ give
\begin{equation}\label{eq:UV_orders}
\sum_aV_a\res_{z_*}\ap_a
= \sum_iU_i\res_{z_*}(\Pi\,\aq(-z))_i = -\frac{\pi i}{z_*}\,.
\end{equation}
The terms linear in $z - z_*$ contain one more coefficient of $\ap$, which
is multiplied by $\Xi^{-1}(z_*)$. It drops out after contraction with the
residues of $\Pi\,\aq(-z)$ \eqref{eq:Xi_null}, and
\eqref{eq:UV_orders} leaves
\begin{equation}\label{eq:UV_order1}
-\frac{2\pi i}{z_*}\Bigl(\frac{c_0}{c_{-1}} + \frac{1}{2z_*}\Bigr)
= \sum_i\partial_zU_i\res_{z_*}(\Pi\,\aq(-z))_i
- \sum_a\partial_zV_a\res_{z_*}\ap_a\,,
\end{equation}
where $c_0/c_{-1}$ is the ratio $(c_0)_a/(c_{-1})_a$, which is the same for every
component of $\ap$. With its value in
\eqref{eq:pq_ratios}
\begin{equation}\label{eq:UV_laurent}
\sum_i\partial_zU_i\res_{z_*}(\Pi\,\aq(-z))_i
- \sum_a\partial_zV_a\res_{z_*}\ap_a
= -2\pi i\Bigl(1 + \frac{C(z_*)}{z_*}\Bigr)
\end{equation}
at every root of $\tau(z^2)$. The condition on $\aq$ is the same equation,
because the ratios for $\ap(z)$ and $\Pi\,\aq(-z)$ add up to $-1/z_*$. The
exchange \eqref{eq:tau_P_reflection} exchanges $U$ with $V$ and transposes
$\Xi^{-1}$.

For $n > 0$ the matrix whose determinant is $\tau$ has size $n + 2$. In
addition to $1$ and $3$ the indices $i$ and $a$ take $n$ values, labelled
by numbers $x_k$, with
\begin{equation}\label{eq:UV_extra}
U_{x_k} = e^{-x_kz}\,, \qquad V_{x_k} = e^{x_kz}\,, \qquad
(\Xi^{-1})_{x_k|x_k} = -\frac{1}{\pi i}\Bigl(\frac{z^2}{2} - w_k\Bigr)\,.
\end{equation}
The integrand of these diagonal entries has no exponential, so they have a
constant of integration $w_k$. The other entries are the integrals
\eqref{eq:tau_det}. The equation \eqref{eq:UV_laurent}, with the sums over
all $n + 2$ values, determines $x_k$, $w_k$ and the coefficients in
\eqref{eq:UV_form}. This is derived in the ancillary note
\texttt{taus.tex}, where the $x_k$ are assumed to be distinct and different
from $\pm\hat\delta$ and $\pm\hat\jmath$.

\subsection{Hermite string polynomials}
\label{sec:tau_explicit}

For a left-right symmetric string polynomial that saturates the bound
\eqref{eq:sigma_kappa_bound} there are no extra
$x_k$ and $\Xi^{-1}$ is a $2 \times 2$ matrix. Given the exponential
weights, we guess that the polynomials in \eqref{eq:UV_form} are
Hermite polynomials,
\begin{equation}\label{eq:UV_hermite}
U_{1,3}(z) \propto e^{\mp\hat\delta z}
H_{\sigma - 1}(z \pm \hat\delta)\,, \qquad
V_{1,3}(z) \propto e^{\pm\hat\jmath z}
H_{\kappa - 1}\bigl(i(z \pm \hat\jmath)\bigr)\,,
\end{equation}
and show that they satisfy \eqref{eq:UV_laurent} with $C = 0$. The
Hermite equation $H_n'' = 2\xi H_n' - 2nH_n$ of $H_n(\xi)$ gives
\begin{equation}\label{eq:UV_ode}
\begin{aligned}
\partial_z^2U_{1,3} &= 2z\,\partial_zU_{1,3}
+ \bigl(\hat\delta^2 - 2\sigma + 2 \pm 2\hat\delta z\bigr)U_{1,3}\,, \\
\partial_z^2V_{1,3} &= -2z\,\partial_zV_{1,3}
+ \bigl(\hat\jmath^2 + 2\kappa - 2 \pm 2\hat\jmath z\bigr)V_{1,3}\,.
\end{aligned}
\end{equation}
With $\hat\delta^2 - \hat\jmath^2 = 2L = 2(\sigma + \kappa - 1)$ the
constants in the two brackets differ by $2$, so
\begin{equation}
\partial_z\bigl(\partial_zU_1\,V_1 - U_1\,\partial_zV_1\bigr)
= 2\,\partial_z(z\,U_1V_1) + 2(\hat\delta - \hat\jmath)\,z\,U_1V_1\,.
\end{equation}
The integral in \eqref{eq:tau_det} is therefore
\begin{equation}\label{eq:Xi_explicit}
-\pi i\,(\hat\delta - \hat\jmath)\,(\Xi^{-1})_{1|1}
= \frac{1}{2}\bigl(\partial_zU_1\,V_1 - U_1\,\partial_zV_1\bigr)
- z\,U_1V_1\,,
\end{equation}
and the other entries have the sign of $\hat\delta$ reversed for $i = 3$
and that of $\hat\jmath$ for $a = 3$. Contracting the four equations
with the residues of $\aq_i$ and $\ap_a$ at a root, the left-hand side
vanishes \eqref{eq:Xi_null}. On the right-hand side the sums
\eqref{eq:UV_orders} leave \eqref{eq:UV_laurent} at $C = 0$.

With the recursion
$H_m(\xi) = 2\xi H_{m-1}(\xi) - \partial_\xi H_{m-1}(\xi)$ for both
polynomials, \eqref{eq:Xi_explicit} is
\begin{equation}\label{eq:Xi_hermite}
\begin{aligned}
-2\pi i\,(\hat\delta - \hat\jmath)\,(\Xi^{-1})_{1|1}
= e^{(\hat\jmath - \hat\delta)z}\Bigl[
&\bigl((2z + \hat\delta + \hat\jmath)H_{\sigma - 1}(z + \hat\delta)
- H_\sigma(z + \hat\delta)\bigr)H_{\kappa - 1}(iz + i\hat\jmath) \\
&+ i\,H_{\sigma - 1}(z + \hat\delta)\,
H_\kappa(iz + i\hat\jmath)\Bigr]\,.
\end{aligned}
\end{equation}
The string polynomial is the determinant of the four entries,
\begin{equation}\label{eq:tau_hermite_det}
\tau(z^2) \propto (\Xi^{-1})_{1|1}(\Xi^{-1})_{3|3}
- (\Xi^{-1})_{1|3}(\Xi^{-1})_{3|1}\,,
\end{equation}
in which the exponentials cancel, and the numerator of $\aq_1$ is
\begin{equation}\label{eq:N1_from_UV}
e^{\hat\delta z}N_1(z) \propto V_1\,(\Xi^{-1})_{3|3} - V_3\,(\Xi^{-1})_{3|1}\,.
\end{equation}
At $\sigma = \kappa = 1$ these are the Konishi
string polynomial \eqref{eq:n1_kR}.
The polynomial $N_2$ follows from \eqref{eq:TN_poly_z}
and \eqref{eq:current_poly_id}.

At $\kappa = 1$, where $L = \sigma$, the functions
$V_{1,3} \propto e^{\pm\hat\jmath z}$ are pure exponentials. This string
polynomial has the largest spin $S = 2L$ at level $L$, and leading energy
$\bar{\Delta}^2 \simeq 2S\sqrt{\lambda} + J^2$. In the following,
\emph{the Hermite string polynomial} $\tau_{L,1}$ refers to this case. The
subscripts are $\sigma$ and $\kappa$, with $L = \sigma + \kappa - 1$. The bracket in
\eqref{eq:Xi_hermite} is
$(\hat\delta - \hat\jmath)H_{\sigma - 1}(z + \hat\delta)
- H_\sigma(z + \hat\delta)$, and with
$\hat\delta^2 - \hat\jmath^2 = 2\sigma$ the numerator
\eqref{eq:N1_from_UV} and the determinant \eqref{eq:tau_hermite_det} are
\begin{equation}\label{eq:Hermite_PQD}
\begin{aligned}
N_1(z) &= 2^{-\sigma}H_{\sigma}(z - \hat\delta)\,, \\
\tau(z^2)&= 4^{-\sigma}
\Bigl[H_\sigma(z-\hat\delta)\,H_\sigma(z+\hat\delta)
- \frac{\sigma}{\hat\delta}\bigl(H_\sigma(z-\hat\delta)\,
H_{\sigma-1}(z+\hat\delta)
- H_{\sigma-1}(z-\hat\delta)\,H_\sigma(z+\hat\delta)\bigr)\Bigr]\,.
\end{aligned}
\end{equation}
For real $\hat\jmath$ the $2\sigma$ roots of $\tau(z^2)$ in $z$ are real
and simple, and the equations linearised around \eqref{eq:Hermite_PQD}
have no solution other than
\begin{equation}\label{eq:lin_shift}
\delta \tau = 0\,, \qquad \delta N_1 = 0\,, \qquad \delta N_2 \propto N_1\,,
\end{equation}
so the corrections to this string polynomial in $1/(2\pi g)$ are unique. The
proofs are in the ancillary note \texttt{taus.tex}, and the dimensions beyond
leading order are in Appendix~\ref{sec:detailed_coefficients}.

At $\sigma = 1$, where $L = \kappa$, the string polynomial has spin $S = 2$. 
It is the exchange \eqref{eq:tau_P_reflection} of the previous
one. We call it the \emph{reflected Hermite string polynomial}, and
$\tau_{1,L}$ is its value at $\hat\jmath = 0$. There $\hat\delta^2 = 2L$, and it
is $(-1)^L$ times the limit $\hat\delta \to 0$ of \eqref{eq:Hermite_PQD} at
$\sigma = L$, with $z$ replaced by $iz$. In terms of
\begin{equation}\label{eq:hn_def}
h_L(z) = (2i)^{-L}H_L(iz)\,, \qquad
\partial_z^2h_L + 2z\,\partial_zh_L = 2Lh_L\,,
\end{equation}
which has real coefficients and leading coefficient $1$, it is
\begin{equation}\label{eq:Pn_def}
\tau_{1,L}(z^2) = h_L^2 + h_L\,\partial_z^2h_L - (\partial_zh_L)^2\,, \qquad
\partial_z\bigl(e^{z^2}\tau_{1,L}\bigr) = 2z\,e^{z^2}h_L^2\,.
\end{equation}
Its roots are simple and lie off $z^2 \le 0$, as shown in
\texttt{taus.tex}. For $L \ge 2$ this string polynomial is the common limit at
$\hat\jmath = 0$ of $L$ string polynomials that exist at $\hat\jmath \ne 0$,
found in Appendix~\ref{sec:multiplets}.

\subsection{String polynomials with additional exponents}
\label{sec:extra_exponents}

This subsection gives examples of string polynomials with 
$n > 0$ in \eqref{eq:tau_det}. In
the left-right symmetric string polynomials $z \to -z$ exchanges the
components $1$ and $3$ of $\ap$ and $\aq$, so the set of $x_k$ is symmetric
under $x_k \to -x_k$, with equal $w_k$ for $\pm x_k$. At $n = 1$ this
leaves $x_1 = 0$. The first example is $L = 2$ with
$\sigma = \kappa = 1$, where
$U_i$ and $V_a$ are pure exponentials. Up to the normalisation of
$U_{1,3}$ and $V_{1,3}$, which only multiplies the determinant by a
constant, they are
\begin{equation}\label{eq:UV_level2}
U = \bigl(e^{-\hat\delta z}, e^{\hat\delta z}, 1\bigr)\,, \qquad
V = \bigl(e^{\hat\jmath z}, e^{-\hat\jmath z}, 1\bigr)\,,
\end{equation}
and the only unknown is $w_1$. The condition \eqref{eq:UV_laurent} gives
\begin{equation}\label{eq:h_level2}
w_1 = \frac{(\hat\delta^2 + \hat\jmath^2)(\hat\delta^4 - 4\hat\jmath^2)}
{16\,\hat\delta^2\hat\jmath^2}\,, \qquad
\hat\delta^2 = 4 + \hat\jmath^2\,,
\end{equation}
and the $3 \times 3$ determinant \eqref{eq:tau_det} is
\begin{equation}\label{eq:tau_level2}
\tau(z^2) = \Bigl(z^2 - \frac{1}{2} - \frac{\hat\jmath^2}{4}\Bigr)^2 + 1\,.
\end{equation}

The string polynomials with odd $\sigma_1 - \sigma_2$ have half integer 
spin, so are fermionic. We present 
explicit string polynomials, again built out of Hermite polynomials, in the
cases
\begin{equation}\label{eq:fermion_powers}
(\sigma_1, \sigma_2) = (\sigma + 1, \sigma)\,, \qquad
(\kappa_1, \kappa_2) = (\kappa + 1, \kappa)\,, \qquad
\sigma + \kappa = L - 1\,,
\end{equation}
so $n = 1$ \eqref{eq:sigma_kappa_general}, and
$x_1 = (\hat\delta - \hat\jmath)/2$. With
\begin{equation}\label{eq:fermion_uv}
u_{1,3} = e^{\mp\hat\delta z}H_{\sigma - 1}(z \pm \hat\delta)\,, \qquad
v_{1,3} = e^{\pm\hat\jmath z}
H_{\kappa - 1}\bigl(i(z \pm \hat\jmath)\bigr)\,,
\end{equation}
which are the functions \eqref{eq:UV_hermite}, $U$ and $V$ are the
exponentials times polynomials that solve
\begin{equation}\label{eq:UV_fermion}
\begin{aligned}
(\partial_z + x_1)U_1 &= u_1\,, &
(\partial_z + x_1)(U_3 + x_1u_3)
&= \bigl((\hat\delta + x_1)z - \alpha\bigr)u_3\,, \\
(\partial_z - x_1)V_3 &= v_3\,, &
(\partial_z - x_1)(V_1 + x_1v_1)
&= \bigl((\hat\jmath - x_1)z - \beta\bigr)v_1\,,
\end{aligned}
\end{equation}
with the constants
\begin{equation}\label{eq:fermion_constants}
\begin{aligned}
\alpha &= \frac{\kappa - \sigma + 1}{2}
+ \frac{(\hat\delta + \hat\jmath)^2}{8}
\Bigl(1 + \frac{1}{x_1\hat\delta}\Bigr)\,, \\
\beta &= \frac{\sigma - \kappa + 1}{2}
- \frac{(\hat\delta + \hat\jmath)^2}{8}
\Bigl(1 + \frac{1}{x_1\hat\jmath}\Bigr)\,, \\
w_1 &= \frac{\bigl((\hat\delta + \hat\jmath)^2
- 4(\sigma - \kappa)\bigr)^2 + 16(2L - 1)}
{32(\hat\delta + \hat\jmath)^2}\,.
\end{aligned}
\end{equation}
Plugging this into the determinant \eqref{eq:tau_det} gives $\tau$. 
The proof that it is even
and that \eqref{eq:UV_laurent} holds with an even $C$, which does not
vanish, is in \texttt{taus.tex}. The exchange of $\kappa_1$ and $\kappa_2$ is
$\hat\jmath \to -\hat\jmath$, and that of both pairs is $z \to -z$. Up to
these exchanges there are $L - 2$ such string polynomials at level $L$, and the
one with $\kappa = 1$ has the largest spin.

At $L = 3$ the only case is $\sigma = \kappa = 1$, where $u_{1,3}$ and
$v_{1,3}$ are pure exponentials. With $\hat\delta + \hat\jmath = 3/x_1$
the string polynomial is rational in $x_1$,
\begin{equation}\label{eq:tau_level3}
\begin{aligned}
\tau(z^2) = z^6 &- \Bigl(3x_1^2 + \frac{27}{8x_1^2}\Bigr)z^4
+ \Bigl(3x_1^4 + \frac{9}{4} + \frac{729}{256\,x_1^4}\Bigr)z^2
- \frac{(16x_1^4 + 9)(64x_1^8 + 84x_1^4 + 81)}{1024\,x_1^6}\,.
\end{aligned}
\end{equation}
In the limit $\hat\jmath \to 0$, where $x_1^2 \to 3/2$ and $\beta$ diverges,
this is \eqref{eq:tau3c}, which is the same for
$(\sigma_1, \sigma_2) = (1, 2)$, and the coefficient of $z^4$ at general
$\hat\jmath$ satisfies \eqref{eq:tau3c_curve}.

For $n \ge 2$ the $x_k$ and $w_k$ are roots of the algebraic equations
\eqref{eq:UV_laurent}. We compared \eqref{eq:tau_det} with $62$
left-right symmetric string polynomials, $n \le 3$ and $L \le 7$, and with
string polynomials without this symmetry, $n \le 2$ and $L \le 5$.

\section{Chiral string polynomials and their curves}
\label{sec:organising}

The equations of Appendix~\ref{sec:algorithm} depend on the integer $L$
and on the continuous parameter $\hat\jmath$. This appendix follows their
solutions at fixed $L$ as $\hat\jmath$ varies. Each string polynomial then moves
along an algebraic curve, on which it turns into other string polynomials, and
different curves meet at $\hat\jmath = 0$ and at $\hat\delta = 0$. In
this way the string polynomial \eqref{eq:Hermite_PQD} and the string
polynomials of \eqref{eq:fermion_powers} lead to all the others, which we
found through $L = 8$. The solutions at
level $L$ are in correspondence with the states of one chiral half of the
flat-space string, and at large $\hat\jmath$ the roots of $\tau(z^2)$ give
the mode numbers of its oscillators. Appendix~\ref{sec:states} combines
the string polynomials at the two branch points into states.

\subsection{Curves at levels one and two}
\label{sec:continuation_reflection}

Label the coefficients of the string polynomial \eqref{eq:Pdef} as
\begin{equation}\label{eq:tau_c_expansion}
\tau(z^2) = z^{2L} + c_1\,z^{2L-2} + c_2\,z^{2L-4} + \dots + c_L\,.
\end{equation}
The first coefficient captures the sum of $z_*^2$ over the $2L$ roots
$\pm z_*$, which is $-2c_1$,
and determines the energy at order $\lambda^0$; see
\eqref{eq:two_end_mean} below.

At $L = 1$ there is a unique 
polynomial \eqref{eq:n1_kR}, with
\begin{equation}\label{eq:c1_level1}
c_1 = -1 - \hat\jmath^2\,.
\end{equation}
It is mapped to itself by \eqref{eq:tau_P_reflection}, which exchanges
$\sigma_{1,2}$ with $\kappa_{1,2}$ and acts on $c_1$ as
\begin{equation}\label{eq:c1_reflection}
c_1(\hat\jmath^2) \;\mapsto\; -c_1(-2L - \hat\jmath^2)\,.
\end{equation}

At $L = 2$ there are three string polynomials, which are all left-right
symmetric. The one with the largest spin is \eqref{eq:Hermite_PQD}, with
$\sigma = 2$ and $\kappa = 1$. The reflection \eqref{eq:tau_P_reflection}
maps it to a string polynomial with $\sigma = 1$ and $\kappa = 2$. The third is
\eqref{eq:tau_level2}, with $\sigma = \kappa = 1$, and is mapped to
itself. The string polynomials and the values of $c_1$ are
\begin{equation}\label{eq:tau2_j}
\begin{aligned}
(\sigma, \kappa) &= (2, 1):\quad &
\tau &= z^4 - \bigl(7 + 2\hat\jmath^2\bigr)z^2
+ \hat\jmath^4 + 5\hat\jmath^2 + \frac{21}{4}\,, \quad&
c_1 &= -7 - 2\hat\jmath^2\,, \\
(\sigma, \kappa) &= (1, 2):\quad &
\tau &= z^4 - \bigl(1 + 2\hat\jmath^2\bigr)z^2
+ \hat\jmath^4 + 3\hat\jmath^2 + \frac{5}{4}\,, \quad&
c_1 &= -1 - 2\hat\jmath^2\,, \\
(\sigma, \kappa) &= (1, 1):\quad &
\tau &= \Bigl(z^2 - \frac{1}{2} - \frac{\hat\jmath^2}{4}\Bigr)^2 + 1\,, \quad&
c_1 &= -1 - \frac{\hat\jmath^2}{2}\,.
\end{aligned}
\end{equation}
The last two have the same limit $\tau_{1,2}$ \eqref{eq:Pn_def} at
$\hat\jmath = 0$, and the first and the third have the same limit at
$\hat\delta = 0$, where $\hat\jmath^2 = -4$.


At higher levels $c_1$ is in general not a polynomial in $\hat\jmath^2$.
The equations of Appendix~\ref{sec:algorithm} are polynomial in
$\hat\jmath$, $\hat\delta$ and the coefficients of $\tau$, $N$, $M$ and
$C$, and $\hat\delta^2 = 2L + \hat\jmath^2$, so all the coefficients are
algebraic functions of $\hat\jmath$. The equations are invariant under
$(z, \hat\delta, \hat\jmath, C) \mapsto
-(z, \hat\delta, \hat\jmath, C)$, which does not change $\tau(z^2)$ or
$\sigma_{1,2}$ and $\kappa_{1,2}$. The left-right symmetry
exchanges $(\sigma_1, \kappa_1)$ with $(\sigma_2, \kappa_2)$ and changes
the sign of $C$ at fixed $\tau(z^2)$. For given $\sigma_{1,2}$
and $\kappa_{1,2}$ the coefficient $c_1$ therefore satisfies a polynomial
equation
\begin{equation}\label{eq:c1_curve}
P\bigl(c_1, \hat\jmath^2, \hat\jmath\hat\delta\bigr) = 0
\end{equation}
with rational coefficients. The root $c_1$ determines the other coefficients of
$\tau$, unless two string polynomials have the same $c_1$ for every
$\hat\jmath$.

String polynomials may be exchanged on closed paths in the $\hat\jmath^2$
plane, so are on different sheets of one curve. 
Around $\hat\jmath^2 = 0$ the sign of
$\hat\jmath$ changes, which exchanges $\kappa_1$ with $\kappa_2$
\eqref{eq:nP_ansatz}, and around $\hat\jmath^2 = -2L$ the sign of
$\hat\delta$ changes, which exchanges $\sigma_1$ with $\sigma_2$
\eqref{eq:NJ_ansatz}. The other branch points are between sheets with the
same $\sigma_{1,2}$ and $\kappa_{1,2}$. If these have different $c_1$, the
branch points are among the solutions of

\begin{equation}\label{eq:branch_points}
P = \partial_{c_1}P = 0\,.
\end{equation}
The branch points are the exceptional points of the spectrum as a function of
$\hat\jmath^2$, as for the anharmonic oscillator as a function of its
coupling~\cite{Bender:1973rz}. A closed path from $\hat\jmath = 0$ around
one of them leads from one sheet to another, which is a different string
polynomial at the same $L$ and $\hat\jmath$. This is demonstrated for $L=3$ in 
Appendix~\ref{sec:level_three}.

Instead of $\hat\jmath^2$ and $\hat\jmath\hat\delta$ with the condition
$\hat\delta^2 = \hat\jmath^2 + 2L$, for some purposes it 
is more convenient to use
\begin{equation}\label{eq:rhohat}
\hat\rho = \frac{\hat\delta + \hat\jmath}{\hat\delta - \hat\jmath}\,,
\qquad
\hat\jmath^2 + L = \frac{L}{2}\Bigl(\hat\rho + \frac{1}{\hat\rho}\Bigr)\,,
\qquad
\hat\jmath\hat\delta
= \frac{L}{2}\Bigl(\hat\rho - \frac{1}{\hat\rho}\Bigr)\,.
\end{equation}
The relation of $\hat\rho$ to $\hat\jmath^2$ is similar to 
that of $x$ to $u$ in
\eqref{eq:Zhukovsky}, so $\hat\rho$ is a Zhukovsky variable 
with the branch points $\hat\jmath = 0$ at $\hat\rho = 1$ 
and $\hat\delta = 0$ at $\hat\rho = -1$. Changing the sign of
$\hat\jmath$ or of $\hat\delta$ replaces $\hat\rho$ by $1/\hat\rho$.
For the most part we 
continue to use $\hat\jmath^2$ as the variable, but when expressions 
are easier in terms of $\hat\rho$, point it out.

\subsection{Curves of the Hermite and fermionic string polynomials}
\label{sec:exponent_sums}

For the string polynomials in Appendices~\ref{sec:tau_explicit}
and~\ref{sec:extra_exponents} $c_1$ follows from the exponents $x_k$ in
\eqref{eq:UV_extra}. The conditions \eqref{eq:pq_ratios} at the $2L$ roots
$\pm z_*$ are linear in the residues of a component of $\aq$ or of $\ap$.
The exponents for which these linear equations have a solution are the
eigenvalues of two matrices. For $\aq$ they are $\hat\delta$ and
$-\hat\delta$ with multiplicities $\sigma_1$ and $\sigma_2$,
$-\hat\jmath$ and $\hat\jmath$ with multiplicities $\kappa_1 - 1$ and
$\kappa_2 - 1$, and each $-x_k$ twice \eqref{eq:NJ_ansatz}.
For $\ap$ the multiplicities of
$\pm\hat\delta$ are smaller by one and those of $\pm\hat\jmath$ larger by
one \eqref{eq:nP_ansatz}.
The two matrices differ only in the sign of the diagonal entries
$z_*$. Comparing the traces of their first four powers
gives $\hat\delta^2 - \hat\jmath^2 = 2L$ \eqref{eq:quantisation} and
\begin{equation}\label{eq:exponent_sums}
2\sum_{k=1}^n x_k
= (\sigma_1 - \sigma_2)\,\hat\delta - (\kappa_1 - \kappa_2)\,\hat\jmath\,,
\end{equation}
\begin{equation}\label{eq:c1_exponents}
-2c_1 = \frac{3(\sigma_1 + \sigma_2) - L - 3}{2}\,\hat\delta^2
+ \frac{3(\kappa_1 + \kappa_2) - L - 3}{2}\,\hat\jmath^2
+ 3\sum_{k=1}^n x_k^2\,.
\end{equation}
The derivation is in \texttt{taus.tex}, for simple nonzero roots and
$\hat\delta\hat\jmath \ne 0$.

At $n = 0$ the left-hand side of \eqref{eq:exponent_sums} vanishes, so at
generic $\hat\jmath$ this requires $\sigma_{1,2} = \sigma$ and
$\kappa_{1,2} = \kappa$, with $\sigma + \kappa = L + 1$. These are the
string polynomials of Appendix~\ref{sec:tau_explicit}, with
\begin{equation}\label{eq:c1_n0}
c_1 = -L\,\hat\jmath^2 - \frac{L(6\sigma - L - 3)}{2}
= \frac{L}{2}\Bigl[-L\Bigl(\hat\rho + \frac{1}{\hat\rho}\Bigr)
+ 3(\kappa - \sigma)\Bigr]\,.
\end{equation}
There is one string polynomial for each $\sigma$ and $\kappa$, so its curve has
one sheet.

At $n = 1$ the only exponent $x_1$ is fixed by \eqref{eq:exponent_sums}.
For $\sigma_{1,2} = \sigma$ and $\kappa_{1,2} = \kappa$ it is $x_1 = 0$, with
$\sigma + \kappa = L$ and
\begin{equation}\label{eq:c1_n1}
c_1 = -\Bigl(L - \frac{3}{2}\Bigr)\hat\jmath^2
- \frac{L(6\sigma - L - 3)}{2}
= \frac{L}{2}\Bigl[-\Bigl(L - \frac{3}{2}\Bigr)
\Bigl(\hat\rho + \frac{1}{\hat\rho}\Bigr) + 3(\kappa - \sigma)\Bigr]\,.
\end{equation}
The condition \eqref{eq:UV_laurent} is then a quadratic equation for $w_1$.
For $\sigma, \kappa \ge 2$ both roots give string polynomials, with the same
$c_1$, and in the examples we constructed their coefficients $c_2$ include
\begin{equation}\label{eq:c2_n1}
\pm \frac{5}{8}\sqrt{\bigl((L - 2)\hat\jmath^2 + 2L(\kappa + 1)\bigr)^2
- 16L(\sigma - 1)\hat\jmath^2}\,.
\end{equation}
The two string polynomials are the two sheets of one curve, which meet where the
square root vanishes. For $\sigma = 1$ or $\kappa = 1$ the expression under
the root is a square and only one of the two gives a string polynomial, so the
curve has one sheet.

The reflection
\eqref{eq:c1_reflection}, which exchanges $\hat\jmath^2$ with
$-\hat\delta^2 = -2L - \hat\jmath^2$ and changes overall sign, 
maps each formula to the same one with $\sigma$ and $\kappa$ exchanged.

For the fermionic string polynomials \eqref{eq:fermion_powers} it is
$x_1 = (\hat\delta - \hat\jmath)/2$, with $\sigma + \kappa = L - 1$ and
\begin{equation}\label{eq:c1_fermion}
c_1 = -\Bigl(L - \frac{3}{4}\Bigr)\hat\jmath^2
+ \frac{3}{4}\,\hat\jmath\hat\delta - \frac{L(12\sigma - 2L + 3)}{4}
= \frac{L}{2}\Bigl[-\Bigl(L - \frac{3}{2}\Bigr)\hat\rho
- \frac{L}{\hat\rho} + 3(\kappa - \sigma)\Bigr]\,.
\end{equation}
As a function of $\hat\jmath^2$ this $c_1$ has two values, which differ
in the sign of $\hat\jmath\hat\delta$; this is resolved in terms 
of $\hat\rho$. The branch points are $\hat\jmath^2 = 0$, where $\hat\jmath$ changes sign and
$\kappa_1$ is exchanged with $\kappa_2$, and $\hat\jmath^2 = -2L$, where
$\hat\delta$ changes sign and $\sigma_1$ is exchanged with $\sigma_2$.
Over $\hat\jmath^2$ the curve has four sheets, related by exchanging $\sigma_1$ with 
$\sigma_2$ and $\kappa_1$ with $\kappa_2$. The
reflection exchanges the two branch points. It sends
$\hat\jmath\hat\delta$ to $-\hat\jmath\hat\delta$ and also maps
\eqref{eq:c1_fermion} to the same formula with $\sigma$ and $\kappa$
exchanged. Viewed over $\hat\rho$, the four sheets are two 
different curves.

For $n \ge 2$ the sum of $x_k^2$ is not fixed by
\eqref{eq:exponent_sums}, and \eqref{eq:c1_curve} is an equation for it.

\subsection{Curves at level three}
\label{sec:level_three}

At $L = 3$ one finds the first 
curve with more than one sheet. 
The formulas \eqref{eq:c1_n0} and \eqref{eq:c1_n1} are
\begin{equation}\label{eq:c1_level3}
\begin{aligned}
(\sigma, \kappa) &= (3, 1):\quad & c_1 &= -18 - 3\hat\jmath^2\,, \qquad &
(\sigma, \kappa) &= (2, 1):\quad &
c_1 &= -9 - \frac{3}{2}\hat\jmath^2\,, \\
(\sigma, \kappa) &= (2, 2):\quad & c_1 &= -9 - 3\hat\jmath^2\,, \qquad &
(\sigma, \kappa) &= (1, 2):\quad & c_1 &= -\frac{3}{2}\hat\jmath^2\,, \\
(\sigma, \kappa) &= (1, 3):\quad & c_1 &= -3\hat\jmath^2\,. &&
\end{aligned}
\end{equation}
The remaining string polynomials with $\sigma_1 = \sigma_2$ and
$\kappa_1 = \kappa_2$ have $\sigma = \kappa = 1$ and $n = 2$.

\begin{figure}[t]
\centering
\begin{tikzpicture}
\begin{axis}[
  width=0.72\textwidth, height=8.5cm,
  xmin=-8, xmax=2, ymin=-25, ymax=25,
  xlabel={$\hat\jmath^2$}, ylabel={$c_1$},
  xtick={-8,-6,-4,-2,0,2},
  grid=both, grid style={gray!15},
  samples=200,
  legend pos=outer north east, legend cell align=left,
  legend style={draw=none, font=\footnotesize},
]
  \addplot[Blue, thick, domain=-8:2] {-3*x-18};
  \addlegendentry{$(3, 1)$}
  \addplot[Cyan, thick, domain=-8:2] {-3*x-9};
  \addlegendentry{$(2, 2)$}
  \addplot[NavyBlue, thick, densely dashdotted, domain=-8:2] {-3*x};
  \addlegendentry{$(1, 3)$}
  \addplot[ForestGreen, thick, domain=-8:2] {-1.5*x-9};
  \addlegendentry{$(2, 1)$}
  \addplot[ForestGreen, thick, densely dashdotted, domain=-8:2] {-1.5*x};
  \addlegendentry{$(1, 2)$}
  \addplot[BrickRed, thick, domain=-8:2]
    {-5/3*(x+3) + sqrt(16*x^2+96*x+225)/3};
  \addlegendentry{$(1, 1)_\pm$}
  \addplot[BrickRed, thick, domain=-8:2, forget plot]
    {-5/3*(x+3) - sqrt(16*x^2+96*x+225)/3};
  \addplot[Purple, thick, dashed, domain=0:2]
    {(-9*x-27 + 3*sqrt(x*(x+6)))/4};
  \addlegendentry{odd $\sigma_1 - \sigma_2$}
  \addplot[Purple, thick, dashed, domain=0:2, forget plot]
    {(-9*x-27 - 3*sqrt(x*(x+6)))/4};
  \addplot[Purple, thick, dashed, domain=-8:-6, forget plot]
    {(-9*x-27 + 3*sqrt(-x)*sqrt(-x-6))/4};
  \addplot[Purple, thick, dashed, domain=-8:-6, forget plot]
    {(-9*x-27 - 3*sqrt(-x)*sqrt(-x-6))/4};
  \addplot[black, only marks, mark=*, mark size=1.6pt, forget plot]
    coordinates {(0,0) (0,-10) (0,-9) (0,-18) (0,-6.75)
      (-6,0) (-6,10) (-6,9) (-6,18) (-6,6.75)};
\end{axis}
\end{tikzpicture}
\caption{The string polynomials at level three for real $\hat\jmath^2$. The
labels are $(\sigma, \kappa)$ for $\sigma_{1,2} = \sigma$ and
$\kappa_{1,2} = \kappa$. The
dots mark $\hat\jmath^2 = 0$ and $\hat\jmath^2 = -6$, where
$\hat\delta = 0$ and different curves meet. The reflection
\eqref{eq:tau_P_reflection} rotates the figure by $180$ degrees around
$\hat\jmath^2 = -3$, $c_1 = 0$. The two sheets $(1, 1)_\pm$ meet only at
complex $\hat\jmath^2$. The curve \eqref{eq:tau3c_curve} is complex for
$-6 < \hat\jmath^2 < 0$.}
\label{fig:level3_sheets}
\end{figure}
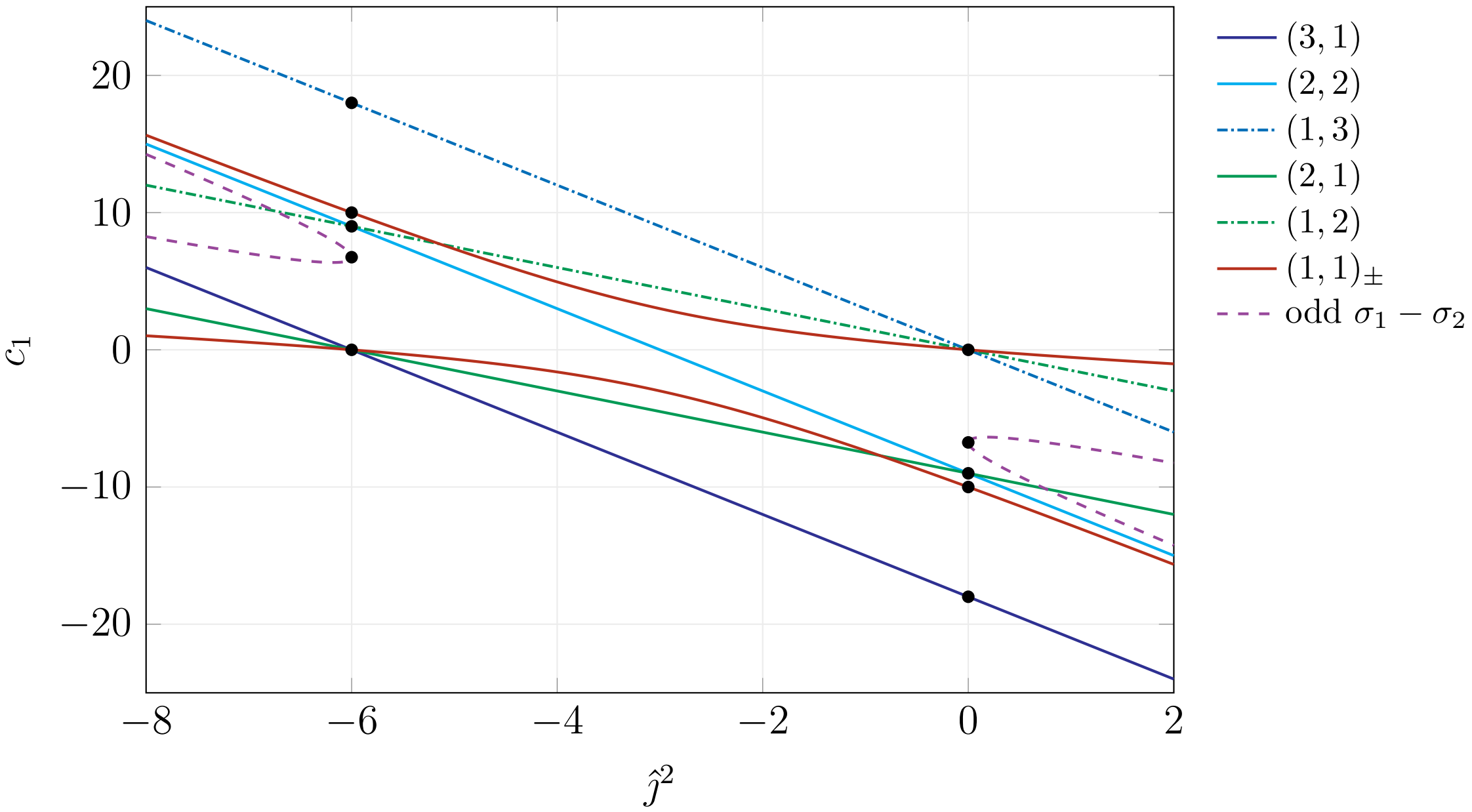

We now find the multisheeted curve and all the string polynomials in 
\eqref{eq:c1_level3}, starting from the string polynomial
with $(3, 1)$ in \eqref{eq:Hermite_PQD}.

The reflection \eqref{eq:tau_P_reflection} maps the string polynomial $(3, 1)$
to $(1, 3)$, which at $\hat\jmath = 0$ is \eqref{eq:Pn_def} at $L = 3$,
\begin{equation}\label{eq:tau3}
\tau_{1,3}(z^2) = z^6 + \frac{9}{4}z^2 - \frac{9}{4}\,.
\end{equation}
The equations expanded around $\tau_{1,3}$ leave the derivative $c_1'$ at
$\hat\jmath = 0$ free at orders $\hat\jmath^2$ and $\hat\jmath^4$, and at
order $\hat\jmath^6$ they have a solution only for
\begin{equation}\label{eq:tau3_slopes}
(c_1' + 3)(2c_1' + 3)(5c_1' + 3) = 0\,.
\end{equation}
The first root is $(1, 3)$ itself. The second is $(1, 2)$, on which the
expansion terminates at order $\hat\jmath^6$,
\begin{equation}\label{eq:tau3_poly_j}
\tau(z^2) = z^6 - \frac{3}{2}\hat\jmath^2 z^4
+ \frac{9}{16}(\hat\jmath^2 + 2)^2z^2
- \frac{1}{16}(\hat\jmath^6 + 9\hat\jmath^4
+ 48\hat\jmath^2 + 36)\,.
\end{equation}
On the third the expansion does not terminate. It is the expansion of
\begin{equation}\label{eq:tau3_curved_j}
\tau(z^2) = z^6 + c_1z^4 + \Bigl(\frac{9}{4} + \frac{c_1^2}{3}\Bigr)z^2
- \frac{9}{4} - \frac{3}{4}\hat\jmath^2 - \frac{3}{2}c_1
+ \frac{c_1^3}{27}\,,
\end{equation}
where $c_1$ is a root of
\begin{equation}\label{eq:tau3_c1_quad}
3c_1^2 + 10(\hat\jmath^2 + 3)c_1
+ 3\hat\jmath^2(\hat\jmath^2 + 6) = 0\,.
\end{equation}
The two roots of \eqref{eq:tau3_c1_quad} are
\begin{equation}\label{eq:tau3_sheets}
c_1 = -\frac{5}{3}(\hat\jmath^2 + 3)
\pm \frac{1}{3}\sqrt{16\hat\jmath^4 + 96\hat\jmath^2 + 225}\,,
\end{equation}
both with $\sigma = \kappa = 1$. We denote them by $(1, 1)_\pm$. The
branch points are the zeros of the square root,
$\hat\jmath^2 = -3 \pm 9i/4$. The sheet $(1, 1)_+$ passes through $\tau_{1,3}$
at $\hat\jmath = 0$, and a closed path from there around either branch
point ends on $(1, 1)_-$, where $c_1 = -10$.

The reflection maps the curve \eqref{eq:tau3_c1_quad} to itself and
$(1, 2)$ to $(2, 1)$. At $\hat\jmath = 0$ the value $c_1 = -9$ of $(2, 1)$
is also that of $(2, 2)$ in \eqref{eq:c1_level3}, and the expansion of the
equations in $\hat\jmath^2$ around their common $\tau$ gives both. The
seven string polynomials with $\sigma_1 = \sigma_2$ and $\kappa_1 = \kappa_2$
are thus all connected,
\begin{equation}\label{eq:level3_connections}
\begin{aligned}
(3, 1) &\;\overset{\eqref{eq:tau_P_reflection}}
{\rule[0.5ex]{4.5em}{0.4pt}}\;(1, 3)
\;\overset{\hat\jmath = 0}{\rule[0.5ex]{4.5em}{0.4pt}}\;(1, 2)
\;\overset{\eqref{eq:tau_P_reflection}}
{\rule[0.5ex]{4.5em}{0.4pt}}\;(2, 1)
\;\overset{\hat\jmath = 0}{\rule[0.5ex]{4.5em}{0.4pt}}\;(2, 2)\,, \\
(1, 3) &\;\overset{\hat\jmath = 0}{\rule[0.5ex]{4.5em}{0.4pt}}
\;(1, 1)_+
\;\overset{\eqref{eq:branch_points}}
{\rule[0.5ex]{4.5em}{0.4pt}}\;(1, 1)_-\,.
\end{aligned}
\end{equation}

The string polynomial \eqref{eq:tau_level3} has
$(\sigma_1, \sigma_2) = (\kappa_1, \kappa_2) = (2, 1)$. Together with
those obtained by exchanging $\sigma_1$ with $\sigma_2$ or $\kappa_1$ with
$\kappa_2$ there are four solutions, for which \eqref{eq:c1_fermion} gives
\begin{equation}\label{eq:tau3c_curve}
c_1 = -\frac{9}{4}(\hat\jmath^2 + 3)
\pm \frac{3}{4}\,\hat\jmath\hat\delta\,, \qquad
\hat\delta^2 = \hat\jmath^2 + 6\,.
\end{equation}
The upper sign is for $(\sigma_1, \sigma_2; \kappa_1, \kappa_2)=(2, 1; 2, 1)$ 
and $(1, 2; 1, 2)$, and the lower sign for
$(2, 1; 1, 2)$ and $(1, 2; 2, 1)$. The solutions with different order of
$\kappa_1$ and $\kappa_2$ meet at $\hat\jmath = 0$, where all four have
\begin{equation}\label{eq:tau3c}
\tau(z^2) = z^6 - \frac{27}{4}z^4 + \frac{657}{64}z^2
- \frac{495}{64}\,,
\end{equation}
and those with different order of $\sigma_1$ and $\sigma_2$ meet at
$\hat\delta = 0$. The four solutions are therefore connected to each
other. They are not connected to \eqref{eq:level3_connections}, because
$\sigma_1 - \sigma_2$ and $\kappa_1 - \kappa_2$ are odd. The two always
have the same parity, because $\sigma_1 + \sigma_2 + \kappa_1 + \kappa_2 =
2(L + 1 - n)$, and the reflection, the branch points and the meetings at
$\hat\jmath = 0$ and $\hat\delta = 0$ do not change it. Figure~\ref{fig:level3_sheets} shows the eleven solutions.

\subsection{Representations and the number of solutions}
\label{sec:multiplets}

Two of the features at levels two and three, the values of
$\sigma_{1,2}$ and $\kappa_{1,2}$ and which solutions meet at
$\hat\jmath = 0$, follow from symmetry. 
The number $L$ of pairs of poles is the excitation level of the string in
the flat-space spectrum \eqref{eq:flat_spectrum}. The two chiral halves of
the string are described by
the string polynomials at the two branch points, and 
each is a representation of $SO(9)$, the rotations of the nine space
directions in the rest frame of the string. Four of these directions are
in $AdS_5$ and five in $S^5$.
The rotations that preserve the string 
with $\hat\jmath = 0$ and at $\hat\jmath \ne 0$ are
\begin{equation}\label{eq:sym_breaking_chain}
SO(9) \;\supset\; SO(4)_{\mathrm{AdS}} \times SO(5)_{S^5}
\;\supset\; SO(4)_{\mathrm{AdS}} \times SO(4)_{S^5}\,.
\end{equation}
The last group is the bosonic part of
$\mathfrak{psu}(2|2)_L \oplus \mathfrak{psu}(2|2)_R$. Each factor $SO(4)$
is $SU(2) \times SU(2)$ up to a discrete group.

At $\hat\jmath \ne 0$ a string polynomial with $\sigma_{1,2}$ and
$\kappa_{1,2}$ in \eqref{eq:NJ_ansatz} and \eqref{eq:nP_ansatz} is the
representation of $SO(4)_{\mathrm{AdS}} \times SO(4)_{S^5}$ in which the
four $SU(2)$ factors have the dimensions
$(\sigma_1, \sigma_2; \kappa_1, \kappa_2)$. At $\hat\jmath = 0$ the
exponentials in \eqref{eq:nP_ansatz} are absent and the four components of
$\ap$ are an $SO(5)_{S^5}$ spinor. In \texttt{taus.tex} we derive that
their powers are $z^{1 \pm (a + 1)}$ and $z^{1 \pm (a + b + 2)}$ with
integers $a, b \ge 0$. We identify the string polynomial with the representation
$[a, b]$ of $SO(5)_{S^5}$, where $[1, 0]$ is the $\mathbf{5}$ and $[0, 1]$
the $\mathbf{4}$. Its highest weight plus half the sum of the positive
roots has the products $\pm(a + 1)/2$ and $\pm(a + b + 2)/2$ with the four
weights of the spinor. For $SO(4)_{S^5}$ the same products are
$\pm\kappa_1/2$ and $\pm\kappa_2/2$, in agreement with the powers in
\eqref{eq:nP_ansatz}. The representation
$[a, b]$ contains once each representation of $SO(4)_{S^5}$ with
\begin{equation}\label{eq:so5_branching}
|\kappa_1 - \kappa_2| \le b \le \kappa_1 + \kappa_2 - 2 \le 2a + b\,,
\end{equation}
where $\kappa_1 - \kappa_2$ and $\kappa_1 + \kappa_2 - 2$ are odd or even
as $b$ is. The string polynomials with these $\kappa_{1,2}$ and the same
$\sigma_{1,2}$ form one multiplet at $\hat\jmath = 0$.

The string polynomial $\tau_{1,L}$ \eqref{eq:Pn_def} is the representation
$[L - 1, 0]$ and is the limit of $L$ string polynomials with $\sigma_{1,2} = 1$
and $\kappa_1 = \kappa_2 = 1, \dots, L$, as in \eqref{eq:tau2_j} and
\eqref{eq:tau3_slopes}. The string polynomial \eqref{eq:tau3c} at $L = 3$ is
$[0, 1]$, the limit of the string polynomials with
$(\kappa_1, \kappa_2) = (1, 2)$ and $(2, 1)$.

The reflection \eqref{eq:tau_P_reflection} exchanges $AdS_5$ with $S^5$ and
$\hat\jmath = 0$ with $\hat\delta = 0$. String polynomials
with the same $\kappa_{1,2}$ therefore combine 
at $\hat\delta = 0$ into representations of an
$SO(4,1)_{\mathrm{AdS}}$, with $\sigma_{1,2}$ in place
of $\kappa_{1,2}$ in \eqref{eq:so5_branching}.

The states of a chiral half are generated by eight bosonic and eight
fermionic oscillators for each mode 
number~\cite{Green:1981yb,Bianchi:2003wx,Beisert:2003te}. 
The $256$ states of
the lowest massive supermultiplet factor out of the states at every
level. With the Cartan angles $\theta_1, \dots, \theta_4$ of $SO(9)$ the
character $\chi_L(\theta)$ of the states that remain is given
by~\cite{Hanany:2010da,Georgoudis:2026pzy}
\begin{equation}\label{eq:chiral_so9_char}
\sum_{L=1}^{\infty} q^L\,\chi_L(\theta)
= \frac{1}{\chi_{16}(\theta)}
\left(
\prod_{r=1}^{\infty}
\frac{\prod_{\epsilon_k = \pm 1,\,\prod \epsilon_k = 1}
\bigl(1 + q^r e^{i\sum_k \epsilon_k \theta_k/2}\bigr)}
{\prod_{k=1}^{4}
\bigl(1 - q^r e^{i\theta_k}\bigr)\bigl(1 - q^r e^{-i\theta_k}\bigr)}
- 1
\right)\,,
\end{equation}
where the character of the oscillators of one mode number is
\begin{equation}\label{eq:chi16_def}
\chi_{16}(\theta)
= \sum_{k=1}^{4}\bigl(e^{i\theta_k} + e^{-i\theta_k}\bigr)
+ \sum_{\epsilon_k = \pm 1,\,\prod \epsilon_k = 1}
e^{i\sum_k \epsilon_k \theta_k/2}\,.
\end{equation}
The $256$ states are the product of these $16$ and the $16$ states of the
fermion zero modes, which do not appear in \eqref{eq:chiral_so9_char}.
At $L = 1$, $2$ and $3$ this gives the representations $\mathbf{1}$,
$\mathbf{9}$ and $\mathbf{44} \oplus \mathbf{16}$ of $SO(9)$. 
Under $SO(4)_{\mathrm{AdS}}\times SO(5)_{S^5}$ they decompose as
\begin{equation}\label{eq:low_level_branching}
\begin{aligned}
\mathbf{9} &= (\mathbf{4}, \mathbf{1}) \oplus (\mathbf{1}, \mathbf{5})\,, \\
\mathbf{44} &= (\mathbf{9}, \mathbf{1}) \oplus (\mathbf{4}, \mathbf{5})
\oplus (\mathbf{1}, \mathbf{14}) \oplus (\mathbf{1}, \mathbf{1})\,, \\
\mathbf{16} &= (\mathbf{2}, \mathbf{4}) \oplus (\mathbf{2}', \mathbf{4})\,.
\end{aligned}
\end{equation}
Each matches one string polynomial $\tau$ at $\hat\jmath = 0$. In the
$\mathbf{44}$ they are $(3, 1)$, the common limit of $(2, 1)$ and $(2, 2)$, the
limit $\tau_{1,3}$ of $(1, 1)_+$, $(1, 2)$ and $(1, 3)$, and $(1, 1)_-$ in 
the previous subsection. The
$\mathbf{16}$ is \eqref{eq:tau3c} for the two orders of $\sigma_1$ and
$\sigma_2$.

The number of solutions with given $\sigma_{1,2}$ and $\kappa_{1,2}$ is the
multiplicity of the
representation $(\sigma_1, \sigma_2; \kappa_1, \kappa_2)$ in $\chi_L$. The
totals up to $L=8$, for which we found explicit solutions
of the equations of Appendix~\ref{sec:algorithm} for all
$\sigma_{1,2}$ and $\kappa_{1,2}$,
are in Table~\ref{tab:multiplet_counts}.
The table also lists the curves on which the solutions lie and their
numbers of sheets. Up to
$L = 4$ all the solutions with $\sigma_1 = \sigma_2$ and
$\kappa_1 = \kappa_2$ are left-right symmetric. From $L = 5$ on
there are also pairs with the same $\tau(z^2)$ and opposite
$C(z_*) \ne 0$, which are exchanged under left-right symmetry. 
Each pair meets a
left-right symmetric solution at the values of $\hat\jmath^2$ where
$C(z_*)$ vanishes.

\begin{table}[t]
\centering
\setlength{\tabcolsep}{8pt}
\begin{tabular}{rrrp{0.62\textwidth}}
\hline
$L$ & solutions & curves & sheets \\
\hline
1 & 1 & 1 & $1$ \\
2 & 3 & 3 & $1^3$ \\
3 & 11 & 7 & $1^5, 2, 4$ \\
4 & 39 & 15 & $1^6, 2^3, 3, 4^4, 8$ \\
5 & 131 & 31 & $1^7, 2^{10}, 4^5, 5^2, 6^2, 7^2, 12^2, 24$ \\
6 & 419 & 56 & \raggedright
$1^8$, $2^{15}$, $4^{11}$, $7^2$, $8^6$, $10$, $11$, $12^4$, $14^2$,
$15^2$, $16$, $36^2$, $60$ \tabularnewline
7 & 1279 & 90 & \raggedright
$1^9$, $2^{22}$, $4^{11}$, $6^2$, $7^2$, $8^9$, $9$, $12^2$, $14^4$,
$16^6$, $18^2$, $20^5$, $21^2$, $23$, $24$, $30$, $38^2$, $40^4$, $56$,
$104^2$, $144$ \tabularnewline
8 & 3743 & 136 & \raggedright
$1^{10}$, $2^{31}$, $4^{14}$, $6^4$, $7^2$, $8^{10}$, $9^2$, $12^2$,
$14^2$, $15^2$, $16^5$, $18^3$, $20^4$, $22^2$, $24^2$, $26^4$, $28$,
$30^2$, $32^2$, $35$, $39^2$, $40^2$, $46^2$, $48^2$, $50$, $52^2$,
$54^2$, $56^2$, $58^2$, $60^2$, $76$, $88$, $90^2$, $106^2$, $116^2$,
$176$, $272^2$, $336$ \tabularnewline
\hline
\end{tabular}
\caption{Number of solutions at one branch point for
$\hat\jmath \ne 0$, from the decomposition of $\chi_L$
\eqref{eq:chiral_so9_char} under
$SO(4)_{\mathrm{AdS}} \times SO(4)_{S^5}$, and the curves on which they
lie. In the last column $m^k$ stands for $k$ curves with $m$ sheets
over $\hat\jmath^2$, where both orders of $\sigma_{1,2}$ and of
$\kappa_{1,2}$ are included.}
\label{tab:multiplet_counts}
\end{table}

We constructed the string polynomials following the same steps as 
for level three, starting from a seed string polynomial, 
following the curve to generate more, and 
repeatedly using the reflection \eqref{eq:tau_P_reflection}.
Pairs with opposite
$C(z_*)$ are reached from the points where $C(z_*)$ vanishes. 
Starting from \eqref{eq:Hermite_PQD} this gives the string polynomials with even
$\sigma_1 - \sigma_2$, and from \eqref{eq:fermion_powers} with
$\kappa = 1$ those with odd $\sigma_1 - \sigma_2$. 
The curves are in the ancillary notebook
\texttt{tau\_curves.nb}, with the explicit $\tau(z^2)$ through
$L = 6$.

\subsection{Mode numbers at large \texorpdfstring{$\hat\jmath$}{j-hat}}
\label{sec:large_j_modes}

At large $\hat\jmath$ the string polynomials are labelled by the oscillators in
\eqref{eq:chiral_so9_char}. For fixed $z/\hat\jmath$
\begin{equation}\label{eq:large_j_tau}
\tau(z^2) = \prod_l
\Bigl(z^2 - \frac{\hat\jmath^2}{n_l^2}\Bigr)^{n_l}
+ \mathcal{O}\bigl(\hat\jmath^{2L-2}\bigr)\,, \qquad
\sum_l n_l = L\,,
\end{equation}
where $n_l$ are positive integers, not necessarily distinct. This is
derived in \texttt{taus.tex} for string polynomials whose roots are simple at
generic $\hat\jmath$. We identify $n_l$ with the mode numbers of the
oscillators, whose sum is the level. The number of solutions below
supports this. The coefficient of $z^{2L-2}$ is
\begin{equation}\label{eq:large_j_c1}
c_1 = -\hat\jmath^2\sum_l\frac{1}{n_l} + \mathcal{O}(1)\,.
\end{equation}
At $L = 2$ the string polynomials $(2, 1)$ and $(1, 2)$ in \eqref{eq:tau2_j}
have two oscillators with $n_l = 1$ and $(1, 1)$ has one with $n_1 = 2$. The
string polynomials \eqref{eq:c1_n0} have $L$ oscillators with $n_l = 1$ at every
level, and \eqref{eq:c1_n1} have $L - 2$ of them and one with $n_l = 2$.

String polynomials with the same mode numbers differ in the symmetry of the
state under permutations of the oscillators with equal $n_l$, which is given by
a Young diagram. This is derived in \texttt{taus.tex} from the
Calogero--Moser~\cite{Calogero:1970nt,Moser:1975qp,Wilson:1998} form of
the determinant in~\cite{Mukhin:2009cm}. The number of solutions obtained
there from the mode numbers and the diagrams is that in
Table~\ref{tab:multiplet_counts}. Table~\ref{tab:large_j_states} lists the
mode numbers for $L \le 3$.

\begin{table}[htbp]
\centering
\setlength{\tabcolsep}{8pt}
\begin{tabular}{ccl}
\hline
$L$ & $n_l$
& $(\sigma, \kappa)$ or $(\sigma_1, \sigma_2; \kappa_1, \kappa_2)$ \\
\hline
$1$ & $1$ & $(1, 1)$ \\
\hline
$2$ & $2$ & $(1, 1)$ \\
 & $1, 1$ & $(2, 1)$, $(1, 2)$ \\
\hline
$3$ & $3$ & $(1, 1)_+$ \\
 & $1, 2$ & $(2, 1)$, $(1, 2)$, $(2, 1; 2, 1)$, $(1, 2; 1, 2)$ \\
 & $1, 1, 1$ & $(3, 1)$, $(2, 2)$, $(1, 3)$, $(1, 1)_-$,
$(2, 1; 1, 2)$, $(1, 2; 2, 1)$ \\
\hline
\end{tabular}
\caption{The mode numbers of the string polynomials with $L \le 3$, from $c_1$ at
$\hat\jmath \to +\infty$ \eqref{eq:large_j_c1}.}
\label{tab:large_j_states}
\end{table}

\section{States and their energies}
\label{sec:states}

The string polynomials of the previous appendices describe one chiral half
of the string. A state is a pair of them, one at each branch point, 
with the same $\hat\jmath^2$. 
This appendix derives the energy of a
state from the zeros of its two string polynomials, and the corrections to the
energy and to the polynomials in $1/g$. 
Pairs of curves of Appendix~\ref{sec:organising} 
for the chiral and anti-chiral 
string polynomials intersect as a single curve in the space with 
the appropriate $c_{+,1}$, $c_{-,1}$ and $\hat\jmath^2$. 
The $1/g$ corrections deform the
curve and separate the sheets that cross at $\hat\jmath = 0$. 
This strongly affects states with finite
$J$, since their $\hat\jmath\sim g^{-1/2}$---close 
to the crossings.

\subsection{Pairs of string polynomials}
\label{sec:further_higherS}

The equations of Appendix~\ref{sec:algorithm} hold at the branch point
$u = 2g$ in the coordinate $z$, and at $u = -2g$ in the coordinate%
\footnote{The reflection $u \to -u$ in \eqref{eq:z_reflection} is $x \to -1/x$ and
gives $-8\pi g/z$. Here it is $x \to -x$, which gives $8\pi g/z$. The two
give the same $\tau(z^2)$ and differ by the exchange of 
$\mathbf{Q}_{1,2}$ with
$\mathbf{Q}_{3,4}$ and $\mathbf{P}_{1,2}$ with $\mathbf{P}_{3,4}$.}
$8\pi g/z$. We
denote the string polynomials at $u = \pm 2g$ by $\tau_\pm$, and use the same subscripts
for their zeros $z_{\pm,*}$, 
coefficients $c_{\pm,1}$ and for $\sigma_{\pm,\alpha}$, 
and $\kappa_{\pm,\alpha}$ with $\alpha=1,2$. 
The functions $\mathbf{Q}$ and $\mathbf{P}$ 
are defined at both branch points at finite $g$, 
and near each of them encode one of the string polynomials. 
Since $\mathbf{Q}$ contains only one $\bar\Delta$, and $\mathbf{P}$ 
contains one $J$, the string polynomials
$\tau_\pm$ have the same $\hat\delta$ and $\hat\jmath$. 
They therefore have the same level \eqref{eq:quantisation}
\begin{equation}\label{eq:level_matching}
L_+ = L_- = L\,,
\end{equation}
which is nothing but the level matching condition of the string. 
A state is thus a pair of
points with the same $\hat\jmath^2$ on two curves 
$P_\pm(c_{\pm,1},\hat\jmath^2, \hat\jmath\hat\delta)$ 
\eqref{eq:c1_curve} of level $L$.

Each chiral half is in a representation of
$SO(4)\times SO(4)$, whose four $SU(2)$ factors have the dimensions
$\sigma_{\alpha}$ and $\kappa_{\alpha}$. 
A state with Lorentz spins $S_{1,2}$ and $SO(6)$ representation $[q_1, p, q_2]$
\eqref{eq:J_labels} is in the product of the chiral representations, in a
representation with the dimensions $S_\alpha - 1$ and $q_\alpha + 1$.
The product contains
\begin{equation}\label{eq:spin_rule}
\begin{aligned}
S_\alpha &= |\sigma_{+,\alpha} - \sigma_{-,\alpha}| + 2\,,
|\sigma_{+,\alpha} - \sigma_{-,\alpha}| + 4\,,\ \dots\,,\
\sigma_{+,\alpha} + \sigma_{-,\alpha}\,, \\
q_\alpha &= |\kappa_{+,\alpha} - \kappa_{-,\alpha}|\,,\
|\kappa_{+,\alpha} - \kappa_{-,\alpha}| + 2\,,\ \dots\,,\
\kappa_{+,\alpha} + \kappa_{-,\alpha} - 2\,.
\end{aligned}
\end{equation}

At $L = 1$ the only string polynomial has $\sigma = \kappa = 1$, and the only state
has $S = 2$ and $q_{1,2} = 0$. At $L = 2$ there are three string
polynomials \eqref{eq:tau2_j}, and their six pairs give the states of
Table~\ref{tab:level_two}.

\subsection{The energy from the zeros}
\label{sec:energy_zeros}

This appendix derives the energy \eqref{eq:energy_main} of
Section~\ref{sec:main_energies} for any spins and representations. At leading order the energy
\eqref{eq:flat_spectrum} depends only on the number
of zeros of the string polynomials. As shown below, 
the first correction depends on their positions,
\begin{equation}\label{eq:two_end_mean}
\begin{aligned}
\bar{\Delta}^2 &= 4L\sqrt{\lambda} + J^2
+\sum z_{+,*}^2+\sum z_{-,*}^2
+\sum_{\alpha = 1, 2}\frac{q_\alpha(q_\alpha + 2)
- S_\alpha(S_\alpha - 2)}{2} + \mathcal{O}(\lambda^{-1/2})\,,
\end{aligned}
\end{equation}
where the sums include both 
$z_{\pm,*}$ and $-z_{\pm,*}$. In the following we write
\begin{equation}\label{eq:calE}
\mathcal{E} = \bar\Delta^2 - 4L\sqrt\lambda - J^2\,.
\end{equation}

As at leading order \eqref{eq:quantisation}, the energy follows from
the residue theorem on the $z$ sphere, where the branch points are $z = 0$
and $z = \infty$ and $u = \infty$ is the two points $z = \pm 2\sqrt{2\pi g}$
\eqref{eq:wzdef}. 
The energy is encoded in the asymptotics of the 
$\mathbf{Q}$ functions \eqref{eq:Qpow_u}. The products
$\bB_i\bB^i$~\cite{Gromov:2014caa}, which generalise \eqref{eq:BB_exact}
give at large $u$
\begin{equation}\label{eq:R_Q_bracket}
\frac{\langle \mathbf{Q}, u\partial_u\mathbf{Q}\rangle}{2\pi i}
= -\frac{1}{4\pi}\Bigl[\bar{\Delta}^2 - J^2
-\sum_{\alpha = 1, 2}\frac{q_\alpha(q_\alpha + 2)
-S_\alpha(S_\alpha - 2)}{2}\Bigr]\frac{1}{u} + \mathcal{O}(u^{-2})\,.
\end{equation}
To pick the coefficient of $1/u$ as a residue we multiply the one-form
$\langle\mathbf{Q}, d\mathbf{Q}\rangle/(2\pi i)$ by
\begin{equation}\label{eq:w_v_rel}
\frac{u}{2g} = 1 + \frac{\log y}{4\pi g}\,, \qquad
\log y = \frac{z^2}{1 - z^2/(8\pi g)}\,.
\end{equation}
At large $u$ the product is proportional to $du/u$, which has residue $-1$ at
$u = \infty$. 
Crucially, the residue at $z = 2\sqrt{2\pi g}$ is the square bracket in
\eqref{eq:R_Q_bracket} divided by $8\pi g$.

It remains to find the residue at $z = -2\sqrt{2\pi g}$ and the
singularities away from these two points. For left-right symmetric states the
gluing \eqref{eq:Qgluing_x} relates
$\langle\mathbf{Q}, \partial_u\mathbf{Q}\rangle$ at $-z$ and at $z$. 
With $(\omega\chi)^2 = I$ \eqref{eq:Psi_symmetric} the relation is
\begin{equation}\label{eq:pairing_glued}
\langle\mathbf{Q}, \partial_u\mathbf{Q}\rangle\big|_{-z + i0}
= \Bigl[\langle\mathbf{Q}, \partial_u\mathbf{Q}\rangle
+ \mathbf{Q}^{\mathsf T}\chi\omega\chi\,(\partial_u\omega)\,
\chi\mathbf{Q}\Bigr]_{z + i0}\,,
\qquad z > 0\,.
\end{equation}
The matrix $\omega(y)$ tends to constants at $y \to \infty$ and $y \to 0$, so
for $z^2$ of order $g$ the last term is exponentially small in $g$. At every
order in $1/\sqrt{g}$ this leaves
\begin{equation}\label{eq:pairing_even}
\langle\mathbf{Q}, \partial_u\mathbf{Q}\rangle\big|_{-z + i0}
= \langle\mathbf{Q}, \partial_u\mathbf{Q}\rangle\big|_{z + i0}
= -\overline{\langle\mathbf{Q}, \partial_u\mathbf{Q}\rangle}\big|_{z + i0}\,,
\qquad z > 0\,.
\end{equation}
The residue at $z = -2\sqrt{2\pi g}$ is therefore equal to the one at
$z = 2\sqrt{2\pi g}$. For states that are not left-right symmetric, 
only the last expression, with complex 
conjugation, is correct, as derived in \texttt{lambda.tex}.

The left-hand side of \eqref{eq:pairing_even} is also the value at $z - i0$
\eqref{eq:Qparity_x}, so
$\langle\mathbf{Q}, \partial_u\mathbf{Q}\rangle$ is continuous across the
real axis. The only singularities other than $z = \pm 2\sqrt{2\pi g}$ are then
the branch points $z = 0$ and $z = \infty$. The four residues add to zero, and
with the two equal residues at $u = \infty$
\begin{equation}\label{eq:residue_x_one}
\sum_{z = 0, \infty}\operatorname{Res}\,\frac{u}{2g}\,
\frac{\langle \mathbf{Q}, d\mathbf{Q}\rangle}{2\pi i}
= -\frac{1}{4\pi g}\Bigl[\bar{\Delta}^2 - J^2
-\sum_{\alpha = 1, 2}\frac{q_\alpha(q_\alpha + 2)
-S_\alpha(S_\alpha - 2)}{2}\Bigr].
\end{equation}
We represent $\mathbf{Q}$ by iteratively 
integrating \eqref{eq:backwardODEq} 
from $y$ to $0$ with the boundary values
\eqref{eq:backward_ends}, so
\begin{equation}\label{eq:volterra_ordered_bose}
\mathbf{Q}(y) = \mathbf{q}(y) + \sum_{\nu \ge 1}
\int_{y > t_1 > \dots > t_\nu > 0}
\mathbf{q}(t_\nu)\prod_{s=1}^{\nu}
\Bigl(-\frac{\langle \mathbf{q}(t_s), \mathbf{q}(t_{s-1})\rangle}
{2\pi i\,(y - t_s)}\,dt_s\Bigr)\,, \qquad t_0 = y\,,
\end{equation}
where the lower endpoint $e^{-8\pi g}$ is replaced by $0$, up to exponentially
small terms.

The poles of $\langle\mathbf{Q}, d\mathbf{Q}\rangle$ at $z = 0$ are split
between the terms in \eqref{eq:volterra_ordered_bose}. The first,
$\langle\mathbf{q}, d\mathbf{q}\rangle/(2\pi i)$, has poles only at the $2L$
zeros $\pm z_*$ of $\tau_+$, with residue $-1$ \eqref{eq:currentpole}. The
terms with integrals cancel these poles and restore them at $z = 0$. On a
circle $1 \ll |z| \ll \sqrt{8\pi g}$ around all of them the sum of the
residues is the same, and it is carried by the first term, up to the terms
with integrals, which are small there. The same holds at $z = \infty$ on a
circle $\sqrt{8\pi g} \ll |z| \ll 8\pi g$. With the prefactor
\eqref{eq:w_v_rel}, the first term gives
\begin{equation}\label{eq:lead_current_roots}
\oint_{|z|} \frac{u}{2g}
\frac{\langle\mathbf{q},d\mathbf{q}\rangle}{2\pi i}
=-2L - \frac{1}{4\pi g}\sum_{z_{+,*}}\log y(z_{+,*})\,.
\end{equation}
On the second circle, around the zeros of $\tau_-$ at
$8\pi g/z = \pm z_{-,*}$, both $u$ and the one-form have the opposite sign,
and
\begin{equation}\label{eq:lead_current_roots-min}
\oint_{|8\pi g/z|} \frac{u}{2g}
\frac{\langle\mathbf{q},d\mathbf{q}\rangle}{2\pi i}
= -2L - \frac{1}{4\pi g}\sum_{z_{-,*}}\log y(z_{-,*})\,.
\end{equation}
The difference between $\mathbf{Q}$ and $\mathbf{q}$ is 
subleading, as shown in \eqref{eq:zeta3_residue} below, 
so plugging these residues in
\eqref{eq:residue_x_one}, and using that at leading order
$\log y_* = z_*^2$, the result is \eqref{eq:two_end_mean}. 
Recalling that the sums over the zeros are $-2c_{\pm,1}$ \eqref{eq:tau_c_expansion}, the
energies at order $\lambda^0$ are read from the curves of
Appendix~\ref{sec:organising}.

For the largest spin $S = 2L$ both
string polynomials are \eqref{eq:Hermite_PQD} with $\sigma = L$ and
$\kappa = 1$. With $c_1$ from \eqref{eq:c1_n0} the energy at fixed $J$
is~\cite{Basso:2011rs,Gromov:2011de,Beccaria:2012xm}
\begin{equation}\label{eq:mode1_q1}
\bar{\Delta}^2 = 2S\sqrt{\lambda} + J^2 + \frac{3S^2}{2} - S
+ \mathcal{O}(\lambda^{-1/2})\,,
\end{equation}
which at $J = 2$ was also found from closed string field
theory~\cite{Cho:2026kue}.
This is the leading Regge trajectory and we discuss it, 
including higher order corrections through $\lambda^{-7/2}$, in
Appendices~\ref{sec:detailed_coefficients} and~\ref{sec:regge_limit}.

For the smallest spin $S = 2$, with $q_{1,2} = 0$ and
$\tau_{1,L}$ of \eqref{eq:Pn_def} at both branch points, \eqref{eq:c1_n0} at
$\sigma = 1$, $\kappa = L$ and $\hat\jmath = 0$ gives
\begin{equation}\label{eq:Frolov_alln}
\bar{\Delta}^2 = 4L\sqrt{\lambda} + J^2 + 2L(3 - L)
+ \mathcal{O}(\lambda^{-1/2})\,,
\end{equation}
as conjectured in~\cite{Frolov:2012zv} for $L \le 4$. The values found from the
numerical spectrum in~\cite{Gromov:2023hzc} and proposed there as exact are all
reproduced by \eqref{eq:two_end_mean}. Higher order corrections are
in Appendix~\ref{sec:every_level} at order $\lambda^{-1/2}$ for every $L$,
and through order $\lambda^{-2}$ for all the states at $L \le 4$ and some of those
at $L = 5, \dots, 24$ in the ancillary data set.

What is left from the difference between $\mathbf{Q}$ and $\mathbf{q}$
is best organised by the number of integrals in 
\eqref{eq:volterra_ordered_bose}, each of which is of order $1/g$. 
Specifically
\begin{equation}\label{eq:pairing_first_order}
\langle\mathbf{Q}, \partial_u\mathbf{Q}\rangle
- \langle\mathbf{q}, \partial_u\mathbf{q}\rangle
= \partial_u\langle\mathbf{q}, \mathbf{Q}\rangle
+ 2\langle\mathbf{Q} - \mathbf{q}, \partial_u\mathbf{q}\rangle
+ \langle\mathbf{Q} - \mathbf{q},
\partial_u(\mathbf{Q} - \mathbf{q})\rangle\,.
\end{equation}
The last has two integrals and with $y\partial_y = \partial_u/(2\pi)$,
and $\langle\mathbf{q}, \mathbf{q}\rangle = 0$ 
the first two are
\begin{equation}
\begin{aligned}
\frac{y\partial_y\langle\mathbf{q}(y), \mathbf{Q}(y)\rangle}{2\pi i}
&= \int_0^y y\partial_y\biggl[\frac{1}{y - t_1}
\Bigl(\frac{\langle\mathbf{q}(t_1), \mathbf{q}(y)\rangle}{2\pi i}\Bigr)^2\biggr] dt_1
+ \dots\,, \\
\frac{2\langle\mathbf{Q} - \mathbf{q}, y\partial_y\mathbf{q}\rangle}{2\pi i}
&= -\int_0^y\frac{dt_1}{y - t_1}\,y\partial_y
\Bigl(\frac{\langle\mathbf{q}(t_1), \mathbf{q}(y)\rangle}{2\pi i}\Bigr)^2 + \dots\,.
\end{aligned}
\end{equation}
In the sum the derivatives of the square cancel, and ignoring 
the last term in \eqref{eq:pairing_first_order},
\begin{equation}\label{eq:resolvent_current_shift}
\frac{\langle\mathbf{Q}, y\partial_y\mathbf{Q}\rangle
- \langle\mathbf{q}, y\partial_y\mathbf{q}\rangle}{2\pi i}
= -\int_0^y\frac{y\,dt_1}{(y - t_1)^2}
\Bigl(\frac{\langle\mathbf{q}(t_1), \mathbf{q}(y)\rangle}{2\pi i}\Bigr)^2
+ \dots\,.
\end{equation}
To evaluate the integral we expand the square in powers of $\log(y/t_1)$
with \eqref{eq:Phi_pairing_Taylor},
\begin{equation}\label{eq:pairing_square}
\Bigl(\frac{\langle\mathbf{q}(t_1), \mathbf{q}(y)\rangle}{2\pi i}\Bigr)^2
= \Bigl[\log^2\frac{y}{t_1} - \frac{1}{2}\log^3\frac{y}{t_1}\,
y\partial_y + \dots\Bigr]
\Bigl(\frac{\langle\mathbf{q}, y\partial_y\mathbf{q}\rangle}{2\pi i}\Bigr)^2\,.
\end{equation}
Without the left-right symmetry the two pairings come from
$\mathbf{Q}_i$ and $\mathbf{Q}^i$ in \eqref{eq:backwardODEq}, and the square is
replaced by
\begin{equation}
-\frac{\langle\mathbf{q}(t_1), \mathbf{q}(y)\rangle\,
\langle\mathbf{q}(y), \mathbf{q}(t_1)\rangle}{(2\pi i)^2}\,.
\end{equation}
The expansion \eqref{eq:pairing_square} is the same at the orders shown, because the
terms with
$\langle\partial_y\mathbf{q}, \partial_y\mathbf{q}\rangle$ cancel between the two
pairings.
Each power of the logarithm integrates to a zeta value,
\begin{equation}\label{eq:double_pole_zeta}
\int_0^y\frac{y\,dt_1}{(y - t_1)^2}\,\log^k\frac{y}{t_1} = k!\,\zeta_k\,,
\end{equation}
and the right-hand side of \eqref{eq:resolvent_current_shift} is
\begin{equation}\label{eq:pairing_shift}
\bigl[-2\zeta_2 + 3\zeta_3\,y\partial_y + \dots\bigr]
\Bigl(\frac{\langle\mathbf{q}, y\partial_y\mathbf{q}\rangle}
{2\pi i}\Bigr)^2\,.
\end{equation}
At higher orders in perturbation theory, further nested 
integrals in \eqref{eq:volterra_ordered_bose} give multi-zeta 
values via
\begin{equation}\label{eq:ordered_bose_mzv}
\begin{gathered}
\int_{y > t_1 > \dots > t_\nu > 0} \prod_{s=1}^{\nu}
\frac{\log^{k_s}(t_{s-1}/t_s)\,dt_s}{y - t_s}
= \left(\prod_{s=1}^{\nu} k_s!\right)\zeta(k_1+1,\dots,k_\nu+1)\,, \\
\zeta(k_1,\dots,k_\nu) = \sum_{n_1>\cdots>n_\nu\ge 1}
\frac{1}{n_1^{k_1}\cdots n_\nu^{k_\nu}}\,, \qquad
\zeta_k = \zeta(k)\,.
\end{gathered}
\end{equation}
All the zeta values in the energies come from here.

Going back to the contour integrals, \eqref{eq:pairing_shift} adds to
\eqref{eq:lead_current_roots} its integral with $d\log y$ and the same
prefactor $u/2g$. The
$2L$ poles of residue $-1$ are inside the circle, so on it
$\langle\mathbf{q}, d\mathbf{q}\rangle/(2\pi i) = -L\,d\log z^2$. In terms of
$\log y$, $z^2 = 8\pi g\log y/(\log y + 8\pi g)$ \eqref{eq:w_v_rel}, and
\begin{equation}\label{eq:pairing_logy}
\frac{\langle\mathbf{q}, y\partial_y\mathbf{q}\rangle}{2\pi i}
= -L\Bigl[\frac{1}{\log y} - \frac{1}{\log y + 8\pi g}\Bigr]\,, \qquad
\frac{u}{2g} = \frac{\log y + (\log y + 8\pi g)}{8\pi g}\,.
\end{equation}
The circle goes twice around $\log y = 0$, and the two terms of
\eqref{eq:pairing_shift} give
\begin{equation}\label{eq:zeta3_residue}
\begin{aligned}
-2\zeta_2\oint\frac{u}{2g}\Bigl(\frac{\langle\mathbf{q}, y\partial_y\mathbf{q}\rangle}{2\pi i}\Bigr)^2
 \frac{d\log y}{2\pi i}
&= -2L^2\zeta_2\oint\Bigl[\frac{1}{\log^2 y}
- \frac{1}{(\log y + 8\pi g)^2}\Bigr]\frac{d\log y}{2\pi i} = 0\,, \\
3\zeta_3\oint\frac{u}{2g}\,y\partial_y\Bigl(\frac{\langle\mathbf{q}, y\partial_y\mathbf{q}\rangle}{2\pi i}\Bigr)^2
 \frac{d\log y}{2\pi i}
&= -\frac{3\zeta_3}{4\pi g}\oint \Bigl(\frac{\langle\mathbf{q}, y\partial_y\mathbf{q}\rangle}{2\pi i}\Bigr)^2
 \frac{d\log y}{2\pi i} \\
&= \frac{3L^2\zeta_3}{2\pi g}\oint
\frac{1}{\log y\,(\log y + 8\pi g)}\,\frac{d\log y}{2\pi i}
= \frac{3L^2\zeta_3}{8\pi^2 g^2}\,,
\end{aligned}
\end{equation}
where the second line is integrated by parts with
$y\partial_y(u/2g) = 1/(4\pi g)$, and only the product of the two terms of
\eqref{eq:pairing_logy} has a residue.

On the second circle the calculation is the same in the variable
$-8\pi g - \log y$. The corrections to \eqref{eq:pairing_logy} from the positions of the
zeros enter the first line of \eqref{eq:zeta3_residue} at order $g^{-2}$. Its
integrand is invariant under $\log y \to -8\pi g - \log y$ and regular at
$u = \infty$, so its integrals over the two circles add to zero. The same
holds for the terms with two integrals in \eqref{eq:volterra_ordered_bose},
which contain the third power of
$\langle\mathbf{q}, y\partial_y\mathbf{q}\rangle$ and no derivative.

Adding \eqref{eq:lead_current_roots}, \eqref{eq:lead_current_roots-min} and
twice the term with $\zeta_3$, equation \eqref{eq:residue_x_one} is then
\begin{equation}\label{eq:energy_poles}
\begin{aligned}
\bar{\Delta}^2 &= 4L\sqrt{\lambda} + J^2
+ \sum_{z_{+,*}}\log y(z_{+,*})
+ \sum_{z_{-,*}}\log y(z_{-,*}) \\
&\quad + \frac{1}{2}\sum_{\alpha = 1, 2}\bigl[q_\alpha(q_\alpha + 2)
- S_\alpha(S_\alpha - 2)\bigr]
- \frac{12L^2\zeta_3}{\sqrt{\lambda}} + \mathcal{O}(\lambda^{-1})\,.
\end{aligned}
\end{equation}
In fact, in all the cases we checked, the corrections to the energy 
enter in the same form, as a shift in the location of the zeros and 
with additional odd multiple zeta values.

\subsection{Perturbation theory at fixed \texorpdfstring{$\hat\jmath$}{j}}
\label{sec:perturbation}

We set up now a systematic perturbation theory to capture the 
shift in the location of the zeros, which is the other ingredient 
in extending \eqref{eq:energy_poles} to higher orders. In the 
expansion $\hat\delta^2$ and $\hat\jmath^2$ retain their 
asymptotic values and $z$ is kept finite. In particular the angular 
momentum scales as $J^2 = 8\pi g \hat\jmath^2$.

Beyond leading order $\hat\Delta$, $\tau_\pm$ and the numerators of $\aq$ and
$\ap$ are series in $1/g$. For every such quantity we write
\begin{equation}\label{eq:pole_side_series}
X = \sum_{j \ge 0} X^{(j)}\Bigl(\frac{1}{2\pi g}\Bigr)^j\,, \qquad
(\hat\Delta^2)^{(0)} = \hat\delta^2\,.
\end{equation}
The corrected
$\tau_\pm$ remain of degree $2L$ with leading coefficient $1$
and their coefficients $c_{\pm,1},\dots,\allowbreak c_{\pm,L}$ 
are expanded as in \eqref{eq:pole_side_series}.

At the zeros of $\tau$ the conditions are those of Appendix~\ref{sec:algorithm}
where the exponentials in \eqref{eq:NJ_ansatz} and \eqref
{eq:nP_ansatz} are replaced by their exact values written as 
powers of $x$ \eqref{eq:xDelta},
\begin{equation}\label{eq:Phi_finite_ansatz}
\begin{aligned}
\aq_{1,2}(z) &= \hat{\bB}_{1,2}\,x^{\frac{\bar{\Delta}}{2}}\,
\frac{N_{1,2}(z)}{\tau(z^2)}\,, \qquad
\ap_{1,2}(z) = \hat{\bA}_{1,2}\,x^{-\frac{J}{2}}\,
\frac{M_{1,2}(z)}{\tau(z^2)}\,.
\end{aligned}
\end{equation}
With the logarithmic derivative of $x^{\bar\Delta/2}$ given below
\eqref{eq:xDelta} and after multiplication by $(1 - z^2/(8\pi g))^2$, the
Laurent condition
\eqref{eq:finite_laurent} with $\log y$ from \eqref{eq:w_v_rel} is
\begin{equation}\label{eq:finite_laurent_poly}
\begin{aligned}
&2z\Bigl(1 - \frac{z^2}{8\pi g}\Bigr)^2\partial_z \tau(z^2)\,
\partial_z N_a(z)
- z\Bigl(1 - \frac{z^2}{8\pi g}\Bigr)^2\partial_z^2 \tau(z^2)\,N_a(z) \\
&\quad + \Bigl[2z\hat\Delta\Bigl(1 - \frac{z^2}{8\pi g}\Bigr) + 2z^2 + 1
+ \frac{z^2}{4\pi g} - \frac{3z^4}{(8\pi g)^2}\Bigr]\partial_z \tau(z^2)\,
N_a(z) \equiv 0 \pmod{\tau(z^2)}
\end{aligned}
\end{equation}
for $a = 1, 2$, and reduces to \eqref{eq:TN_poly_z} at $g = \infty$. For $M_{1,2}$ the
exponent $\hat\Delta$ is replaced by $-\hat\jmath$ and $2z^2$ by $-2z^2$.
Without left-right symmetry the function $C(z)$ appears in both as in
\eqref{eq:TN_poly_z}, and is corrected as well. The other condition is the residue $-1$ of
$\langle\aq, \partial_z\aq\rangle/(2\pi i)$ at each zero \eqref{eq:currentpole},
\begin{equation}\label{eq:finite_current_modD2}
\tau(z^2)^2\left(\frac{\langle \aq(z), \partial_z\aq(z)\rangle}{2\pi i}
+ \frac{\partial_z \tau(z^2)}{\tau(z^2)}\right) \equiv 0
\pmod{\tau(z^2)^2}\,,
\end{equation}
and the same for $\ap$.

In perturbation theory, the numerators $N$ and $M$ gain higher powers 
of $z$ at each order in $1/g$ and the conditions 
\eqref{eq:finite_laurent_poly} and \eqref{eq:finite_current_modD2} do
not fix the degrees of $N$ and $M$ and their higher coefficients.
Fixing those requires tracking the solutions between the two 
branch points, as encoded in $\mathbf{Q}$ and $\mathbf{P}$.

A simple way to see how $N_\pm$ interact is when $\tau_+=\tau_-$ 
and the relations follow from a symmetry.
The map
$z \to 8\pi g/z$ exchanges the two branch points and maps the component
$x^{-\bar\Delta/2}\mathbf{Q}_1$ to itself up to a sign. At each order in
$1/g$ we expand $x^{-\bar\Delta/2}\mathbf{Q}_1$ at large $z$, in the region
$1 \ll |z| \ll \sqrt{8\pi g}$ away from the zeros and from $u = \infty$.
Every term then has an image,
\begin{equation}\label{eq:image_terms}
\frac{z^{-k}}{(8\pi g)^n} \quad\longleftrightarrow\quad
\pm\frac{z^k}{(8\pi g)^{n + k}}\,,
\end{equation}
with the same coefficient and one sign common to all the terms. A term that
decays as $z^{-k}$ at order $g^{-n}$ thus gives the term that grows as $z^k$
at order $g^{-n-k}$.

When the two halves differ, a similar relation requires studying the 
analytical properties of $\mathbf{Q}$ and $\mathbf{P}$. 
The functions $x^{-\bar\Delta/2}\mathbf{Q}_{1,2}$ have the powers
\begin{equation}\label{eq:pair_powers}
z \to 0:\ z^{\mp\sigma_{+,1}}\,, \qquad
z \to \infty:\ z^{\pm\sigma_{-,1}}\,, \qquad
z^2 \to 8\pi g:\ \Bigl(1 - \frac{z^2}{8\pi g}\Bigr)^{\frac{1 \pm (S_1 - 1)}{2}}\,.
\end{equation}
Up to corrections of relative order $1/g$ at fixed $z^2/8\pi g$, 
the Wronskian of the
two functions in $\log z$ is a constant, and the equation with these powers is
\begin{equation}\label{eq:between_ends}
\begin{aligned}
\biggl[(z\partial_z)^2 - \sigma_{+,1}^2
&- (\sigma_{+,1}^2 - \sigma_{-,1}^2)\,\frac{z^2}{8\pi g - z^2}
- S_1(S_1 - 2)\,\frac{8\pi g\,z^2}{(8\pi g - z^2)^2}\biggr]
x^{-\frac{\bar\Delta}{2}}\mathbf{Q}_{1,2} = 0\,.
\end{aligned}
\end{equation}
This is a hypergeometric equation and 
the solution with the upper signs in \eqref{eq:pair_powers} is
\begin{equation}\label{eq:between_solution}
x^{-\frac{\bar\Delta}{2}}\mathbf{Q}_1 \propto
z^{-\sigma_{+,1}}\Bigl(1 - \frac{z^2}{8\pi g}\Bigr)^{\frac{S_1}{2}}
\sum_{k=0}^{m}\frac{(-m)_k\,(m + S_1 - \sigma_{+,1})_k}
{(1 - \sigma_{+,1})_k\,k!}\Bigl(\frac{z^2}{8\pi g}\Bigr)^k\,,
\end{equation}
where $m = (\sigma_{+,1} + \sigma_{-,1} - S_1)/2$ and
$(a)_k = a(a + 1)\cdots(a + k - 1)$. The spins \eqref{eq:spin_rule}
make $m$ a non-negative integer smaller than $\sigma_{+,1}$, so the
series terminates. The expansion of
\eqref{eq:between_solution} at small $z^2/(8\pi g)$ gives the growing terms
of $N_1$, with one more power of $z^2$ at each order in $1/g$.
For $\mathbf{Q}_{3,4}$ the index $1$ is replaced by $2$, and for $\mathbf{P}$
the numbers $\kappa_{\pm,\alpha}$ and $q_\alpha + 2$ replace
$\sigma_{\pm,\alpha}$ and $S_\alpha$. At higher orders the Wronskian and the
term without derivatives are corrected by polynomials in $z$ and $1/z$,
since the powers at $z^2 = 8\pi g$ do not change, and by terms with a pole
at $z^2 = 8\pi g$, which are derived in \texttt{taus.tex}.

The higher powers enter the conditions on $N$ and $\tau$ 
\eqref{eq:finite_laurent_poly} and \eqref{eq:finite_current_modD2}, 
as do the terms of the relation \eqref{eq:image_terms} when $\tau_+=\tau_-$. 
These are linear relations that are easy to implement iteratively 
and find $\tau$ to higher orders, and through it the corrections 
to the energy due to the location of poles. 
Note that the map between $\mathbf Q$ and $\tau$ passes through 
$\mathbf q$ using \eqref{eq:volterra_ordered_bose}, so the corrections
to the location of the poles also include zeta values.
We provide the details for the Konishi operator in the next subsection.

\subsection{The Konishi operator}
\label{sec:konishi}

The Konishi operator is the state with $L = 1$ and $J = 2$. We solve the
equations of Appendix~\ref{sec:perturbation} at $L = 1$ first at fixed
$\hat\jmath$ and then expand it at fixed $J$. At leading order the 
string polynomial at both branch
points is $\tau = z^2 - 1 - \hat\jmath^2$, with $N_1 = z - \hat\delta$ and
$\hat\delta^2 = 2 + \hat\jmath^2$ \eqref{eq:n1_kR}. The energy
\eqref{eq:two_end_mean} is
\begin{equation}\label{eq:Konishi_first}
\bar{\Delta}^2 = 4\sqrt{\lambda} + J^2 + 4 + 4\hat\jmath^2
+ \mathcal{O}(\lambda^{-1/2})\,, \qquad
\hat\Delta^2 = 2 + \hat\jmath^2 + \frac{1 + \hat\jmath^2}{2\pi g}
+ \mathcal{O}(g^{-2})\,.
\end{equation}
This expression for $\hat\Delta$ fixes the first correction 
to $\tau$ via $\aq_1$ alone.

The correction requires the next term of $N_1$, which comes from
$\mathbf{Q}_1$ between the branch points. Here $\sigma_\pm = 1$ and $S = 2$, so the
solution \eqref{eq:between_solution} with $m=0$ is
\begin{equation}\label{eq:n1_outer}
x^{-\frac{\bar\Delta}{2}}\mathbf{Q}_1 
\propto \frac{1}{z}\Bigl(1 - \frac{z^2}{8\pi g}\Bigr)\,.
\end{equation}

At every order $x^{-\bar\Delta/2}\mathbf{Q}_1$ has the same powers at $z^2 =
8\pi g$, so its ratio to \eqref{eq:n1_outer} is singular only at $z = 0$ and $z
= \infty$. Here $\tau_+ = \tau_-$ (and likewise their $N$'s), so the ratio is
invariant under $z \to 8\pi g/z$, which exchanges them. At large $z$ the leading
solution is
\begin{equation}
\frac{N_1(z)}{\tau(z^2)} = \frac{1}{z}\Bigl(1 - \frac{\hat\delta}{z}
+ \mathcal{O}(z^{-2})\Bigr)\,.
\end{equation}
The first correction to the ratio is therefore the term $-\hat\delta/z$ and
its image \eqref{eq:image_terms}. Together with \eqref{eq:n1_outer}
\begin{equation}\label{eq:konishi_growth}
\begin{aligned}
x^{-\frac{\bar\Delta}{2}}\mathbf{Q}_1
&\propto \frac{1}{z}\Bigl(1 - \frac{z^2}{8\pi g}\Bigr)
\Bigl(1 - \frac{\hat\delta}{z} - \frac{\hat\delta z}{8\pi g} + \dots\Bigr)
= \frac{1}{z}\Bigl(1 - \frac{\hat\delta}{z} - \frac{z^2}{8\pi g}
+ \dots\Bigr)\,.
\end{aligned}
\end{equation}
The difference between $\mathbf{Q}_1$ and $\mathbf{q}_1$ 
is of relative order $z^{-2}$ \eqref{eq:Phi_aQ_zeta2} 
and does not affect the terms written here. 
Multiplying by $\tau$ gives the numerator and 
normalising the coefficient of $z$ to $1$ yields
\begin{equation}\label{eq:N_first}
N_1(z) = N_1(0) + z - \frac{z^3}{8\pi g} + \mathcal{O}(g^{-2})\,.
\end{equation}

The Laurent condition \eqref{eq:finite_laurent_poly} with $\tau = z^2 - z_*^2$
is
\begin{equation}\label{eq:n1_laurent_g}
1 - \frac{3z^2}{8\pi g} + N_1(z)\Bigl[
\hat\Delta\Bigl(1 + \frac{z^2}{8\pi g}\Bigr)
+ z\Bigl(1 + \frac{1 + z^2}{4\pi g}\Bigr)\Bigr]
= \mathcal{O}(g^{-2})
\end{equation}
at $z = \pm z_*$. The odd and even parts in $z$ vanish separately and give, up
to terms of order $g^{-2}$,
\begin{equation}\label{eq:n1_root_eq}
N_1(0) = -\hat\Delta\Bigl(1 - \frac{1 + z_*^2}{4\pi g}\Bigr)\,, \qquad
\hat\Delta^2 = 1 + z_*^2 + \frac{1 + z_*^2 + z_*^4}{4\pi g}\,.
\end{equation}
With $\hat\Delta^2$ from \eqref{eq:Konishi_first} the second equation is solved
by
\begin{equation}\label{eq:konishi_root_jhat}
z_*^2 = 1 + \hat\jmath^2 - \frac{1 + \hat\jmath^2 + \hat\jmath^4}{4\pi g}\,,
\qquad
\log y_* = z_*^2 + \frac{z_*^4}{8\pi g}
= 1 + \hat\jmath^2 - \frac{1 + \hat\jmath^4}{8\pi g}\,.
\end{equation}

The energy \eqref{eq:energy_poles} contains four times $\log y_*$, two from
each branch point, so
\begin{equation}\label{eq:konishi_jhat_first}
\bar{\Delta}^2 = 4\sqrt{\lambda} + J^2 + 4 + 4\hat\jmath^2
- \frac{2 + 2\hat\jmath^4 + 12\zeta_3}{\sqrt{\lambda}}
+ \mathcal{O}(\lambda^{-1})\,.
\end{equation}
The solution of the linear equations at the next order adds to it
\begin{equation}\label{eq:konishi_jhat_second}
\frac{1}{\lambda}\Bigl[4 + 6\hat\jmath^2 + 2\hat\jmath^6
+ 12(1 + 2\hat\jmath^2)\zeta_3 + 30(1 + \hat\jmath^2)\zeta_5\Bigr]\,.
\end{equation}

For operators of finite $J$, one simply expands the above 
at $\hat\jmath \to 0$. In the case of the Konishi with
$L = 1$, the string polynomial starts at $\tau^{(0)}=z^2-1$ 
with $c_1=-1$ which gets corrections in powers of
\begin{equation}\label{eq:jhat_fixed_J}
\hat\jmath^2 = \frac{J^2}{8\pi g}\,.
\end{equation}
The next corrections are
\begin{align}
\label{eq:Delta12_arbJ}
(\hat\Delta^2)^{(1)} &= \frac{J^2 + 4}{4}\,, &
\tau^{(1)} &= -\frac{J^2 - 2}{4}\,, \\
\label{eq:Delta_second_third}
(\hat\Delta^2)^{(2)} &= \frac{J^2 - 1 - 6\zeta_3}{4}\,, &
\tau^{(2)} &= \frac{2J^2 - 7}{16}\,, \\
\label{eq:tau_third}
(\hat\Delta^2)^{(3)} &= \frac{2 + 6\zeta_3 + 15\zeta_5}{8}\,, &
\tau^{(3)} &= \frac{2J^4 - 11J^2 + 30 - 4(3J^2 - 4)\zeta_3}{64}\,.
\end{align}
The energy comes from expanding \eqref{eq:konishi_jhat_first} 
and \eqref{eq:konishi_jhat_second} to give
\begin{equation}\label{eq:Konishi_Delta2_J}
\bar{\Delta}^2 = 4\sqrt{\lambda} + J^2 + 4
+ \frac{2(J^2 - 1 - 6\zeta_3)}{\sqrt{\lambda}}
+ \frac{2(2 + 6\zeta_3 + 15\zeta_5)}{\lambda}
+ \mathcal{O}(\lambda^{-3/2})\,.
\end{equation}

At $J = 2$, with $\bar{\Delta} = \Delta + 2$ and one more order, the dimension of
the Konishi operator is
\begin{equation}\label{eq:Konishi_dimension}
\begin{aligned}
\Delta &= 2\lambda^{1/4} - 2 + \frac{2}{\lambda^{1/4}}
+ \frac{1/2 - 3\zeta_3}{\lambda^{3/4}}
+ \frac{1/2 + 6\zeta_3 + 15\zeta_5/2}{\lambda^{5/4}} \\
&\quad - \frac{1}{\lambda^{7/4}}\Bigl(\frac{27}{16} - \frac{\zeta_3}{4}
+ 40\zeta_5 + \frac{81}{4}\zeta_3^2+ \frac{315}{16}\zeta_7\Bigr)
+ \mathcal{O}(\lambda^{-9/4})\,.
\end{aligned}
\end{equation}
The orders written contain only odd zeta values and their products. The first five
terms agree with~\cite{Roiban:2009aa,Gromov:2011de,Roiban:2011fe,Vallilo:2011fj,%
Gromov:2011bz,Basso:2011rs,Gromov:2014bva}. The last one agrees with the numerical
solution of the quantum spectral
curve~\cite{Hegedus:2016eop,Gromov:2023hzc} and with the analytic conjecture
of~\cite{Ekhammar:2024rfj}. The orders through $\lambda^{-19/4}$ are
in \eqref{eq:Konishi_exact}, and Figure~\ref{fig:sl2_spectrum_egr} compares the
series with the numerical solution at finite coupling.

\subsection{The curves at level two}
\label{sec:splitting}

Level two is the first with several states of the same charges. 
The three string polynomials
\eqref{eq:tau2_j} have the values of $c_1$
\begin{equation}\label{eq:c1_values_two}
(\sigma, \kappa) = (1, 1):\ -1 - \frac{\hat\jmath^2}{2}\,, \qquad
(1, 2):\ -1 - 2\hat\jmath^2\,, \qquad
(2, 1):\ -7 - 2\hat\jmath^2\,.
\end{equation}
The nine pairings decompose into irreducible representations 
of $SO(4)\times SO(4)$ with $2\leq S_1,S_2\leq4$ and 
$0\leq q_1,q_2\leq 2$, and a total of 
$15$ representations as in \eqref{eq:spin_rule}.
Those are shown in the first columns of 
Table~\ref{tab:level_two}, omitting 
$+\leftrightarrow-$ copies. 

The first correction to each string polynomial is the 
solution of the linear equations of Appendix~\ref{sec:perturbation}, 
derived in \texttt{taus.tex} and included to higher orders in the 
ancillary notebooks. The subsequent columns are the corrections 
to the energy at order $\lambda^0$ and $\lambda^{-1/2}$.

\begin{table}[htbp]
\centering
\renewcommand{\arraystretch}{1.25}
\begin{tabular}{@{}ccccll@{}}
\toprule
$(\sigma_+, \kappa_+)$, $(\sigma_-, \kappa_-)$ & $S_1, S_2$ & $q_1, q_2$
& $J \ge$ & $\mathcal{E}^{(0)}$ & $2\mathcal{E}^{(1)}$ \\
\midrule
$(1, 1)$, $(1, 1)$ & $2, 2$ & $0, 0$ & $4$
& $4 + 2\hat\jmath^2$ & $-5 - \hat\jmath^4/4 - 48\zeta_3$ \\
$(1, 2)$, $(1, 2)$ & $2, 2$ & $0, 0$ & $2$
& $4 + 8\hat\jmath^2$ & $-11 + 24\hat\jmath^2 - 4\hat\jmath^4 - 48\zeta_3$ \\
$(2, 1)$, $(2, 1)$ & $2, 2$ & $0, 0$ & $2$
& $28 + 8\hat\jmath^2$ & $-59 - 24\hat\jmath^2 - 4\hat\jmath^4 - 48\zeta_3$ \\
\midrule
$(1, 2)$, $(1, 2)$ & $2, 2$ & $0, 2$ & $3$
& $8 + 8\hat\jmath^2$ & $-7 + 16\hat\jmath^2 - 4\hat\jmath^4 - 48\zeta_3$ \\
$(1, 2)$, $(1, 2)$ & $2, 2$ & $2, 2$ & $4$
& $12 + 8\hat\jmath^2$ & $-3 + 8\hat\jmath^2 - 4\hat\jmath^4 - 48\zeta_3$ \\
$(1, 2)$, $(1, 1)$ & $2, 2$ & $1, 1$ & $3$, $4$
& $7 + 5\hat\jmath^2$ & $-19/2 + 3\hat\jmath^2 - 17\hat\jmath^4/8 - 48\zeta_3$ \\
$(2, 1)$, $(1, 1)$ & $3, 3$ & $0, 0$ & $3$
& $13 + 5\hat\jmath^2$ & $-23 - 15\hat\jmath^2/2 - 17\hat\jmath^4/8 - 48\zeta_3$ \\
$(2, 1)$, $(1, 2)$ & $3, 3$ & $1, 1$ & $3$
& $16 + 8\hat\jmath^2$ & $-17 - 4\hat\jmath^4 - 48\zeta_3$ \\
$(2, 1)$, $(2, 1)$ & $2, 4$ & $0, 0$ & $2$
& $24 + 8\hat\jmath^2$ & $-39 - 16\hat\jmath^2 - 4\hat\jmath^4 - 48\zeta_3$ \\
$(2, 1)$, $(2, 1)$ & $4, 4$ & $0, 0$ & $2$
& $20 + 8\hat\jmath^2$ & $-19 - 8\hat\jmath^2 - 4\hat\jmath^4 - 48\zeta_3$ \\
\bottomrule
\end{tabular}
\caption{The states at level two, with the first two coefficients of
$\mathcal{E}$ \eqref{eq:calE} in the expansion \eqref{eq:pole_side_series} at
fixed $\hat\jmath$. The factor $2$ makes the last column the coefficient of
$\lambda^{-1/2}$. The column $J \ge$
is the smallest $J$ of the states, which is derived in \texttt{taus.tex}. For
$(1, 2)$, $(1, 1)$ the antisymmetric combination of the two orders of the string
polynomials starts at $J = 3$ and the symmetric one at $J = 4$. The
exchanges of $S_1$ with $S_2$ and of $q_1$ with $q_2$, and of the two branch points,
give further states with the same energies.}
\label{tab:level_two}
\end{table}

Each of the chiral halves has a string polynomial, decoupled at 
leading order and described by the curve
$P_\pm(c_{\pm,1}, \hat\jmath^2)$ with $c_{\pm,1}$ in 
\eqref{eq:tau2_j}
\begin{equation}\label{eq:c1_level_two}
P_\pm(c_{\pm,1}, \hat\jmath^2)
=\Bigl(c_{\pm,1} + 1 + \frac{\hat\jmath^2}{2}\Bigr)
\bigl(c_{\pm,1} + 1 + 2\hat\jmath^2\bigr)
\bigl(c_{\pm,1} + 7 + 2\hat\jmath^2\bigr) = 0\,.
\end{equation}

To describe the states, one can take the pair of curves 
in the space of $c_{+,1}$, $c_{-,1}$ and $\hat\jmath^2$, and the two
equations give nine lines, one for each factor of $P_+$ 
and each factor of $P_-$.


Fixing the charges selects some of the nine lines. A factor of $P_+$ with a
different factor of $P_-$ has charges that are shared only with the line in
which the two branch points are exchanged, and the two lines have the same
energy. The charges $S_{1,2} = 2$ and $q_{1,2} = 0$ are the smallest in
\eqref{eq:spin_rule} and require $\sigma_+ = \sigma_-$ and
$\kappa_+ = \kappa_-$, which is the same factor in $P_+$ and $P_-$. These are
the three lines with $c_{+,1} = c_{-,1}$ and the first three 
rows of Table~\ref{tab:level_two}. On them \eqref{eq:two_end_mean} is
$\mathcal{E} = -4c_{\pm,1}$, and
\eqref{eq:c1_level_two} becomes
\begin{equation}\label{eq:n2_node}
\bigl(\mathcal{E} - 4 - 2\hat\jmath^2\bigr)
\bigl(\mathcal{E} - 4 - 8\hat\jmath^2\bigr)
\bigl(\mathcal{E} - 28 - 8\hat\jmath^2\bigr) = 0\,.
\end{equation}
This is the curve of these states over the $\hat\jmath^2$ plane, and two of its
sheets cross at $\hat\jmath = 0$. The first corrections
in Table~\ref{tab:level_two} are regular there. At the next order the linear
equations around each sheet give the terms
\begin{equation}\label{eq:n2_second_order}
\begin{aligned}
(1, 1):&\quad \frac{1}{\lambda}\Bigl[\frac{\hat\jmath^6}{16}
+ \frac{15\hat\jmath^2}{4} + 5 - \frac{12}{\hat\jmath^2}
- \frac{12}{\hat\jmath^2 + 4}
+ 24(\hat\jmath^2 + 1)\zeta_3 + 120(\hat\jmath^2 + 2)\zeta_5\Bigr]\,, \\
(1, 2):&\quad \frac{1}{\lambda}\Bigl[4\hat\jmath^6 - 48\hat\jmath^4
+ 99\hat\jmath^2 - 4 + \frac{12}{\hat\jmath^2}
+ 24(4\hat\jmath^2 + 1)\zeta_3 + 120(\hat\jmath^2 + 2)\zeta_5\Bigr]\,, \\
(2, 1):&\quad \frac{1}{\lambda}\Bigl[4\hat\jmath^6 + 48\hat\jmath^4
+ 243\hat\jmath^2 + 404 + \frac{12}{\hat\jmath^2 + 4}
+ 24(4\hat\jmath^2 + 7)\zeta_3 + 120(\hat\jmath^2 + 2)\zeta_5\Bigr]
\end{aligned}
\end{equation}
in $\bar\Delta^2$. The terms with zeta values have no poles.

The poles arise because the string polynomials $(1, 1)$ and $(1, 2)$
\eqref{eq:tau2_j} become equal to $\tau_{1,2}$ \eqref{eq:Pn_def} at
$\hat\jmath = 0$ and leave this point with different derivatives,
\begin{equation}\label{eq:n2_derivatives}
\frac{\partial\tau}{\partial\hat\jmath^2}\Big|_{(1, 2)}
- \frac{\partial\tau}{\partial\hat\jmath^2}\Big|_{(1, 1)}
= \bigl(-2z^2 + 3\bigr) - \Bigl(-\frac{z^2}{2} + \frac{1}{4}\Bigr)
= -\frac{3}{2}\Bigl(z^2 - \frac{11}{6}\Bigr)\,.
\end{equation}
Both string polynomials satisfy the equations at every $\hat\jmath$, so at
$\hat\jmath = 0$ the matrix of the linear equations has a null vector
in which $\tau$ changes by
\begin{equation}\label{eq:lin_dP}
\delta\tau_{1,2}(z^2) = z^2 - \frac{11}{6}\,.
\end{equation}
Close to $\hat\jmath = 0$ the coefficient of this null vector in the correction
is
an inhomogeneous term divided by $\hat\jmath^2$. The factor $1/\hat\jmath^2$ is the energy
denominator of perturbation theory for two levels that cross. In the same way
$(1, 1)$ and $(2, 1)$ have the same string polynomial \eqref{eq:tau2_j} at
$\hat\delta = 0$, where $\hat\jmath^2 = -4$, and opposite poles there.

 With the
corrections of Table~\ref{tab:level_two} and \eqref{eq:n2_second_order}, and
without the zeta values, the product of the three factors of
\eqref{eq:n2_node} becomes
\begin{align}\label{eq:n2_sum}
&\bigl(\mathcal{E} - 4 - 2\hat\jmath^2\bigr)
\bigl(\mathcal{E} - 4 - 8\hat\jmath^2\bigr)
\bigl(\mathcal{E} - 28 - 8\hat\jmath^2\bigr) 
\nonumber\\
&+ \frac{1}{\sqrt\lambda}\Bigl[\Bigl(\frac{33\hat\jmath^4}{4} + 75\Bigr)
\mathcal{E}^2
- 12\bigl(7\hat\jmath^6 + 14\hat\jmath^4 + 17\hat\jmath^2 + 82\bigr)\mathcal{E}
+ 36\bigl(4\hat\jmath^8 + 16\hat\jmath^6 + 23\hat\jmath^4 + 64\hat\jmath^2
+ 76\bigr)\Bigr]
\nonumber\\
&- \frac{1}{\lambda}\Bigl[\Bigl(\frac{129\hat\jmath^6}{16}
+ \frac{1383\hat\jmath^2}{4} + 405\Bigr)\mathcal{E}^2
- \Bigl(99\hat\jmath^8 + 162\hat\jmath^6 + \frac{4179\hat\jmath^4}{2}
+ 8160\hat\jmath^2 + 4119\Bigr)\mathcal{E}
\nonumber\\
&\qquad\quad + 180\hat\jmath^{10} + 624\hat\jmath^8 + 3651\hat\jmath^6
+ 18792\hat\jmath^4 + 27942\hat\jmath^2 + 9588\Bigr]
= \mathcal{O}(\lambda^{-3/2})\,.
\end{align}
All the poles cancel and the coefficients are polynomials in $\hat\jmath^2$.
The same holds with the zeta values. The curve is deformed smoothly,
and only the expansion of its separate sheets is singular.

The same holds for the other charges at $L \le 3$. None of the curves has a pole
at $\hat\jmath = 0$, and poles at $\hat\delta = 0$ remain only when both $S_1
\ne S_2$ and $q_1 \ne q_2$.

\subsubsection{Two states at fixed \texorpdfstring{$J$}{J}}
\label{sec:fixed_J}

Light string states have finite $J$, so $\hat\jmath^2 = J^2/(8\pi g)$
approaches the crossing at large $g$, where the expansion at fixed
$\hat\jmath$ is singular. The poles are then not small,
\begin{equation}\label{eq:pole_resum}
\frac{1}{\lambda^{(k+1)/2}\,\hat\jmath^{2k}}
= \frac{2^k}{\sqrt{\lambda}\,J^{2k}}\,,
\end{equation}
and all orders in the expansion around one sheet contribute to the 
energy at order $\lambda^{-1/2}$.

The coefficients of the curve \eqref{eq:n2_sum} are regular through 
order $1/\lambda$ (and we checked that also at higher orders). Fixing $J$ and 
expanding in $\lambda^{-1/2}$, the first two terms vanish and beyond 
that we keep terms of order $\lambda^{-1}$ and $\lambda^{-1/2}$ 
to find
\begin{equation}\label{eq:n2_conic}
\Bigl[(\mathcal{E} - 4)^2
- \frac{5J^2 - 16}{\sqrt\lambda}\,(\mathcal{E} - 4)
+ \frac{4J^4 - 31J^2 - 17}{\lambda}\Bigr]
\Bigl[\mathcal{E} - 28 - \frac{4J^2 - 59}{\sqrt\lambda}\Bigr] = 0\,.
\end{equation}
The roots of the first factor are the two energies that cross, without
$\zeta_3$, and the second factor is the third state, which stays apart.

In terms of $J^2$ and $\mathcal{E}$ the first bracket is a hyperbola 
that replaces the first two lines of \eqref{eq:n2_node} that cross at
$\hat\jmath = 0$, and at large $J$ its branches have the slopes of the lines, as
shown on the right of Figure~\ref{fig:level_two_main}. Solving \eqref{eq:n2_conic} and restoring
$\zeta_3$ from \eqref{eq:energy_poles} gives
\begin{equation}\label{eq:n2_Tpm_roots}
\bar{\Delta}^2_\pm = 8\sqrt{\lambda} + J^2 + 4
+ \frac{1}{\sqrt{\lambda}}\left(
\frac{5J^2 - 16 \pm 3\sqrt{J^4 - 4J^2 + 36}}{2} - 48\zeta_3\right)
+ \mathcal{O}(\lambda^{-1})\,,
\end{equation}
in agreement with~\cite{Ekhammar:2024rfj}. The same energies follow 
by working directly at finite $J$ 
in Appendix~\ref{sec:every_level}. The two energies are
different for
all real $J$. They are equal at the branch points
\begin{equation}\label{eq:n2_discriminant}
J^2 = 2 \pm 4\sqrt{2}\,i\,,
\end{equation}
and a path in the $J^2$ plane around one of them exchanges the two states. At
leading order the string polynomials $(1, 1)$ and $(1, 2)$ are on separate
curves, and at finite $g$ the two states are on two sheets of the same
one.

The two states are on the first and second rows of 
Table~\ref{tab:level_two}. The first has the lower sign in 
\eqref{eq:n2_Tpm_roots} and exists only for $J\geq4$. The second has 
the upper sign and exists for all $J\geq2$.
Its coefficients of $\lambda^{-1/2}$ are
\begin{equation}\label{eq:n2_low_J}
11 - 48\zeta_3 \quad (J = 2)\,, \qquad 28 - 48\zeta_3 \quad (J = 3)\,,
\end{equation}
in agreement with the numerical dimensions of~\cite{Gromov:2023hzc}.
At large $J$ the lower sign is the sheet $(1, 1)$,
\begin{equation}\label{eq:n2_GV_diff}
\frac{5J^2 - 16 - 3\sqrt{J^4 - 4J^2 + 36}}{2} - 48\zeta_3
= J^2 - 5 - 48\zeta_3 - \frac{24}{J^2} + \mathcal{O}(J^{-4})\,.
\end{equation}
Here $-24/J^2$ is the pole $-12/\hat\jmath^2$ of \eqref{eq:n2_second_order} and the 
terms without the inverse power of $J^2$ are the values
in~\cite{Gromov:2011bz,Frolov:2012zv}, where the coefficient was assumed to be a
polynomial in $J^2$. It was already noted in~\cite{Gromov:2011bz,Gromov:2014bva}
that this assumption is not consistent for mode numbers above one.

The same conclusions are reached from traditional degenerate 
perturbation theory in the next subsection.

\subsection{The states with \texorpdfstring{$S = 2$}{S = 2} at every level}
\label{sec:every_level}

At level $L$ the string polynomials with $\sigma = 1$ and $\kappa = 1,
\dots, L$ are all equal to $\tau_{1,L}$ \eqref{eq:Pn_def} at $\hat\jmath = 0$. With
$S = 2$ and $q_{1,2} = 0$ they give $L$ sheets that cross there, and at fixed
$J$ the energies \eqref{eq:Frolov_alln} are equal at order $\lambda^0$.

The $L$ string polynomials leave $\hat\jmath = 0$ with different derivatives.
As at level two \eqref{eq:n2_derivatives}, the differences are multiples of one
polynomial $\delta\tau_{1,L}$ of degree $L - 1$ in $z^2$ with leading coefficient
$1$,
\begin{equation}\label{eq:tauL_derivatives}
\frac{\partial\tau}{\partial\hat\jmath^2}\Big|_{\kappa}
- \frac{\partial\tau}{\partial\hat\jmath^2}\Big|_{\kappa'}
= \Bigl(\frac{\partial c_1}{\partial\hat\jmath^2}\Big|_{\kappa}
- \frac{\partial c_1}{\partial\hat\jmath^2}\Big|_{\kappa'}\Bigr)\,
\delta\tau_{1,L}(z^2)\,,
\end{equation}
with all the derivatives at $\hat\jmath = 0$, 
where
\begin{equation}\label{eq:delta_tau_L}
\begin{aligned}
\delta\tau_{1,L} = \frac{2}{9L(L - 1)}\Bigl[&\bigl((4L - 3)z^2 - 2L + 3\bigr)h_L^2
+ 2(2L - 3)\,z\,h_L\,\partial_zh_L \\
&- \bigl((4L - 3)z^2 + (L - 1)(8L - 3)\bigr)\tau_{1,L}\Bigr]\,,
\end{aligned}
\end{equation}
with $h_L$ and $\tau_{1,L}$ in \eqref{eq:hn_def} and \eqref{eq:Pn_def}. At $L = 2$
it is \eqref{eq:lin_dP}, and this was checked for $L\leq8$. All $L$ string polynomials
satisfy the equations of Appendix~\ref{sec:algorithm} at every $\hat\jmath$,
so $\delta\tau_{1,L}$ is the change of $\tau$ in a null vector of the equations
linearised around $\tau_{1,L}$. The Hermite string polynomials 
$\tau_{L,1}$ \eqref{eq:Hermite_PQD} have no such null
vector \eqref{eq:lin_shift}.

The states with $S = 2$ and $q_{1,2} = 0$ have the same string polynomial at
both branch points, and at order $\lambda^0$ their energy is $\mathcal{E} =
-4c_1$ \eqref{eq:two_end_mean}. The $L$ sheets are therefore
\begin{equation}\label{eq:S2_lines}
\mathcal{E} = 2L(3 - L)
- 4\,\frac{\partial c_1}{\partial\hat\jmath^2}\Big|_{\hat\jmath = 0}\,
\hat\jmath^2 + \mathcal{O}(\hat\jmath^4)\,,
\end{equation}
which at $L = 2$ are the first two factors of \eqref{eq:n2_node}. The
corrections at fixed $\hat\jmath$ to each sheet contain the null vector with a
coefficient that has a pole at $\hat\jmath = 0$, as in
\eqref{eq:n2_second_order}.

At fixed $J$ the term $\hat\jmath^2\,\partial\tau/\partial\hat\jmath^2$ is of
the order of the first correction \eqref{eq:jhat_fixed_J}. The expansion
\eqref{eq:pole_side_series} is then around $\tau_{1,L}$ itself, as for the Konishi
operator in \eqref{eq:Delta12_arbJ}, and the null vector solves the homogeneous
equations at first order. The first correction is
\begin{equation}\label{eq:tau1_free}
\tau^{(1)}(z^2) = c_1^{(1)}\,\delta\tau_{1,L}(z^2) + \mathcal{O}(z^{2L-4})\,,
\end{equation}
where the last term does not depend on $c_1^{(1)}$ and is $-(J^2 + 1)/6$ at
$L = 2$. The equations at this order have a solution for every $c_1^{(1)}$.
On the sheet with a given $\kappa$ the value at large $J$ is
\begin{equation}\label{eq:c1_sheet}
c_1^{(1)} = \frac{J^2}{4}\,
\frac{\partial c_1}{\partial\hat\jmath^2}\Big|_{\hat\jmath = 0}
+ \mathcal{O}(J^0)\,,
\end{equation}
so at large $J$ the $L$ sheets are $L$ values of $c_1^{(1)}$, and at fixed
$J$ it is not restricted to them. The first correction to the energy
is \eqref{eq:Frolov_alln} for every $c_1^{(1)}$, and the second is
\begin{equation}\label{eq:n2_second_energy}
(\hat\Delta^2)^{(2)} = -c_1^{(1)} + \frac{L(L - 5)(2L - 3)}{16}
- \frac{3L^2}{2}\zeta_3\,.
\end{equation}
The term $-c_1^{(1)}$ is the first correction to $-4c_1$ in $\mathcal{E}$, and
at $L = 1$ this is \eqref{eq:Delta_second_third}.

The coefficient $c_1^{(1)}$ remains free until order $(2\pi g)^{-L}$, where
the residue condition \eqref{eq:finite_current_modD2} requires it to be a
root of a polynomial of degree $L$. Let $D$ be the
$(2L + 1)\times(2L + 1)$ matrix with the nonzero entries
\begin{equation}\label{eq:split_D}
D_{k-1,k} = k\,(J - k)\,, \qquad
D_{k+1,k} = (2L - k)(2L + J - k)\,, \qquad 0 \le k \le 2L\,,
\end{equation}
and $D^2_{\mathrm{odd}}$ the $L\times L$ block of $D^2$ with odd $k$. The
condition is
\begin{equation}\label{eq:c1_D2}
\det\Bigl[3D^2_{\mathrm{odd}} + 32(2L - 1)\,c_1^{(1)}
+ 4L(L - 2)J^2 - 8L(2L^3 - 10L^2 + 11L - 4)\Bigr] = 0\,.
\end{equation}
Each root belongs to one eigenvalue of $D^2_{\mathrm{odd}}$, and the
energies \eqref{eq:n2_second_energy} are
\begin{equation}\label{eq:split_allL}
\bar{\Delta}^2 = 4L\sqrt{\lambda} + J^2 + 2L(3 - L)
+ \frac{1}{\sqrt{\lambda}}\Bigl[-8c_1^{(1)}
+ \frac{L(L - 5)(2L - 3)}{2} - 12L^2\zeta_3\Bigr]
+ \mathcal{O}(\lambda^{-1})\,.
\end{equation}

The matrix $D$ arises from the equation of fourth order, analogous 
to \eqref{eq:between_ends}, that the four
components of $\mathbf{P}$ satisfy between the branch points at fixed $J$.
This equation depends on the powers multiplying $\bA$ in \eqref{eq:Ppow_u}.
This equation and the relation of its solutions to $c_1^{(1)}$ are in
\texttt{lambda.tex}.

At large $J$ the eigenvalues of $D^2_{\mathrm{odd}}$ are
$4\kappa^2J^2 + \mathcal{O}(J^0)$ with $\kappa = 1, \dots, L$,
so the terms of degree $L$ in $c_1^{(1)}$ and $J^2$ together in
\eqref{eq:c1_D2} are proportional to
\begin{equation}\label{eq:splitting_large_J}
\prod_{\kappa = 1}^{L}\Bigl(c_1^{(1)} - \frac{J^2}{4}\,
\frac{\partial c_1}{\partial\hat\jmath^2}\Big|_{\kappa}\Bigr)\,, \qquad
\frac{\partial c_1}{\partial\hat\jmath^2}\Big|_{\kappa}
= -L + \frac{3(L^2 - \kappa^2)}{2(2L - 1)}\,.
\end{equation}
The roots at large $J$ are thus the $L$ sheets \eqref{eq:c1_sheet}, and the
second equation gives their slopes at $\hat\jmath = 0$. At $\kappa = L$ and
$L - 1$ these are the slopes of \eqref{eq:c1_n0} and \eqref{eq:c1_n1}, at
$L = 3$ they are \eqref{eq:tau3_slopes}, and they agree with the derivatives
of the string polynomials through $L = 8$.

A root represents a state when its eigenvalue of $D^2_{\mathrm{odd}}$ is
positive. When the coefficient $\bA_3$ in \eqref{eq:Ppow_u}
vanishes, while $\bA_2\bA_3$ is not zero \eqref{eq:AA_exact}, 
the root is not a solution, as in the case of $J=2,3$ with the 
lower sign in \eqref{eq:n2_Tpm_roots}. 
The number of positive eigenvalues at integer $J \ge 2$,
which is the number of states, is
\begin{equation}\label{eq:state_count}
\min\bigl(L, \lfloor J/2\rfloor\bigr)\,.
\end{equation}
For $J = 2$ and $3$ there is one state at each level, with the eigenvalues
$4L(L + 1)$ and $4(4L^2 + 4L - 1)$.
The number \eqref{eq:state_count} is also the number of representations
$[2k, 0]$ of $SO(5)_{S^5}$ with $2k \le J - 2$ in the product of $[L - 1, 0]$
with itself.

At $L = 1$ the matrix $D^2_{\mathrm{odd}}$ is the number $4J^2 - 8$ and the
root of \eqref{eq:c1_D2} is $\tau^{(1)}$ in \eqref{eq:Delta12_arbJ}. At
$L = 2$, with $\tau_{1,2} = z^4 - z^2 + 5/4$, the residue of
$\langle\aq, \partial_z\aq\rangle/(2\pi i)$ at the zeros of $\tau$ is
\begin{equation}\label{eq:n2_residue}
-1 - \frac{32\bigl(c_1^{(1)}\bigr)^2 + (20J^2 - 40)\,c_1^{(1)}
+ 2J^4 - 8J^2 - 28}{288\,(2\pi g)^2} + \mathcal{O}(g^{-3})\,,
\end{equation}
and the condition is
\begin{equation}\label{eq:n2_P_T}
32\bigl(c_1^{(1)}\bigr)^2 + (20J^2 - 40)\,c_1^{(1)}
+ 2J^4 - 8J^2 - 28 = 0\,,
\end{equation}
which is \eqref{eq:c1_D2}. Without $\zeta_3$ the energy
\eqref{eq:n2_second_energy} is
$\sqrt\lambda\,(\mathcal{E} - 4) = -8c_1^{(1)} - 3$, and with it
\eqref{eq:n2_P_T} is the first factor of \eqref{eq:n2_conic}. The curve of the
two states at fixed $J$ is thus the condition that fixes the coefficient of
the null vector. The eigenvalues of $D^2_{\mathrm{odd}}$ are
$10J^2 - 52 \pm 6\sqrt{J^4 - 4J^2 + 36}$ and the energies are
\eqref{eq:n2_Tpm_roots}. At $J = 2$ and $3$ the lower sign has the
eigenvalues $-48$ and $-16$, which excludes it in \eqref{eq:n2_low_J}. At $L = 3$, with
$\tau_{1,3}$ in \eqref{eq:tau3}, the condition \eqref{eq:c1_D2} at order
$(2\pi g)^{-3}$ is
\begin{equation}\label{eq:S2_n3_f_cubic}
\begin{aligned}
&640\bigl(c_1^{(1)}\bigr)^3 + (816J^2 - 4704)\bigl(c_1^{(1)}\bigr)^2
+ (288J^4 - 3600J^2 + 3312)\,c_1^{(1)} \\
&\quad + 27J^6 - 486J^4 + 648J^2 + 3456 = 0\,.
\end{aligned}
\end{equation}

Other string polynomials are also the common limit at $\hat\jmath = 0$ of
several values of $\kappa$. In all cases with $L \le 8$ where at least
three values meet, the derivatives are linear in $\kappa^2$,
\begin{equation}\label{eq:casimir_derivative}
\frac{\partial\tau}{\partial\hat\jmath^2}\Big|_{\hat\jmath = 0}
= \alpha(z^2) + (\kappa^2 - 1)\,\beta(z^2)\,,
\end{equation}
as in \eqref{eq:tauL_derivatives} and \eqref{eq:splitting_large_J}, with
$\beta$ the change of $\tau$ in a null vector. At fixed $J$ its coefficient is
again free at first order and fixed by a polynomial equation at a higher order.

The energies of all the states at $L \le 4$, and of the states at
$L = 5, \dots, 8$ with $S_1 = S_2$, $q_{1,2} = 0$ and the same left-right
symmetric string polynomial at both branch points, are found in this way
through order $\lambda^{-2}$. The states with the same charges and the same
energy at order $\lambda^0$ are the roots of one polynomial, as in
\eqref{eq:n2_conic}. There are $1$, $9$, $77$ and $589$ such polynomials at
 $L = 1, \dots, 4$, and in all of them the coefficients are polynomials in
$J$.

\section{Regge surfaces and trajectories}
\label{sec:regge_limit}

The curves of the previous appendices give the energies of the states at
fixed level $L$ and fixed spins as functions of $\hat\jmath^2$. 
Some string polynomials are known at every level, for example those built
from Hermite polynomials, and the energies of their states are explicit
functions of $L$ and of the spins as well. The energies are then defined for all values of these 
parameters, and we call the
result a Regge surface. The curves are its sections at fixed $L$ and $S_{1,2}$.
A Regge trajectory~\cite{Regge:1959mz,Gribov:1961fr} is the section at fixed $J$
and fixed $2L - S_{1,2}$, along which $L$ varies together with the spins.
The leading trajectory and the surface of the first daughters are introduced in
Section~\ref{sec:main_regge}.

At $J = 2$ and $S_{1,2} = S$ the supermultiplet of the state contains an $SO(6)$
singlet of dimension $2 + \bar\Delta$ and spin%
\footnote{$j$ and $j_0$ are defined to match the literature and
are unrelated to $\hat\jmath$ and the indices used above.}
\begin{equation}\label{eq:regge_j_def}
j = S + 2\,.
\end{equation}
The reflection $\bar\Delta \to -\bar\Delta$ exchanges the singlet with its
shadow, so along a trajectory
\begin{equation}\label{eq:regge_traj_def}
j = j_0 + \mathcal{D}\,\bar\Delta^2 + \mathcal{O}(\bar\Delta^4)\,,
\end{equation}
with the intercept $j_0$ and the diffusion coefficient $\mathcal{D}$. The values
at imaginary $\bar\Delta$ govern the Regge limit of the four-point function of
the stress-tensor multiplet~\cite{Costa:2012cb}. The trajectory with the largest
$j$ is the Pomeron, with the intercept of the BFKL equation at weak
coupling~\cite{Lipatov:1976zz,Kuraev:1977fs,Balitsky:1978ic,Kotikov:2002ab,
Kotikov:2000pm,Alfimov:2014bwa,Gromov:2015vua}. At strong coupling it is the
trajectory of the graviton, with
$j_0 = 2 - 2\lambda^{-1/2}$~\cite{Brower:2006ea}. In a conformal field theory
the continuation in spin is provided by the Lorentzian inversion
formula~\cite{Caron-Huot:2017vep} and the light-ray
operators~\cite{Kravchuk:2018htv}.

In the following we show some of these structures. More are 
presented in \texttt{regge.tex} and in the dataset of thousands 
of states and their energies to fifth order, that are organised 
according to these curves and surfaces.

\subsection{Surfaces}
\label{sec:regge_surfaces}

The string polynomials of Appendix~\ref{sec:tau_explicit} exist for all
$\sigma$ and $\kappa$ with $\sigma + \kappa = L + 1$. For simplicity 
consider states with the same string polynomial 
at both branch points and $q_{1,2} = 0$, whose spins are even and
between $2$ and $2\sigma$ \eqref{eq:spin_rule}. At order $\lambda^0$ the energy
$\mathcal{E}$ \eqref{eq:calE} follows from \eqref{eq:two_end_mean} and
\eqref{eq:c1_n0}. The equations of Appendix~\ref{sec:perturbation} give the
corrections at each level, and their dependence on the parameters is
\begin{equation}\label{eq:regge_surface}
\begin{aligned}
\mathcal{E} &= 4L(L + \hat\jmath^2) + 6L(\sigma - \kappa)
- \sum_{\alpha = 1,2}\frac{S_\alpha(S_\alpha - 2)}{2} \\
&\quad + \frac{1}{\sqrt\lambda}\Bigl[-2L\hat\jmath^4
- 12L(\sigma - \kappa)\hat\jmath^2 - \frac{25}{4}L^3 + \frac{5}{2}L^2
+ \frac{13}{4}L - \frac{3}{2} - 6L^2(\sigma - \kappa) \\
&\qquad\qquad - \frac{3}{4}(L - 2)(\sigma - \kappa)^2 - 12L^2\zeta_3
+ \frac{8\hat\jmath^2 + 13L - 3(\sigma - \kappa) - 3}{4}
\sum_{\alpha = 1,2}\frac{S_\alpha(S_\alpha - 2)}{2}\Bigr] \\
&\quad + \frac{1}{\lambda}\Bigl[\frac{3\kappa^3(\kappa - 1)}{2\hat\jmath^2}
+ \frac{3\sigma}{32(\sigma - 1)(\hat\jmath^2 + 2L)}
\prod_{\alpha = 1,2}(2\sigma - S_\alpha)(2\sigma + S_\alpha - 2)
+ \dots\Bigr] + \mathcal{O}(\lambda^{-3/2})\,.
\end{aligned}
\end{equation}
At $\sigma = 1$ the only spin is $S_\alpha = 2$, the product vanishes and
the second pole is absent. The dots are a polynomial in
$\hat\jmath^2$, given in \texttt{regge.tex} together with the case of
different string polynomials at the two branch points. The formula was fitted at
$L \le 5$ and agrees with all the energies computed at $L \le 14$. At $L = 2$ it
gives the states $(1, 2)$ and $(2, 1)$ of Table~\ref{tab:level_two} and
\eqref{eq:n2_second_order}. We assume that it holds at all values of the
parameters. For the states with $\sigma = L$ and one of the spins equal to $2L$
this is tested at non-integer $L$ in \eqref{eq:ags_intercept_main}.

The poles are at the points where string polynomials coincide. At
$\hat\jmath = 0$ these are the ones with equal $\sigma$ and different $\kappa$,
and at $\hat\jmath^2 = -2L$, where $\hat\delta = 0$, those with equal $\kappa$
and different $\sigma$. States with the same charges then have equal energies at
order $\lambda^0$, and the expansion of a single energy fails. At level two the
three energies with the poles of \eqref{eq:n2_second_order} are the roots of the
cubic equation \eqref{eq:n2_sum}, whose coefficients are polynomials in
$\hat\jmath^2$. Such an equation describes a surface with several sheets. We
expect one wherever states meet, and find it on the first daughter in
the next subsection.

The Hermite string polynomial \eqref{eq:Hermite_PQD} at $\sigma = L$ and
$\kappa = 1$ gives the simplest states, which we call the Hermite states. Only
the second pole is present, and it is absent when one of the spins is $2L$.
When the spins are equal we write them as
\begin{equation}\label{eq:regge_daughter_def}
S_1 = S_2 = 2L - 2r\,, \qquad j = 2L + 2 - 2r\,,
\end{equation}
where $r = 0$ is the leading trajectory and $r \ge 1$ is the $r$-th daughter.

\subsection{The surface of the first daughters}
\label{sec:regge_daughters}

The first subleading Regge trajectories, or first daughters, 
have $r = 1$. They include a Hermite state and two other states with
the same spins, $q_{1,2} = 0$ and the same string polynomial at both branch
points. We call the latter the vector states. Their string polynomials have
$\sigma = L - 1$ and coincide at $\hat\jmath = 0$. One has $\kappa = 2$ and is
in \eqref{eq:regge_surface}, and the other has $\kappa = 1$, with $c_1$ in
\eqref{eq:c1_n1}. At fixed $L\geq2$ and finite coupling the three states 
are on the same curve. For $L=2$ those are the three 
states on the curve in Appendix~\ref{sec:splitting}.

Measured from the leading trajectory at the same $L$ and $\hat\jmath$,
\begin{equation}\label{eq:regge_Ecal_def}
\tilde{\mathcal{E}} = \mathcal{E} - \mathcal{E}\big|_{S = 2L} + 4L + 8\,,
\end{equation}
the energies of the Hermite state and of the two vector states at order
$\lambda^0$ are
\begin{equation}\label{eq:regge_leading_three}
\tilde{\mathcal{E}} = 12L\,, \qquad 0\,, \qquad -6\hat\jmath^2\,.
\end{equation}
Continuing in $L$, the 
Hermite state meets the first vector state at $L = 0$. It meets the second at
$\hat\jmath^2 = -2L$, and the vector states meet at $\hat\jmath = 0$. With the
corrections computed at $L \le 14$ the three energies are the roots of
\begingroup\allowdisplaybreaks
\begin{align}
&\tilde{\mathcal{E}}\bigl(\tilde{\mathcal{E}} - 12L\bigr)
\bigl(\tilde{\mathcal{E}} + 6\hat\jmath^2\bigr)
+ \frac{1}{\sqrt\lambda}\Bigl[
\Bigl(18L^2 - 54 + (9L - 42)\hat\jmath^2
- \frac{15}{4}\hat\jmath^4\Bigr)\tilde{\mathcal{E}}^2 \nonumber\\
&\qquad + \bigl(24L(L^2 - 10L + 27) + 18(11L^2 + 14L - 8)\hat\jmath^2
+ (93L - 192)\hat\jmath^4\bigr)\tilde{\mathcal{E}} \nonumber\\
&\qquad + 72L(L - 4)(L - 6)\hat\jmath^2
+ 576L(L + 2)\hat\jmath^4\Bigr] \nonumber\\
&+ \frac{1}{\lambda}\Bigl[
\Bigl(135 - 96L + 186L^2 - 102L^3
+ \Bigl(\frac{159}{4} + \frac{291}{4}L - \frac{171}{2}L^2\Bigr)\hat\jmath^2
+ \Bigl(\frac{279}{4} - \frac{87}{8}L\Bigr)\hat\jmath^4
+ \frac{63}{16}\hat\jmath^6 \nonumber\\
&\qquad\quad + 36L(2L + \hat\jmath^2)\zeta_3\Bigr)\tilde{\mathcal{E}}^2
\nonumber\\
&\qquad + \Bigl(648 - 756L - 1458L^2 + 492L^3 - 159L^4
+ (1728 - 1749L + 1773L^2 - 1077L^3)\hat\jmath^2 \nonumber\\
&\qquad\quad + \Bigl(666 - \frac{375}{2}L - \frac{4011}{4}L^2\Bigr)\hat\jmath^4
+ \Bigl(504 - \frac{693}{4}L\Bigr)\hat\jmath^6
- 216L^2(4L + \hat\jmath^2)\zeta_3\Bigr)\tilde{\mathcal{E}} \nonumber\\
&\qquad - 12L(L^2 - 10L + 18)(L^2 - 10L + 36)
- 12L(47L^3 - 172L^2 + 356L + 768)\hat\jmath^2 \nonumber\\
&\qquad + (576 - 4344L + 3666L^2 - 2085L^3)\hat\jmath^4
+ (1536 - 3792L - 2280L^2)\hat\jmath^6
- 2592L^3\hat\jmath^2\zeta_3\Bigr] \nonumber\\
&\qquad+ \mathcal{O}(\lambda^{-3/2})\,.
\label{eq:regge_cubic}
\end{align}
\endgroup
This is a surface with three sheets over $L$ and $\hat\jmath^2$. The order
$\lambda^{-3/2}$ is in \texttt{regge.tex} and the order $\lambda^{-2}$ in the
ancillary data. All the coefficients are polynomials in $L$ and
$\hat\jmath^2$, fitted at $L \le 10$ and tested at
$L = 11, \dots, 14$. The intersection with $L = 2$ is,
without the zeta values, \eqref{eq:n2_sum}. At integer $J$ both vector states exist for $J \ge 4$, and
only the one with the higher energy at $J = 2$ and $3$, as at level two
\eqref{eq:n2_low_J}. At $J = 2$ the roots agree with the term of order
$\lambda^{-1/2}$ fitted to the numerical solution in~\cite{Julius:2024ewf}. At
$L = 1$ the Hermite state on the first daughter has $S = 0$ and the energy of
the Konishi operator. It is the spin shadow of this operator, which was found on
a subleading trajectory in~\cite{Brizio:2024nso,Julius:2024ewf}.
More daughter surfaces are in \texttt{regge.tex}.

\subsection{Trajectories of the Hermite states}
\label{sec:regge_trajectories}
\label{sec:regge_unequal_spins}

The trajectories of the first daughter in the next subsection start from
those of the Hermite states, which follow from \eqref{eq:regge_surface}
alone. For the Hermite states with $S_\alpha = 2L - 2r_\alpha$ at fixed $J$, where
$\hat\jmath^2 = J^2/(2\sqrt\lambda)$ \eqref{eq:jhat_def}, the surface
\eqref{eq:regge_surface} is linear in $L$ through the first two orders at small
$L$,
\begin{equation}\label{eq:regge_r_fixed_J}
\bar\Delta^2 - J^2 + \sum_{\alpha = 1,2}2r_\alpha(r_\alpha + 1)
= L\bigl(4\sqrt\lambda + 4r_1 + 4r_2 - 2\bigr)
+ \mathcal{O}(\lambda^{-1})\,.
\end{equation}
At fixed $\bar\Delta$ this makes $L$ of order $\lambda^{-1/2}$, and the
trajectories are
\begin{equation}\label{eq:regge_r_hermite_j}
S_\alpha + 2r_\alpha = 2L
= \Bigl(\bar\Delta^2 - J^2 + \sum_{\beta = 1,2}2r_\beta(r_\beta + 1)\Bigr)
\Bigl(\frac{1}{2\lambda^{1/2}} - \frac{2r_1 + 2r_2 - 1}{4\lambda}\Bigr)
+ \mathcal{O}(\lambda^{-3/2})\,.
\end{equation}

At $r_1 = r_2 = 0$ this is the leading trajectory, for which the higher orders
of $j_0$ and $\mathcal{D}$ are in Appendix~\ref{sec:detailed_regge}. When only
one of the spins is $2L$ the energy has no poles and the expansion also
continues. With $r_1 = 0$, $r_2 = n$ and the terms of order $1/\lambda$ of the
surface, the intercept at $J = 2$ is
\begin{equation}\label{eq:ags_intercept_main}
S_1 = (n - 1)(n + 2)\Bigl[\frac{1}{\lambda^{1/2}} - \frac{2n - 1}{2\lambda}
+ \frac{7n^2 - 9n - 1}{8\lambda^{3/2}}\Bigr] + \mathcal{O}(\lambda^{-2})\,.
\end{equation}
The three coefficients are those that Alfimov, Gromov and
Sizov~\cite{Alfimov:2018cms} found for $S_1 - n$ by a fit to the numerical
solution of the quantum spectral curve. This tests the surface at non-integer
$L$. The intercept vanishes at $n = 1$, where $\bar\Delta = 0$ is a protected
point.

When both $r_\alpha$ are positive, the two orders in
\eqref{eq:regge_r_hermite_j} are still regular, but the following ones have
poles at $L = 0$. At fixed $J$ the highest pole at order $\lambda^{-m/2}$ of the
energy is $L^{2-m}$, so for $L$ of order $\lambda^{-1/2}$ the highest poles at
all $m$ contribute at the same order. Finding the next term requires the other
sheets of the surface.

\subsection{The first daughter trajectory at small \texorpdfstring{$L$}{L}}
\label{sec:first_daughter}

On the first daughter $j = 2L$, and the other sheets are the vector states.
We assume that the coefficients of \eqref{eq:regge_cubic} are regular at $L = 0$
at every order, as they are at the orders computed. The definition
\eqref{eq:regge_Ecal_def} with \eqref{eq:fixed_jhat_012} at $S = j$ is
\begin{equation}\label{eq:regge_E_of_j}
\tilde{\mathcal{E}} = \bar\Delta^2 - J^2 + 8 - 2j\sqrt{\lambda} + 3j
- \frac{3j^2}{2} - \frac{(4J^2 - 1)j}{4\sqrt\lambda}
+ \mathcal{O}(\lambda^{-3/2})\,.
\end{equation}
At fixed $\bar\Delta$ and $J$ then $\tilde{\mathcal{E}}$, $j$ and
$\hat\jmath^2$ are all of order $\lambda^{-1/2}$, and only the terms of lowest
degree in $L$ and $\hat\jmath^2$ contribute at each order of
\eqref{eq:regge_cubic}. The first two orders are
\begin{equation}\label{eq:regge_cubic_limit}
\begin{aligned}
&\bigl(\tilde{\mathcal{E}} - 6j\bigr)
\Bigl(\tilde{\mathcal{E}} - \frac{b_+}{\lambda^{1/2}}\Bigr)
\Bigl(\tilde{\mathcal{E}} - \frac{b_-}{\lambda^{1/2}}\Bigr) \\
&- \frac{60}{\lambda^{1/2}}\,j^2\tilde{\mathcal{E}}
- \frac{1}{\lambda}\Bigl[3(7J^2 - 45)\tilde{\mathcal{E}}^2
- 63(J^2 - 6)j\tilde{\mathcal{E}} + 90(J^2 - 18)j^2\Bigr] \\
&- \frac{48(J^2 - 9)}{\lambda^{3/2}}
\Bigl[(J^2 - 9)\tilde{\mathcal{E}} - 3(J^2 - 7)j\Bigr]
+ \frac{144(J^2 - 9)^2}{\lambda^2} = \mathcal{O}(\lambda^{-5/2})\,,
\end{aligned}
\end{equation}
with
\begin{equation}\label{eq:regge_bpm_main}
b_\pm = 27 - \frac{3}{2}J^2 \pm \frac{3}{2}\sqrt{J^4 - 4J^2 + 36}\,.
\end{equation}
The product is of order $\lambda^{-3/2}$ and the other terms are of order
$\lambda^{-2}$. The first factor is the Hermite state and the other two are the
vector states.

At $J = 2$, where $b_+ = 30$ and $b_- = 12$, only the vector state with $b_+$
exists. Where the third factor meets the Hermite state, at
$\tilde{\mathcal{E}} = 6j = 12\lambda^{-1/2}$, the terms of order $\lambda^{-2}$
cancel, so the root that is not a state stays separate.

\begin{figure}[htbp]
\centering
\begin{tikzpicture}
\begin{axis}[
  width=0.6\textwidth, height=6cm,
  tick label style={font=\footnotesize}, label style={font=\small},
  legend style={font=\footnotesize, at={(0.97,0.5)}, anchor=east},
  xmin=-4, xmax=16, ymin=-15, ymax=0.5,
  xlabel={$\bar\Delta^2$},
  ylabel={$\lambda\,j - \frac{\lambda^{1/2}}{2}(\bar\Delta^2 + 4)$},
  samples=200, domain=-4:16,
]
  \addplot[gray, densely dotted, thick, forget plot] {-7.5 - 0.75*(x - 6)};
  \addplot[gray, densely dotted, thick, forget plot] {-7.5 + 0.75*(x - 6)};
  \addplot[BrickRed, thick] {-7.5 + 0.75*sqrt((x - 6)^2 + 200/(4*pi*1))};
  \addlegendentry{$g = 1$}
  \addplot[BrickRed, thick, forget plot]
    {-7.5 - 0.75*sqrt((x - 6)^2 + 200/(4*pi*1))};
  \addplot[MidnightBlue, thick, dashed]
    {-7.5 + 0.75*sqrt((x - 6)^2 + 200/(4*pi*10))};
  \addlegendentry{$g = 10$}
  \addplot[MidnightBlue, thick, dashed, forget plot]
    {-7.5 - 0.75*sqrt((x - 6)^2 + 200/(4*pi*10))};
  \node[font=\footnotesize, anchor=west] at (axis cs:1,-1.6)
    {$j_{\mathrm{H}}$};
  \node[font=\footnotesize, anchor=west] at (axis cs:1,-13.6)
    {$j_{\mathrm{v}}$};
\end{axis}
\end{tikzpicture}
\caption{The two trajectories \eqref{eq:regge_avoided_main} of the first
daughter at $J = 2$, with the common linear term removed, at $g = 1$ and
$g = 10$. The dotted lines are $j_{\mathrm{H}}$ and $j_{\mathrm{v}}$
of \eqref{eq:regge_hermite_j_main}.}
\label{fig:regge_crossing}
\end{figure}
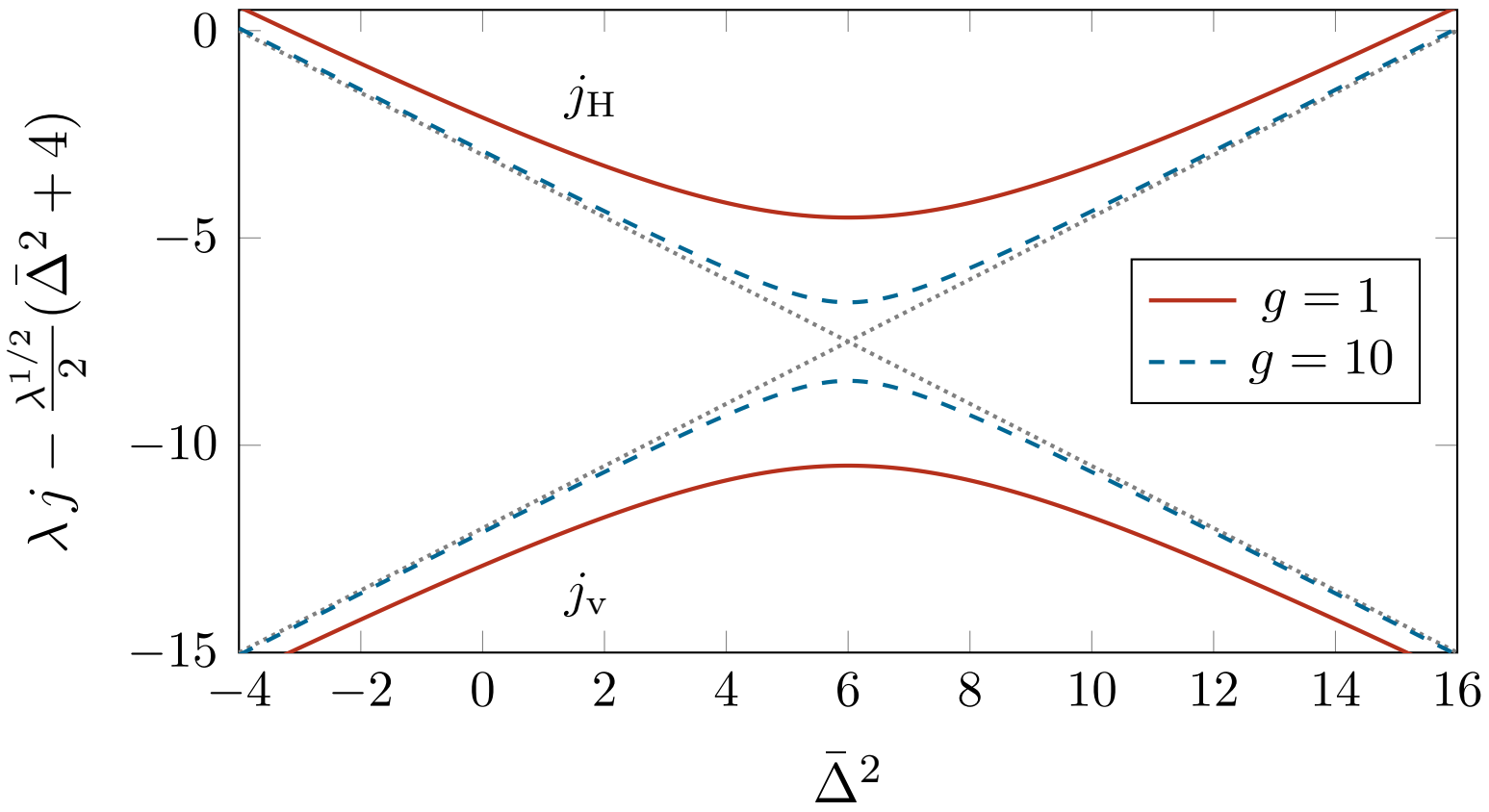

The rest of this subsection is at $J = 2$. The first two factors and \eqref{eq:regge_E_of_j} give the trajectories
\begin{equation}\label{eq:regge_hermite_j_main}
j_{\mathrm{H}} = \frac{\bar\Delta^2 + 4}{2}
\Bigl(\frac{1}{\lambda^{1/2}} - \frac{3}{2\lambda}\Bigr)\,, \qquad
j_{\mathrm{v}} = \frac{\bar\Delta^2 + 4}{2}
\Bigl(\frac{1}{\lambda^{1/2}} + \frac{3}{2\lambda}\Bigr)
- \frac{15}{\lambda}\,,
\end{equation}
up to $\mathcal{O}(\lambda^{-3/2})$, where $j_{\mathrm{H}}$ is
\eqref{eq:regge_r_hermite_j} at $r_{1,2} = 1$. They cross at
$\bar\Delta^2 = 6$, where $\tilde{\mathcal{E}} = 6j = 30\lambda^{-1/2}$. There
the third factor is $18\lambda^{-1/2}$ and the terms of order $\lambda^{-2}$ add
up to $-8100\lambda^{-2}$. With $6j = 3(\bar\Delta^2 + 4)\lambda^{-1/2}$ at
leading order, \eqref{eq:regge_cubic_limit} becomes
\begin{equation}\label{eq:regge_avoided_E}
\Bigl(\tilde{\mathcal{E}} - \frac{3(\bar\Delta^2 + 4)}{\lambda^{1/2}}\Bigr)
\Bigl(\tilde{\mathcal{E}} - \frac{30}{\lambda^{1/2}}\Bigr)
= \frac{450}{\lambda^{3/2}}\,,
\end{equation}
and its two roots in \eqref{eq:regge_E_of_j} are
\begin{equation}\label{eq:regge_avoided_main}
j = \frac{\bar\Delta^2 + 4}{2\lambda^{1/2}} - \frac{15}{2\lambda}
\pm \frac{3}{4\lambda}\sqrt{(\bar\Delta^2 - 6)^2 + 200\lambda^{-1/2}}
+ \mathcal{O}(\lambda^{-3/2})\,.
\end{equation}
The trajectories do not cross at real $\bar\Delta$, as shown in
Figure~\ref{fig:regge_crossing}. They meet at the complex points
$\bar\Delta^2 = 6 \pm 10i\sqrt{2}\,\lambda^{-1/4}$. The trajectories of twist
three in the numerical solution at finite coupling~\cite{Klabbers:2023zdz} are
likewise joined at complex points.

The upper trajectory is $j_{\mathrm{H}}$ at $\bar\Delta = 0$ and
$j_{\mathrm{v}}$ for $\bar\Delta^2 > 6$. From there to integer $L$ the two
energies differ by $12L$ at leading order \eqref{eq:regge_leading_three} and do
not meet again. The trajectory that starts at the intercept of the Hermite state
therefore continues to the vector states at integer $L$, and the one that starts
at the intercept of the vector state continues to the Hermite states.

Away from the crossing \eqref{eq:regge_cubic_limit} gives one more order. The
intercepts at $J = 2$ are
\begin{equation}\label{eq:regge_j0_daughter_main}
\begin{aligned}
j_0^{\mathrm{H}} &= \frac{2}{\lambda^{1/2}} - \frac{3}{\lambda}
- \frac{9}{4\lambda^{3/2}}
+ \frac{1}{\lambda^2}\Bigl(\frac{103}{18} + 6\zeta_3\Bigr)
+ \frac{1}{\lambda^{5/2}}\Bigl(\frac{79639}{5184} - 18\zeta_3\Bigr)
+ \mathcal{O}(\lambda^{-3})\,, \\
j_0^{\mathrm{v}} &= \frac{2}{\lambda^{1/2}} - \frac{12}{\lambda}
- \frac{49}{4\lambda^{3/2}} + \mathcal{O}(\lambda^{-2})\,,
\end{aligned}
\end{equation}
where the last two terms of $j_0^{\mathrm{H}}$ are from \texttt{regge.tex}, and
the diffusion coefficients are
\begin{equation}\label{eq:regge_D_daughter}
\begin{aligned}
\mathcal{D}^{\mathrm{H}} &= \frac{1}{2\lambda^{1/2}} - \frac{3}{4\lambda}
- \frac{83}{48\lambda^{3/2}} + \mathcal{O}(\lambda^{-2})\,, \\
\mathcal{D}^{\mathrm{v}} &= \frac{1}{2\lambda^{1/2}} + \frac{3}{4\lambda}
- \frac{103}{48\lambda^{3/2}} + \mathcal{O}(\lambda^{-2})\,.
\end{aligned}
\end{equation}
The trajectories at every $J$, where for $J \ge 4$ the Hermite state avoids both
vector states, are in \texttt{regge.tex}.

On the lower daughters the equation for all the states that meet the Hermite
state is known only in part. If it is regular at $L = 0$ as well, the highest
poles of the Hermite energy sum to a rational function of $L\sqrt\lambda$, which
the poles computed at integer $L$ determine. The intercepts of the Hermite
states with $r = 2$ and $3$ at $J = 2$ are then
\begin{equation}\label{eq:regge_r2_j0}
\begin{aligned}
r = 2& \qquad j_0 = -2 + \frac{10}{\lambda^{1/2}} - \frac{35}{\lambda}
+ \frac{1139}{20\lambda^{3/2}} + \mathcal{O}(\lambda^{-2})\,, \\
r = 3& \qquad j_0 = -4 + \frac{22}{\lambda^{1/2}} - \frac{121}{\lambda}
+ \frac{1465}{4\lambda^{3/2}} + \mathcal{O}(\lambda^{-2})\,,
\end{aligned}
\end{equation}
where the first three terms are \eqref{eq:regge_r_hermite_j}. The derivation and
the states that they meet are in \texttt{regge.tex}.

\subsection{The quantum spectral string at non-even spin}
\label{sec:regge_hermite}

The quantum spectral curve can also be solved directly at non-even
spin~\cite{Brizio:2024nso}. For the quantum spectral string this gives the
trajectories of the Hermite states directly and not 
via continuation of the energy from integer $L$. The
derivations are in \texttt{regge.tex}.

At non-even spin the gluing \eqref{eq:Qgluing_x} contains an additional
term proportional to 
$\sinh(2\pi u - i\pi\bar\Delta/2)$~\cite{Gromov:2015wca,Brizio:2024nso}. The parity
\eqref{eq:Phireflect} then fails, and in the limit $g \to \infty$ the
determinant $\tau(z)$ is not a polynomial and not even in $z$. The spin appears
as its phase at large $z$ on the imaginary axis,
\begin{equation}\label{eq:regge_spin_phase_main}
j = \frac{i}{\pi}\log\frac{\tau(-z)}{\tau(z)} \pmod 2\,.
\end{equation}

For the Hermite states the continuation in $L$ follows from a differential
equation. At integer $L = \sigma$ the polynomial $N_1$ in \eqref{eq:Hermite_PQD}
satisfies
\begin{equation}\label{eq:mode1_hermite_ode}
\partial_z^2N_1 - 2(z - \hat\delta)\,\partial_zN_1 + 2\sigma N_1 = 0\,,
\end{equation}
and with $\partial_\xi H_\sigma(\xi) = 2\sigma H_{\sigma-1}(\xi)$ the string
polynomial is a Wronskian,
\begin{equation}\label{eq:Hermite_W_dP}
W\bigl(e^{\hat\delta z} N_1(z), e^{-\hat\delta z} N_1(-z)\bigr)
= -2\hat\delta(-1)^\sigma \tau(z^2)\,,
\end{equation}
whose derivative is
\begin{equation}\label{eq:mode1_second}
\frac{d}{d(z^2)}\Bigl(e^{-z^2}\tau(z^2)\Bigr)
= -(-1)^\sigma e^{-z^2}N_1(z)N_1(-z)\,.
\end{equation}
At a root of $\tau$ these two equations are the difference and the sum of the
Laurent conditions \eqref{eq:c0_c1_ratio} for $\aq_1(z)$ and $\aq_1(-z)$. They
use only the differential equation, which at complex $L$ in place of $\sigma$ is
solved by the Hermite function
\begin{equation}\label{eq:regge_hermite_function}
2^{-L}H_L(\xi) = \frac{1}{\Gamma(-L)}
\int_0^\infty t^{-L-1}e^{-\xi t - t^2/4}\,dt\,,
\end{equation}
with the singular terms at $t = 0$ removed. With $2^{-L}H_L(z - \hat\delta)$ for
$N_1(z)$ and $2^{-L}H_L(z + \hat\delta)$ for $(-1)^\sigma N_1(-z)$ the Wronskian
\eqref{eq:Hermite_W_dP} becomes
\begin{equation}\label{eq:regge_hermite_tau}
\tau(z) = -\frac{1}{2\hat\delta}\,
W\bigl(e^{\hat\delta z}2^{-L}H_L(z - \hat\delta),\,
e^{-\hat\delta z}2^{-L}H_L(z + \hat\delta)\bigr)\,.
\end{equation}
It behaves as $z^{2L}$ in the closed right half-plane, so on the imaginary axis
$\tau(-z)/\tau(z)$ is $e^{-2\pi iL}$ and \eqref{eq:regge_spin_phase_main} gives
$j = 2L \pmod 2$. This agrees with \eqref{eq:regge_daughter_def} for every $r$.

The energy follows from the residues of
$u\langle\mathbf{Q}, d\mathbf{Q}\rangle$ as in Appendix~\ref{sec:energy_zeros}.
In the Regge limit $\hat\delta \to 0$, where \eqref{eq:regge_hermite_tau} gives
\begin{equation}\label{eq:regge_dlogtau_main}
\partial_z\log\tau = \frac{2L}{z} + \frac{L^2 - 3L}{z^3}
+ \mathcal{O}(z^{-5})\,.
\end{equation}
The residue at $x = 1$ is half of the right-hand side of \eqref{eq:residue_x_one}
with $S_{1,2} = j - 2$ and $q_{1,2} = 0$. With
$(x + 1/x)/2 = 1 + \lambda^{-1/2}z^2 + \mathcal{O}(\lambda^{-1})$ from
\eqref{eq:w_v_rel} it is minus the sum of the first coefficient in
\eqref{eq:regge_dlogtau_main} and $\lambda^{-1/2}$ times the second,
\begin{equation}\label{eq:regge_charge_match_main}
\frac{1}{2\lambda^{1/2}}\bigl(\bar\Delta^2 - J^2 + (j - 2)(j - 4)\bigr)
= 2L + \frac{L^2 - 3L}{\lambda^{1/2}}\,.
\end{equation}
With $j = 2L + 2 - 2r$ and through first order in $L$ this is
\eqref{eq:regge_r_fixed_J} at $r_{1,2} = r$. One function $\tau(z)$ thus gives
the first two orders of the leading trajectory and of all the daughters.

The next order requires the correction to $\tau$ at finite coupling. It was
computed on the first daughter at $J = 2$, under assumptions on the growth of
the solution that are stated in \texttt{regge.tex}. The result is the
coefficient $-9/4$ in $j_0^{\mathrm{H}}$ and, with a different function
$\tau(z)$, the coefficients $-12$ and $-49/4$ in $j_0^{\mathrm{v}}$
\eqref{eq:regge_j0_daughter_main}. This supports the assumption that the
coefficients of \eqref{eq:regge_cubic} are regular at $L = 0$.

\section{ABJM theory}
\label{sec:abjm}

Planar ABJM theory~\cite{Aharony:2008ug}, 
dual to type IIA strings on
$AdS_4 \times \mathbb{CP}^3$~\cite{Nilsson:1984bj}, has the $\osp(4|6)$
quantum spectral curve~\cite{Cavaglia:2014exa,
Bombardelli:2017vhk,Bombardelli:2018bqz}, which followed the Bethe
ansatz~\cite{Minahan:2008hf,Gaiotto:2008cg,Bak:2008cp,Gromov:2008qe}, the
study of the classical
string~\cite{Arutyunov:2008if,Stefanski:2008ik,Gromov:2008bz} and the
TBA~\cite{Bombardelli:2009xz,Gromov:2009at}, see~\cite{Klose:2010ki} for a
review. This appendix takes its strong
coupling limit as in Appendix~\ref{sec:deriveQSS} and defines the
quantum spectral string of ABJM theory. The limit and the resulting
equations have the same form as in $AdS_5 \times S^5$, with the roles of
the matrix and of the vector exchanged. What is not available is the
reduction of these equations to polynomial ones, and they are solved
numerically. The second part of the appendix obtains the strong coupling
expansion of the dimensions from the expansion of the curve in the spin
and compares the two. The result for $J = S = 1$ is \eqref{eq:abjm_main}. The
derivations are in the ancillary file \texttt{abjm.tex}.

The Zhukovsky map is~\eqref{eq:Zhukovsky} with $g$ replaced by the
interpolating function 
$h$~\cite{Nishioka:2008gz,Gaiotto:2008cg,Grignani:2008is,Gromov:2014eha,%
Cavaglia:2016ide} 
of the 't~Hooft coupling $N/k$. Following the
literature, the strong coupling expansions are written in powers
of~\cite{Gromov:2014eha}
\begin{equation}\label{eq:abjm_gdef}
g = 2\pi h + \log 2
= \pi\sqrt{\frac{2N}{k} - \frac{1}{12}} + \mathcal{O}(e^{-2\pi h})\,,
\end{equation}
where the shift of $N/k$ by $1/24$ is that of the radius of the string
background~\cite{Bergman:2009zh}. 
In addition to this change, this appendix uses
$\bar{\Delta} = \Delta + 1/2$.

\subsection{The quantum spectral curve}
\label{subsec:abjm_qsc}

The formulation of the QSC in ABJM theory uses the antisymmetric
$4 \times 4$ matrix $\mathbf{Q}_{ij}$ and a four-component vector
$\tau_i$~\cite{Bombardelli:2017vhk}. On the mirror sheet $\mathbf{Q}$
has only the long cut $(-\infty, -2h] \cup [2h, \infty)$. The vector
$\tau$ has the cuts $[-2h, 2h] + in$ for all integers $n$ and is
periodic under $u \to u + 2i$. The states considered here have twist $J$
and spin $S$ in the $\slf(2)$ sector and are invariant under the
exchange $4 \leftrightarrow \bar{4}$
of~\cite{Bombardelli:2017vhk}. For them $\mathbf{Q}$ has four components and a singlet,
\begin{equation}\label{eq:abjm_Q_matrix}
\mathbf{Q} = \begin{pmatrix}
0 & -\mathbf{Q}_1 & -\mathbf{Q}_2 & -\mathbf{Q}_\circ/4 \\
\mathbf{Q}_1 & 0 & \mathbf{Q}_\circ/4 & -\mathbf{Q}_3 \\
\mathbf{Q}_2 & -\mathbf{Q}_\circ/4 & 0 & -\mathbf{Q}_4 \\
\mathbf{Q}_\circ/4 & \mathbf{Q}_3 & \mathbf{Q}_4 & 0
\end{pmatrix}\,,
\end{equation}
with $\Pf\mathbf{Q} = -1$, and
\begin{equation}\label{eq:abjm_K_diag}
\tau(u + i) = \mathbb{K}\tau(u)\,, \qquad
\mathbb{K} = \diag(1, -1, -1, 1)\,.
\end{equation}
With $\chi$ of~\eqref{eq:chi}, the continuation around $u = 2h$ is
\begin{equation}\label{eq:abjm_sym_Q_jumps}
\tilde{\mathbf{Q}} = (I_4 + e^{-i\mathcal{P}}\tau\tau^{\mathsf T}\chi
\mathbb{K})\,\mathbf{Q}\,(I_4 + e^{-i\mathcal{P}}\tau\tau^{\mathsf T}
\chi\mathbb{K})^{\mathsf T}\,, \qquad
\tilde{\tau} = -e^{-i\mathcal{P}}\mathbf{Q}\chi\mathbb{K}\,\tau\,,
\end{equation}
where $e^{i\mathcal{P}} = \pm 1$ is a sign that depends on the
state~\cite{Bombardelli:2017vhk}. The matrix $\mathbb{K}$ commutes with
$\chi$, so $\chi\mathbb{K}$ is antisymmetric, and
$\tau^{\mathsf T}\chi\mathbb{K}\tau = 0$. The first relation
in~\eqref{eq:abjm_sym_Q_jumps} is therefore the
jump~\eqref{eq:omegajump} with
\begin{equation}\label{eq:abjm_dictionary}
(\omega_+,\, \omega_-,\, \mathbf{Q},\, \chi) \to
(\tilde{\mathbf{Q}},\, \mathbf{Q},\, \tau,\,
e^{-i\mathcal{P}}\chi\mathbb{K})\,,
\end{equation}
and $\Pf\mathbf{Q} = -1$ gives $(\mathbf{Q}\chi\mathbb{K})^2 = I_4$,
so $\tau$ is glued by an
involution, as $\mathbf{Q}$ is glued by $-\omega_+\chi$
in~\eqref{eq:Qwsystem}.

The equations are similar to those of $AdS_5 \times S^5$, but the functions
that obey them have different cuts. There the matrix $\omega$ is
periodic and the vector $\mathbf{Q}$ has the long cut. Here the vector
$\tau$ is periodic and the matrix $\mathbf{Q}$ has the long cut. The
dimension appears in the large-$u$ behaviour of the matrix,
\begin{equation}\label{eq:abjm_large_u}
\begin{gathered}
\mathbf{Q}_1 \sim \bB_1 u^{\bar{\Delta} + S - 3/2}\,, \qquad
\mathbf{Q}_2 \sim \bB_2 u^{\bar{\Delta} - S - 1/2}\,, \qquad
\mathbf{Q}_3 \sim \bB_3 u^{-\bar{\Delta} + S - 3/2}\,, \qquad
\mathbf{Q}_4 \sim \bB_4 u^{-\bar{\Delta} - S - 1/2}\,, \\
\mathbf{Q}_\circ \sim 4 + \frac{1}{u^2}\Bigl(\bar{\Delta}^2 - J(J + 1)
- \frac{1}{4} + S(S - 1)\Bigr)\,,
\end{gathered}
\end{equation}
where the products $\bB_1\bB_4$ and $\bB_2\bB_3$ are fixed by the
charges and the coefficient of $u^{-2}$ in $\mathbf{Q}_\circ$ is twice
the quadratic Casimir. The other half of the curve, an antisymmetric
matrix $\mathbf{P}_{ab}$ with the single short cut $[-2h, 2h]$ and a
vector $\nu_a$, obeys relations of the same form and is used in
Appendix~\ref{subsec:abjm_spin}.

This exchange has one consequence when trying to follow 
Appendix~\ref{sec:sol}. The construction there applies to any jump of
the form~\eqref{eq:omegajump}, and with~\eqref{eq:abjm_dictionary} its
Fredholm kernel on the half-line $(u_0, \infty)$, oriented towards
$u = \infty$, is (c.f.\ \eqref{eq:Kdef})
\begin{equation}\label{eq:abjm_K_Qtau}
K_{u_0}(u, u') = \frac{e^{-i\mathcal{P}}\,\tau(u')^{\mathsf T}\chi
\mathbb{K}\,\tau(u)}{2\pi i(u' - u)}\,, \qquad u, u' > u_0\,.
\end{equation}
Here the endpoint $u_0 \ge 2h$ is the equivalent of $t$
in~\eqref{eq:Phidef}. The cut closes as $u_0 \to \infty$ and is
complete at $u_0 = 2h$.
The periodicity~\eqref{eq:abjm_K_diag} makes the determinant periodic in
$u_0$, and the expansion of $\tau$ in powers of $e^{-\pi(u - 2h)}$ at
large $u$ makes it tend to $1$,
\begin{equation}\label{eq:abjm_det_decay}
\det(I - K_{u_0 + i}) = \det(I - K_{u_0})\,, \qquad
\log\det(I - K_{u_0}) = \mathcal{O}\bigl(e^{-2\pi(u_0 - 2h)}\bigr)\,,
\quad u_0 \to \infty\,.
\end{equation}
In $AdS_5 \times S^5$ the endpoint vector $\aq$ carries the factors
$e^{\pm\hat{\delta}z}$, and the residue~\eqref{eq:currentinf_res} that
they produce at infinity counts the zeros of the
determinant~\eqref{eq:Freddet_exact}. Here the kernel is built from the
periodic vector, which tends to a constant, and $\bar{\Delta}$ appears
only in the involution $\mathbf{Q}\chi\mathbb{K}$ that glues it. The
determinant~\eqref{eq:abjm_det_decay} has no residue at infinity, so
there is no counterpart of the count~\eqref{eq:quantisation}. The same
holds for the determinant built from $\nu$ on the short cut of
$\mathbf{P}$, as shown in \texttt{abjm.tex}.

\subsection{The quantum spectral string}
\label{subsec:abjm_qss}

The strong coupling limit of Appendix~\ref{sec:deriveQSS} applies
to~\eqref{eq:abjm_sym_Q_jumps}. It is written here for the lightest
unprotected state, which has $J = S = 1$ and $e^{i\mathcal{P}} = -1$.
The coordinate $z$ is~\eqref{eq:wzdef} with $g$ replaced by $h$. Since
the period of $\tau$ is $2i$ and not $i$, the variable $y$
of~\eqref{eq:qdef} is replaced by its square root,
\begin{equation}\label{eq:abjm_z_qx}
z = 2\sqrt{2\pi h}\,\frac{x - 1}{x + 1}\,, \qquad
\hat{y} = e^{\pi(u - 2h)} \simeq e^{z^2/2}\,, \qquad
\hat{\delta} = \lim_{h \to \infty}\frac{\bar{\Delta}}{\sqrt{2\pi h}}\,.
\end{equation}
The shift $u \to u + i$ is $\hat{y} \to -\hat{y}$, so the short
cut $[-2h, 2h]$ of $\tau$ maps to $\hat{y} \in [e^{-4\pi h}, 1]$ and its
image at $\operatorname{Im} u = 1$ maps to $[-1, -e^{-4\pi h}]$. At strong
coupling the endpoints $\pm e^{-4\pi h}$ move to $\hat{y} = 0$.
The matrix $\mathbf{Q}$
is a vector of $SO(3,2)$ and not a spinor of $Sp(4)$, so it carries
$x^{\pm\bar{\Delta}}$ in place of $x^{\pm\bar{\Delta}/2}$, and
$\hat{\delta}$ in~\eqref{eq:abjm_z_qx} is defined such that
$x^{\pm\bar{\Delta}} \to e^{\pm\hat{\delta}z}$ as in~\eqref{eq:xDelta}.

As in~\eqref{eq:Qrescaling}, a constant change of basis makes the
limit finite. A first $Sp(4)$ transformation, which depends on
$\bar{\Delta}$, brings the value of $\tau$ at $u = +\infty$ to the fixed
vector $\tau_\infty$ of~\eqref{eq:abjm_qss_defs}. A second one rescales
and mixes the components by powers of $\sqrt{2\pi h}$, as
\eqref{eq:Qrescaling} does. The limit $\aQ$ of $\mathbf{Q}$ is a matrix
of the form~\eqref{eq:abjm_Q_matrix} with components
$\aQ_1, \dots, \aQ_4$ and $\aQ_\circ$. It is analytic for
$\operatorname{Im} z > 0$, and its components have the structure
of~\eqref{eq:Qinner}, with two real densities $F$ and $f$,
\begin{equation}\label{eq:abjm_Q_densities}
\begin{aligned}
\aQ_1(z) &= \frac{i\pi\hat{\delta}^{3/2}e^{\hat{\delta}z}}{2\sqrt{2z}}
\int_{-\infty}^{\infty}\frac{F(z')}{z - z'}\,dz'\,, \\
\aQ_2(z) &= \frac{i\pi\hat{\delta}^{3/2}e^{\hat{\delta}z}}{\sqrt{2z}}
\Bigl(-\frac{z}{4} - \frac{1}{\hat{\delta}}
- \frac{1}{4}\int_{-\infty}^{\infty}z'F(z')\,dz'
+ \frac{1}{2}\int_{-\infty}^{\infty}\frac{f(z')}{z - z'}\,
dz'\Bigr)\,, \\
\aQ_{3}(z) &= i\,\overline{\aQ_{1}(-\bar{z})}\,, \qquad
\aQ_{4}(z) = i\,\overline{\aQ_{2}(-\bar{z})}\,, \qquad
\aQ_\circ^2 = 16\,(1 + \aQ_1\aQ_4 - \aQ_2\aQ_3)\,,
\end{aligned}
\end{equation}
and
\begin{equation}\label{eq:abjm_density_norm}
\int_{-\infty}^{\infty}F(z')\,dz' = 1\,, \qquad
\int_{-\infty}^{\infty}f(z')\,dz' = 0\,.
\end{equation}
The prefactors and the coefficient of $z$ in the bracket are fixed by the
limits of $\bB_1\bB_4$ and $\bB_2\bB_3$. The last relation
of~\eqref{eq:abjm_Q_densities} is $\Pf\aQ = -1$. The constant in the
bracket is fixed by the coefficient of $u^{-2}$
in~\eqref{eq:abjm_large_u}, whose limit is
\begin{equation}\label{eq:abjm_c_asymp}
\aQ_\circ = 4 + \frac{\pi^2\hat{\delta}^2}{z^2} + \mathcal{O}(z^{-3})\,.
\end{equation}
The point $z = 0$ is $u = 2h$, where $\mathbf{Q}$ is regular, so the
principal values of the integral in $\aQ_1$ and of the bracket in
$\aQ_2$ vanish there.

The vector $\tau$ is analytic in $\hat{y}$ away from its two cuts,
vanishes at $\hat{y} = 0$ and tends at $\hat{y} = \infty$ to
\begin{equation}\label{eq:abjm_qss_defs}
\tau_\infty = (e^{i\pi/4},\, 0,\, 0,\, e^{-i\pi/4})^{\mathsf T}\,.
\end{equation}
The cut at negative $\hat{y}$ is the image of the cut at positive
$\hat{y}$ under~\eqref{eq:abjm_K_diag}, so the Cauchy representation
of $\tau$ is
\begin{equation}\label{eq:abjm_tau_cauchy}
\tau(\hat{y}) = \tau_\infty + \frac{1}{2\pi i}\int_0^1
\left(\frac{I_4}{\hat{y}' - \hat{y}}
+ \frac{\mathbb{K}}{\hat{y}' + \hat{y}}\right)
\bigl(\tau(\hat{y}' + i0) - \tau(\hat{y}' - i0)\bigr)\,d\hat{y}'\,.
\end{equation}
The two relations
in~\eqref{eq:abjm_sym_Q_jumps} become the quantum spectral string of
ABJM theory,
\begin{align}\label{eq:abjm_shortcut_eq}
\tau(\hat{y} - i0) &= \aQ\chi\mathbb{K}\,\tau(\hat{y} + i0)\,,
& \hat{y} &\in (0, 1)\,, \\
\aQ(-z + i0) &= (I_4 - \tau\tau^{\mathsf T}\chi\mathbb{K})\,
\aQ(z + i0)\,(I_4 - \tau\tau^{\mathsf T}\chi\mathbb{K})^{\mathsf T}\,,
& z &> 0\,,
\label{eq:abjm_ext_gluing_star}
\end{align}
where in the first line $\aQ$ is evaluated at
$z = i\sqrt{-2\log\hat{y}}$ and in the second $\tau$ at
$\hat{y} = e^{z^2/2}$. The two lines are the counterparts of those
of~\eqref{eq:Qw_folded_index}. The first is the jump of the periodic
function across its cut, here the vector $\tau$ and there the matrix
$\omega$. The second is the gluing of $\aQ$ across the real axis, here
of a matrix by $\tau$ and there of a vector by $\omega$.
With~\eqref{eq:abjm_tau_cauchy} the first line is an integral equation
for the discontinuity of $\tau$. The unknowns are $\tau$, $F$, $f$ and
$\hat{\delta}$.

This completes the formalism. In $AdS_5 \times S^5$ the next step is
the count~\eqref{eq:quantisation}, which gives the level and reduces the
equations to those of a string polynomial. That step uses the
determinant \eqref{eq:taudef}, which in this case is trivial
\eqref{eq:abjm_det_decay}, and near $z = 0$ the local solution
of~\eqref{eq:abjm_shortcut_eq}--\eqref{eq:abjm_ext_gluing_star} is regular
for every $\hat{\delta}$. The QSS equations have to be solved 
therefore as they stand.

\subsection{Solutions at \texorpdfstring{$J = S = 1$}{J = S = 1}}
\label{subsec:abjm_results}

Solving~\eqref{eq:abjm_shortcut_eq}--\eqref{eq:abjm_ext_gluing_star}
numerically with $\hat{\delta}$ as one of the unknowns gives solutions
at
\begin{equation}\label{eq:abjm_levels}
\hat{\delta}^2 = 4n\,, \qquad n = 1, 2, 3, 4\,,
\end{equation}
to twelve digits for $n = 1, 2$ and nine digits for $n = 3, 4$. The
solution with $n = 1$ has $\bar{\Delta} \simeq 2\sqrt{g}$, the leading
term found from the numerical solution of the curve
in~\cite{Bombardelli:2018bqz}. In \texttt{abjm.tex} the
values~\eqref{eq:abjm_levels} are related to a fourth-order
differential equation that holds at fixed $u/(2h) > 1$ and whose
single-valued solutions have odd integer exponents. This gives
$\hat{\delta}^2 = 4n$ for all $n$ under two conditions on the moments of
$F$ and $f$. They hold on the four numerical solutions and
are not derived.

Corrections in $1/(2\pi h)$ around the solution with $n = 1$ follow
by
linearising~\eqref{eq:abjm_shortcut_eq}--\eqref{eq:abjm_ext_gluing_star},
as in Appendix~\ref{sec:states}, once $z$ in
$e^{\pm\hat{\delta}z}$ is replaced by its exact form 
$x^{\pm\bar\Delta}$ via
\begin{equation}\label{eq:abjm_zhukovsky_v}
\sqrt{2\pi h}\log x
= 2\sqrt{2\pi h}\,\operatorname{artanh}\frac{z}{2\sqrt{2\pi h}}\,.
\end{equation}
The coupling then enters through~\eqref{eq:abjm_zhukovsky_v}, through
the measure of the
densities at fixed $z$ and through the products of the $\bB$, which
replace~\eqref{eq:abjm_density_norm} beyond leading order. With the
expansion
\begin{equation}\label{eq:abjm_delta_series}
\Delta_{J,S} = \sum_{k \ge -1}\Delta_{J,S}^{(k)}\,g^{-k/2}\,,
\end{equation}
the numerical solution of the first two orders gives, to eleven and ten
digits,
\begin{equation}\label{eq:abjm_alpha1_alpha2}
\Delta_{1,1}^{(1)} = \frac{9}{16}\,, \qquad
\Delta_{1,1}^{(3)} = -\frac{81}{1024} - \frac{9}{4}\zeta_3\,,
\end{equation}
after all $\log 2$ terms cancel in the change from $2\pi h$ to $g$. These
two values were proposed in~\cite{Bombardelli:2018bqz} from a fit to the
numerical solution of the curve. The next three orders give
\begin{equation}\label{eq:abjm_alpha3_alpha4}
\Delta_{1,1}^{(5)} = 8.4187279(2)\,, \qquad
\Delta_{1,1}^{(7)} = -55.6966826(6)\,, \qquad
\Delta_{1,1}^{(9)} = 374.2139(1)\,.
\end{equation}

\subsection{Expansion in the spin}
\label{subsec:abjm_spin}

The dimensions at strong coupling also follow from $\mathbf{P}$ and
$\nu$, which are expanded in the spin around a protected point at finite
$h$, as done for the slope in~\cite{Gromov:2014eha}. At $J = 1$ the states
of odd spin are continued to
$(S, \Delta) = (-1, 0)$ with $e^{i\mathcal{P}} = -1$~\cite{Brizio:2024nso},
and the states of even spin are continued at any $J$ to
$(S, \Delta) = (0, J)$ with $e^{i\mathcal{P}} = 1$~\cite{Gromov:2014eha}.
Each order in the distance from the protected point is a linear
Riemann--Hilbert problem on $[-2h, 2h]$. For the odd spins it is solved
in \texttt{abjm.tex} and its expansion in $1/g$ gives the terms with
$S + 1$ and $(S + 1)^2$ in closed form, up to corrections of order
$he^{-\pi h}$.

Reaching the physical spins requires an assumption. The coefficient of
$g^{-k}$ in $\bar{\Delta}^2$ is taken to be a polynomial in $S$ of degree
at most $k + 2$~\cite{Gromov:2014eha,Bombardelli:2018bqz}, the counterpart
of~\eqref{eq:degree_bound}. Its terms of degree $k + 2$ and $k + 1$ are
then those of the classical energy of the folded string and of its
one-loop correction~\cite{Beccaria:2012qd}, which for the odd spins
includes one excitation in $\mathbb{CP}^3$. Through order $g^{-2}$ this
fixes all the terms with $(S + 1)^3$ and $(S + 1)^4$, and
\begin{equation}\label{eq:abjm_odd_D2}
\begin{aligned}
\bar{\Delta}_{1,S}^2 &= 2(S + 1)g + \frac{1}{4} - 2(S + 1)
+ \frac{3}{2}(S + 1)^2 \\
&\quad + \frac{1}{g}\left[\left(\frac{3}{4}
- \frac{9}{4}\zeta_3\right)(S + 1)^2 - \frac{3}{8}(S + 1)^3\right] \\
&\quad + \frac{1}{g^2}\left[\left(\frac{17}{16}
- \frac{27}{8}\zeta_3\right)(S + 1)^2
+ \frac{39\zeta_3 + 45\zeta_5 - 24}{16}(S + 1)^3
+ \frac{31}{64}(S + 1)^4\right] + \mathcal{O}(g^{-3})\,.
\end{aligned}
\end{equation}
The coefficient of $(S + 1)^3g^{-2}$ agrees with the numerical solution
of the Riemann--Hilbert problem at the third order.

For the even spins the coefficient of $S^ng^{-k}$ is also assumed to be a
polynomial in $(J + 1/2)^2$ of degree at most
$(k - n + 3)/2$~\cite{Gromov:2014eha}. The slope of~\cite{Gromov:2014eha}
and the folded string then determine
\begin{equation}\label{eq:abjm_even_D2}
\begin{aligned}
\bar{\Delta}_{J,S}^2 &= 2 S g + J(J + 1) + \frac{1}{4} - S + \frac{3}{2}S^2
+ \frac{1}{g}\left[J(J + 1) S + \left(\frac{5}{8}
- \frac{9}{4}\zeta_3\right)S^2 - \frac{3}{8}S^3\right] \\
&\quad + \frac{1}{g^2}\biggl[J(J + 1)\left(\left(1 - \frac{3}{4}\zeta_3
\right)S - \frac{1}{2}S^2\right) + \left(\frac{17}{16}
- \frac{3}{4}\zeta_3\right)S^2 \\
&\qquad\quad + \frac{39\zeta_3 + 45\zeta_5 - 19}{16}S^3
+ \frac{31}{64}S^4\biggr] + \mathcal{O}(g^{-3})\,,
\end{aligned}
\end{equation}
except for the coefficient $17/16 - 3\zeta_3/4$, which is identified from
a fifteen-digit evaluation of the term with $S^2$ at $J = 1$. The terms
through $1/g$ are those
of~\cite{Beccaria:2012qd,Gromov:2014eha,McLoughlin:2008he,Chester:2024esn}.

At $S = 1$ the rational terms with inverse powers of $g$
in~\eqref{eq:abjm_odd_D2} cancel,
\begin{equation}\label{eq:abjm_D11_squared}
\bar{\Delta}_{1,1}^2 = 4g + \frac{9}{4} - \frac{9\zeta_3}{g}
+ \frac{12\zeta_3 + 45\zeta_5}{2g^2} + \mathcal{O}(g^{-3})\,.
\end{equation}
The next two orders need the coefficients of $(S + 1)^3$ and $(S + 1)^4$
beyond the one-loop correction. They are evaluated numerically in
\texttt{abjm.tex} and identified there with combinations of zeta values,
where at order $g^{-4}$ the rational term of $\bar{\Delta}_{1,1}^2$ is
assumed to vanish as in~\eqref{eq:abjm_D11_squared}. The square root is
\begin{equation}\label{eq:abjm_konishi_dim}
\begin{aligned}
\Delta_{1,1} &= 2\sqrt{g} - \frac{1}{2} + \frac{9}{16\sqrt{g}}
- \left(\frac{81}{1024} + \frac{9}{4}\zeta_3\right)g^{-3/2}
+ \left(\frac{729}{32768} + \frac{273}{128}\zeta_3
+ \frac{45}{8}\zeta_5\right)g^{-5/2} \\
&\quad - \left(\frac{32805}{4194304} + \frac{5643}{8192}\zeta_3
+ \frac{5805}{256}\zeta_5 + \frac{945}{64}\zeta_7
+ \frac{729}{64}\zeta_3^2\right)g^{-7/2} \\
&\quad + \biggl(\frac{413343}{134217728} + \frac{79461}{262144}\zeta_3
+ \frac{338535}{16384}\zeta_5 + \frac{302085}{2048}\zeta_7
+ \frac{5355}{128}\zeta_9 \\
&\qquad\quad + \frac{61587}{2048}\zeta_3^2
+ \frac{6075}{64}\zeta_3\zeta_5\biggr)g^{-9/2}
+ \mathcal{O}(g^{-11/2})\,.
\end{aligned}
\end{equation}
All the coefficients agree with~\eqref{eq:abjm_alpha1_alpha2}
and~\eqref{eq:abjm_alpha3_alpha4} within the numerical errors. The
quantum spectral string does not use the assumption on the degree, so the
agreement supports both calculations. The next coefficient is known only
numerically, $\Delta_{1,1}^{(11)} = -3123.2174954$.

\begin{figure}[!t]
\tikzexternaldisable 
\input{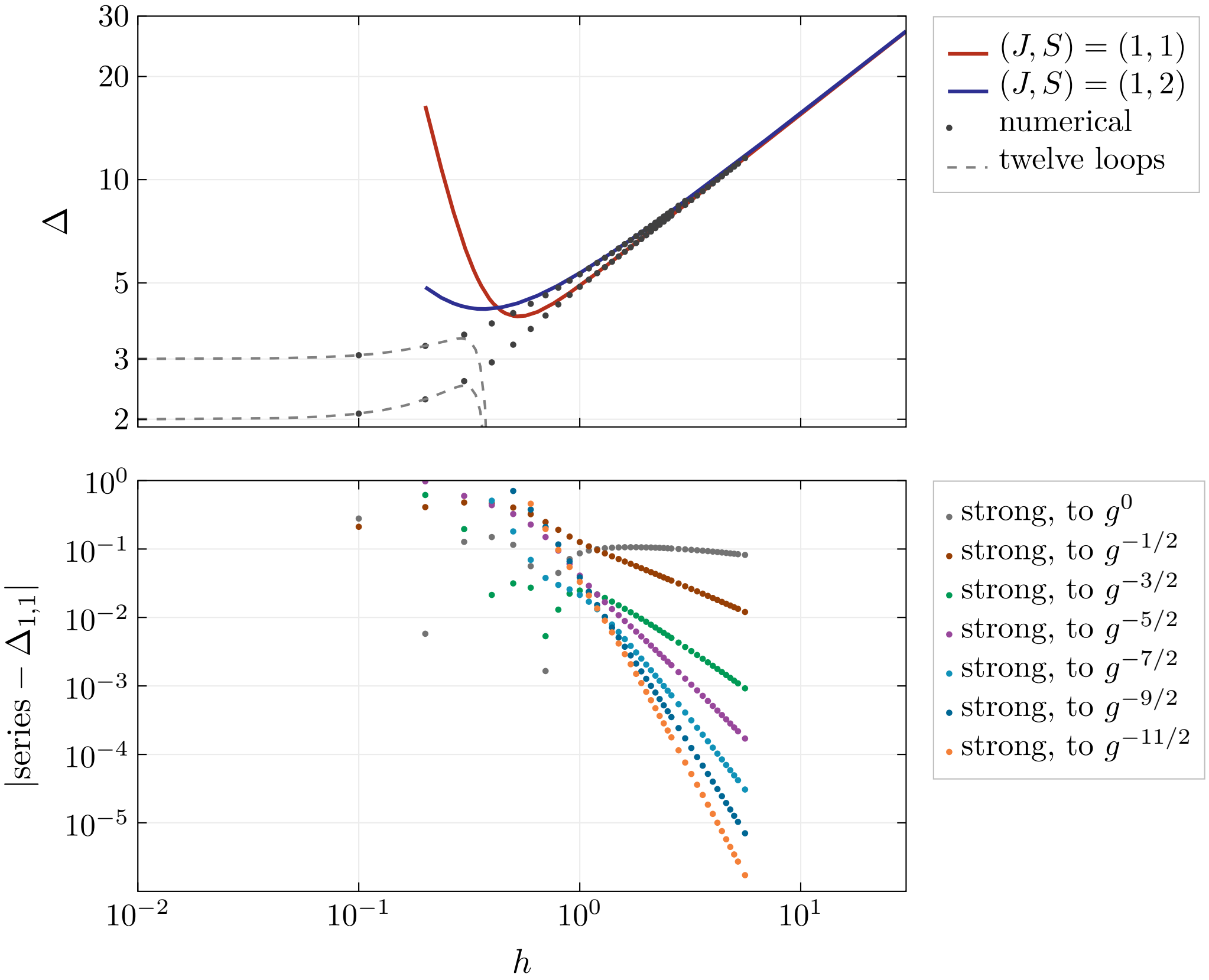}
\centering
\begin{tikzpicture}[x=1cm, y=1cm]
  \begin{scope}[yshift=5.2cm]
    \foreach \x in {0,2.473,4.947,7.42}
      \draw[gray!15] (\x,0) -- (\x,4.6);
    \foreach \y in {0.086,0.761,1.613,2.769,3.924,4.6}
      \draw[gray!15] (0,\y) -- (8.6,\y);
    \begin{scope}
      \clip (0,0) rectangle (8.6,4.6);
      \drawcurve[BrickRed, very thick]{abjm_overview_L1S1_strong}
      \drawcurve[Blue, very thick]{abjm_overview_L1S2_strong}
      \drawmarks[black!75]{1.0pt}{abjm_overview_L1S1_data}
      \drawmarks[black!75]{1.0pt}{abjm_overview_L1S2_data}
      \drawcurve[gray, thick, dashed]{abjm_overview_L1S1_weak}
      \drawcurve[gray, thick, dashed]{abjm_overview_L1S2_weak}
    \end{scope}
    \draw (0,0) rectangle (8.6,4.6);
    \foreach \x in {0,2.473,4.947,7.42}
      \draw (\x,0) -- (\x,0.10) (\x,4.6) -- (\x,4.50);
    \foreach \y/\lbl in {0.086/2, 0.761/3, 1.613/5, 2.769/10, 3.924/20, 4.6/30} {
      \draw (0,\y) -- (0.10,\y) (8.6,\y) -- (8.50,\y);
      \node[font=\footnotesize, anchor=east, inner sep=2.5pt] at (0,\y) {\lbl};
    }
    \node[font=\small, rotate=90, anchor=south] at (-0.65,2.3) {$\Delta$};
    \node[anchor=north west, draw=gray!50, fill=white, font=\footnotesize,
      inner sep=4pt] at (8.9,4.6) {%
      \begin{tabular}{@{}l@{\;}l@{}}
        \tikz\draw[BrickRed, very thick] (0,0) -- (0.45,0); & $(J, S) = (1, 1)$ \\
        \tikz\draw[Blue, very thick] (0,0) -- (0.45,0); & $(J, S) = (1, 2)$ \\
        \tikz\fill[black!75] (0.22,0) circle (1.0pt); &
          numerical \\
        \tikz\draw[gray, thick, dashed] (0,0) -- (0.45,0); &
          twelve loops
      \end{tabular}};
  \end{scope}

  \begin{scope}
    \foreach \x in {0,2.473,4.947,7.42}
      \draw[gray!15] (\x,0) -- (\x,4.6);
    \foreach \y in {0.767,1.533,2.3,3.067,3.833,4.6}
      \draw[gray!15] (0,\y) -- (8.6,\y);
    \begin{scope}
      \clip (0,0) rectangle (8.6,4.6);
      \drawmarks[black!55]{1.0pt}{abjm_ws_s0}
      \drawmarks[RawSienna]{1.0pt}{abjm_ws_s1}
      \drawmarks[ForestGreen]{1.0pt}{abjm_ws_s3}
      \drawmarks[Purple]{1.0pt}{abjm_ws_s5}
      \drawmarks[Cyan!70!black]{1.0pt}{abjm_ws_s7}
      \drawmarks[MidnightBlue]{1.0pt}{abjm_ws_s9}
      \drawmarks[Orange]{1.0pt}{abjm_ws_s11}
    \end{scope}
    \draw (0,0) rectangle (8.6,4.6);
    \foreach \x/\lbl in {0/$10^{-2}$, 2.473/$10^{-1}$, 4.947/$10^{0}$, 7.42/$10^{1}$} {
      \draw (\x,0) -- (\x,0.10) (\x,4.6) -- (\x,4.50);
      \node[font=\footnotesize, anchor=north, inner sep=2.5pt] at (\x,0) {\lbl};
    }
    \foreach \y/\lbl in {0.767/$10^{-5}$, 1.533/$10^{-4}$, 2.3/$10^{-3}$,%
        3.067/$10^{-2}$, 3.833/$10^{-1}$, 4.6/$10^{0}$} {
      \draw (0,\y) -- (0.10,\y) (8.6,\y) -- (8.50,\y);
      \node[font=\footnotesize, anchor=east, inner sep=2.5pt] at (0,\y) {\lbl};
    }
    \node[font=\small, anchor=north] at (4.3,-0.5) {$h$};
    \node[font=\small, rotate=90, anchor=south] at (-0.95,2.3)
      {$|\text{series} - \Delta_{1,1}|$};
    \node[anchor=north west, draw=gray!50, fill=white, font=\footnotesize,
      inner sep=4pt] at (8.9,4.6) {%
      \begin{tabular}{@{}l@{\;}l@{}}
        \tikz\fill[black!55] (0,0) circle (1.0pt); & strong, to $g^{0}$ \\
        \tikz\fill[RawSienna] (0,0) circle (1.0pt); & strong, to $g^{-1/2}$ \\
        \tikz\fill[ForestGreen] (0,0) circle (1.0pt); & strong, to $g^{-3/2}$ \\
        \tikz\fill[Purple] (0,0) circle (1.0pt); & strong, to $g^{-5/2}$ \\
        \tikz\fill[Cyan!70!black] (0,0) circle (1.0pt); & strong, to $g^{-7/2}$ \\
        \tikz\fill[MidnightBlue] (0,0) circle (1.0pt); & strong, to $g^{-9/2}$ \\
        \tikz\fill[Orange] (0,0) circle (1.0pt); & strong, to $g^{-11/2}$
      \end{tabular}};
  \end{scope}
\end{tikzpicture}
\caption{The top panel shows the series~\eqref{eq:abjm_konishi_dim}
for $\Delta_{1,1}$ and the series for $\Delta_{1,2}$
from~\eqref{eq:abjm_even_D2} as solid curves, with the numerical
solutions of~\cite{Bombardelli:2018bqz} and the weak coupling series
of~\cite{Anselmetti:2015mda}. The bottom panel shows the difference
between the partial sums of~\eqref{eq:abjm_konishi_dim}, with the next
term $-3123.2\,g^{-11/2}$, and the numerical values of
$\Delta_{1,1}$.}
\label{fig:abjm_spectrum}
\end{figure}

Figure~\ref{fig:abjm_spectrum} compares~\eqref{eq:abjm_konishi_dim}
and~\eqref{eq:abjm_even_D2} with the numerical solutions
of~\cite{Bombardelli:2018bqz}. At $h = 5.6$ the
series~\eqref{eq:abjm_konishi_dim} differs from them by
$7.0 \times 10^{-6}$, and by $1.7 \times 10^{-6}$ when the next term is
included. At $J = 1$ and $S = 2$ the coefficient
$\Delta_{1,2}^{(5)} = 12.4208947$ from~\eqref{eq:abjm_even_D2} differs
from the fit $12.420858(8)$ of~\cite{Bombardelli:2018bqz} by $4.6$ times
its quoted error.

Both expansions at $J = 1$ also determine a Regge
trajectory~\eqref{eq:regge_traj_def}, where $j = S + 2$ is the spin of
the component of the multiplet used in~\cite{Brizio:2024nso}. Solving
$\bar{\Delta} = 0$ for $S$ in~\eqref{eq:abjm_even_D2}
and~\eqref{eq:abjm_odd_D2} gives the intercepts
\begin{equation}\label{eq:abjm_intercepts}
\begin{aligned}
\text{even } S\,:\quad j_0 &= 2 - \frac{9}{8g} - \frac{9}{16g^2}
- \frac{27}{256g^3} + \frac{297(1 + 2\zeta_3)}{1024g^4}
+ \mathcal{O}(g^{-5})\,, \\
\text{odd } S\,:\quad j_0 &= 1 - \frac{1}{8g} - \frac{1}{8g^2}
- \frac{35}{256g^3} - \frac{85 - 9\zeta_3}{512g^4}
+ \mathcal{O}(g^{-5})\,.
\end{aligned}
\end{equation}
The higher orders and the diffusion coefficients are in
\texttt{abjm.tex}. Through order $g^{-6}$ the intercept of the even
spins agrees at $h = 2$ with the finite-coupling value
of~\cite{Brizio:2024nso} within $3.1 \times 10^{-8}$.

\section{\texorpdfstring{$AdS_3\times S^3\times T^4$}{AdS3xS3xT4}}
\label{sec:ads3}

Strings on $AdS_3 \times S^3 \times T^4$ with pure Ramond--Ramond flux
have a quantum spectral curve with two $\mathfrak{psu}(1,1|2)$
wings~\cite{Cavaglia:2021eqr,Ekhammar:2021pys,Cavaglia:2022xld,
Ekhammar:2026ykk,Ekhammar:2024kzp,Cavaglia:2026scj,Cavaglia:2026tqc}. It
builds on the integrability of the classical
string~\cite{Babichenko:2009dk} and on the worldsheet
$S$-matrix~\cite{OhlssonSax:2011ms,Borsato:2013qpa,Borsato:2014hja,%
Frolov:2021fmj}, reviewed in~\cite{Sfondrini:2014via}. This appendix takes
its strong coupling limit as in Appendix~\ref{sec:deriveQSS} and defines the
$AdS_3$ quantum spectral string. Each wing carries a two-component vector in
place of the four-component $\mathbf{Q}$, and the gluing relates the vector
of one wing to that of the other. With this change every step of
Sections~\ref{sec:main_polynomial} to~\ref{sec:main_energies} goes through. Each wing has
a determinant as in Appendix~\ref{sec:sol}, its
zeros at strong coupling are the roots of a string polynomial, and the
conditions at the roots are polynomial equations. Because the reflection
$z \to -z$ exchanges the wings, the string polynomial is not even in $z$,
and the dimensions are series in $\lambda_h^{-1/4}$, where
$AdS_5 \times S^5$ has $\lambda^{-1/2}$. The result is the
dimension~\eqref{eq:ads3_delta_boxed} of the lowest state of even spin $S$
through order $\lambda_h^{-3/2}$, whose first terms at $S = 2$ are
\eqref{eq:ads3_main}. The derivations are in the ancillary file
\texttt{ads3.tex}.

The spectral parameter and the Zhukovsky variable are related by
\begin{equation}\label{eq:ads3_coupling}
u = h\left(x + \frac{1}{x}\right)\,, \qquad
\lambda_h = 16\pi^2 h^2\,,
\end{equation}
with $h$ in place of $g$ in~\eqref{eq:coupling}
and~\eqref{eq:Zhukovsky}. A state carries the dimension $\Delta$, the spin
$S$ and two $S^3$ charges $J$ and $K$, where $(J - K)/2$ and $(J + K)/2$ are
the angular momenta of the two wings.

\subsection{The quantum spectral curve}
\label{subsec:ads3_qsc}

The formulation in this case involves 
a pair of two-component vectors $\mathbf{P}$, $\mathbf{Q}$ and a
$2 \times 2$ matrix $\cQ$ of determinant
$1$~\cite{Cavaglia:2021eqr,Ekhammar:2021pys}---one for 
every $\mathfrak{psu}(1,1|2)$ wing. The wings are labelled $l$
and $r$, with indices $a, k \in \{1, 2\}$ on wing $l$ and
$\dot a, \dot k \in \{\dot 1, \dot 2\}$ on wing $r$. On wing $l$ they
satisfy
\begin{equation}\label{eq:ads3_QQ}
\cQ_l^- = \bigl(I_2 + \mathbf{P}_l\mathbf{P}_l^{\mathsf T}\epsilon\bigr)
\cQ_l^+\,, \qquad
\mathbf{Q}_l = (\cQ_l^+)^{\mathsf T}\epsilon\,\mathbf{P}_l\,, \qquad
\epsilon = \begin{pmatrix} 0 & 1 \\ -1 & 0 \end{pmatrix}\,,
\end{equation}
with $\epsilon$ in place of $\chi$ of~\eqref{eq:chi}, and likewise 
for wing $r$. At large $u$,
\begin{equation}\label{eq:ads3_powers}
\begin{aligned}
\mathbf{P}_1 &\sim \bA_1 u^{-(J - K)/2 - 1}\,, &
\mathbf{P}_2 &\sim \bA_2 u^{(J - K)/2}\,, &
\mathbf{Q}_1 &\sim \bB_1 u^{(\Delta - S)/2}\,, &
\mathbf{Q}_2 &\sim \bB_2 u^{-(\Delta - S)/2 - 1}\,, \\
\mathbf{P}_{\dot 1} &\sim \bA_{\dot 1} u^{-(J + K)/2}\,, &
\mathbf{P}_{\dot 2} &\sim \bA_{\dot 2} u^{(J + K)/2 - 1}\,, &
\mathbf{Q}_{\dot 1} &\sim \bB_{\dot 1} u^{(\Delta + S)/2 - 1}\,, &
\mathbf{Q}_{\dot 2} &\sim \bB_{\dot 2} u^{-(\Delta + S)/2}\,,
\end{aligned}
\end{equation}
and the relations~\eqref{eq:ads3_QQ} fix the products of the coefficients,
\begin{equation}\label{eq:ads3_BB}
\bB_1\bB_2 = -\frac{i}{4}\,
\frac{(\Delta - S + 1)^2 - (J - K + 1)^2}{\Delta - S + 1}\,, \qquad
\bB_{\dot 1}\bB_{\dot 2} = -\frac{i}{4}\,
\frac{(\Delta + S - 1)^2 - (J + K - 1)^2}{\Delta + S - 1}\,.
\end{equation}
We restrict to the parity-symmetric states of~\cite{Ekhammar:2026ykk} in the
$\slf(2)$ sector, which have even spin $S$ and $K = 0$, and set $K = 0$ in
the rest of this appendix.

On the cut $[-2h, 2h]$ the continuations $\tilde{\mathbf{Q}}_l$ and
$\tilde{\mathbf{Q}}_r$ of $\mathbf{Q}_l$ and $\mathbf{Q}_r$ to the lower
half-plane are each glued to the vector of the other wing,
\begin{equation}\label{eq:ads3_gluing}
\tilde{\mathbf{Q}}_r = \dot G\,\omega_l\,\mathbf{Q}_l\,, \qquad
\tilde{\mathbf{Q}}_l = G\,\omega_r\,\mathbf{Q}_r\,,
\end{equation}
where $\omega_l$ and $\omega_r$ are $i$-periodic matrices of determinant
$1$, and $G$ and $\dot G$ are constant off-diagonal matrices with
$\dot G = G^{-1}$ and $\det G = 1$ for even $S$. This replaces the first
relation in~\eqref{eq:Qwsystem}, which glues $\mathbf{Q}$ to itself. The
off-diagonal form of $G$ is found in~\cite{Cavaglia:2022xld} under a
condition on the continuation of $\mathbf{P}$ twice through the cut, which
is not checked for the solutions of this appendix. The steps leading
to~\eqref{eq:omegajump} apply to~\eqref{eq:ads3_QQ}
and~\eqref{eq:ads3_gluing} and give, for $u \in (-2h, 2h)$ and with
$\mathbf{Q}_l$ and $\mathbf{Q}_r$ evaluated at $u + i0$,
\begin{equation}\label{eq:ads3_mult_jump}
\begin{aligned}
(\dot G\omega_l)_-
&= \bigl(I_2 + \mathbf{Q}_r\mathbf{Q}_r^{\mathsf T}\epsilon\bigr)\,
(\dot G\omega_l)_+\,
\bigl(I_2 - \mathbf{Q}_l\mathbf{Q}_l^{\mathsf T}\epsilon\bigr)\,, \\
(G\omega_r)_-
&= \bigl(I_2 + \mathbf{Q}_l\mathbf{Q}_l^{\mathsf T}\epsilon\bigr)\,
(G\omega_r)_+\,
\bigl(I_2 - \mathbf{Q}_r\mathbf{Q}_r^{\mathsf T}\epsilon\bigr)\,.
\end{aligned}
\end{equation}
Each jump has the form of~\eqref{eq:omegajump}, with the vector of one wing
on the left and that of the other on the right.

\subsection{The quantum spectral string}
\label{subsec:ads3_qss}

Near $u = 2h$ the limit $h \to \infty$ is that of
Appendix~\ref{sec:deriveQSS} with $g$ replaced by $h$. The coordinates are
$z = 2\sqrt{2\pi h}\,(x - 1)/(x + 1)$ of~\eqref{eq:wzdef} and
$y = e^{2\pi(u - 2h)}$ of~\eqref{eq:qdef}, with $y \to\exp(z^2)$. The long
cut $u > 2h$ becomes the real axis of $z$, on which $x \to 1/x$ is
$z \to -z$, and the short cut becomes the positive imaginary axis, which
is $y \in (0, 1)$. The factors $x^{\pm\Delta/2}$ of $\mathbf{Q}_1$ and
$\mathbf{Q}_2$ become $e^{\pm\hat\delta z}$ with
\begin{equation}\label{eq:ads3_deltahat}
\hat\delta = \lim_{h \to \infty}\frac{\Delta}{2\sqrt{2\pi h}}
= \lim_{h \to \infty}\frac{\Delta}{\sqrt{2}\,\lambda_h^{1/4}}\,,
\end{equation}
which is~\eqref{eq:Deltahat} with the unshifted $\Delta$ in place of
$\bar\Delta$. We assume, as for~\eqref{eq:Qinner}, that the
discontinuities of $\mathbf{Q}_l$ across the long cut are concentrated at
$z = \mathcal{O}(1)$. The large coupling 
limits $\aQ_l(z)$ and $\aQ_r(z)$ of
$\mathbf{Q}_l$ and $\mathbf{Q}_r$ at fixed $z$ are then analytic for
$\operatorname{Im} z > 0$. Away from $u = \pm 2h$ the factors $u^{-S/2}$ and
$u^{S/2 - 1}$ that multiply $x^{\pm\Delta/2}$ in~\eqref{eq:ads3_powers} become
the same powers of $\sqrt{u^2 - 4h^2}$, as for $AdS_5$
in~\eqref{eq:n1_outer}, and near $u = 2h$ this is proportional to $z$. At
large $z$ off the real axis therefore
\begin{equation}\label{eq:ads3_Q_asymp}
\aQ_1(z) \simeq \hat{\bB}_1\,e^{\hat\delta z}z^{-\frac{S}{2}}\,, \qquad
\aQ_2(z) \simeq \hat{\bB}_2\,e^{-\hat\delta z}z^{\frac{S}{2} - 1}\,, \qquad
\hat{\bB}_1\hat{\bB}_2 = -\frac{i\pi\hat\delta}{2}\,.
\end{equation}
Unlike in~\eqref{eq:Q_asymp_summary}, each exponential
$e^{\pm\hat\delta z}$ appears only once, so the powers are fixed by $S$ and
there is no $\sigma$.

The periodic matrices are functions of $y$, analytic on
$\bC\setminus[0, 1]$, with determinant $1$ and
$\omega_l(\infty) = \omega_r(\infty) = I_2$.
The jumps~\eqref{eq:ads3_mult_jump} and the
gluing~\eqref{eq:ads3_gluing} on the long cut become the $AdS_3$ quantum
spectral string,
\begin{equation}\label{eq:ads3_QSS}
\begin{aligned}
(\dot G\omega_l)_- &= \bigl(I_2 + \aQ_r\aQ_r^{\mathsf T}\epsilon\bigr)\,
(\dot G\omega_l)_+\,
\bigl(I_2 - \aQ_l\aQ_l^{\mathsf T}\epsilon\bigr)\,, & y &\in (0, 1)\,, \\
(G\omega_r)_- &= \bigl(I_2 + \aQ_l\aQ_l^{\mathsf T}\epsilon\bigr)\,
(G\omega_r)_+\,
\bigl(I_2 - \aQ_r\aQ_r^{\mathsf T}\epsilon\bigr)\,, & y &\in (0, 1)\,, \\
\aQ_r(-z + i0) &= (\dot G\omega_l)(e^{z^2})\,\aQ_l(z + i0)\,, & z &> 0\,, \\
\aQ_l(-z + i0) &= (G\omega_r)(e^{z^2})\,\aQ_r(z + i0)\,, & z &> 0\,,
\end{aligned}
\end{equation}
with $\aQ_l$ and $\aQ_r$ evaluated at $z = i\sqrt{-\log y}$ in the first
two lines.
This is~\eqref{eq:Qw_folded_index} with two vectors and two matrices in
place of one of each. The parity~\eqref{eq:Qparity} of $\aQ$ is replaced
by the exchange of the wings,
\begin{equation}\label{eq:ads3_exchange}
\aQ_r(-z) = \dot G\,\aQ_l(z)\,,
\end{equation}
so that~\eqref{eq:ads3_QSS} is a set of equations on $\aQ_l$ and
$\omega_l$ alone.

\subsection{Leading order string polynomials}
\label{subsec:ads3_leading}

The construction of Appendix~\ref{sec:sol} applies to each of the
first two lines of~\eqref{eq:ads3_QSS}. Each wing has a Fredholm
determinant and a vector, $\aq_l$ or $\aq_r$, at the endpoint of the cut,
with $\aq_r(-z) = \dot G\,\aq_l(z)$ as in~\eqref{eq:ads3_exchange}.
The pairing of two vectors is now
$\langle a, b\rangle = a^{\mathsf T}\epsilon\,b$. At a pole of $\aq_l$ the
Laurent condition~\eqref{eq:laurent_z_cond} is unchanged, and the residue
condition~\eqref{eq:polemonodromy} fixes the residue of
$\langle \aq_l, d\aq_l\rangle/(2\pi i)$ to $1$. As in~\eqref{eq:NJ_ansatz},
solutions are sought with
\begin{equation}\label{eq:ads3_Phi_ansatz}
\aq_l(z) = \begin{pmatrix}
\hat{\bB}_1\,e^{\hat\delta z}\,\dfrac{N_1(z)}{\tau_l(z)} \\[6pt]
\hat{\bB}_2\,e^{-\hat\delta z}\,\dfrac{N_2(z)}{\tau_l(z)}
\end{pmatrix}\,,
\end{equation}
where $\tau_l$, $N_1$ and $N_2$ are polynomials with leading coefficient $1$,
and the roots of $\tau_l$ are simple. The exponentials cancel in the pairing
of $\aq_l$ with its derivative, which is therefore a rational function of
$z$. Its poles are the roots of $\tau_l$, with residue $1$, and at large
$z$, where $\aq_l$ approaches $\aQ_l$, \eqref{eq:ads3_Q_asymp} gives
$N_1N_2/\tau_l^2 \simeq 1/z$. The determinant
identity~\eqref{eq:current_logP} and the count~\eqref{eq:quantisation} of
the poles become
\begin{equation}\label{eq:ads3_current_exact}
\frac{\langle \aq_l(z), \partial_z\aq_l(z)\rangle}{2\pi i}
= \frac{\hat\delta}{4}\,
\frac{2\hat\delta N_1N_2 - N_1\partial_zN_2 + N_2\partial_zN_1}
{\tau_l^2}
= \frac{\partial_z\tau_l}{\tau_l}\,, \qquad
\hat\delta^2 = 2L\,, \qquad L = \deg\tau_l\,.
\end{equation}
The left-hand side is $\partial_z\log\det(I - K_{l,t})$,
so the determinant of wing $l$ is $\tau_l(z)$ up to a constant, and that
of wing $r$ is $\tau_l(-z)$. In $AdS_5 \times S^5$ the roots $\pm z_*$ of
$\tau(z^2)$ are poles of the same vector. Here $z_*$ is a pole of $\aq_l$
and $-z_*$ a pole of $\aq_r$, and $\tau_l$ need not be even. The level
$L$ again counts the pairs, and~\eqref{eq:ads3_current_exact} is the
spectrum~\eqref{eq:flat_spectrum} at large $\lambda_h$,
$\Delta^2 \simeq 4L\sqrt{\lambda_h}$. The lowest states of spin $S$ have
$L = S/2$.

The conditions at the roots are polynomial equations, obtained as
in Appendix~\ref{sec:leading_solutions}. The Laurent
identity~\eqref{eq:TN_poly_z} and the residue
identity~\eqref{eq:current_poly_id} become
\begin{gather}\label{eq:ads3_pole_poly}
4z\,\partial_z\tau_l\,\partial_zN_{1,2}
+ \Bigl[\bigl(\pm 4\hat\delta z + 4z^2
+ 2\bigr)\partial_z\tau_l - 2z\,\partial_z^2\tau_l\Bigr]N_{1,2}
\equiv 0 \pmod{\tau_l}\,, \\
2\hat\delta N_1N_2 - N_1\partial_zN_2 + N_2\partial_zN_1
= \frac{4}{\hat\delta}\,\tau_l\,\partial_z\tau_l\,,
\label{eq:ads3_current_poly}
\end{gather}
with the upper sign for $N_1$ and the lower sign for $N_2$. The
powers of $z$ in~\eqref{eq:ads3_Q_asymp} fix the degrees
$\deg N_1 = L - S/2$ and $\deg N_2 = L + S/2 - 1$.

At $L = S/2$ the degree of $N_1$ is zero and $N_1 = 1$. For $S = 2$ and
$\tau_l = z - z_*$ the Laurent identity for $N_1$ is
\begin{equation}\label{eq:ads3_double_root}
4z_*^2 + 4\hat\delta z_* + 2
= (2z_* + \hat\delta)^2 - \hat\delta^2 + 2 = 0\,,
\end{equation}
and at $\hat\delta^2 = 2$ the solution is
\begin{equation}\label{eq:ads3_S2_sol}
\hat\delta = \sqrt{2}\,, \qquad
\tau_l(z) = z + \frac{1}{\sqrt{2}}\,, \qquad
N_1(z) = 1\,, \qquad
N_2(z) = z + \frac{3}{2\sqrt{2}}\,.
\end{equation}
The root $z_* = -1/\sqrt{2}$ is a double root
of~\eqref{eq:ads3_double_root}. At finite coupling this equation is
corrected at relative order $\lambda_h^{-1/2}$, which moves $z_*$ at order
$\lambda_h^{-1/4}$. This is the origin of the quarter powers. In
$AdS_5 \times S^5$ the roots of $\tau(z^2) = z^2 - 1$ are simple roots of
their equation and move at order $\lambda^{-1/2}$.

When $J$ grows as $\sqrt{h}$ the double root splits into
\begin{equation}\label{eq:ads3_level1_sheets}
z_* = -\frac{\hat\delta \pm \hat\jmath}{2}\,, \qquad
\hat\jmath = \lim_{h\to\infty}\frac{J}{2\sqrt{2\pi h}}\,,
\end{equation}
with $\hat\delta^2 = 2 + \hat\jmath^2$, so $\hat\jmath = 0$ is an exceptional
point as in Appendix~\ref{sec:continuation_reflection}.

For higher spin and $N_1 = 1$, the Laurent identity for $N_1$ states
that the bracket in~\eqref{eq:ads3_pole_poly} is $\tau_l$ times a
polynomial of degree one in $z$, and~\eqref{eq:ads3_current_poly} is a
first-order equation for $N_2$. For every even $S$ the solution obeys
\begin{equation}\label{eq:ads3_lowest_ode}
z\,\partial_z^2\tau_l - \bigl(2z^2 + 2\hat\delta z + 1\bigr)\partial_z\tau_l
+ \hat\delta\bigl(\hat\delta z + 1\bigr)\tau_l = 0\,, \qquad
\bigl(2\hat\delta - \partial_z\bigr)N_2
= \frac{4}{\hat\delta}\,\tau_l\,\partial_z\tau_l\,,
\qquad \hat\delta = \sqrt{S}\,.
\end{equation}
The first equation has one polynomial solution with leading
coefficient $1$, the shifted Hermite polynomial corrected by its
derivative,
$\tau_l = 2^{-S/2}\bigl(H_{S/2}(z + \hat\delta)
- H_{S/2}'(z + \hat\delta)/\hat\delta\bigr)$, as shown in the ancillary
note \texttt{ads3.tex}. Its roots are simple and
negative, so the determinant has no zero on the cut. For $S = 4$ it is
$\tau_l = z^2 + 3z + 3/2$. At the roots of $\tau_l$ the current
equation~\eqref{eq:ads3_current_poly} gives
$\partial_zN_2 = 2\hat\delta N_2$, so the condition~\eqref{eq:ads3_pole_poly}
for $N_2$ follows from the one for $N_1$. There is therefore exactly one
string polynomial with $L = S/2$ at every even spin.

Higher levels are solved in the same way. At spin $S = 2$ there is a
string polynomial at every level $L$, expressed through the Hermite polynomial
$H_L$,
\begin{equation}\label{eq:ads3_hermite}
\tau_l(z) = (2i)^{-L}\Bigl[H_L(iz)
+ \frac{\partial_zH_L(iz)}{\sqrt{2L}}\Bigr]\,, \qquad
\hat\delta = \sqrt{2L}\,,
\end{equation}
which is~\eqref{eq:ads3_S2_sol} at $L = 1$ and $z^2 + z + 1/2$ at
$L = 2$. At $L = 2$ there are two further string polynomials, and
Table~\ref{tab:ads3_level2_S2} lists the first corrections to the
dimensions of all three, computed as in the next subsection. In
Appendix~\ref{sec:splitting} the level-two states share the coefficient of
$\lambda^0$ in $\bar\Delta^2$ and split at order $\lambda^{-1/2}$. Here
the three polynomials differ, and the dimensions split at order
$\lambda_h^0$ in $\Delta^2$. No numerical solution of the curve is
available at this level for comparison.

At $\hat\jmath \ne 0$ the three string polynomials are the sheets of one curve
of genus one, given in \texttt{ads3.tex}, and are connected by continuation
around its exceptional points, as in Appendix~\ref{sec:level_three}.

\begin{table}[htbp]
\centering
\small
\renewcommand{\arraystretch}{1.35}
\begin{tabular}{@{}ccc@{}}
\toprule
$\tau_l(z)$ & $\lambda_h^0$ in $\Delta^2$ & $\lambda_h^{-1/2}$ in $\Delta$ \\
\midrule
$z^2 + z + 1/2$ & $J^2$ & $J/6$ \\
$z^2 + z - (5 - \sqrt{33})/8$ & $J^2 + 9 - \sqrt{33}$ &
$(11 + 17\sqrt{33})J/264$ \\
$z^2 + z - (5 + \sqrt{33})/8$ & $J^2 + 9 + \sqrt{33}$ &
$(11 - 17\sqrt{33})J/264$ \\
\bottomrule
\end{tabular}
\caption{The three string polynomials with $S = 2$ and $L = 2$, where
$\Delta^2 = 8\lambda_h^{1/2} + \mathcal{O}(\lambda_h^0)$.}
\label{tab:ads3_level2_S2}
\end{table}

\subsection{Strong coupling expansion}
\label{subsec:ads3_results}

The dimensions at finite coupling are obtained by expanding around
the string polynomials of the previous subsection in powers of
$\lambda_h^{-1/4}$, with the steps of
Appendix~\ref{sec:states}. At finite $h$ the vector $\aq_l$ keeps
the form~\eqref{eq:ads3_Phi_ansatz} with $x^{\pm\Delta/2}$ in place of
$e^{\pm\hat\delta z}$ and the same $\hat{\bB}_{1,2}$, while the degrees of
$N_{1,2}$ grow with the order and their leading coefficients are no longer $1$, the number $L$ of
roots of $\tau_l$ at $|z| \ll \sqrt{h}$ does not change, the Laurent condition
is~\eqref{eq:finite_laurent} with $g$ replaced by $h$, and $\mathbf{Q}_l$
follows from $\aq_l$ as in~\eqref{eq:backward_volterra}. The dimension enters
through~\eqref{eq:ads3_BB}, the coefficients of $\mathbf{Q}_l$ at
$x \to \infty$ and, with~\eqref{eq:ads3_exchange}, at $x \to 0$. Each order in
$\lambda_h^{-1/4}$ is a linear system for the corrections to $\tau_l$, $N_1$,
$N_2$ and $\Delta$. These equations are invariant under
\begin{equation}\label{eq:ads3_sign_flip}
\sqrt{h} \to -\sqrt{h}\,, \qquad x \to \frac{1}{x}\,, \qquad
\Delta \to -\Delta\,, \qquad J \to -J\,,
\end{equation}
which preserves $z$, $x^{\pm\Delta/2}$ and $\Delta/\lambda_h^{1/4}$ and
exchanges $\bB_1\bB_2$ with $-\bB_{\dot 1}\bB_{\dot 2}$. The coefficient
of $\lambda_h^{-j/4}$ in $\Delta/\lambda_h^{1/4}$ is therefore even in $J$
for even $j$ and odd in $J$ for odd $j$, and it vanishes at $j = 1$,
where it does not depend on $J$.

\begin{figure}[htbp]
\tikzexternaldisable 
\input{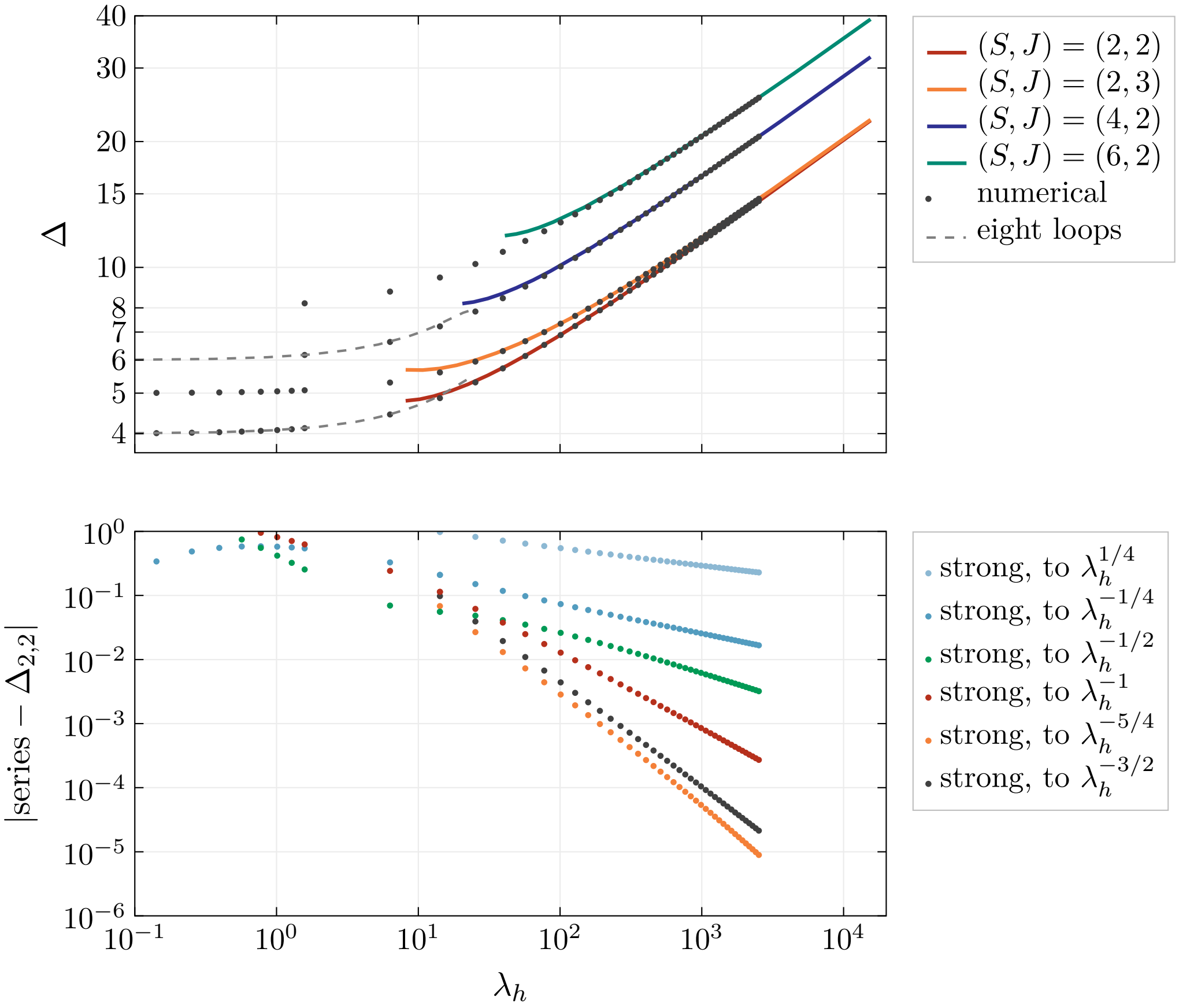}
\centering
\begin{tikzpicture}[x=1cm, y=1cm]
  \begin{scope}[yshift=5.3cm]
    \foreach \x in {0,1.622,3.245,4.867,6.489,8.112}
      \draw[gray!15] (\x,0) -- (\x,5.0);
    \foreach \y in {0.219,0.682,1.061,1.381,1.658,2.121,2.963,3.561,4.403,5.0}
      \draw[gray!15] (0,\y) -- (8.6,\y);
    \begin{scope}
      \clip (0,0) rectangle (8.6,5.0);
      \drawcurve[BrickRed, very thick]{ads3_overview_strong_S2J2}
      \drawcurve[Orange, very thick]{ads3_overview_strong_S2J3}
      \drawcurve[Blue, very thick]{ads3_overview_strong_S4J2}
      \drawcurve[PineGreen, very thick]{ads3_overview_strong_S6J2}
      \drawmarks[black!75]{1.0pt}{ads3_overview_data_S2J2}
      \drawmarks[black!75]{1.0pt}{ads3_overview_data_S2J3}
      \drawmarks[black!75]{1.0pt}{ads3_overview_data_S4J2}
      \drawmarks[black!75]{1.0pt}{ads3_overview_data_S6J2}
      \drawcurve[gray, thick, dashed]{ads3_overview_weak_S2J2}
      \drawcurve[gray, thick, dashed]{ads3_overview_weak_S4J2}
    \end{scope}
    \draw (0,0) rectangle (8.6,5.0);
    \foreach \x in {0,1.622,3.245,4.867,6.489,8.112}
      \draw (\x,0) -- (\x,0.10) (\x,5.0) -- (\x,4.90);
    \foreach \y/\lbl in {0.219/4, 0.682/5, 1.061/6, 1.381/7, 1.658/8,%
        2.121/10, 2.963/15, 3.561/20, 4.403/30, 5.0/40} {
      \draw (0,\y) -- (0.10,\y) (8.6,\y) -- (8.50,\y);
      \node[font=\footnotesize, anchor=east, inner sep=2.5pt] at (0,\y) {\lbl};
    }
    \node[font=\small, rotate=90, anchor=south] at (-0.65,2.5) {$\Delta$};
    \node[anchor=north west, draw=gray!50, fill=white, font=\footnotesize,
      inner sep=4pt] at (8.9,5.0) {%
      \begin{tabular}{@{}l@{\;}l@{}}
        \tikz\draw[BrickRed, very thick] (0,0) -- (0.45,0); & $(S, J) = (2, 2)$ \\
        \tikz\draw[Orange, very thick] (0,0) -- (0.45,0); & $(S, J) = (2, 3)$ \\
        \tikz\draw[Blue, very thick] (0,0) -- (0.45,0); & $(S, J) = (4, 2)$ \\
        \tikz\draw[PineGreen, very thick] (0,0) -- (0.45,0); & $(S, J) = (6, 2)$ \\
        \tikz\fill[black!75] (0.22,0) circle (1.0pt); &
          numerical \\
        \tikz\draw[gray, thick, dashed] (0,0) -- (0.45,0); &
          eight loops
      \end{tabular}};
  \end{scope}

  \begin{scope}
    \foreach \x in {0,1.622,3.245,4.867,6.489,8.112}
      \draw[gray!15] (\x,0) -- (\x,4.4);
    \foreach \y in {0,0.733,1.467,2.2,2.933,3.667,4.4}
      \draw[gray!15] (0,\y) -- (8.6,\y);
    \begin{scope}
      \clip (0,0) rectangle (8.6,4.4);
      \drawmarks[MidnightBlue!35]{1.0pt}{ads3_S2J2_rs0}
      \drawmarks[MidnightBlue!55]{1.0pt}{ads3_S2J2_rs2}
      \drawmarks[ForestGreen]{1.0pt}{ads3_S2J2_rs3}
      \drawmarks[BrickRed]{1.0pt}{ads3_S2J2_rs4}
      \drawmarks[Orange]{1.0pt}{ads3_S2J2_rs6}
      \drawmarks[black!75]{1.0pt}{ads3_S2J2_rs7}
      \drawmarks[MidnightBlue!35]{1.0pt}{ads3_S2J2_rs0_low}
      \drawmarks[MidnightBlue!55]{1.0pt}{ads3_S2J2_rs2_low}
      \drawmarks[ForestGreen]{1.0pt}{ads3_S2J2_rs3_low}
      \drawmarks[BrickRed]{1.0pt}{ads3_S2J2_rs4_low}
    \end{scope}
    \draw (0,0) rectangle (8.6,4.4);
    \foreach \x/\lbl in {0/$10^{-1}$, 1.622/$10^{0}$, 3.245/$10^{1}$,%
        4.867/$10^{2}$, 6.489/$10^{3}$, 8.112/$10^{4}$} {
      \draw (\x,0) -- (\x,0.10) (\x,4.4) -- (\x,4.30);
      \node[font=\footnotesize, anchor=north, inner sep=2.5pt] at (\x,0) {\lbl};
    }
    \foreach \y/\lbl in {0/$10^{-6}$, 0.733/$10^{-5}$, 1.467/$10^{-4}$,%
        2.2/$10^{-3}$, 2.933/$10^{-2}$, 3.667/$10^{-1}$, 4.4/$10^{0}$} {
      \draw (0,\y) -- (0.10,\y) (8.6,\y) -- (8.50,\y);
      \node[font=\footnotesize, anchor=east, inner sep=2.5pt] at (0,\y) {\lbl};
    }
    \node[font=\small, anchor=north] at (4.3,-0.5) {$\lambda_h$};
    \node[font=\small, rotate=90, anchor=south] at (-0.95,2.2)
      {$|\text{series} - \Delta_{2,2}|$};
    \node[anchor=north west, draw=gray!50, fill=white, font=\footnotesize,
      inner sep=4pt] at (8.9,4.4) {%
      \begin{tabular}{@{}l@{\;}l@{}}
        \tikz\fill[MidnightBlue!35] (0,0) circle (1.0pt); &
          strong, to $\lambda_h^{1/4}$ \\
        \tikz\fill[MidnightBlue!55] (0,0) circle (1.0pt); &
          strong, to $\lambda_h^{-1/4}$ \\
        \tikz\fill[ForestGreen] (0,0) circle (1.0pt); &
          strong, to $\lambda_h^{-1/2}$ \\
        \tikz\fill[BrickRed] (0,0) circle (1.0pt); &
          strong, to $\lambda_h^{-1}$ \\
        \tikz\fill[Orange] (0,0) circle (1.0pt); &
          strong, to $\lambda_h^{-5/4}$ \\
        \tikz\fill[black!75] (0,0) circle (1.0pt); &
          strong, to $\lambda_h^{-3/2}$
      \end{tabular}};
  \end{scope}
\end{tikzpicture}
\caption{The top panel shows the series~\eqref{eq:ads3_delta_boxed} for
four states as solid curves, with the numerical solutions
of~\cite{Ekhammar:2026ykk} and the weak coupling series
of~\cite{Cavaglia:2022xld}. The bottom panel shows the difference between
the partial sums of~\eqref{eq:ads3_delta_boxed} and the numerical values
of $\Delta_{2,2}$, where the term of order $\lambda_h^{-1}$ vanishes.}
\label{fig:ads3_spectrum}
\end{figure}

We solved these systems through order $\lambda_h^{-3/2}$ around the
string polynomials~\eqref{eq:ads3_lowest_ode} at $S = 2, 4, \dots, 28$, for
arbitrary $J$. The integrals of~\eqref{eq:backward_volterra} produce multiple
zeta values, of which only $\zeta_3$ and $\zeta_5$ remain in $\Delta$. For the
dependence on $S$ we assume the form proposed in~\cite{Ekhammar:2026ykk}, in
which the numerator at each order is a polynomial in $S$. The fourteen spins
give more conditions than there are coefficients, and all are satisfied by
\begingroup\allowdisplaybreaks
\begin{align}
\Delta &= \sqrt{2S}\,\lambda_h^{\frac{1}{4}}
+ \frac{2J^2 - 4S + 3S^2}{4\sqrt{2S}\,\lambda_h^{\frac{1}{4}}}
+ \frac{J}{2\lambda_h^{\frac{1}{2}}} \nonumber \\
&\quad + \frac{-4J^4 + 20J^2 S^2 - 16J^2 S - 21S^4
+ (56 - 48\zeta_3)S^3 - 24S^2}{32(2S)^{\frac{3}{2}}\,\lambda_h^{\frac{3}{4}}}
- \frac{J(S - 2)}{8\lambda_h} \nonumber \\
&\quad + \frac{1}{128(2S)^{\frac{5}{2}}\,\lambda_h^{\frac{5}{4}}}
\Bigl[8J^6 + (16S - 28S^2)J^4
+ S^2\bigl(-80 + (272 + 96\zeta_3)S - 146S^2\bigr)J^2 \nonumber \\
&\qquad\quad + S^3\bigl(-224 + 952S - 796S^2 + 187S^3
+ 48(9S^2 - 12S - 4)\zeta_3 + 480S^2\zeta_5\bigr)\Bigr] \nonumber \\
&\quad + \frac{J\bigl(-2J^2 + 3S^2 - 9S + 5 + 6(S + 1)\zeta_3\bigr)}
{16\lambda_h^{\frac{3}{2}}}
+ \mathcal{O}(\lambda_h^{-\frac{7}{4}})\,,
\label{eq:ads3_delta_boxed}
\end{align}
\endgroup
whose square is
\begin{equation}\label{eq:ads3_delta2}
\Delta^2 = 2S\,\lambda_h^{\frac{1}{2}} + J^2 + \frac{S(3S - 4)}{2}
+ \frac{J\sqrt{2S}}{\lambda_h^{\frac{1}{4}}}
+ \frac{8J^2(S - 1) - S(3S^2 - 8S + 2) - 12\zeta_3 S^2}
{8\lambda_h^{\frac{1}{2}}}
+ \mathcal{O}(\lambda_h^{-\frac{3}{4}})\,.
\end{equation}
The first three terms of~\eqref{eq:ads3_delta_boxed} are the conjecture
of~\cite{Ekhammar:2026ykk}, based on their numerical solution of the
curve. At order $\lambda_h^{-3/4}$ their fit fixes
$-4J^4 + 20J^2S^2 - 21S^4$, the terms of the classical folded
string~\cite{Beccaria:2012pm}, and
gives $-15.8$, $-23.5$ and $-1.98$ for the coefficients of $J^2S$, $S^2$
and $S^3$, in agreement with $-16$, $-24$ and
$56 - 48\zeta_3 \approx -1.70$. The closed forms proposed there for the
last two, $-2$ and $92 - 96\zeta_3$, are attached to the opposite powers
of $S$ and are replaced by the values in~\eqref{eq:ads3_delta_boxed}. The
terms from order $\lambda_h^{-1}$ on are new. Figure~\ref{fig:ads3_spectrum}
compares~\eqref{eq:ads3_delta_boxed} with their numerical dimensions. At
$S = J = 2$ and their largest couplings, the numerical dimension minus the
series is about $-19\,\lambda_h^{-7/4}$, the order of the first omitted term.

In~\eqref{eq:ads3_delta2}, in the expansion \eqref{eq:Delta2_coeff_def} in
$AdS_5 \times S^5$ and in~\eqref{eq:abjm_even_D2} the leading terms are
$2S\sqrt{\lambda_h}$, $2S\sqrt{\lambda}$ and $2Sg$. With the expansion
parameters normalised in this way the term $3S^2/2$ at the next order is
common to the three theories, the term linear in $S$ at the same order
is $-2S$ in $AdS_3$ and $-S$ in the other two, and the
coefficient of $\zeta_3S^2$ at the following order is $-3/2$, $-3$ and
$-9/4$.

\subsection{The leading Regge trajectory}
\label{subsec:ads3_regge}

The string~\eqref{eq:ads3_QSS} also has solutions at odd spin
$S = 2n + 1$, where the gluing matrices satisfy $\dot G = -G^{-1}$ and two
reflections $z \to -z$ change the sign of $\aq_l$. This is the case when $N_1$ and
$N_2$ in~\eqref{eq:ads3_Phi_ansatz} are $z^{-1/2}$ times polynomials. With
$N_1 = z^{-1/2}$ the Laurent identity~\eqref{eq:ads3_pole_poly} becomes the
Hermite equation, and
\begin{equation}\label{eq:ads3_LRT_sol}
\tau_l(z) = 2^{-n}H_n\bigl(z + \hat\delta\bigr)\,, \qquad
\hat\delta = \sqrt{2n}\,.
\end{equation}
The first correction follows from the coefficients of $\mathbf{Q}_l$ at large
$u$ as for even spin, and gives
\begin{equation}\label{eq:ads3_LRT}
\Delta = 2\sqrt{n}\,\lambda_h^{\frac{1}{4}}
+ \frac{J^2 + 6n^2 - 2n}{4\sqrt{n}\,\lambda_h^{\frac{1}{4}}}
+ \mathcal{O}(\lambda_h^{-\frac{1}{2}})\,.
\end{equation}
This state is in the multiplet whose superprimary has dimension $\Delta - 1$,
spin $2n$ and $SU(2) \times SU(2)$ spins $((J - 1)/2, (J - 1)/2)$. These are the
multiplets of the leading Regge trajectory, and~\eqref{eq:ads3_LRT} agrees with
the worldsheet bootstrap~\cite{Chester:2024wnb,Jiang:2026xnh} and string field
theory~\cite{Cho:2026kue,Alday:2026jkn}. The states
of~\eqref{eq:ads3_delta_boxed} are in different multiplets, with a
superprimary of odd spin $S - 1$ and $SU(2) \times SU(2)$ spins
$((J - 2)/2, J/2)$, up to the exchange of the wings.

The gluing at finite coupling is not known for odd spin, so the expansion
beyond~\eqref{eq:ads3_LRT} is open. It also has to explain the factor
$z^{-1/2}$, since the functions of one wing have no square-root branch point at
$u = 2h$. Restrictions on this limit are derived in \texttt{ads3.tex}.

\subsection{Mixed flux}
\label{subsec:ads3_mixed}

In a background with both R--R and NS--NS flux the dimensions
depend on $\lambda = R^4/\ell_s^4$ and on a parameter $q \in [0, 1]$, with pure
R--R flux at $q = 0$ and the WZW
model~\cite{Giveon:1998ns,Maldacena:2000hw} at
$q = 1$~\cite{Alday:2026jkn}, and the string is classically integrable
at every $q$~\cite{Cagnazzo:2012se,Hoare:2013pma}. For the states
of~\eqref{eq:ads3_delta_boxed} we write
\begin{equation}\label{eq:ads3_fj_def}
\Delta(q) = \sqrt{2S}\,\lambda^{\frac{1}{4}}
+ \sum_{j \ge 1} f_j(q)\,\lambda^{-\frac{j}{4}}\,, \qquad
\Delta(1) = \sqrt{2S\lambda^{\frac{1}{2}} + J^2}\,.
\end{equation}
We assume that $\lambda_h = \lambda$ at $q = 0$, so that $f_j(0)$ are the
coefficients of~\eqref{eq:ads3_delta_boxed}, and, as in~\cite{Alday:2026jkn},
that the coefficient of $J^r$ in $f_j$ is an even polynomial in $q$ of degree
at most $j + 1 - r$. The other inputs are $\Delta(1)$ and the first order in
$1 - q$. The latter is given by string field theory, in~\cite{Alday:2026jkn}
through order $\lambda^{-3/4}$ and in \texttt{ads3.tex} at order
$\lambda^{-1}$. Together they give
\begin{equation}\label{eq:ads3_f3_f4}
\begin{aligned}
f_3(q) &= \frac{3(1 - q^2)(39q^2 - 7)}{64\sqrt{2}}S^{\frac{5}{2}}
+ \frac{(1 - q^2)(1 - 5q^2)}{64\sqrt{2}}
\bigl[(56 - 48\zeta_3)S^{\frac{3}{2}} - 24\sqrt{S}\bigr] \\
&\quad + \frac{(1 - q^2)(5S - 4)J^2}{16\sqrt{2S}}
- \frac{J^4}{8(2S)^{\frac{3}{2}}}\,, \\
f_4(q) &= \frac{J(1 - q^2)}{8}\bigl[-(S - 2) + (9S - 10)q^2\bigr]\,.
\end{aligned}
\end{equation}
The terms of $f_3$ with $S^{3/2}$ and $\sqrt{S}$ replace those
of~\cite{Alday:2026jkn}, which use the closed forms proposed
in~\cite{Ekhammar:2026ykk} at $q = 0$. The other terms agree.

\section{Detailed results}
\label{sec:detailed_results}
\begingroup
\allowdisplaybreaks

The linear
equations of Appendix~\ref{sec:perturbation} give the corrections 
to the string polynomial at each order
in $1/g$, and with them the energy. At fixed $J$ it is
\begin{equation}\label{eq:Delta2_coeff_def}
\bar{\Delta}^2 = \sqrt{\lambda}\sum_{j=0}^{\infty}(\bar\Delta^2)^{(j)}\,
\lambda^{-j/2}\,, \qquad
(\bar\Delta^2)^{(0)} = 4L\,, \qquad
(\bar\Delta^2)^{(j)} = 2^{j+1}(\hat\Delta^2)^{(j)}\,.
\end{equation}
The coefficients contain multiple zeta values multiplied by rational or algebraic
functions of $J$. From $L = 3$ on, the energies of some states also contain odd
powers of $\lambda^{-1/4}$ \eqref{eq:L3_quarter}. Table~\ref{tab:detailed_summary}
lists the states and the orders reached.

For the Konishi operator we derive the expansion in closed form through order
$\lambda^{-19/4}$, six orders beyond the previous closed form, and compute ten
more orders numerically. Konishi is the case $S = J = 2$ of the Hermite
string polynomials \eqref{eq:Hermite_PQD}, which give one state for every even
$S$ and every $J$. Their $(\bar\Delta^2)^{(j)}$ were conjectured to be
polynomials in $S$ and $J^2$ of bounded
degree~\cite{Basso:2011rs,Beccaria:2012xm}. We derive this through order $j = 8$ and
compute all the coefficients. At large $S$ or $J$ they reproduce the classical
and one-loop energies of folded and rotating strings and predict higher loops.
Continued in $S$, they determine the intercept of the Pomeron through order
$\lambda^{-4}$.

At $S = 2$ we sum parts of the energy to all orders. The rational terms give the
root of a quartic equation, and the terms with a single $\zeta_3$ or $\zeta_5$
are rational functions of this root and $\lambda^{-1/2}$.

For the other states we give the order $\lambda^{-1/2}$ for any pair of string
polynomials, and the order $1/\lambda$ for all Hermite states with $\kappa = 1$ and
all states at level two. Many states have the same energy at leading order, and
the higher orders split them. At $S = 2$ the eigenvalues of a finite matrix give
the splitting at every level. The energies of all the states at $L \le 4$, and of
some at $L = 5, \dots, 24$, are computed through order $\lambda^{-2}$ and are in the
ancillary data set described in Appendix~\ref{sec:dataset}.

\begin{table}[t]
\centering
\begin{tabular}{lll}
\toprule
states & order in $\bar\Delta^2$ & \\
\midrule
Konishi, $S = J = 2$ & $\lambda^{-9/2}$, numerically $\lambda^{-19/2}$
& Appendix~\ref{sec:detailed_konishi} \\
one state for each even $S$ and $J$ & $\lambda^{-7/2}$
& Appendix~\ref{sec:detailed_coefficients} \\
\quad terms linear in $S$ & all orders
& Appendix~\ref{sec:detailed_limits} \\
\quad terms quadratic in $S$ & $\lambda^{-11/2}$
& Appendix~\ref{sec:detailed_limits} \\
\quad rational, $\zeta_3$ and $\zeta_5$ terms at $S = 2$ & all orders
& Appendix~\ref{sec:detailed_weight} \\
split states at $S = 2$, every $L$ & $\lambda^{-1/2}$
& Appendix~\ref{sec:every_level} \\
Hermite states, every $S_1$, $S_2$ & $\lambda^{-1}$
& Appendix~\ref{sec:hermite_any_spin} \\
all states at $L = 2$ & $\lambda^{-1}$
& Appendix~\ref{sec:detailed_modes} \\
\quad $S_{1,2} = 3$, $q_{1,2} = 0$ & $\lambda^{-3/2}$
& Appendix~\ref{sec:detailed_modes} \\
any pair of string polynomials, fixed $\hat\jmath$ & $\lambda^{-1/2}$
& Appendix~\ref{sec:pair_first_order} \\
\quad $\zeta_3$ and $\zeta_5$ terms & $\lambda^{-1}$
& Appendix~\ref{sec:detailed_zeta} \\
all states at $L \le 4$, some at $L = 5, \dots, 24$ & $\lambda^{-2}$
& ancillary data set \\
\bottomrule
\end{tabular}
\caption{The orders to which the energies are computed. Where the last order is
not printed here, it is in the ancillary files.}
\label{tab:detailed_summary}
\end{table}

\subsection{General spin and twist}
\label{sec:detailed_coefficients}

The energies of the Hermite string polynomials \eqref{eq:Hermite_PQD} start
with \eqref{eq:mode1_q1}, which is
\begin{equation}\label{eq:Delta2_0to1}
(\bar\Delta^2)^{(0)} = 2S\,, \qquad
(\bar\Delta^2)^{(1)} = J^2 - S + \frac{3}{2}S^2\,.
\end{equation}
The next three are
\begin{align}
(\bar\Delta^2)^{(2)} &= \Bigl(J^2 - \frac{1}{4}\Bigr)S
+ \Bigl(\frac{3}{8} - 3\zeta_3\Bigr)S^2 - \frac{3}{8}S^3\,,  \nonumber\\
(\bar\Delta^2)^{(3)} &= \Bigl(J^2 - \frac{1}{4}\Bigr)S
+ \Bigl(\frac{5}{16} - \frac{J^2}{2} - \frac{9}{2}\zeta_3\Bigr)S^2
+ \Bigl(-\frac{9}{16} + \frac{15}{4}\zeta_3 + \frac{15}{4}\zeta_5\Bigr)S^3
+ \frac{31}{64}S^4\,,  \nonumber\\
(\bar\Delta^2)^{(4)} &= \Bigl(-\frac{25}{64} + \frac{13}{8}J^2
- \frac{J^4}{4}\Bigr)S
+ \Bigl(-\frac{3}{16} - \frac{93}{8}\zeta_3 - \frac{15}{2}\zeta_5
+ J^2\Bigl(-\frac{27}{16} + 3\zeta_3 + \frac{15}{4}\zeta_5\Bigr)\Bigr)
S^2  \nonumber\\
&\quad + \Bigl(\frac{131}{128} + \frac{13}{16}J^2 + 21\zeta_3
- \frac{15}{4}\zeta_5 - 9\zeta_3^2\Bigr)S^3  \nonumber\\
&\quad + \Bigl(\frac{337}{512} - \frac{295}{32}\zeta_3 - \frac{65}{8}\zeta_5
- \frac{315}{64}\zeta_7\Bigr)S^4 - \frac{411}{512}S^5\,,\label{eq:Delta2_2to4}
\end{align}
and the following two are
\begin{align}
(\bar\Delta^2)^{(5)} &= - \frac{13}{16}\,S + \frac{7}{2}\,SJ^2 - SJ^{4} +
S^{2}\Bigl(-\frac{203}{64} - \frac{1181}{32}\zeta_{3} -
\frac{395}{16}\zeta_{5}\Bigr) \nonumber\\
&\quad + S^{2}J^2\Bigl(-\frac{39}{8} + \frac{29}{2}\zeta_{3} +
\frac{25}{2}\zeta_{5}\Bigr) + \frac{1}{2}\,S^{2}J^{4} \nonumber\\
&\quad + S^{3}\Bigl(\frac{997}{64} + \frac{3359}{32}\zeta_{3} -
\frac{1005}{64}\zeta_{5} - \frac{81}{2}\zeta_{3}^2 +
\frac{2905}{128}\zeta_{7}\Bigr) \nonumber\\
&\quad + S^{3}J^2\Bigl(\frac{31}{8} - \frac{39}{4}\zeta_{3} - 10\zeta_{5} -
\frac{35}{4}\zeta_{7}\Bigr) \nonumber\\
&\quad + S^{4}\Bigl(-\frac{3231}{256} - \frac{2941}{32}\zeta_{3} +
\frac{255}{64}\zeta_{5} + \frac{135}{4}\zeta_{3}^2 + \frac{3325}{128}\zeta_{7}
+ \frac{315}{8}\zeta_{3}\zeta_{5}\Bigr) - \frac{53}{32}\,S^{4}J^2 \nonumber\\
&\quad + S^{5}\Bigl(\frac{107}{256} + \frac{6811}{256}\zeta_{3} +
\frac{5725}{256}\zeta_{5} + \frac{3955}{256}\zeta_{7} +
\frac{1785}{256}\zeta_{9}\Bigr) + \frac{393}{256}\,S^{6}\,, \nonumber\\
(\bar\Delta^2)^{(6)} &= - \frac{1073}{512}\,S + \frac{1187}{128}\,SJ^2 -
\frac{115}{32}\,SJ^{4} + \frac{1}{8}\,SJ^{6} \nonumber\\
&\quad + S^{2}\Bigl(-\frac{19645}{1024} - \frac{17449}{128}\zeta_{3} -
\frac{1545}{16}\zeta_{5} - \frac{3325}{64}\zeta_{7}\Bigr) \nonumber\\
&\quad + S^{2}J^2\Bigl(-\frac{215}{16} + \frac{2129}{32}\zeta_{3} +
\frac{3495}{64}\zeta_{5} + \frac{4375}{128}\zeta_{7}\Bigr) + S^{2}J^{4}\Bigl(\frac{225}{64} - \frac{25}{8}\zeta_{3} -
\frac{15}{4}\zeta_{5} - \frac{35}{8}\zeta_{7}\Bigr) \nonumber\\
&\quad + S^{3}\Bigl(\frac{57907}{512} + \frac{68229}{128}\zeta_{3} -
\frac{775}{64}\zeta_{5} - \frac{2889}{16}\zeta_{3}^2 - \frac{4739}{64}\zeta_{7}
- 180\zeta_{3}\zeta_{5}\Bigr) \nonumber\\
&\quad + S^{3}J^2\Bigl(\frac{2231}{256} - \frac{6129}{64}\zeta_{3} -
\frac{1465}{32}\zeta_{5} + \frac{45}{2}\zeta_{3}^2 - \frac{35}{32}\zeta_{7} +
45\zeta_{3}\zeta_{5}\Bigr) - \frac{85}{64}\,S^{3}J^{4} \nonumber\\
&\quad + S^{4}\Bigl(-\frac{328489}{2048} - \frac{355543}{512}\zeta_{3} +
\frac{44359}{256}\zeta_{5} + \frac{10269}{32}\zeta_{3}^2 +
\frac{42119}{512}\zeta_{7} + \frac{225}{4}\zeta_{3}\zeta_{5} \nonumber\\
&\quad \qquad - \frac{32949}{256}\zeta_{9} - \frac{243}{4}\zeta_{3}^3\Bigr)
\nonumber\\
&\quad + S^{4}J^2\Bigl(-\frac{8423}{1024} + \frac{1163}{32}\zeta_{3} +
\frac{8725}{256}\zeta_{5} + \frac{7315}{256}\zeta_{7} +
\frac{4305}{256}\zeta_{9}\Bigr) \nonumber\\
&\quad + S^{5}\Bigl(\frac{334353}{4096} + \frac{199779}{512}\zeta_{3} +
\frac{1115}{64}\zeta_{5} - \frac{543}{4}\zeta_{3}^2 -
\frac{59017}{512}\zeta_{7} - \frac{1515}{8}\zeta_{3}\zeta_{5} \nonumber\\
&\quad \qquad - \frac{10185}{128}\zeta_{9} - \frac{4725}{64}\zeta_{3}\zeta_{7}
- \frac{675}{16}\zeta_{5}^2\Bigr) \nonumber\\
&\quad + \frac{3867}{1024}\,S^{5}J^2 \nonumber\\
&\quad + S^{6}\Bigl(-\frac{64969}{8192} - \frac{1327}{16}\zeta_{3} -
\frac{70501}{1024}\zeta_{5} - \frac{101549}{2048}\zeta_{7} -
\frac{7371}{256}\zeta_{9} - \frac{21483}{2048}\zeta_{11}\Bigr) \nonumber\\
&\quad - \frac{26391}{8192}\,S^{7}\,.
\label{eq:Delta2_5to6}
\end{align}
The polynomials of orders $j = 7$ and $j = 8$ are longer and are printed in
\texttt{expansions.tex}.

We obtain them from the linear system of Appendix~\ref{sec:perturbation},
solved at $S = 2, 4, \dots, 20$ with $J$ symbolic. These ten values fix the
dependence on $S$ because the degree is bounded,
\begin{equation}\label{eq:degree_bound}
(\bar\Delta^2)^{(j)} = \sum_{k,l}(\bar\Delta^2)^{(j)}_{k,l}\,S^kJ^{2l}\,, \qquad
k \ge 1\,, \quad k + 2l \le j + 1\,,
\end{equation}
apart from the term $J^2$ at order $j = 1$. The bound was conjectured
in~\cite{Basso:2011rs,Beccaria:2012xm,Ekhammar:2024rfj}, and
\texttt{lambda.tex} derives it at every even spin through order $j = 8$. Figure~\ref{fig:kl_lattice} shows the
monomials that it allows at order $j = 6$. Assuming it also
at higher orders determines part of the coefficients through order $j = 12$, which are
listed in \texttt{expansions.tex}.

\begin{figure}[t]
\centering
\begin{tikzpicture}[scale=0.85]
\fill[blue!12, rounded corners=5pt] (0.7,-0.3) rectangle (1.3,3.3);
\fill[blue!12, rounded corners=5pt] (1.7,-0.3) rectangle (2.3,2.3);
\fill[red!14, rounded corners=5pt] (0.6,1.75) rectangle (3.4,2.25);
\draw[->] (0,0) -- (8,0) node[right] {$k$};
\draw[->] (0,0) -- (0,3.8) node[above] {$l$};
\foreach \x in {1,...,7} \node[below] at (\x,-0.3) {\small $\x$};
\foreach \y in {0,...,3} \node[left] at (-0.1,\y) {\small $\y$};
\draw[green!50!black, thick] (0.5,3.25) -- (7.5,-0.25);
\draw[green!50!black, thick, dashed] (0.5,2.75) -- (6.5,-0.25);
\draw[orange!80!black, thick, dotted] (0.6,3.4) -- (4.4,-0.4);
\foreach \x/\y in {1/0,1/1,1/2,1/3,2/0,2/1,2/2,3/0,3/1,3/2,4/0,4/1,
5/0,5/1,6/0,7/0}
  \fill (\x,\y) circle (2.2pt);
\begin{scope}[shift={(9.2,0.2)}]
\fill[blue!12, rounded corners=3pt] (0,3.0) rectangle (0.8,3.4);
\node[right] at (1,3.2) {\small $k = 1, 2$, fixed $J$};
\fill[red!14, rounded corners=3pt] (0,2.2) rectangle (0.8,2.6);
\node[right] at (1,2.4) {\small $l = 2$, fixed $J^2/\lambda$};
\draw[green!50!black, thick] (0,1.6) -- (0.8,1.6);
\node[right] at (1,1.6) {\small $\ell = 0$};
\draw[green!50!black, thick, dashed] (0,0.8) -- (0.8,0.8);
\node[right] at (1,0.8) {\small $\ell = 1$};
\draw[orange!80!black, thick, dotted] (0,0) -- (0.8,0);
\node[right] at (1,0) {\small $k + l = 4$, fixed $J^2/(S\sqrt{\lambda})$};
\end{scope}
\end{tikzpicture}
\caption{The coefficients $(\bar\Delta^2)^{(6)}_{k,l}$ allowed by
\eqref{eq:degree_bound} and the lines summed in the limits of
Appendix~\ref{sec:detailed_limits}.}
\label{fig:kl_lattice}
\end{figure}
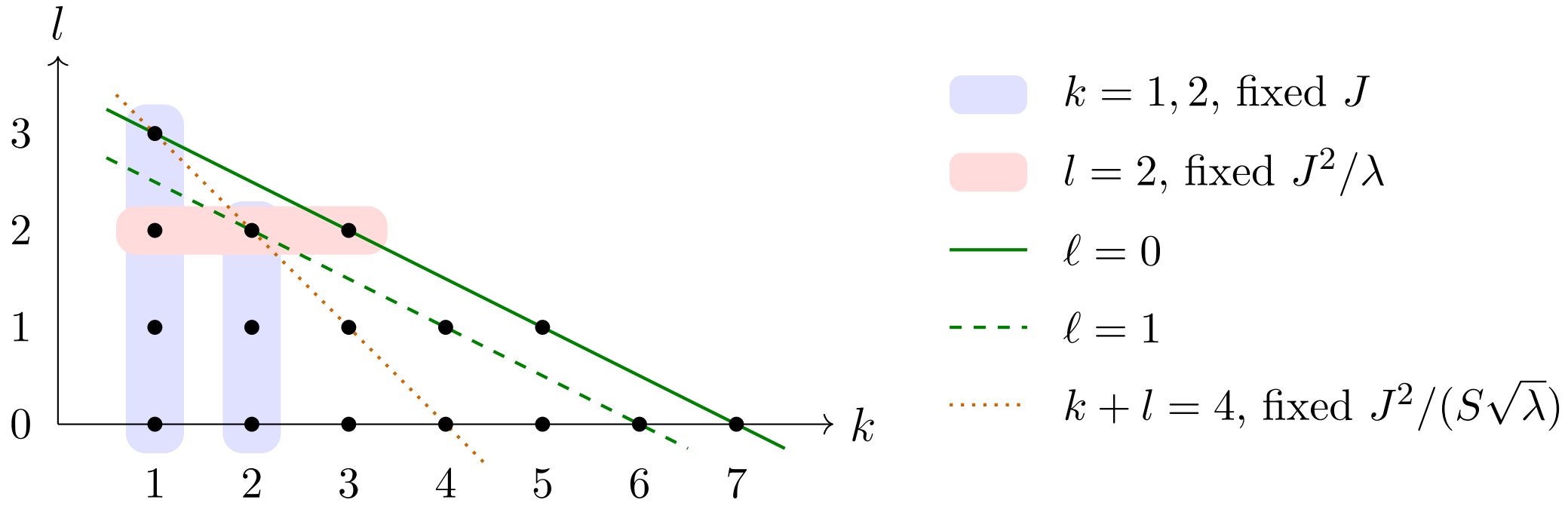

The slope~\cite{Basso:2011rs} gives the terms linear in $S$, and together with
the one-loop energy of the folded string it
gives $(\bar\Delta^2)^{(2)}$~\cite{Gromov:2011bz,Beccaria:2012tu,Beccaria:2012xm}.
Two of the later coefficients were found by fits, that of $S^2$ in
$(\bar\Delta^2)^{(3)}$ to the curvature function~\cite{Gromov:2014bva} and part of
that of $S^3$ in $(\bar\Delta^2)^{(4)}$ to numerical solutions of the quantum
spectral curve~\cite{Ekhammar:2024rfj}. The polynomials confirm both.

\subsection{The Konishi operator}
\label{sec:detailed_konishi}

At $S = J = 2$ the polynomials give the dimension of the Konishi operator,
\begin{equation}\label{eq:Konishi_from_poly}
\Delta = -2 + \lambda^{1/4}\biggl(\,\sum_{j=0}^{\infty}
(\bar\Delta^2)^{(j)}\Big|_{S=J=2}\,\lambda^{-j/2}\biggr)^{1/2}\,,
\end{equation}
where the terms with $j \le m$ determine $\Delta$ through order
$\lambda^{1/4-m/2}$. The polynomials printed above therefore give $\Delta$
through $\lambda^{-11/4}$, and the seventh and eighth give the orders
$\lambda^{-13/4}$ and $\lambda^{-15/4}$. For the orders $\lambda^{-17/4}$ and
$\lambda^{-19/4}$ we solve the linear system of
Appendix~\ref{sec:perturbation}
directly at $S = J = 2$.

The zeta values in the energies come from the
integrals \eqref{eq:ordered_bose_mzv},
\begin{equation}\label{eq:mzv_explicit}
\begin{aligned}
\zeta(k_1, \dots, k_\nu)
&= \int_{1 > t_1 > \dots > t_\nu > 0}\,\prod_{s=1}^{\nu}
\frac{\log^{k_s-1}(t_{s-1}/t_s)}{(k_s - 1)!}\,\frac{dt_s}{1 - t_s} 
\qquad t_0 = 1\\
&= \sum_{n_1 > \dots > n_\nu \ge 1}
\frac{1}{n_1^{k_1}\cdots n_\nu^{k_\nu}}\,,
\end{aligned}
\end{equation}
in the convention of~\cite{Blumlein:2009cf,%
Hoffman:1992,Zagier:1994}. Through order $\lambda^{-13/4}$ they
combine into products of $\zeta_k = \zeta(k)$ with odd $k$, and the last three
orders also contain irreducible multiple zeta
values~\cite{Broadhurst:1996kc,Hoffman:1997,Brown:2011uzk}. They appear
in the single-valued combinations~\cite{Brown:2013gia} of~\cite{Marboe:2014gma},
\begin{align}
Z_{11}^{(2)} &= \zeta_3\zeta(5,3) - \zeta(3,5,3)\,,  \nonumber\\
Z_{13}^{(2)} &= -\zeta(5,3,5) + 11\zeta_5\zeta(5,3) + 5\zeta_5\zeta_8\,,
 \nonumber\\
Z_{13}^{(3)} &= -\zeta(3,7,3) + \zeta_3\zeta(7,3)
+ 12\zeta_5\zeta(5,3) + 6\zeta_5\zeta_8\,,  \nonumber\\
Z_{15}^{(2)} &= \zeta(5,7,3) - \zeta_5\zeta(7,3) - 3\zeta_5\zeta_{10}
+ 21\zeta_9\zeta_6 + \frac{175}{2}\zeta_{11}\zeta_4
+ \frac{637}{2}\zeta_{13}\zeta_2\,,  \nonumber\\
Z_{15}^{(3)} &= -\zeta(3,9,3) + \zeta_3\zeta(9,3) + 12\zeta_5\zeta(7,3)
+ 30\zeta_7\zeta(5,3) + 6\zeta_5\zeta_{10} + 15\zeta_7\zeta_8\,,\label{eq:Z_basis}
\end{align}
where $\zeta_{3,5}$ of~\cite{Marboe:2014gma} is $\zeta(5,3)$ here. The first of
them enters at order $j = 8$, and at general $S$ and $J$ its coefficient is
\begin{equation}\label{eq:Z11_allS}
(\bar\Delta^2)^{(8)} = \frac{33}{32}S^4(11S^2 - 24)\,Z_{11}^{(2)} + \cdots\,.
\end{equation}

The dimension of the Konishi operator is
\begin{align}
\Delta &= 2\lambda^{1/4} - 2 + \frac{2}{\lambda^{1/4}}
+ \frac{1}{\lambda^{3/4}}\Bigl(\frac{1}{2} - 3\zeta_3\Bigr)
+ \frac{1}{\lambda^{5/4}}\Bigl(\frac{1}{2} + 6\zeta_3
+ \frac{15}{2}\zeta_5\Bigr) \nonumber\\
&+ \frac{1}{\lambda^{7/4}}\Bigl(-\frac{27}{16} + \frac{1}{4}\zeta_3
- 40\zeta_5 - \frac{315}{16}\zeta_7 - \frac{81}{4}\zeta_3^2\Bigr)
\nonumber\\
&+ \frac{1}{\lambda^{9/4}}\Bigl(-\frac{23}{16} - \frac{11}{4}\zeta_3
+ \frac{1175}{8}\zeta_5 + \frac{14245}{64}\zeta_7
+ \frac{1785}{32}\zeta_9 + \frac{333}{4}\zeta_3^2
+ \frac{675}{4}\zeta_3\zeta_5\Bigr)  \nonumber\\
&+ \frac{1}{\lambda^{11/4}}\Bigl(\frac{127}{64} - \frac{743}{32}\zeta_3
- \frac{1529}{8}\zeta_5 - \frac{82495}{64}\zeta_7
- \frac{89523}{64}\zeta_9 - \frac{21483}{128}\zeta_{11}
- \frac{1125}{16}\zeta_3^2  \nonumber\\
&\qquad - \frac{6165}{4}\zeta_3\zeta_5 - \frac{19845}{32}\zeta_3\zeta_7
- \frac{5625}{16}\zeta_5^2 - \frac{2187}{8}\zeta_3^3\Bigr) \nonumber\\
&+ \frac{1}{\lambda^{13/4}}\Bigl(\frac{499}{64} + \frac{71}{8}\zeta_3 -
\frac{6749}{64}\zeta_5 +
\frac{1179829}{256}\zeta_7 + \frac{187551}{16}\zeta_9 +
\frac{4235847}{512}\zeta_{11} +
\frac{135135}{256}\zeta_{13} \nonumber\\
&\qquad - \frac{1577}{16}\zeta_3^2 + \frac{117795}{16}\zeta_3\zeta_5 +
1674\zeta_3^3 +
\frac{1343545}{128}\zeta_3\zeta_7 + \frac{96225}{16}\zeta_5^2 +
\frac{66825}{16}\zeta_3^2\zeta_5
\nonumber\\
&\qquad + \frac{144585}{64}\zeta_3\zeta_9 +
\frac{165375}{64}\zeta_5\zeta_7\Bigr) \nonumber\\
&+ \frac{1}{\lambda^{15/4}}\Bigl(- \frac{573}{1024} + \frac{9863}{128}\zeta_3 +
\frac{2757}{32}\zeta_5 - \frac{4821271}{512}\zeta_7 -
\frac{15452617}{256}\zeta_9 -
\frac{226672281}{2048}\zeta_{11} \nonumber\\
&\qquad - \frac{11664939}{256}\zeta_{13} - \frac{7028307}{4096}\zeta_{15} +
\frac{165}{2}Z_{11}^{(2)} - \frac{23661}{128}\zeta_3^2 -
\frac{245061}{16}\zeta_3\zeta_5 -
\frac{98667}{32}\zeta_3^3 \nonumber\\
&\qquad - \frac{2577645}{32}\zeta_3\zeta_7 - \frac{2955925}{64}\zeta_5^2 -
\frac{423655}{8}\zeta_3^2\zeta_5 - \frac{10268667}{128}\zeta_3\zeta_9 -
\frac{16975275}{256}\zeta_5\zeta_7 \nonumber\\
&\qquad - \frac{312741}{64}\zeta_3^4 - \frac{2321865}{128}\zeta_3^2\zeta_7 -
\frac{658125}{32}\zeta_3\zeta_5^2 - \frac{2126817}{256}\zeta_3\zeta_{11} -
\frac{1204875}{128}\zeta_5\zeta_9 \nonumber\\
&\qquad - \frac{4862025}{1024}\zeta_7^2\Bigr) \nonumber\\
&+ \frac{1}{\lambda^{17/4}}\Bigl(- \frac{26725}{1024} +
\frac{11451}{128}\zeta_3 +
\frac{288505}{256}\zeta_5 + \frac{10138525}{2048}\zeta_7 +
\frac{221172405}{1024}\zeta_9 \nonumber\\
&\qquad + \frac{13460587503}{16384}\zeta_{11} +
\frac{15476115369}{16384}\zeta_{13} +
\frac{3894017985}{16384}\zeta_{15} + \frac{46857525}{8192}\zeta_{17} -
\frac{21153}{16}Z_{11}^{(2)}
\nonumber\\
&\qquad - \frac{63921}{512}Z_{13}^{(3)} + \frac{150579}{256}Z_{13}^{(2)} +
\frac{99361}{128}\zeta_3^2 + \frac{425599}{128}\zeta_3\zeta_5 -
\frac{25407}{32}\zeta_3^3 +
\frac{188598641}{512}\zeta_3\zeta_7 \nonumber\\
&\qquad + \frac{6850875}{32}\zeta_5^2 + \frac{20091745}{64}\zeta_3^2\zeta_5 +
\frac{112732623}{128}\zeta_3\zeta_9 + \frac{103058075}{128}\zeta_5\zeta_7
\nonumber\\
&\qquad + \frac{2539431}{64}\zeta_3^4 + \frac{207257281}{512}\zeta_3^2\zeta_7 +
\frac{14648025}{32}\zeta_3\zeta_5^2 + \frac{143274285}{256}\zeta_3\zeta_{11}
\nonumber\\
&\qquad + \frac{27258525}{64}\zeta_5\zeta_9 + \frac{326782225}{2048}\zeta_7^2 +
\frac{3553875}{32}\zeta_3^3\zeta_5 + \frac{19518975}{256}\zeta_3^2\zeta_9
\nonumber\\
&\qquad + \frac{22325625}{128}\zeta_3\zeta_5\zeta_7 +
\frac{2109375}{64}\zeta_5^3 +
\frac{15810795}{512}\zeta_3\zeta_{13} + \frac{17723475}{512}\zeta_5\zeta_{11}
\nonumber\\
&\qquad + \frac{35423325}{1024}\zeta_7\zeta_9\Bigr) \nonumber\\
&+ \frac{1}{\lambda^{19/4}}\Bigl(- \frac{110473}{4096} -
\frac{612569}{2048}\zeta_3 -
\frac{54455}{256}\zeta_5 + \frac{24114263}{2048}\zeta_7 -
\frac{1069698175}{2048}\zeta_9 \nonumber\\
&\qquad - \frac{16574694301}{4096}\zeta_{11} -
\frac{337076789049}{32768}\zeta_{13} -
\frac{1281441067049}{163840}\zeta_{15} - \frac{19518681325}{16384}\zeta_{17}
\nonumber\\
&\qquad - \frac{637269633}{32768}\zeta_{19} + \frac{176957}{32}Z_{11}^{(2)} -
\frac{725725}{128}Z_{13}^{(2)} + \frac{774631}{256}Z_{13}^{(3)} +
\frac{6567}{4}Z_{11}^{(2)}\zeta_3
- \frac{18733}{64}Z_{15}^{(3)} \nonumber\\
&\qquad + \frac{98241}{256}Z_{15}^{(2)} + \frac{555573}{512}\zeta_3^2 +
\frac{2692027}{128}\zeta_3\zeta_5 + \frac{677337}{256}\zeta_3^3 -
\frac{1000578565}{1024}\zeta_3\zeta_7 \nonumber\\
&\qquad - \frac{297555565}{512}\zeta_5^2 - \frac{57239973}{64}\zeta_3^2\zeta_5 -
\frac{2890910883}{512}\zeta_3\zeta_9 - \frac{6026016855}{1024}\zeta_5\zeta_7
\nonumber\\
&\qquad - \frac{28988253}{256}\zeta_3^4 -
\frac{1987981527}{512}\zeta_3^2\zeta_7 -
\frac{560348525}{128}\zeta_3\zeta_5^2 -
\frac{39407339719}{4096}\zeta_3\zeta_{11} \nonumber\\
&\qquad - \frac{1890584955}{256}\zeta_5\zeta_9 -
\frac{46076303525}{16384}\zeta_7^2 -
\frac{57377215}{32}\zeta_3^3\zeta_5 - \frac{1798373331}{512}\zeta_3^2\zeta_9
\nonumber\\
&\qquad - \frac{2873656275}{512}\zeta_3\zeta_5\zeta_7 -
\frac{273435609}{256}\zeta_5^3 -
\frac{13049829}{128}\zeta_3^5 - \frac{906482863}{256}\zeta_3\zeta_{13}
\nonumber\\
&\qquad - \frac{5600871045}{2048}\zeta_5\zeta_{11} -
\frac{7473822755}{4096}\zeta_7\zeta_9 -
\frac{136632825}{256}\zeta_3^3\zeta_7 - \frac{116184375}{128}\zeta_3^2\zeta_5^2
\nonumber\\
&\qquad - \frac{325403001}{1024}\zeta_3^2\zeta_{11} -
\frac{184345875}{256}\zeta_3\zeta_5\zeta_9 -
\frac{210853125}{512}\zeta_5^2\zeta_7 - \frac{743889825}{2048}\zeta_3\zeta_7^2
\nonumber\\
&\qquad - \frac{948821445}{8192}\zeta_3\zeta_{15} -
\frac{131756625}{1024}\zeta_5\zeta_{13} -
\frac{521070165}{4096}\zeta_7\zeta_{11} - \frac{258084225}{4096}\zeta_9^2\Bigr)
+ \mathcal{O}(\lambda^{-21/4})\,.\label{eq:Konishi_exact}
\end{align}

The terms through $\lambda^{-1/4}$ were found from short strings near the
centre of $AdS_5$, by extrapolating semiclassical
strings~\cite{Roiban:2009aa,Roiban:2011fe}, from a pure spinor vertex
operator~\cite{Vallilo:2011fj} and from the one-loop algebraic
curve~\cite{Gromov:2011de,%
Beisert:2005bm,Gromov:2007aq,Gromov:2008ec}. The slope added the order
$\lambda^{-3/4}$~\cite{Gromov:2011bz,Basso:2011rs} and the curvature the order
$\lambda^{-5/4}$~\cite{Gromov:2014bva}. The orders $\lambda^{-7/4}$ and
$\lambda^{-9/4}$ were fitted to numerical solutions of the quantum spectral
curve~\cite{Hegedus:2016eop}, the first of them later in closed
form~\cite{Ekhammar:2024rfj}, and both agree with \eqref{eq:Konishi_exact}. The
orders from $\lambda^{-11/4}$ on are new. The same multiple zeta values appear
at weak
coupling~\cite{Bajnok:2008bm,Fiamberti:2007rj,Velizhanin:2008jd,%
Bajnok:2009vm,Arutyunov:2010gb,Leurent:2013mr}, those of transcendental weight
thirteen first at nine loops~\cite{Marboe:2014gma} in the combination
$Z_{13}^{(3)} - Z_{13}^{(2)}$, which differs from the one at order
$\lambda^{-17/4}$.

\begin{table}[htb]
\centering
\begin{tabular}{@{}rr@{\qquad\quad}rr@{}}
\toprule
order & coefficient & order & coefficient \\
\midrule
$\lambda^{-21/4}$ & $1344431582.5746986500$ &
$\lambda^{-31/4}$ & $-899097707720902.45064$ \\
$\lambda^{-23/4}$ & $-18150398251.744789521$ &
$\lambda^{-33/4}$ & $14673189971789049.041$ \\
$\lambda^{-25/4}$ & $255708144207.74466393$ &
$\lambda^{-35/4}$ & $-247537398131618919.95$ \\
$\lambda^{-27/4}$ & $-3747390525481.6738815$ &
$\lambda^{-37/4}$ & $4312455154771724379.7$ \\
$\lambda^{-29/4}$ & $57018440653207.486503$ &
$\lambda^{-39/4}$ & $-77514109056478054270$ \\
\bottomrule
\end{tabular}
\caption{Coefficients of the Konishi dimension beyond \eqref{eq:Konishi_exact},
rounded to $20$ significant digits.}
\label{tab:Konishi_numeric}
\end{table}

Table~\ref{tab:Konishi_numeric} continues the series numerically to order
$\lambda^{-39/4}$. It is computed by expanding $F$ and $f$ in Hermite functions
of degree up to $952$, which also reproduces the exact coefficients. A second
solution with degree up to $768$ agrees with it to $49$ significant digits at
$\lambda^{-21/4}$ and $46$ at $\lambda^{-27/4}$, and we estimate that the
accuracy decreases by two to three digits per order. Pad\'e and Borel--Pad\'e
sums~\cite{Dorigoni:2014hea,Aniceto:2018bis} of the series and the
singularities of its Borel transform are in
\texttt{expansions.tex}.

\subsection{Limits of large spin or twist}
\label{sec:detailed_limits}

The monomial $S^kJ^{2l}$ in $(\bar\Delta^2)^{(j)}$ comes with the power
$\lambda^{(1-j)/2}$ in $\bar\Delta^2$. When $S$ or $J$ grows with $\lambda$,
infinitely many monomials contribute at the same order, and each limit sums them
along a different line in the $(k, l)$ plane of
Figure~\ref{fig:kl_lattice}. The columns of fixed $k$ are the expansion at small
$S$ and fixed $J$. The lines of fixed $k + l$ are the short strings, with
$J^2/(S\sqrt{\lambda})$ fixed. The lines of fixed $k + 2l$ are the long strings,
with $S/\sqrt{\lambda}$ and $J/\sqrt{\lambda}$ fixed.

At small $S$ and fixed $J$ the terms linear in $S$ sum to the exact
slope~\cite{Basso:2011rs,Gromov:2014bva}
\begin{equation}\label{eq:slope_bessel}
\bar{\Delta}^2 = J^2
+ 2S\sqrt{\lambda}\,\frac{I_J'(\sqrt{\lambda})}{I_J(\sqrt{\lambda})}
+ \mathcal{O}(S^2)\,,
\end{equation}
whose expansion agrees with the coefficients of $S$ through order $j = 8$. The
coefficient of $S^2$ is a double integral over the cut~\cite{Gromov:2014bva}. The
polynomials give its expansion through $\lambda^{-7/2}$. The first five terms
agree with~\cite{Gromov:2014bva,Ekhammar:2024rfj} and the last three, of order
$\lambda^{-5/2}$, $\lambda^{-3}$ and $\lambda^{-7/2}$, are new. The integral itself
is expanded through $\lambda^{-11/2}$ in \texttt{expansions.tex} at six values of
$J$, which with \eqref{eq:degree_bound} determine the four further coefficients
as polynomials in $J^2$. At $J = 2$ no products of zeta values appear in this
expansion. The terms with the highest zeta value in the coefficient of
$\lambda^{-m/2}$ grow as $m!/2^m$, which gives an ambiguity of order
$e^{-2\sqrt\lambda}$ in their sum.

At fixed $\hat\jmath$ \eqref{eq:jhat_def}, where
$J^2 = 2\sqrt{\lambda}\,\hat\jmath^2$, each order in $\lambda^{-1/2}$ collects the
coefficients with fixed $j - l$,
\begin{equation}\label{eq:fixed_jhat_exp}
\frac{\bar{\Delta}^2}{\sqrt{\lambda}} = \sum_{m=0}^{\infty}\lambda^{-m/2}
\sum_{k,l}(\bar\Delta^2)^{(m+l)}_{k,l}\,S^k(2\hat\jmath^2)^l\,,
\end{equation}
with $l \le m$ \eqref{eq:degree_bound}, apart from the term $J^2$ at $m = 0$.
The first three orders are
\begin{align}
\frac{\bar{\Delta}^2}{\sqrt{\lambda}} &= 2(S + \hat\jmath^2)
+ \frac{S}{\sqrt{\lambda}}\Bigl(2\hat\jmath^2 + \frac{3S}{2} - 1\Bigr)
\nonumber\\
&\quad + \frac{1}{\lambda}\Bigl[S\Bigl(2\hat\jmath^2 - \frac{1}{4}
- \hat\jmath^4\Bigr) + S^2\Bigl(\frac{3}{8} - 3\zeta_3 - \hat\jmath^2\Bigr)
- \frac{3}{8}S^3\Bigr] + \mathcal{O}(\lambda^{-3/2})\,.
\label{eq:fixed_jhat_012}
\end{align}
They also follow from the quantum spectral string at fixed $\hat\jmath$, for
every even spin and without assuming \eqref{eq:degree_bound}. At $J = 2$ the
term of order $\lambda^{-1/2}$ agrees with the leading Regge trajectory of the
AdS Virasoro--Shapiro amplitude~\cite{Alday:2022uxp,Alday:2022xwz,%
Alday:2023jdk,Alday:2023mvu}.

The expansion of~\cite{Beccaria:2012tu} for short strings is in $S/\sqrt\lambda$
at fixed $\hat\jmath^2/S$. Its leading term contains only the coefficients with
$k = 1$ and the term $J^2$, so it follows from \eqref{eq:slope_bessel} at
$J \to 0$,
\begin{equation}\label{eq:short_leading}
\bar{\Delta} = \sqrt{S}\,\lambda^{1/4}\,
\sqrt{\frac{2\hat\jmath^2}{S}
+ \frac{2I_1(\sqrt{\lambda})}{I_0(\sqrt{\lambda})}}
+ \mathcal{O}\bigl(S^{3/2}\bigr)\,.
\end{equation}
The next term agrees at one loop with~\cite{Beccaria:2012tu}. The one after it
was conjectured there from an ansatz, and its rational part is different from
the one that follows from the polynomials, as shown in \texttt{expansions.tex}.

At fixed $S/\sqrt{\lambda}$ and $J/\sqrt{\lambda}$ the polynomials regroup into
the worldsheet loop
expansion~\cite{Roiban:2009aa,Gromov:2011bz,Beccaria:2012tu,Beccaria:2012xm,%
Beccaria:2012kp}
\begin{equation}\label{eq:loop_regrouping}
\frac{\bar{\Delta}^2}{\lambda} = \sum_{\ell=0}^{\infty}\lambda^{-\ell/2}
\sum_{k,l}(\bar\Delta^2)^{(\ell+k+2l-1)}_{k,l}
\Bigl(\frac{S}{\sqrt{\lambda}}\Bigr)^k
\Bigl(\frac{J}{\sqrt{\lambda}}\Bigr)^{2l}\,,
\end{equation}
where $\ell = j + 1 - k - 2l \ge 0$ \eqref{eq:degree_bound}. The $26$
coefficients with $\ell = 0$ through order $j = 8$ agree with the classical energy of the
folded string~\cite{Gubser:2002tv,Frolov:2002av,Beccaria:2010ry,Gromov:2011bz,%
deVega:1996mv}, and the $20$ with $\ell = 1$ with its one-loop
energy~\cite{Beccaria:2010ry,Gromov:2011de,Gromov:2011bz}. Of the $16$
two-loop coefficients, four follow from the slope and three were proposed from
fits~\cite{Gromov:2014bva,Ekhammar:2024rfj}. The other nine are new. The first
multiple zeta value \eqref{eq:Z11_allS} appears at three and at five loops.

\subsection{All-order results at spin two}
\label{sec:detailed_weight}

At $S = 2$ and any $J$ the coefficient of every multiple zeta value in
$\bar{\Delta}^2$ is an algebraic function of
$\lambda^{-1/2}$.\footnote{The argument shows that a solution of the equations at
a given transcendental weight is algebraic. That a solution exists at every
weight is assumed.}
The integral \eqref{eq:ordered_bose_mzv} with $\nu$ integration variables is
proportional to $\zeta(k_1 + 1, \dots, k_\nu + 1)$, whose transcendental
weight, the sum of the arguments, is at least $\nu + 1$, because $k_1 \ge 1$. The
part of the energy of fixed transcendental weight therefore receives contributions from finitely
many integrals at all orders in $\lambda^{-1/2}$. The proof is in the
ancillary note \texttt{lambda.tex}, with the derivation of the following closed
forms for the rational, $\zeta_3$ and $\zeta_5$ terms.

At weight zero $\mathbf{Q} = \mathbf{q}$ at finite coupling, the
densities $F$ and $f$ are supported at the two poles of $\mathbf{q}$, and
the conditions at the poles and the charge conditions give
\begin{equation}\label{eq:wt0_quartic}
\bar{\Delta}^2\big|_{\text{weight }0} = J^2 + 4\sqrt{\lambda}\,\mathcal{C}\,,
\qquad
\mathcal{C}^4 - \frac{2}{\sqrt{\lambda}}\,\mathcal{C}^3
- \Bigl(1 + \frac{J^2 - 1}{\lambda}\Bigr)\mathcal{C}^2
+ \frac{1}{\lambda} = 0\,,
\end{equation}
with the root $\mathcal{C} \to 1$ at $\lambda \to \infty$. At $J = 2$ the
quartic factorises into $\mathcal{C} + \lambda^{-1/2}$ and a cubic that is
linear in $\lambda^{-1/2}$, so the rational part of the Konishi dimension
lies on the rational curve
\begin{equation}\label{eq:Konishi_wt0_curve}
\frac{1}{\sqrt{\lambda}} = \frac{\mathcal{C}(\mathcal{C}^2 - 1)}
{3\mathcal{C}^2 - 1}\,, \qquad
\Delta\big|_{\text{weight }0} = 2\lambda^{1/4}
\sqrt{\mathcal{C} + \lambda^{-1/2}} - 2\,.
\end{equation}
Its expansion reproduces the rational terms of
\eqref{eq:Konishi_exact}.

At transcendental weight three only $\nu = 1$ contributes, and the coefficient of
$\zeta_3$ is the solution of the conditions at weight zero linearised around \eqref{eq:wt0_quartic} with this term as a source,
\begin{equation}\label{eq:Z3_allorder}
\bar{\Delta}^2\big|_{\zeta_3} = -\frac{4\lambda^{-1/2}
(\mathcal{C}^2 - \lambda^{-1})(4\mathcal{C}^2 + \mathcal{C} + 1)}
{\mathcal{C}(\mathcal{C} + 1)(\mathcal{C}^4 - \mathcal{C}^3\lambda^{-1/2}
- \lambda^{-1})}\,\zeta_3\,.
\end{equation}
At $J = 2$ it gives the $\zeta_3$ terms of the Konishi dimension at all
orders,
\begin{align}
\Delta\big|_{\zeta_3} &= -2\lambda^{1/4}\sqrt{\mathcal{C} + \lambda^{-1/2}}\,
\frac{\mathcal{C}^2(\mathcal{C} - 1)^2(\mathcal{C} + 1)
(4\mathcal{C}^2 + \mathcal{C} + 1)}{(2\mathcal{C}^2 - 1)
(3\mathcal{C}^2 - 1)(3\mathcal{C}^4 + 1)}\,\zeta_3 \nonumber\\
&= \lambda^{1/4}\zeta_3\Bigl(-\frac{3}{\lambda} + \frac{6}{\lambda^{3/2}}
+ \frac{1}{4\lambda^2} - \frac{11}{4\lambda^{5/2}} + \cdots\Bigr)\,,
\label{eq:Z3_allorder_Konishi}
\end{align}
which agree with the direct solution through $\lambda^{-27/4}$. The
coefficient of $\zeta_5$ is found in the same way in \texttt{expansions.tex}.

\subsection{Order \texorpdfstring{$\lambda^{-1/2}$}{1/sqrt(lambda)} for any pair
of string polynomials}
\label{sec:pair_first_order}

The energy at order $\lambda^0$ is a sum of one term for each branch point and
one for the charges \eqref{eq:two_end_mean}. At the next order each branch point
also depends on the other. The components of $\ap$ at $x = -1$ behave at large
$z$ as $e^{\pm\hat\jmath z}$ times powers of $z$ and a series in $1/z$. At
$x = 1$ the variable $1/z$ is replaced by $-z/8\pi g$ \eqref{eq:z_reflection}, so
the first term of the series multiplies the functions at $x = 1$ by
$1 + \mathcal{O}(z/g)$. This is the same as a change of the exponent,
\begin{equation}\label{eq:pair_shift}
\hat\jmath^2 \to \hat\jmath^2 + \frac{X_\mp}{\sqrt\lambda}
\end{equation}
in $c_{\pm,1}$, where $X_\mp$ is a function of the string polynomial at the other
branch point. The remaining dependence on the other branch point is through the
powers of $u$ in $\mathbf{Q}$ and $\mathbf{P}$, which contain the charges. With
the $\zeta_3$ term of \eqref{eq:energy_poles}
\begin{equation}\label{eq:pair_energy}
\begin{aligned}
\mathcal{E} &= -2(c_{+,1} + c_{-,1})
+ \frac{1}{2}\sum_{\alpha=1,2}\bigl[q_\alpha(q_\alpha + 2)
- S_\alpha(S_\alpha - 2)\bigr] \\
&\quad - \frac{1}{\sqrt\lambda}\Bigl[4(A_+ + A_-)
+ 2\,\frac{\partial c_{+,1}}{\partial\hat\jmath^2}\,X_-
+ 2\,\frac{\partial c_{-,1}}{\partial\hat\jmath^2}\,X_+ + 12L^2\zeta_3 \\
&\qquad\quad + 4\sum_{\alpha=1,2}\bigl[(S_\alpha - 1)^2 - \sigma_{+,\alpha}^2
- \sigma_{-,\alpha}^2 + 1\bigr]\bigl(U^\sigma_{+,\alpha}
+ U^\sigma_{-,\alpha}\bigr) \\
&\qquad\quad + 4\sum_{\alpha=1,2}\bigl[(q_\alpha + 1)^2 - \kappa_{+,\alpha}^2
- \kappa_{-,\alpha}^2 + 1\bigr]\bigl(U^\kappa_{+,\alpha}
+ U^\kappa_{-,\alpha}\bigr)\Bigr] + \mathcal{O}(\lambda^{-1})\,.
\end{aligned}
\end{equation}
The functions $X$, $A$, $U^\sigma$ and $U^\kappa$ with the index $\pm$ depend
only on the string polynomial at that branch point and on $\hat\jmath^2$. The
square brackets vanish when $\sigma_{+,\alpha}$ or $\sigma_{-,\alpha}$,
respectively $\kappa_{+,\alpha}$ or $\kappa_{-,\alpha}$, is $1$, and then
$U$ is not needed. The derivation is in \texttt{regge.tex}.

For the Hermite string polynomials \eqref{eq:c1_n0}, with
$\sigma + \kappa = L + 1$, the functions are
\begin{equation}\label{eq:pair_hermite}
\begin{aligned}
X &= -\frac{\kappa}{2} + \kappa\Bigl(1 - \frac{1}{L}\Bigr)\hat\jmath^2\,, \qquad
U^\sigma = \frac{3\sigma - 8L - 4\hat\jmath^2}{32}\,, \qquad
U^\kappa = \frac{3\kappa - 4L + 4\hat\jmath^2}{32}\,, \\
A &= \frac{L^3}{2} - \frac{29L^2}{32} + \frac{L}{2} - \frac{3}{32}
+ (\sigma - \kappa)\Bigl(\frac{L^2}{2} - \frac{L}{8}\Bigr)
+ \frac{3(\sigma - \kappa)^2}{32} \\
&\quad + \frac{L^2 - 1 + (3L - 1)(\sigma - \kappa)}{4}\,\hat\jmath^2
+ \frac{L}{4}\,\hat\jmath^4\,.
\end{aligned}
\end{equation}
At $L = 1$ and $\sigma = \kappa = 1$ they are $X = -1/2$ and
$A = \hat\jmath^4/4$, and \eqref{eq:pair_energy} is
\begin{equation}
\mathcal{E} = 4 + 4\hat\jmath^2 - \frac{2 + 2\hat\jmath^4 + 12\zeta_3}{\sqrt\lambda}
+ \mathcal{O}(\lambda^{-1})\,,
\end{equation}
the energy of the Konishi operator \eqref{eq:fixed_jhat_012}.

The next string polynomials are those of Appendices~\ref{sec:extra_exponents}
and~\ref{sec:exponent_sums} with $n = 1$ and equal spins, where $x_1 = 0$ and
$\sigma + \kappa = L$. For
$\sigma, \kappa \ge 2$ there are two of them with the same $c_1$
\eqref{eq:c1_n1}, so they give the same energy at order $\lambda^0$. They differ
in the sign of the square root in $c_2$ \eqref{eq:c2_n1}, and their functions in
\eqref{eq:pair_energy} are different. In terms of
\begin{equation}\label{eq:pair_fpm}
f_\pm = L(L + 2) - (\sigma - \kappa)(L + \hat\jmath^2)
\pm \sqrt{\bigl((L - 2)\hat\jmath^2 + 2L(\kappa + 1)\bigr)^2
- 16L(\sigma - 1)\hat\jmath^2}
\end{equation}
the functions of one of them are
\begin{equation}\label{eq:pair_one_exponent}
\begin{aligned}
X &= -\frac{\kappa}{2} + \Bigl(\kappa - \frac{3}{4}
- \frac{2 - \sigma + \kappa}{4L}\Bigr)\hat\jmath^2 - \frac{f_-}{4L}\,, \\
U^\sigma &= \frac{3\sigma - 8L - 4\hat\jmath^2}{32}
+ \frac{3\hat\jmath^2}{32L} + \frac{3f_+}{64L(\sigma - 1)}\,, \\
U^\kappa &= \frac{3\kappa - 4L + 4\hat\jmath^2}{32}
- \frac{3\hat\jmath^2}{32L} + \frac{3f_+}{64L(\kappa - 1)}\,, \\
A &= \frac{L^3}{2} - \frac{5L^2}{4} + \frac{L}{2}
+ (\sigma - \kappa)\Bigl(\frac{L^2}{2} - \frac{3L}{16} + \frac{3}{16}\Bigr)
+ \Bigl(\frac{L}{4} - \frac{15}{32}\Bigr)\hat\jmath^4 \\
&\quad + \Bigl[\frac{L^2}{4} - \frac{3L}{16} - \frac{13}{16} + \frac{3}{8L}
+ (\sigma - \kappa)\Bigl(\frac{3L}{4} - \frac{9}{16}
+ \frac{3}{16L}\Bigr)\Bigr]\hat\jmath^2 \\
&\quad + \Bigl(\frac{3}{16L} - \frac{1}{4}\Bigr)
\Bigl[f_+ - L(L + 2) + (\sigma - \kappa)(L + \hat\jmath^2)\Bigr]\,,
\end{aligned}
\end{equation}
and those of the other have $f_+$ and $f_-$ exchanged. For $\sigma = 1$ or
$\kappa = 1$ the expression under the square root is a square, and there is a
single string polynomial. Its functions are \eqref{eq:pair_one_exponent} with the
sign of the root for which
\begin{equation}
f_+ = 0\,, \qquad
f_- = 2\bigl[L(L + 2) - (\sigma - \kappa)(L + \hat\jmath^2)\bigr]\,.
\end{equation}
At small $\hat\jmath$ this is the negative root in \eqref{eq:pair_fpm}.
At $L = 2$ it is the string polynomial with $\sigma = \kappa = 1$ in
Appendix~\ref{sec:splitting}. At any $L$ the one with $\sigma = 1$ and
$\kappa = L - 1$ gives one of the states with $S = 2$ in
Appendix~\ref{sec:every_level}, and the one with $\sigma = L - 1$ and
$\kappa = 1$ gives one of the two vector states of the first daughters in
Appendix~\ref{sec:regge_daughters}.

These are all the string polynomials at $L = 2$, and \eqref{eq:pair_energy}
gives the last column of Table~\ref{tab:level_two}. We found
\eqref{eq:pair_hermite} and \eqref{eq:pair_one_exponent} by fitting solutions of
the linear equations of Appendix~\ref{sec:perturbation} at low $L$, and they hold
for all the solutions computed up to $L = 16$. The functions for unequal spins
and for more exponents are in \texttt{regge.tex}. With them \eqref{eq:pair_energy}
agrees with the direct solution for all the states at $L \le 4$.

\subsection{Hermite states of any spins}
\label{sec:hermite_any_spin}

The Hermite string polynomial with $\sigma = L$ and $\kappa = 1$ at both
branch points allows $q_{1,2} = 0$ and all even $S_1$ and $S_2$ between $2$ and
$2L$ \eqref{eq:spin_rule}. The states of
Appendix~\ref{sec:detailed_coefficients} are those with the largest spins,
$S_1 = S_2 = 2L$. No other string polynomial has the same limit at
$\hat\jmath = 0$, so the energies at fixed $J$ follow from those at fixed
$\hat\jmath$ with $\hat\jmath^2 = J^2/2\sqrt\lambda$. At order $\lambda^0$ and
$\lambda^{-1/2}$ they are given by \eqref{eq:pair_energy} and
\eqref{eq:pair_hermite},
\begin{equation}\label{eq:hermite_spins_12}
\begin{aligned}
(\bar\Delta^2)^{(1)} &= J^2 + 10L^2 - 6L
- \frac{1}{2}\sum_{\alpha=1,2}S_\alpha(S_\alpha - 2)\,, \\
(\bar\Delta^2)^{(2)} &= 2LJ^2 - \frac{L(26L^2 - 23L + 1)}{2}
+ \frac{5L}{4}\sum_{\alpha=1,2}S_\alpha(S_\alpha - 2) - 12L^2\zeta_3\,.
\end{aligned}
\end{equation}
The order $1/\lambda$ contains the product of the two Casimirs,
\begin{equation}\label{eq:hermite_spins_3}
\begin{aligned}
(\bar\Delta^2)^{(3)} &= \frac{J^2}{2}\Bigl[12L - 12L^2
+ \sum_{\alpha=1,2}S_\alpha(S_\alpha - 2)\Bigr]
+ \frac{L(245L^3 - 347L^2 + 124L - 6)}{4} \\
&\quad - \frac{102L^2 - 45L + 2}{16}\sum_{\alpha=1,2}S_\alpha(S_\alpha - 2)
- \frac{15}{64}\sum_{\alpha=1,2}S_\alpha^2(S_\alpha - 2)^2 \\
&\quad + \frac{5(4L - 1)}{64(L - 1)}\,S_1(S_1 - 2)S_2(S_2 - 2)
+ 6L^2(5L - 3)\zeta_3 + 30L^3\zeta_5\,,
\end{aligned}
\end{equation}
where the term with $L - 1$ in the denominator is absent at $L = 1$. This is
part of a formula for all pairs of Hermite string polynomials in
\texttt{regge.tex}, which is fitted to the solutions at $L \le 5$ and reproduces
the others computed up to $L = 14$. At $S_1 = S_2 = 2L$ these are the
polynomials \eqref{eq:Delta2_0to1} and \eqref{eq:Delta2_2to4}.

\subsection{All the states at level two}
\label{sec:detailed_modes}

Table~\ref{tab:level_two_fixed_J} gives the energies at fixed $J$ of all the
states of Table~\ref{tab:level_two} through order $1/\lambda$. They are the
expansions at $\hat\jmath^2 = J^2/2\sqrt\lambda$, except for the first two rows,
where the two string polynomials mix and the energies are the roots of the
quadratic equation \eqref{eq:n2_conic} with its next correction.

\begin{table}[htbp]
\centering
\small
\setlength{\tabcolsep}{4.5pt}
\renewcommand{\arraystretch}{1.5}
\begin{tabular}{@{}cccclll@{}}
\toprule
$S_1, S_2$ & $q_1, q_2$ & $J \ge$ & $(\bar\Delta^2)^{(1)} - J^2$
& $(\bar\Delta^2)^{(2)} + 48\zeta_3$
& $(\bar\Delta^2)^{(3)} - 240\zeta_5$ \\
\midrule
$2, 2$ & $0, 0$ & $2$ & $4$
& $\frac{1}{2}\bigl(5J^2 - 16 + 3\sqrt{J^4 - 4J^2 + 36}\bigr)$
& $6J^2 - 1 + \frac{6J^4 - 15J^2 + 54}{\sqrt{J^4 - 4J^2 + 36}} + 24\zeta_3$ \\
$2, 2$ & $0, 0$ & $4$ & $4$
& $\frac{1}{2}\bigl(5J^2 - 16 - 3\sqrt{J^4 - 4J^2 + 36}\bigr)$
& $6J^2 - 1 - \frac{6J^4 - 15J^2 + 54}{\sqrt{J^4 - 4J^2 + 36}} + 24\zeta_3$ \\
$2, 2$ & $0, 0$ & $2$ & $28$ & $4J^2 - 59$
& $-12J^2 + 407 + 168\zeta_3$ \\
\midrule
$2, 2$ & $0, 2$ & $3$ & $8$ & $4J^2 - 7$ & $8J^2 + 8 + 24\zeta_3$ \\
$2, 2$ & $2, 2$ & $4$ & $12$ & $4J^2 - 3$ & $4J^2 + 4 + 24\zeta_3$ \\
$2, 2$ & $1, 1$ & $3$, $4$ & $7$ & $\frac{1}{2}(5J^2 - 19)$
& $\frac{1}{2}(3J^2 + 13) + 24\zeta_3$ \\
$3, 3$ & $0, 0$ & $3$ & $13$ & $\frac{5}{2}J^2 - 23$
& $-\frac{15}{4}J^2 + 95 + 96\zeta_3$ \\
$3, 3$ & $1, 1$ & $3$ & $16$ & $4J^2 - 17$ & $80 + 96\zeta_3$ \\
$2, 4$ & $0, 0$ & $2$ & $24$ & $4J^2 - 39$ & $-8J^2 + 232 + 168\zeta_3$ \\
$4, 4$ & $0, 0$ & $2$ & $20$ & $4J^2 - 19$ & $-4J^2 + 92 + 168\zeta_3$ \\
\bottomrule
\end{tabular}
\caption{The coefficients \eqref{eq:Delta2_coeff_def} of the energies at level two
and fixed $J$. The states and the smallest $J$ are those of
Table~\ref{tab:level_two}.}
\label{tab:level_two_fixed_J}
\end{table}

At $S_{1,2} = 3$ the string polynomials at the two branch points are
different, and their exchange gives a second state with the same energy. For
$q_{1,2} = 0$ these are the states $9/10$, $34/35$ and $173/174$
of~\cite{Gromov:2023hzc} at $J = 3$, $4$ and $5$, whose values $22$, $29$ and
$38$ at order $\lambda^0$ are $J^2 + 13$. The next order is
\begin{equation}\label{eq:S3_odd_spin}
\begin{aligned}
(\bar\Delta^2)^{(4)}\big|_{S_{1,2}=3} &= -\frac{17}{32}J^4
+ \Bigl(\frac{507}{16} + 30\zeta_3 + 60\zeta_5\Bigr)J^2 \\
&\quad - \frac{8513}{16} - 646\zeta_3 - 2120\zeta_5 - 1260\zeta_7
- 576\zeta_3^2\,.
\end{aligned}
\end{equation}
The order $\lambda^{-2}$ for all the rows of the table is in the ancillary data
set.

\subsection{States that mix at fixed \texorpdfstring{$J$}{J}}
\label{sec:detailed_mixing}

The states with $S_{1,2} = 2$ and $q_{1,2} = 0$ at level $L$ have equal
energies at order $\lambda^0$ and split at order $\lambda^{-1/2}$, as derived in
Appendix~\ref{sec:every_level}. The coefficients $(\bar\Delta^2)^{(2)}$ are given
by the eigenvalues of $D^2_{\mathrm{odd}}$ \eqref{eq:c1_D2}, which are algebraic
functions of $J^2$. At large $J$ they are labelled by $\kappa = 1, \dots, L$. The matrix $D$ is $2\kappa J$ on
$(1 + x)^{L+\kappa}(1 - x)^{L-\kappa}$ plus terms independent of $J$ that change
$\kappa$ by one, and perturbation theory in these terms gives the eigenvalues
\begin{equation}\label{eq:D2_large_J}
\begin{aligned}
&4\kappa^2J^2 - 8\kappa^2(L^2 + L - \kappa^2) \\
&\quad - \frac{2\kappa^2}{J^2}\bigl[3L^4 + 6L^3 + L^2 - 2L
- 5(2L^2 + 2L - 1)\kappa^2 + 7\kappa^4\bigr] + \mathcal{O}(J^{-4})\,.
\end{aligned}
\end{equation}
With \eqref{eq:c1_D2} and \eqref{eq:split_allL} the energies are
\begin{align}\label{eq:S2_large_J}
(\bar\Delta^2)^{(2)} &= \Bigl[2L - \frac{3(L^2 - \kappa^2)}{2L - 1}\Bigr]J^2
- 12L^2\zeta_3 
- \frac{4L^4 - 12L^3 + L^2 - L + 12\kappa^2(L^2 + L - \kappa^2)}{2(2L - 1)} 
\nonumber\\
&\quad - \frac{3\kappa^2\bigl[3L^4 + 6L^3 + L^2 - 2L
- 5(2L^2 + 2L - 1)\kappa^2 + 7\kappa^4\bigr]}{2(2L - 1)J^2}
+ \mathcal{O}(J^{-4})\,.
\end{align}
At $L = 2$ and $\kappa = 1$ this is \eqref{eq:n2_GV_diff}. The inverse powers of
$J^2$ are the poles at $\hat\jmath = 0$ of the higher orders at fixed
$\hat\jmath$ \eqref{eq:pole_resum}.

For other charges the energies split already at order $\lambda^{-1/4}$. 
The coefficient $c_1$ of the fermionic string polynomials
\eqref{eq:c1_fermion} contains $\hat\jmath\hat\delta$, which at fixed $J$ is of
order $\lambda^{-1/4}$. The first such states have $L = 3$, $S_{1,2} = 2, 4$ and
$q_{1,2} = 0$. The two signs of $\hat\jmath\hat\delta$ mix, and the energies
at $J \ge 3$ are
\begin{equation}\label{eq:L3_quarter}
\bar\Delta^2 = 12\sqrt\lambda + J^2 + 23
\pm \frac{3\sqrt{3(J^2 - 4)}}{\lambda^{1/4}}
+ \frac{1}{\sqrt\lambda}\Bigl(\frac{9}{2}J^2 - \frac{165}{16}
- 108\zeta_3\Bigr) + \mathcal{O}(\lambda^{-3/4})\,.
\end{equation}
At large $J$ the third term is $\pm3\sqrt3\,J\lambda^{-1/4}$, the value of
$-2(c_{+,1} + c_{-,1})$ at $\hat\delta^2 = 6$.
At $J = 2$ it vanishes, and the two solutions separate at order $\lambda^{-1/2}$,
\begin{equation}\label{eq:L3_quarter_J2}
\bar\Delta^2\big|_{J = 2} = 12\sqrt\lambda + 27
+ \frac{1}{\sqrt\lambda}\Bigl(\frac{123}{16} \pm 27 - 108\zeta_3\Bigr)
+ \mathcal{O}(\lambda^{-1})\,.
\end{equation}
Only the upper sign is a state. Its next order is in \eqref{eq:dataset_example}.

At $L = 4$ with $S_{1,2} = 4$ and $q_{1,2} = 0$ two of the states that are equal
at order $\lambda^0$ have
\begin{equation}\label{eq:L4_pair}
\bar\Delta^2 = 16\sqrt\lambda + J^2 + 32 + \frac{1}{\sqrt\lambda}\Bigl(
\frac{J^2 - 6 \pm 9\sqrt{J^4 - 4J^2 + 36}}{2} - 192\zeta_3\Bigr)
+ \mathcal{O}(\lambda^{-1})\,,
\end{equation}
with the same square root as at $L = 2$ \eqref{eq:n2_Tpm_roots}. The equations
for all the states at $L \le 4$ are in the ancillary data set.

\subsection{Zeta values}
\label{sec:detailed_zeta}

The rational part of the energy is different for each state, but many of the zeta
values are the same for all states at level $L$. At order $\lambda^{-1/2}$ the
only one is $-12L^2\zeta_3$ \eqref{eq:energy_poles}. At order $1/\lambda$ there
are $\zeta_3$ and $\zeta_5$, whose coefficients depend on the state only through
$c_{+,1} + c_{-,1}$. For every pair of string polynomials and all charges they
enter $\mathcal{E}$ at fixed $\hat\jmath$ as
\begin{equation}\label{eq:zeta_jhat}
\frac{1}{\lambda}\Bigl\{-6L\,\frac{\partial}{\partial\hat\jmath^2}
\bigl[\hat\jmath^2(c_{+,1} + c_{-,1})\bigr]\zeta_3
+ 30L^2(L + \hat\jmath^2)\zeta_5\Bigr\}\,.
\end{equation}
The $\zeta_3$ term has two sources. The integrals \eqref{eq:volterra_ordered_bose}
give a correction to $\mathbf{Q}$ at $x = -1$ proportional to $\zeta_3/(gz)$,
which at $x = 1$ is linear in $z$ \eqref{eq:z_reflection}, and the same with the
branch points exchanged. As in \eqref{eq:pair_shift} this is a change of the
exponent. Together with the term $-12L^2\zeta_3$ in the energy the change is
\begin{equation}
\hat\jmath^2 \to \hat\jmath^2 + \frac{3L\zeta_3}{\lambda}\,\hat\jmath^2
\end{equation}
in $c_{\pm,1}$, which gives the terms with
$\partial c_{\pm,1}/\partial\hat\jmath^2$. The second source is the integral of
\eqref{eq:pairing_shift} that gives $-12L^2\zeta_3$ at order $\lambda^{-1/2}$. At
the next order it is $-6L(c_{+,1} + c_{-,1})\zeta_3$. The $\zeta_5$ term is from
the higher powers of the logarithm in \eqref{eq:pairing_square} and from the
double integrals in \eqref{eq:volterra_ordered_bose}, where the products
$\zeta_2\zeta_3$ cancel. The steps are in \texttt{regge.tex}.

At fixed $J$ the coefficients are those at $\hat\jmath = 0$,
\begin{equation}\label{eq:universal_zeta}
\begin{aligned}
(\bar\Delta^2)^{(2)} &= -12L^2\zeta_3 + \cdots\,, \\
(\bar\Delta^2)^{(3)} &= -6L(c_{+,1} + c_{-,1})\big|_{\hat\jmath=0}\,\zeta_3
+ 30L^3\zeta_5 + \cdots\,, \\
(\bar\Delta^2)^{(4)} &= -72L^3\zeta_3^2 - \frac{315}{4}L^4\zeta_7
+ \cdots\,,
\end{aligned}
\end{equation}
where the dots in the first two lines are rational or algebraic, and in the third
they also contain $\zeta_3$ and $\zeta_5$. The combination
$-2(c_{+,1} + c_{-,1})$ is the order $\lambda^0$ of $\mathcal{E}$ without the
charges \eqref{eq:two_end_mean}. All the rows of
Table~\ref{tab:level_two_fixed_J} are of this form. The state 87
of~\cite{Gromov:2023hzc} has $c_{+,1} + c_{-,1} = 0$ and no $\zeta_3$ in
$(\bar\Delta^2)^{(3)}$. For states that mix the second line is not derived, and
we checked it at $L \le 4$ for all rational $c_{+,1} + c_{-,1}$. The third line is
identified from the energies computed at several $L$.

The $\zeta_3$ term of $(\bar\Delta^2)^{(4)}$ is different for the states at
$S_{1,2} = 2$ and $q_{1,2} = 0$ that split at order $\lambda^{-1/2}$. The
difference between two of them is
\begin{equation}\label{eq:zeta_split}
6L\bigl[(\bar\Delta^2)^{(2)} - (\bar\Delta^2)^{(2)\prime}\bigr]\zeta_3\,,
\end{equation}
where the prime denotes the second state. This is checked at $L = 2$
and $3$.

\subsection{Pomeron and other Regge intercepts}
\label{sec:detailed_regge}

The spin at which $\bar\Delta$ vanishes gives the intercept of a Regge
trajectory \eqref{eq:regge_traj_def}, and the coefficient of $\bar\Delta^2$ there
is the diffusion coefficient $\mathcal{D}$. The trajectory of the Hermite
string polynomial follows from solving \eqref{eq:Delta2_coeff_def} for $S$ at
fixed $\bar\Delta$, as in Appendix~\ref{sec:regge_unequal_spins}. This assumes
that the polynomials hold away from even spin. Those through order $j = 5$ give, at
every twist,
\begin{align}
j_0 &= 2 - \frac{J^2}{2\lambda^{1/2}} - \frac{J^2}{4\lambda}
+ \frac{J^2(J^2 - 3)}{16\lambda^{3/2}}
+ \frac{J^2\bigl[(11 + 24\zeta_3)J^2 - 12\bigr]}{64\lambda^2}  \nonumber\\
&\quad + \frac{J^2\bigl[-2J^4 + (114 + 288\zeta_3)J^2 - 63\bigr]}
{256\lambda^{5/2}}  \nonumber\\
&\quad + \frac{J^2\bigl[-(18 + 72\zeta_3 + 120\zeta_5)J^4
+ (637 + 1536\zeta_3 + 480\zeta_5)J^2 - 216\bigr]}{512\lambda^3}
+ \mathcal{O}(\lambda^{-7/2})\,,  \nonumber\\
\mathcal{D} &= \frac{1}{2\lambda^{1/2}} + \frac{1}{4\lambda}
+ \frac{2J^2 + 3}{16\lambda^{3/2}}
+ \frac{(5 - 24\zeta_3)J^2 + 6}{32\lambda^2}
+ \frac{-2J^4 + (4 - 576\zeta_3)J^2 + 63}{256\lambda^{5/2}}  \nonumber\\
&\quad + \frac{-(45 + 132\zeta_3 - 60\zeta_5)J^4
- (173 + 1536\zeta_3 + 480\zeta_5)J^2 + 108}{256\lambda^3}
+ \mathcal{O}(\lambda^{-7/2})\,.\label{eq:regge_j0_genJ_main}
\end{align}
At $J = 2$ this is the Pomeron, for which the polynomials through order $j = 7$ give
the intercept
\begin{align}
j_0 &= 2 - \frac{2}{\lambda^{1/2}} - \frac{1}{\lambda}
+ \frac{1}{4\lambda^{3/2}} + \frac{2 + 6\zeta_3}{\lambda^2}
+ \frac{1}{\lambda^{5/2}}\Bigl(\frac{361}{64} + 18\zeta_3\Bigr)
+ \frac{1}{\lambda^3}\Bigl(\frac{511}{32} + 39\zeta_3\Bigr)  \nonumber\\
&\quad + \frac{1}{\lambda^{7/2}}\Bigl(\frac{26345}{512}
+ \frac{1485}{16}\zeta_3 - \frac{465}{8}\zeta_5 - 72\zeta_3^2\Bigr)  \nonumber\\
&\quad + \frac{1}{\lambda^4}\Bigl(\frac{12231}{64}
+ \frac{9361}{32}\zeta_3 - \frac{3025}{8}\zeta_5 - \frac{315}{8}\zeta_7
- 432\zeta_3^2\Bigr)  \nonumber\\
&\quad + \mathcal{O}(\lambda^{-9/2})\,,\label{eq:pomeron_main}
\end{align}
and the diffusion coefficient
\begin{align}
\mathcal{D} &= \frac{1}{2\lambda^{1/2}} + \frac{1}{4\lambda}
+ \frac{11}{16\lambda^{3/2}}
+ \frac{1}{\lambda^2}\Bigl(\frac{13}{16} - 3\zeta_3\Bigr)
+ \frac{1}{\lambda^{5/2}}\Bigl(\frac{47}{256} - 9\zeta_3\Bigr)
- \frac{1}{\lambda^3}\Bigl(\frac{163}{32} + \frac{129}{4}\zeta_3
+ \frac{15}{4}\zeta_5\Bigr)  \nonumber\\
&\quad - \frac{1}{\lambda^{7/2}}\Bigl(\frac{66781}{2048}
+ \frac{3621}{32}\zeta_3 - \frac{405}{16}\zeta_5 - 54\zeta_3^2\Bigr)
 \nonumber\\
&\quad - \frac{1}{\lambda^4}\Bigl(\frac{21265}{128}
+ \frac{27007}{64}\zeta_3 - \frac{13105}{64}\zeta_5
- \frac{1575}{128}\zeta_7 - 324\zeta_3^2\Bigr)  \nonumber\\
&\quad + \mathcal{O}(\lambda^{-9/2})\,.\label{eq:pomeron_D_main}
\end{align}
The first correction to the intercept is that of~\cite{Brower:2006ea}. The orders
through $\lambda^{-2}$ were obtained from the slope and the semiclassical folded
string~\cite{Costa:2012cb,Kotikov:2013xu,Brower:2013jga} and those through
$\lambda^{-3}$ with the fitted curvature~\cite{Gromov:2014bva}, and they agree
with \eqref{eq:pomeron_main}. The later orders are new.%
\footnote{The intercept at general twist of~\cite{Brower:2014wha} agrees
with~\eqref{eq:regge_j0_genJ_main} through $\lambda^{-5/2}$, up to a sign in one of
the two places where the order $\lambda^{-2}$ is written, and differs by $J^6/32$
at order $\lambda^{-3}$. The rational part of the coefficient of $S^3$ in
$(\bar\Delta^2)^{(3)}$ is $-9/16$ in \eqref{eq:Delta2_2to4} and
in~\cite{Gromov:2014bva} and $-17/16$ in~\cite{Brower:2014wha}. At $J = 2$ this
accounts for the rational term $447/32$ of the review~\cite{Kotikov:2014gia} in
place of $511/32$ in \eqref{eq:pomeron_main}.}
The expansion continues to order $\lambda^{-9/2}$ at general twist and
$\lambda^{-11/2}$ for the Pomeron in \texttt{regge.tex}.

The first Odderon intercept is identified
in~\cite{Brower:2014wha,%
Brower:2008cy} with
$j_0 - 1$ at $J = 4$, and \eqref{eq:regge_j0_genJ_main} gives
\begin{equation}\label{eq:odderon_main}
\begin{aligned}
j_0 - 1 &= 1 - \frac{8}{\lambda^{1/2}} - \frac{4}{\lambda}
+ \frac{13}{\lambda^{3/2}} + \frac{41 + 96\zeta_3}{\lambda^2}
+ \frac{1}{\lambda^{5/2}}\Bigl(\frac{1249}{16} + 288\zeta_3\Bigr) \\
&\quad + \frac{1}{\lambda^3}\Bigl(\frac{671}{4} + 192\zeta_3
- 720\zeta_5\Bigr) + \mathcal{O}(\lambda^{-7/2})\,.
\end{aligned}
\end{equation}
The rational term at order $\lambda^{-3}$ is $671/4$ and not the $159/4$
of~\cite{Brower:2014wha}, because of the coefficient of $S^3$ in
$(\bar\Delta^2)^{(3)}$.
At twist three the intercept was computed numerically from the quantum spectral
curve in~\cite{Klabbers:2023zdz}, and the expansion through $\lambda^{-9/2}$
agrees with it to the printed digits for $g \ge 3$. The intercepts of the
daughter trajectories are in Appendix~\ref{sec:regge_limit}.

\subsection{Ancillary notebooks and datasets}
\label{sec:dataset}

Three Mathematica notebooks and their data files contain the string polynomials
and energies that are too long or too numerous to print, in the notation of this paper.
Their main functions are in Table~\ref{tab:notebook_functions}.

The notebook \texttt{tau\_curves.nb} has the curves \eqref{eq:c1_curve} for all
$\sigma_{1,2}$ and $\kappa_{1,2}$ through $L = 8$, written in terms of $c_1$ and
$\hat\rho$ \eqref{eq:rhohat}, and the string polynomials on them through $L = 6$. For
each of the $219$ states of~\cite{Gromov:2023hzc} it also gives the string polynomials at
$u = \pm2g$ allowed by its charges \eqref{eq:spin_rule} and compares the energy at order
$\lambda^0$ \eqref{eq:two_end_mean} with the value found there. For $L \le 6$ it also
has the matrices in \texttt{taus.tex} whose eigenvalues are conjectured to be the
values of $c_1$.

The notebook \texttt{tau\_perturbation.nb} starts from a left-right symmetric string
polynomial at $\hat\jmath = 0$, such as \eqref{eq:Hermite_PQD} or \eqref{eq:Pn_def}. It
verifies the conditions \eqref{eq:TN_poly_z} and \eqref{eq:current_poly_id} at leading
order and finds $N_1$ and $N_2$ \eqref{eq:NJ_ansatz}. For $\sigma = 1$ and $2$ it solves
\eqref{eq:finite_laurent_poly} and \eqref{eq:finite_current_modD2} order by order in the
expansion \eqref{eq:pole_side_series} at fixed $J$. The first $n$ corrections give
$\bar\Delta^2$ through order $\lambda^{(1 - n)/2}$ \eqref{eq:Delta2_coeff_def}. For states
with the same energy at order $\lambda^0$ the expansion stops at the order that separates
them, which at $L = 2$ and $S = 2$ is \eqref{eq:n2_Tpm_roots}.

The notebook \texttt{energy\_curves.nb} gives the energies through order
$\lambda^{-2}$. The states with the same charges and the same energy at order
$\lambda^0$ \eqref{eq:two_end_mean} are the roots of one polynomial equation, as in
\eqref{eq:n2_conic}, whose coefficients are polynomials in $J$. The data file has the $676$ equations at
$L \le 4$, and they give all the states for every $J$. The coefficients were
interpolated in $J$ from exact solutions, and each equation was verified at a value of
$J$ which is not used in the interpolation. The notebook finds the roots, removes
those that are not states at small $J$, such as the lower sign in
\eqref{eq:L3_quarter_J2}, and gives the energies with $\sigma_{1,2}$
and the $SO(5)$ representation at each branch point. The coefficients are printed as
exact numbers when they contain only rational numbers, square roots and zeta values.

As an example, at $L = 3$ there are three states with $S_1 = 2$, $S_2 = 4$,
$q_{1,2} = 0$ and $J = 2$,
\begin{equation}\label{eq:dataset_example}
\begin{aligned}
(\sigma_1, \sigma_2) = (1, 2)\,:\quad \bar\Delta^2
&= 12\sqrt\lambda + 27
+ \frac{1}{\sqrt\lambda}\Bigl(\frac{555}{16} - 108\zeta_3\Bigr) \\
&\quad + \frac{1}{\lambda}\Bigl(\frac{14009}{128} + 243\zeta_3
+ 810\zeta_5\Bigr) + \mathcal{O}(\lambda^{-3/2})\,, \\
(\sigma_1, \sigma_2) = (2, 2)\,:\quad \bar\Delta^2
&= 12\sqrt\lambda + 36
- \frac{1}{\sqrt\lambda}\bigl(72 + 108\zeta_3\bigr) \\
&\quad + \frac{1}{\lambda}\bigl(749 + 324\zeta_3 + 810\zeta_5\bigr)
+ \mathcal{O}(\lambda^{-3/2})\,, \\
(\sigma_1, \sigma_2) = (3, 3)\,:\quad \bar\Delta^2
&= 12\sqrt\lambda + 72
- \frac{1}{\sqrt\lambda}\bigl(195 + 108\zeta_3\bigr) \\
&\quad + \frac{1}{\lambda}\bigl(2358 + 648\zeta_3 + 810\zeta_5\bigr)
+ \mathcal{O}(\lambda^{-3/2})\,,
\end{aligned}
\end{equation}
with the same $\sigma_{1,2}$ at the two branch points. The first is the upper sign in
\eqref{eq:L3_quarter_J2}. The notebook has two more orders.

At $L = 5, \dots, 15$ there are $1173$ equations for states with $q_{1,2} = 0$. Each
is marked by whether it contains all the solutions with its charges and leading
energy, which is not known for most of those at $L \ge 9$. For some charges at
$L = 5, \dots, 8$ the energies are only at single values of $J$. At
$L = 16, \dots, 24$ the states have $J = 2$ and $S_{1,2} = 2L - 4$, $2L - 6$ and
$2L - 8$. The equations for the leading trajectory and for the first and second
daughters \eqref{eq:regge_daughter_def} have $L$ as a variable. They are fitted to
exact solutions at several $L$. They reach order $\lambda^{-2}$ on the leading
trajectory and for the first daughters with the same string polynomial at the two
branch points, and order $\lambda^{-1/2}$ for the others.

The same notebook has the polynomials $(\bar\Delta^2)^{(j)}$ in $S$ and $J$
\eqref{eq:Delta2_coeff_def} for the Hermite string polynomial at the two branch points.
They continue \eqref{eq:Delta2_0to1}, \eqref{eq:Delta2_2to4} and \eqref{eq:Delta2_5to6}, in
full through order $j = 8$ and through weight nine at $j = 9$ and $10$. The leading Regge
trajectory that follows from them is given through order $\lambda^{-9/2}$, with the
intercept \eqref{eq:regge_j0_genJ_main}.

The Konishi dimension is in the data file \texttt{konishi-numerical.csv}. It has $20$
coefficients to $40$ digits, and the first ten are those of \eqref{eq:Konishi_exact}.

\begin{table}[htbp]
\centering
\renewcommand{\arraystretch}{1.15}
\begin{tabular}{@{}lp{0.47\textwidth}@{}}
\toprule
function & result \\
\midrule
\multicolumn{2}{@{}l}{\texttt{tau\_curves.nb}} \\
\texttt{P[L, \{$\sigma_1$, $\sigma_2$\}, \{$\kappa_1$, $\kappa_2$\}]}
& the polynomial in \eqref{eq:c1_curve} \\
\texttt{$\tau$[L, \{$\sigma_1$, $\sigma_2$\}, \{$\kappa_1$, $\kappa_2$\}]}
& $\tau(z^2)$ as a function of $c_1$ and $\hat\rho$ \\
\texttt{C1Matrix[L, \{$\sigma_1$, $\sigma_2$\}, \{$\kappa_1$, $\kappa_2$\}]}
& matrix with the eigenvalues $c_1$ \\
\texttt{GHJSState[n]} & string polynomials of state $n$
of~\cite{Gromov:2023hzc} \\
\midrule
\multicolumn{2}{@{}l}{\texttt{tau\_perturbation.nb}} \\
\texttt{TestTau[$\tau$, z, $\sigma$]} & test of \eqref{eq:TN_poly_z} and \eqref{eq:current_poly_id} \\
\texttt{SolveN1N2[$\tau$, z, $\sigma$]} & $N_1$ and $N_2$ \\
\texttt{PerturbTau[$\tau$, z, $\sigma$, J, n]} & the first $n$ corrections to
$\tau$, $N_{1,2}$ and $\bar\Delta^2$ \eqref{eq:pole_side_series} \\
\texttt{PerturbSummary[$\tau$, z, $\sigma$, J, n]} & table of $\bar\Delta^2$ through order
$\lambda^{(1 - n)/2}$ \\
\midrule
\multicolumn{2}{@{}l}{\texttt{energy\_curves.nb}} \\
\texttt{ListStates[L, J]} & the states and their energies \eqref{eq:two_end_mean} \\
\texttt{StateEnergies[L, \{$S_1$, $S_2$\}, \{$q_1$, $q_2$\}, J]}
& energies through order $\lambda^{-2}$ \\
\texttt{EnergyCurve[L, \{$S_1$, $S_2$\}, \{$q_1$, $q_2$\}, X0]}
& equation at fixed $J$ \eqref{eq:n2_conic}, where \texttt{X0} is the sum of
$z_{\pm,*}^2$ in \eqref{eq:two_end_mean} \\
\texttt{FixedJhatCurves[L, \{$S_1$, $S_2$\}, \{$q_1$, $q_2$\}]}
& equations at fixed $\hat\jmath$ \eqref{eq:n2_sum}, for $L \le 4$ \\
\texttt{DaughterCurve[r, i, L]} & equations for $S_{1,2} = 2L - 2r$ \eqref{eq:regge_daughter_def}, $r \le 2$ \\
\texttt{Delta2[j]} & $(\bar\Delta^2)^{(j)}$ of \eqref{eq:Delta2_coeff_def}, $j \le 8$ \\
\bottomrule
\end{tabular}
\caption{The main functions in the notebooks.}
\label{tab:notebook_functions}
\end{table}

\endgroup

\bibliographystyle{utphys2}
\bibliography{refs}

\end{document}